\pdfoutput=1
\documentclass{swe-survey}
\usepackage{adjustbox}
\usepackage{flafter}
\usepackage[section]{placeins}
\usepackage{pgfplots}
\pgfplotsset{compat=1.18}

\newcommand{\TableHeader}[1]{\textbf{\sffamily\color{Ink}#1}}

\newcommand{\sweRQ}[1]{\mbox{\textbf{RQ#1}}}
\newcommand{\shortcite}[1]{\mbox{\citeauthor{#1}, \citeyear{#1}}}

\newcommand{\figwork}[2]{\hyperlink{cite.#1}{\mbox{#2}}}

\newtcolorbox{sweinsight}[1]{enhanced,breakable,
  frame hidden,colback=PaperTint,boxrule=0pt,arc=0pt,
  borderline west={1.5pt}{0pt}{AccentTeal},
  left=9pt,right=9pt,top=6pt,bottom=6pt,
  fonttitle=\small\sffamily\bfseries,coltitle=AccentTeal,
  colbacktitle=PaperTint,title={#1},fontupper=\small,
  before={\par\Needspace{8\baselineskip}},after skip=9pt}

\providecommand{\firabook}{}
\newcommand{\figtitle}{\normalfont\bfseries}
\newcommand{\figtext}{\sffamily\firabook}
\newcommand{\fignote}{\rmfamily\itshape}

\usetikzlibrary{shadows.blur}
\tikzset{swecardshadow/.style={blur shadow={shadow blur steps=8,shadow xshift=.5pt,shadow yshift=-.9pt,shadow blur radius=1.6pt,shadow opacity=22}}}
\tikzset{
  swebox/.style={draw=#1!65!Ink,fill=#1!5!white,
    rounded corners=1.5pt,line width=.5pt,align=left,
    inner sep=5pt,font=\figtext\small,
    execute at begin node={\hyphenpenalty=10000\exhyphenpenalty=10000}},
  sweflow/.style={-{Latex[length=1.8mm]},draw=MutedText,line width=.65pt},
  swetag/.style={font=\figtext\footnotesize,text=MutedText,align=center},
  swehead/.style={font=\figtitle\small,text=Ink,align=left}}

\DeclareRobustCommand{\TableTag}[2]{\begingroup\setlength{\fboxsep}{1.6pt}%
  \colorbox{#1!10}{\textcolor{#1}{\sffamily\bfseries\fontsize{7.2}{8}\selectfont\strut #2}}\endgroup}
\DeclareRobustCommand{\ScopeTag}[1]{\ifstrequal{#1}{BR}{\TableTag{MutedText}{BR}}{%
  \ifstrequal{#1}{LS}{\TableTag{AccentIndigo}{LS}}{%
  \ifstrequal{#1}{CW}{\TableTag{AccentTeal}{CW}}{\TableTag{AccentAmber}{HY}}}}}
\newcommand{\ShadeFirst}[2]{\multicolumn{1}{@{}>{\columncolor{PaperTint}[0pt][\tabcolsep]}L{#1}}{#2}}
\newcommand{\ShadeMid}[2]{\multicolumn{1}{>{\columncolor{PaperTint}[\tabcolsep][\tabcolsep]}L{#1}}{#2}}
\newcommand{\ShadeLast}[2]{\multicolumn{1}{>{\columncolor{PaperTint}[\tabcolsep][0pt]}L{#1}@{}}{#2}}
\newcommand{\TableGroup}[2]{\rowcolor{PaperTint}[0pt][\tabcolsep]%
  \multicolumn{#1}{@{}l}{\strut\sffamily\bfseries\color{Ink}#2}}

\colorlet{TableCiteColor}{AccentBlue!72!white}
\colorlet{TableRuleLight}{RuleGray!60}
\definecolor{AccentIndigo}{HTML}{5B5C94}
\newcommand{\TableSetup}{\footnotesize\setlength{\tabcolsep}{4pt}%
  \renewcommand{\arraystretch}{1.2}\hypersetup{citecolor=TableCiteColor}}
\newcommand{\TableSetupCompact}{\footnotesize\setlength{\tabcolsep}{3.5pt}%
  \renewcommand{\arraystretch}{1.05}\hypersetup{citecolor=TableCiteColor}}
\newcommand{\RowRule}{\arrayrulecolor{TableRuleLight}\specialrule{.3pt}{1pt}{1.2pt}\arrayrulecolor{RuleGray}}
\newcommand{\ShadeRuleIn}{\arrayrulecolor{TableRuleLight}\specialrule{.3pt}{1pt}{0pt}\noalign{{\color{PaperTint}\hrule height 1.2pt}}\arrayrulecolor{RuleGray}}
\newcommand{\ShadeRuleMid}{\noalign{{\color{PaperTint}\hrule height 1pt}}\arrayrulecolor{TableRuleLight}\specialrule{.3pt}{0pt}{0pt}\noalign{{\color{PaperTint}\hrule height 1.2pt}}\arrayrulecolor{RuleGray}}
\newcommand{\ShadeRuleOut}{\noalign{{\color{PaperTint}\hrule height 1pt}}\arrayrulecolor{TableRuleLight}\specialrule{.3pt}{0pt}{1.2pt}\arrayrulecolor{RuleGray}}
\newcommand{\swetcsep}{}
\newcommand{\swetcitem}[1]{\swetcsep\mbox{\citealp{#1}}\def\swetcsep{; }}
\DeclareRobustCommand{\TabCite}[1]{{\color{MutedText}(\def\swetcsep{}\forcsvlist{\swetcitem}{#1})}}
\DeclareRobustCommand{\RoleTag}[1]{\ifstrequal{#1}{ACT}{\TableTag{AccentTeal}{ACT}}{%
  \ifstrequal{#1}{PV}{\TableTag{AccentBlue}{PV}}{\TableTag{AccentAmber}{#1}}}}

\newcounter{definition}[section]
\renewcommand{\thedefinition}{\thesection.\arabic{definition}}
\crefname{definition}{Definition}{Definitions}
\Crefname{definition}{Definition}{Definitions}
\newenvironment{swedefinition}[1]
  {\par\addvspace{6pt}\refstepcounter{definition}%
   \noindent{\sffamily\bfseries\color{AccentTeal}Definition~\thedefinition}\ %
   {\sffamily\bfseries\color{Ink}(#1).}\ \ignorespaces}
  {\par\addvspace{6pt}}

\title{Long-Horizon Software Engineering Agents: From Tasks to Projects}
\author{Yanlin Li, Tianjie Ju, Kaixin Li, Yuchen Tian, Shidong Cao, Zhiyong Huang, Yanyu Chen,
  Xiangru Jian, Yan Yang, Pengfei Zhou, Meng Luo, Ziyang Luo, Hongzhan Lin}
\swedisplaytitle{Long-Horizon Software Engineering Agents}
\swesubtitle{From Tasks to Projects}

\sweauthors{%
  \begingroup
  \renewcommand{\arraystretch}{1}
  \begin{tabular}{@{}c@{}}
    Yanlin Li\sweaffilmark{1}\hspace{0.5em}%
    Tianjie Ju\sweaffilmark{1}\hspace{0.5em}%
    Kaixin Li\sweaffilmark{1}\hspace{0.5em}%
    Yuchen Tian\sweaffilmark{2}\hspace{0.5em}%
    Shidong Cao\sweaffilmark{2}\hspace{0.5em}%
    Zhiyong Huang\sweaffilmark{1}\hspace{0.5em}%
    Yanyu Chen\sweaffilmark{3}\\[3pt]
    Xiangru Jian\sweaffilmark{4}\hspace{0.5em}%
    Yan Yang\sweaffilmark{5}\hspace{0.5em}%
    Pengfei Zhou\sweaffilmark{1}\hspace{0.5em}%
    Meng Luo\sweaffilmark{1}\hspace{0.5em}%
    Ziyang Luo\sweaffilmark{2}\hspace{0.5em}%
    Hongzhan Lin\sweaffilmark{1,$\dagger$}
  \end{tabular}
  \endgroup}

\sweaffiliations{%
  \begingroup
  \renewcommand{\arraystretch}{1}
  \begin{tabular}{@{}c@{}}
    \sweaffilmark{1}\,National University of Singapore\hspace{3mm}%
    \sweaffilmark{2}\,Hong Kong Baptist University\hspace{3mm}%
    \sweaffilmark{3}\,The Chinese University of Hong Kong\\[3pt]
    \sweaffilmark{4}\,University of Waterloo\hspace{3mm}%
    \sweaffilmark{5}\,The Australian National University
  \end{tabular}
  \endgroup}

\swecontributions{%
  \textsuperscript{$\dagger$}Corresponding author.}

\sweprojecturl{https://LongHorizonSWE.github.io}
\swegithuburl{https://github.com/LongHorizonSWE/Awesome-LongHorizonSWE}
\swecontact{%
  \href{mailto:yanlin.li@u.nus.edu}{\nolinkurl{yanlin.li@u.nus.edu}},\enspace
  \href{mailto:danielhzlin@nus.edu.sg}{\nolinkurl{danielhzlin@nus.edu.sg}}}

\hypersetup{
  pdftitle={Long-Horizon Software Engineering Agents: From Tasks to Projects},
  pdfauthor={Yanlin Li, Tianjie Ju, Kaixin Li, Yuchen Tian, Shidong Cao, Zhiyong Huang, Yanyu Chen, Xiangru Jian, Yan Yang, Pengfei Zhou, Meng Luo, Ziyang Luo, Hongzhan Lin},
  pdfsubject={Persistent project state, agent mechanisms, and evaluation},
  pdfkeywords={Software engineering agents, long-horizon agents, continuing projects, survey}}

\begin{document}
\newgeometry{left=23mm,right=23mm,top=17mm,bottom=16mm,
  headheight=21pt,headsep=7mm,footskip=12mm}
\maketitle
\begin{abstract}
Software engineering agents can now navigate repositories, run tests, and resolve many real GitHub issues. Most evaluations, however, score each issue in isolation and discard the agent's patch afterward, whereas real projects accumulate: today's changes constrain tomorrow's work. This work examines
what changes when an agent must keep working on software it has already
produced. We compare evaluation protocols on two axes: who produces the state that the next request starts from, and whether behavior accepted earlier is checked again. The axes separate settings that otherwise look alike. Controlled comparisons show that agents succeed markedly less often when
they build on their own earlier work, and that retaining the earlier conversation does not
close this gap. Along these axes, we organize runtime mechanisms, training
methods, and evaluation practice, and find that training remains almost
entirely within single requests while evaluation lacks a common way to report
what is kept across them. We propose measures of retained functionality and of
conformance to active requirements, both defined over a record of obligations, and outline open problems that center on selective revision: keeping useful code and knowledge while correcting what
later changes invalidate. We hope this work helps software engineering agents
grow from solving isolated tasks into sustaining projects.
\end{abstract}
\sweresources
\noindent\input{figures/project-continuity}%
\par
\restoregeometry
\swecontents
\section{Introduction}
\label{sec:introduction}

\subsection{Motivation and Scope}
\label{sec:motivation}

A software change is both an answer to today's request and part of the starting
point for tomorrow's work. Adding an API constrains its future callers,
changing a schema affects migration and compatibility, and accepting a
workaround can create a maintenance obligation. Software engineering (SWE)
agents built on large language models (LLMs), such as SWE-agent
\citep{arxiv240515793} and OpenHands \citep{arxiv240716741}, now navigate
repositories, edit code, and execute tests and other programs. They are usually
judged on whether they complete one request. The harder question is what
happens when they must continue working on software they have already changed.

Repository benchmarks made realistic issue resolution measurable by turning real GitHub issues into executable repository-level tasks
\citep{arxiv231006770}. Each task starts from a prepared snapshot, and the
agent's patch is discarded once it has been scored. Success on such
independently evaluated issues leaves open what happens afterward: a patch may
satisfy the current tests while introducing an assumption that makes the next
change difficult, a useful summary may become misleading after an API revision,
and a completed feature may regress after subsequent changes to the same codebase.
Recent evaluation protocols make such consequences observable by retaining agent-produced
code across dependent issues, as in ChainSWE \citep{arxiv260702606}, across
evolving specifications, as in SlopCodeBench \citep{arxiv260324755}, or across
dependency-structured development units, as in LoopsBench
\citep{arxiv260800267}. On the same ChainSWE issue sequences, every one of the 21 reported combinations of model and configuration resolves fewer issues when it builds on its own earlier patches than when earlier issues carry the fixes that the project's developers merged, and retaining the earlier conversation does not consistently recover the loss (\cref{sec:software-evolution}). SWE-Milestone \citep{arxiv260313428} reports the same pattern for its milestones. Interactive protocols add another source of continuity by
progressively revealing new requirements \citep{arxiv260630573} or by
introducing changes to the shared workspace that the agent does not make
itself \citep{arxiv260802499}.

We study \emph{long-horizon software engineering} through the dependencies that persist from one change to the next: which earlier decisions still matter, and what must
later work preserve or revise? Duration, context length, and action count
describe useful aspects of task scale, but they do not identify what must
survive. A short sequence of dependent changes can expose a failure that a much
longer batch of independent tasks never reaches.
\Cref{fig:project-continuity} illustrates such dependencies with an API change.
Pagination added for the first request shapes a later export, which must
traverse every page, and a compatibility request, which revisits how old
clients are served. The project keeps what earlier decisions produced, while the agent may hold only a partial
account of why they were made, and the code and that account can go wrong independently.

\subsection{Research Questions}
\label{sec:research-questions}

Viewing long-horizon work through persistent dependencies changes how agent
mechanisms should be compared. Each mechanism acts on a different consequence of earlier work: context and memory carry information that a later change can make obsolete, planning and coordination track dependencies that stay active across changes, execution and verification reveal when earlier work has become invalid, and learning prepares agents to recover from states shaped by prior decisions. The benefit of adding memory, planning, or feedback therefore depends on which persistent dependencies a mechanism helps preserve, revise, or recover from. We connect task protocols,
runtime mechanisms, learning, and evaluation through three research questions:

\textbf{\sweRQ{1}: What must persist for an agent to continue a software project?}
Which artifacts, requirements, and retained knowledge connect earlier decisions
to later work, and which benchmark protocols preserve those connections?

\textbf{\sweRQ{2}: How do agents preserve useful progress while revising invalidated work?}
How do context, execution, planning, verification, and learning interact, and
under what conditions do memory, coordination, or feedback help?

\textbf{\sweRQ{3}: How can reliable progress across changes be measured?}
How can evaluation separate local success from retained functionality,
conformance to active requirements, successful recovery, operational cost, and handoff quality?

\begin{figure}[!htb]
\centering
\begin{adjustbox}{max width=\linewidth}
\begin{tikzpicture}[x=1cm,y=1cm,
  head/.style={swebox=#1,swecardshadow,minimum height=1.45cm,align=center,font=\figtitle\footnotesize},
  leaf/.style={swebox=#1,align=flush left,font=\figtext\scriptsize,anchor=north}]
\node[swebox=Ink,swecardshadow,text width=8.6cm,align=center,font=\figtitle\small] (root) at (8.21,1.6) {Long-horizon software engineering agents};
\node[head=AccentTeal,text width=3.85cm] (c1) at (2.112,0) {Tasks and benchmarks\\ \S\ref{sec:tasks}};
\node[head=AccentTeal,text width=4.35cm] (c2) at (6.886,0) {Harness design\\ \S\ref{sec:harness}};
\node[head=AccentTeal,text width=3.0cm] (c3) at (11.235,0) {Training and adaptation\\ \S\ref{sec:training}};
\node[head=AccentTeal,text width=2.824cm] (c4) at (14.821,0) {Evaluation\\ \S\ref{sec:evaluation-reliability}};
\foreach \n in {c1,c2,c3,c4} {\draw[draw=MutedText,line width=.6pt] (root.south) -- (\n.north);}
\node[leaf=AccentTeal,draw=none,fill=none,text width=3.85cm] (l1) at (2.112,-0.9) {\textbf{\color{AccentTeal!75!Ink}Repository issue resolution}\\ \figwork{arxiv231006770}{SWE-bench}; \figwork{title08db4697b5e72161}{SWE-bench Verified}; \figwork{arxiv250402605}{Multi-SWE-bench}; \figwork{arxiv241003859}{SWE-bench Multimodal}; \figwork{arxiv250916941}{SWE-Bench Pro}; \figwork{arxiv260707946}{DeepSWE}; \figwork{arxiv250212115}{SWE-Lancer}; \figwork{arxiv250523419}{SWE-bench-Live}\\[3pt]
  \textbf{\color{AccentTeal!75!Ink}Feature and project development}\\ \figwork{arxiv250306680}{FEA-Bench}; \figwork{arxiv260210975}{FeatureBench}; \figwork{arxiv260211103}{GameDevBench}; \figwork{arxiv260201655}{ProjDevBench}; \figwork{arxiv251212730}{NL2Repo-Bench}; \figwork{arxiv241201769}{Commit0}; \figwork{arxiv260503546}{ProgramBench}; \figwork{arxiv260521384}{SpecBench}; \figwork{arxiv260517526}{SaaSBench}; \figwork{arxiv260504637}{SWE-WebDevBench}; \figwork{arxiv260607682}{SWE-Marathon}\\[3pt]
  \textbf{\color{AccentTeal!75!Ink}Operations and security}\\ \figwork{arxiv260111868}{Terminal-Bench}; \figwork{arxiv260111077}{ABC-Bench}; \figwork{arxiv260605249}{SWE-InfraBench}; \figwork{arxiv260802001}{VulnGym}; \figwork{arxiv250922097}{SecureVibeBench}; \figwork{arxiv260604460}{CyberGym-E2E}; \figwork{arxiv260304915}{EVMbench}; \figwork{arxiv260415384}{LinuxArena}\\[3pt]
  \textbf{\color{AccentTeal!75!Ink}Software maintenance and evolution}\\ \figwork{arxiv251218470}{SWE-EVO}; \figwork{arxiv260515846}{RoadmapBench}; \figwork{arxiv260514415}{SWE-Chain}; \figwork{arxiv260702606}{ChainSWE}; \figwork{arxiv260324755}{SlopCodeBench}; \figwork{arxiv260800267}{LoopsBench}; \figwork{arxiv251100839}{CodeClash}; \figwork{arxiv260935357}{RepoReuse}; \figwork{arxiv260313428}{SWE-Milestone}; \figwork{arxiv260613681}{EvoArena}; \figwork{arxiv250700014}{SWE-Bench-CL}\\[3pt]
  \textbf{\color{AccentTeal!75!Ink}Interaction and external change}\\ \figwork{arxiv250213069}{Ambig-SWE}; \figwork{arxiv260630573}{SWE-INTERACT}; \figwork{arxiv260629957}{SWE-Together}; \figwork{arxiv241214161}{TheAgentCompany}; \figwork{arxiv260524110}{EvoCode-Bench}; \figwork{arxiv260619613}{StaminaBench}; \figwork{arxiv260802499}{SWE-Touch}};
\node[leaf=AccentTeal,draw=none,fill=none,text width=4.35cm] (l2) at (6.886,-0.9) {\textbf{\color{AccentTeal!75!Ink}Execution and environment management}\\ \figwork{arxiv240201030}{CodeAct}; \figwork{arxiv240515793}{SWE-agent}; \figwork{arxiv240716741}{OpenHands}; \figwork{arxiv260901481}{Harness-of-Harness}; \figwork{arxiv260527922}{Harness-Bench}; \figwork{arxiv240405427}{AutoCodeRover}; \figwork{arxiv250200350}{OrcaLoca}; \figwork{arxiv240802232}{SpecRover}; \figwork{arxiv250213681}{Repo2Run}; \figwork{arxiv260200592}{DockSmith}; \figwork{arxiv260203419}{SWE-World}; \figwork{arxiv260428138}{Crab}; \figwork{arxiv260522781}{DeltaBox}; \figwork{arxiv260801964}{LongHorizon-Harness}\\[3pt]
  \textbf{\color{AccentTeal!75!Ink}Context and memory management}\\ \figwork{arxiv230312570}{RepoCoder}; \figwork{arxiv241014684}{RepoGraph}; \figwork{arxiv260116746}{SWE-Pruner}; \figwork{arxiv231008560}{MemGPT}; \figwork{arxiv230311366}{Reflexion}; \figwork{arxiv250925140}{ReasoningBank}; \figwork{arxiv250610484}{ExpeRepair}; \figwork{arxiv250523422}{CTIM-Rover}; \figwork{arxiv260613681}{EvoMem}; \figwork{arxiv260923570}{VibeMemBench}; \figwork{arxiv260820664}{DreamBench-SWE}; \figwork{arxiv250923586}{AgentDiet}; \figwork{arxiv260800808}{Ledger}; \figwork{arxiv260602875}{Handoff Debt}; \figwork{arxiv260804278}{EA-Graph}\\[3pt]
  \textbf{\color{AccentTeal!75!Ink}Planning and multi-agent coordination}\\ \figwork{arxiv230912499}{CodePlan}; \figwork{arxiv241020285}{SWE-Search}; \figwork{arxiv250114723}{CodeMonkeys}; \figwork{arxiv240601304}{CodeR}; \figwork{arxiv240701489}{Agentless}; \figwork{arxiv240611638}{MASAI}; \figwork{arxiv260326458}{ManagerWorker}; \figwork{arxiv230707924}{ChatDev}; \figwork{arxiv230800352}{MetaGPT}; \figwork{arxiv240317927}{MAGIS}; \figwork{arxiv260321489}{CAID}; \figwork{arxiv260810450}{Genesis}; \figwork{arxiv260222124}{SWE-Prot\'{e}g\'{e}}; \figwork{arxiv250723348}{SWE-Debate}; \figwork{arxiv250313657}{MAST}\\[3pt]
  \textbf{\color{AccentTeal!75!Ink}Verification and failure recovery}\\ \figwork{arxiv230400385}{ChatRepair}; \figwork{arxiv240317134}{RepairAgent}; \figwork{arxiv260726777}{CodeSpec}; \figwork{arxiv240612952}{SWT-Bench}; \figwork{arxiv240316218}{CoverUp}; \figwork{arxiv260401518}{PROBE}; \figwork{arxiv260921190}{SWE-Proof}; \figwork{arxiv260104171}{Agentic Rubrics}; \figwork{arxiv260808950}{RETRACE}; \figwork{arxiv260932616}{CAVE-Bench}\\[3pt]
  \textbf{\color{AccentTeal!75!Ink}Security and access control}\\ \figwork{arxiv240302691}{InjecAgent}; \figwork{arxiv240613352}{AgentDojo}; \figwork{arxiv251023675}{QueryIPI}; \figwork{arxiv260607131}{MalSkillBench}; \figwork{arxiv251216962}{MemoryGraft}; \figwork{arxiv260727080}{MemSecBench}; \figwork{arxiv260913889}{PMPA}; \figwork{arxiv241216682}{Task Shield}; \figwork{arxiv250318666}{AgentSpec}; \figwork{arxiv240304960}{IsolateGPT}; \figwork{arxiv251021236}{AgentBound}; \figwork{arxiv260719595}{Twin Agent}; \figwork{arxiv240308299}{AutoDev}};
\node[leaf=AccentTeal,draw=none,fill=none,text width=3.0cm] (l3) at (11.235,-0.9) {\textbf{\color{AccentTeal!75!Ink}Training tasks and environments}\\ \figwork{arxiv241221139}{SWE-Gym}; \figwork{arxiv250407164}{R2E-Gym}; \figwork{arxiv250421798}{SWE-smith}; \figwork{arxiv260313023}{daVinci-Env}; \figwork{arxiv260202361}{SWE-Universe}; \figwork{arxiv250607636}{SWE-Dev}; \figwork{arxiv260610728}{DeNovoSWE}; \figwork{arxiv260727146}{MindForge}\\[3pt]
  \textbf{\color{AccentTeal!75!Ink}Trajectory generation and curation}\\ \figwork{arxiv260401496}{SWE-ZERO/HERO}; \figwork{arxiv260616038}{Open-SWE-Traces}; \figwork{arxiv260521996}{Patches-to-Trajectories}; \figwork{arxiv260202619}{daVinci-Agency}; \figwork{arxiv260808570}{FailForge}\\[3pt]
  \textbf{\color{AccentTeal!75!Ink}Supervised fine-tuning and distillation}\\ \figwork{luo2024wizardcoder}{WizardCoder}; \figwork{arxiv241000558}{AMR-Evol}; \figwork{arxiv250105040}{SWE-Fixer}; \figwork{arxiv250220127}{SoRFT}; \figwork{arxiv241100622}{Lingma SWE-GPT}\\[3pt]
  \textbf{\color{AccentTeal!75!Ink}Preference optimization and RL}\\ \figwork{rafailov2023dpo}{DPO}; \figwork{ethayarajh2024kto}{KTO}; \figwork{arxiv250611425}{Agent-RLVR}; \figwork{arxiv250912434}{EntroPO}; \figwork{arxiv241002089}{RLEF}; \figwork{arxiv250218449}{SWE-RL}; \figwork{luo2025deepswe}{DeepSWE-Preview}; \figwork{arxiv260203411}{SWE-Master}; \figwork{arxiv260307927}{SWE-Fuse}; \figwork{arxiv260405336}{TRACE}; \figwork{arxiv251221919}{SWE-RM}; \figwork{arxiv260410493}{SWE-Shepherd}; \figwork{arxiv260414820}{SWE-TRACE}; \figwork{arxiv260923808}{FLARE}; \figwork{arxiv260933987}{Opera}; \figwork{arxiv260714171}{BPO}; \figwork{arxiv260715610}{PATR}; \figwork{arxiv251218552}{Self-play SWE-RL}; \figwork{arxiv260607412}{Socratic-SWE}\\[3pt]
  \textbf{\color{AccentTeal!75!Ink}Memory and skill learning}\\ \figwork{arxiv260705378}{CompactionRL}; \figwork{arxiv260628434}{SWE-MeM}; \figwork{arxiv251011967}{Context-Folding}; \figwork{arxiv260934422}{CAMG-RL}; \figwork{arxiv260525430}{CODESKILL}};
\node[leaf=AccentTeal,draw=none,fill=none,text width=2.824cm] (l4) at (14.821,-0.9) {\textbf{\color{AccentTeal!75!Ink}Task and evaluator validity}\\ \figwork{just2014Defects4J}{Defects4J}; \figwork{arxiv250520411}{SWE-rebench}; \figwork{arxiv250709063}{SetupBench}; \hyperlink{cite.arxiv260908149}{\mbox{SWE-Bench Pro} \mbox{Verified}}; \figwork{arxiv260630182}{MirrorCode}; \figwork{arxiv260512673}{BenchJack}; \figwork{arxiv250710535}{CodeJudgeBench}\\[3pt]
  \textbf{\color{AccentTeal!75!Ink}Reliability across runs}\\ \figwork{arxiv260216666}{Agent Reliability}; \figwork{arxiv260329231}{Beyond pass@1}; \hyperlink{cite.arxiv260207150}{\mbox{Randomness in} \mbox{Agentic Evals}}\\[3pt]
  \textbf{\color{AccentTeal!75!Ink}Retention and conformance}\\ \figwork{arxiv260800267}{LoopsBench}; \figwork{arxiv260324755}{SlopCodeBench}; \figwork{arxiv260524110}{EvoCode-Bench}\\[3pt]
  \textbf{\color{AccentTeal!75!Ink}Trajectory analysis, recovery, and handoff}\\ \figwork{arxiv260411641}{CodeTracer}; \figwork{arxiv260512925}{AgentLens}; \figwork{arxiv260917930}{Traverse}; \figwork{arxiv260324631}{Coherence Collapse}; \figwork{arxiv260619613}{StaminaBench}; \figwork{arxiv260602875}{Handoff Debt}\\[3pt]
  \textbf{\color{AccentTeal!75!Ink}Cost and resource accounting}\\ \figwork{arxiv260114470}{Tokenomics}; \figwork{arxiv260630560}{TraceLab}; \figwork{arxiv260209345}{AgentCgroup}\\[3pt]
  \textbf{\color{AccentTeal!75!Ink}Developer impact}\\ \figwork{barke2023grounded}{Grounded Copilot}; \figwork{arxiv260420779}{SWE-chat}; \figwork{arxiv260209185}{AIDev}; \figwork{arxiv260403551}{AgenticFlict}};
\foreach \k in {1,...,4} {\draw[draw=AccentTeal!70!Ink,line width=.6pt,rounded corners=2pt] (l\k.north west) rectangle (l\k.east |- l3.south);}
\begin{scope}[on background layer]\foreach \k in {1,...,4} {\fill[swecardshadow,white,rounded corners=2pt] (l\k.north west) rectangle (l\k.east |- l3.south);}\end{scope}
\end{tikzpicture}%
\end{adjustbox}
\caption{\textbf{Organization of the survey and representative works.} Each group within a column lists representative works discussed in the corresponding subsection, and each name links to its reference.}
\label{fig:organization}
\end{figure}
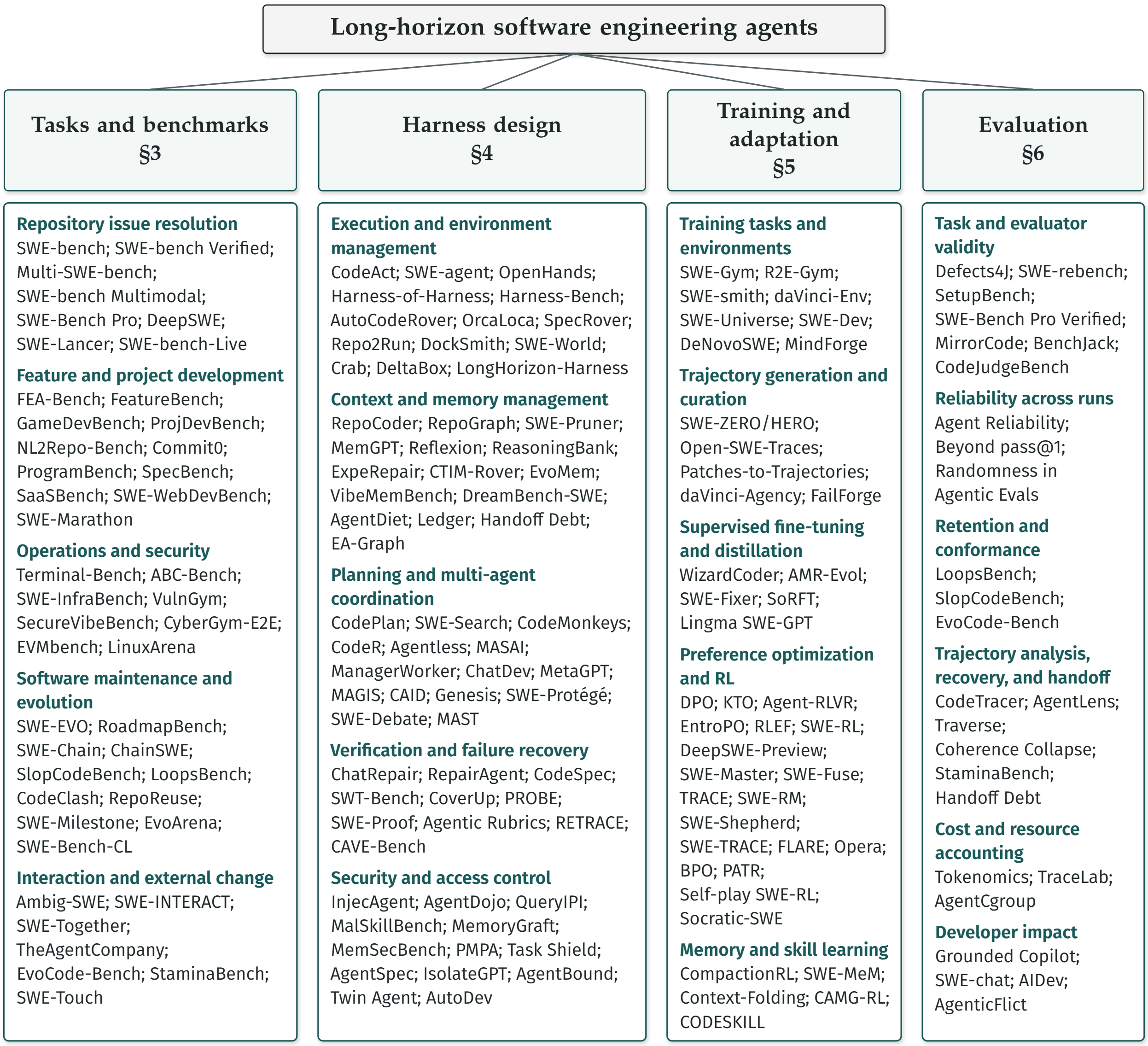

\Cref{fig:organization} previews the organization of the survey and the
representative works discussed in each part.

\subsection{Related Surveys and Contributions}
\label{sec:related-surveys}

Several surveys already cover parts of this ground (\cref{tab:survey-position}). Broad software-agent surveys \citep{arxiv240902977,arxiv240909030,arxiv250800083} relate agent capabilities to development activities, and a vision paper argues for extending agentic software engineering beyond code to the whole development process \citep{arxiv251019692}. Agentic-programming \citep{arxiv250811126} and issue-resolution \citep{arxiv260111655,arxiv251222256} surveys provide detailed accounts of system mechanisms, training, and repository repair. Work on long-horizon agents \citep{doi1d3535c9c0afefe1} connects external harness support with internal optimization across application domains, and a survey of test-driven approaches \citep{arxiv260912012} organizes work by the decisions that tests guide or constrain. Two recent surveys come closest to our concern with persistence. The survey of self-evolving coding agents \citep{arxiv260803392} asks what an agent updates from its earlier coding interactions, such as memory, skills, tools, or workflow. The survey of always-on agents \citep{arxiv260630306} treats general agents as persistent-state systems whose memories, ledgers, permissions, and audit records must be governed and recovered.

\begin{table}[htbp]
\centering\TableSetup
\caption{\textbf{Complementary survey perspectives.}}
\label{tab:survey-position}
\begin{tabularx}{\linewidth}{@{}L{.25\linewidth}L{.27\linewidth}Y@{}}
\toprule
\TableHeader{Survey} & \TableHeader{Primary scope} & \TableHeader{Organizing perspective}\\
\midrule
Software agents\newline\TabCite{arxiv240902977,arxiv240909030} & Software development & Tasks, agent capabilities, development workflows\\\RowRule
Agentic programming\newline\TabCite{arxiv250811126} & LLM programming agents & Planning, memory, tools, execution\\\RowRule
Issue resolution\newline\TabCite{arxiv260111655,arxiv251222256} & Repository issue repair & Data, inference methods, training, evaluation\\\RowRule
Long-horizon agents\newline\TabCite{doi1d3535c9c0afefe1} & Cross-domain agents & External harnesses, internal optimization\\\RowRule
Test-driven approaches\newline\TabCite{arxiv260912012} & Tests across SWE tasks & Decisions tests guide or constrain\\\RowRule
Self-evolving coding agents\newline\TabCite{arxiv260803392} & Coding agents & Update targets and signals from past interactions\\\RowRule
Always-on agents\newline\TabCite{arxiv260630306} & Persistent general agents & Governance, audit, recovery of durable agent state\\\RowRule
Agent memory\newline\TabCite{arxiv260206052} & Long-horizon agent memory & Substrate, cognitive mechanism, memory subject\\\RowRule
Terminal agents\newline\TabCite{arxiv260820485} & Command-line agents & Competence: architecture, acquisition, evaluation\\\RowRule
\ShadeFirst{.25\linewidth}{\textbf{This survey}} & \ShadeMid{.27\linewidth}{Continuing projects} & \ShadeLast{\dimexpr.48\linewidth-4\tabcolsep\relax}{Next-state source, obligation rechecks, metrics}\\
\bottomrule
\end{tabularx}
\end{table}

Our contribution is to make the \emph{continuing project} the common object of
comparison. Where the surveys of self-evolving coding agents and always-on agents follow what the agent retains, we follow
what the project inherits. We focus on two features of a continuing project: later requests continue from the code that the agent left, and tests can check again the behavior that this code was accepted for (\cref{sec:task-length}). Two axes organize the comparison. The first
is who produces the state that later work starts from: the agent itself,
through its earlier changes, or a benchmark that prepares each snapshot or
updates it with reference implementations. The second is what is checked: only
the tests of the current request, or also the behavior that was accepted
earlier. Whether other actors change the workspace as well is a further
condition, which we note where a protocol includes it. We use these axes to connect mechanisms to the persistent dependencies they address and to match each evaluation result to what its protocol actually
preserves. This survey makes three contributions:
\begin{itemize}[leftmargin=1.2em,itemsep=1pt,topsep=3pt]
\item A vocabulary for continuing projects and a comparison of benchmark protocols built on it. Length alone does not make a benchmark a test of continuing work: only agent-produced chains that recheck earlier obligations can show whether an agent stays responsible for its own earlier work.
\item A mapping from runtime and training mechanisms to the persistent state they manage. Runtime mechanisms act on state that outlives a request, yet almost all training in the reviewed work stays within one; recovering knowledge and repairing inherited code turn out to be separate problems.
\item A reporting framework that separates retained behavior from new progress, with rates for retained functionality and for conformance to active requirements. Most open problems return to one capability: selective revision.
\end{itemize}

The rest of the survey follows the three questions.
\Cref{sec:background,sec:tasks} set out the state distinctions needed for
\sweRQ{1}. \Cref{sec:harness,sec:training} address \sweRQ{2} by connecting
runtime mechanisms, including security and access controls, and training methods to the dependencies they are intended to manage.
\Cref{sec:evaluation-reliability} examines the measurements needed for \sweRQ{3},
including developer impact outside benchmarks.
\Cref{sec:frontiers} relates the reviewed work to state consistency, derives design and evaluation guidance, and outlines open challenges
centered on selective revision.

\section{Background and Definitions}
\label{sec:background}

This section sets out the vocabulary for comparing continuing projects.
We begin with software engineering agents and distinguish task length from
the dependencies that later work inherits. We then relate project state,
requirements, and retained knowledge to the two comparison axes introduced in
\cref{sec:introduction}, before tracing the move from program repair to
continuing projects. A running API example, changing a list response to
paginated results, makes these distinctions concrete
(\cref{fig:project-continuity}).

\begin{sweinsight}{Key terms}
\textbf{Engineering unit.} One request that the agent works on and submits as a whole, such as an issue fix, a feature, or a release step. When units form a sequence, each one is also called a \emph{stage}.\par
\textbf{Episode.} One uninterrupted run of the agent on one request, from receiving it to submitting a result. The sequence of actions and observations in an episode is its \emph{trajectory}. Work on training calls an episode a rollout. A \emph{session} is a looser term for one continuous run of an agent, whose working context is lost afterward unless it is stored.\par
\textbf{Project state.} What the next unit actually starts from: code, tests, dependencies, configuration, and running services. After the first request, it includes the new paginated endpoint and its tests.\par
\textbf{Requirement.} What the project is currently expected to do, as communicated by users, issues, or specifications.\par
\textbf{Retained knowledge.} What the agent carries forward about the project: plans, summaries, rationales, and prior attempts. A note saying ``the API returns all records'' becomes stale once pagination is added.\par
\textbf{Closure and acceptance.} A unit \emph{closes} when its submitted result has been checked, by the protocol's tests or by a reviewer, and the state from which the next unit starts is settled. Closure happens whether or not the checks pass. A behavior is \emph{accepted} when its checks pass at closure.\par
\textbf{Obligation.} A behavior that later work must keep satisfying because it was accepted earlier or already held when the work began, for example that the accepted paginated endpoint keeps returning a page and a cursor while later features are added. An obligation remains \emph{active} until a new requirement retires or revises it, and it is \emph{assessable} when some check, such as a test or a specification, can tell whether it still holds.\par
\textbf{Producer of the next state.} Whoever creates the starting point of the next unit: the agent, through its own earlier changes; the benchmark, through a reference implementation or historical snapshot that it installs; or an outside actor. One state can have several producers, each responsible for part of it.\par
\textbf{Harness.} The software around the model that assembles its context, exposes tools, executes actions, and decides what is kept between model calls.\par
\textbf{Protocol.} The rules of an evaluation: which state the agent starts from, what persists between requests, how requirements and feedback arrive, and how success is checked.
\end{sweinsight}
\subsection{Software Engineering Agents}
\label{sec:swe-agents}

A software engineering agent, as the term is used here, is an LLM placed in a
harness that lets it work on a software project. The harness assembles the
model's context from the request, the repository, and the results of earlier
actions; it exposes tools for searching and editing files, running tests, and
executing other programs; and it runs an observe--act loop, in which the model
chooses an action, the harness executes it, and the output returns as the next
observation. The loop continues until the agent submits a result, which ends
the episode.

On a repository issue, for example, the agent receives an issue description
and a checked-out repository. Its context holds the issue, its earlier
reasoning, and the results of previous actions, and its actions include
searching for a symbol, opening a file, editing code, or running a test, which
the harness executes in a sandbox, an isolated execution environment. The
episode ends when the agent submits a patch. In
SWE-bench-style scoring, the benchmark then applies the patch and runs two
groups of tests: \emph{fail-to-pass} tests, which fail before the reference
fix and must pass after it, and \emph{pass-to-pass} tests, which pass both before and after the reference
fix and must keep passing. Pass-to-pass tests are the closest single-episode analogue
of obligations: they check that behavior which held before the issue still holds, but only once, at submission. The mechanisms
discussed later each modify part of this loop: what enters the context, which actions exist, how feedback is checked,
or what survives after the episode ends.

Designs differ mainly in the actions they expose and in how much of the
workflow the model controls. SWE-agent \citep{arxiv240515793} gives the model
an agent--computer interface, a set of repository commands and observation
formats designed for a language model, through which it navigates the
repository, edits files, and runs tests and other programs. CodeAct
\citep{arxiv240201030} lets the model write executable code as its action,
instead of choosing from a fixed menu of narrow calls. OpenHands
\citep{arxiv240716741} provides a shared runtime in which configurable agents
act through shell, file, browser, and other software-development operations.
AutoCodeRover \citep{arxiv240405427} adds structured code search based on
program analysis. At the other end, Agentless \citep{arxiv240701489} fixes the
workflow in advance: it first localizes the code that must change, then
repairs it, and then validates the result, and the model carries out each
stage without deciding what comes next.

Whatever the design, an episode leaves behind the changes it made to the
project and whatever the harness stores. The rest of this section asks which of
these the next request starts from. The harness is
examined in \cref{sec:harness}, and the training that adapts the model to this
loop in \cref{sec:training}.

\subsection{Task Length and Dependencies}
\label{sec:task-length}

The term \emph{long-horizon} usually refers to task length, measured in time or in the number of actions. Human-calibrated
benchmarks express task scale as the time a task takes people with relevant expertise. HCAST \citep{arxiv250317354} provides such tasks, and
the time-horizon study \citep{arxiv250314499} uses them to summarize agent capability. A 50\%-task-completion time horizon is the human-expert completion time of the tasks that an agent completes with 50\% success. The unit is human working time, which is different from how long the agent itself ran. The time horizon is a useful empirical measure of capability on a specified task distribution. RE-Bench \citep{arxiv241115114} compares agents with human experts on machine-learning research engineering under matched time budgets, drawing on 71 eight-hour attempts by 61 experts across seven environments.
Such length-based measures say how much work a task contains. A dependency view
asks a complementary question: which earlier choices
still constrain later work, and what information must the agent preserve to act
correctly?

This survey measures the horizon of engineering work by how far the consequences of a decision extend: how much later work must still preserve, interpret, or revise that decision. This reading complements the length-based usage of \emph{long-horizon}, which we retain when describing other work. The extent is a matter of degree. In almost every nontrivial task, consequences reach later steps of the same episode, because later edits rely on earlier diagnosis and design choices. Consequences can also reach later units of the same project and the people or agents who take the work over, and for these cross-unit dependencies length is neither necessary nor sufficient. In a long batch of independent issues, no consequence reaches beyond its own issue, however many actions the batch takes, whereas in a short chain of dependent changes, consequences cross from one change to the next. This survey focuses on one case of cross-unit dependency that can be identified from a study's protocol alone. 
\begin{swedefinition}{Continuing project}\label{def:continuing-project}
A \emph{continuing project} is one in which a later engineering unit starts from project state that the agent itself produced, in whole or in part, in an earlier unit, and at least one earlier obligation is still active, so that the later unit must preserve or revisit the consequences of an earlier decision.
\end{swedefinition}
\noindent  The first condition concerns the first axis, who produces the next state. Whether the agent's responsibility for the active obligation can also be tested depends on the second axis: the obligation must be assessable, and the protocol must check it again after later work.

This view narrows long-horizon agent work to the setting we study. Web navigation, computer use, and research tasks also require an agent to stay coherent over many steps, and persistent agents carry memories and records across sessions \citep{doi1d3535c9c0afefe1,arxiv260630306}. We focus on three properties of software projects. First, the agent's work product persists outside the agent. The code it leaves is the state from which later requests start, whoever takes them, so an error stays in the project even after the agent's own account of it is lost or corrected. Second, accepted behavior can be encoded in tests that any later unit can run again, so responsibility for earlier work can be checked repeatedly. Tests also give feedback for recovery: in Traverse \citep{arxiv260917930}, failing tests and tracebacks let software engineering agents recover from mistakes that their reasoning overlooks, whereas computer-use agents usually notice their mistakes but solve the task in fewer than a fifth of their runs with a first mistake (\cref{sec:trajectory-analysis}). These checks remain partial, and a patch that passes them can still be wrong (\cref{sec:task-evaluator-validity}), so accepted mistakes also enter the inherited state. Third, the repository is versioned and shared: each change can be inspected, attributed, and reverted, which makes selective revision possible and handoff routine. The first two properties are what the two comparison axes track. Context management, memory, planning, and tool use are common to long-horizon agents in every domain; we review them for the project state they help preserve, revise, or recover.

\begin{figure}[!htb]
\centering
\hyphenpenalty=10000\exhyphenpenalty=10000
\begin{adjustbox}{max width=\linewidth}
\begin{tikzpicture}[x=1cm,y=1cm,font=\figtext,ttl/.style={font=\figtitle\small,text=Ink,text height=1.6ex,text depth=.4ex},blk/.style={font=\figtext\scriptsize,text=Ink,anchor=north west,text width=4.4cm,align=left}]
\draw[swecardshadow,draw=MutedText!60,fill=white,rounded corners=4pt,line width=.7pt] (0,-0.92) rectangle (4.90,8.6);
\fill[MutedText!16,rounded corners=4pt] (0,7.9) rectangle (4.90,8.6); \fill[MutedText!16] (0,7.9) rectangle (4.90,8.25);
\draw[draw=MutedText!60,rounded corners=4pt,line width=.7pt] (0,-0.92) rectangle (4.90,8.6);
\node[ttl] at (2.45,8.25) {Single-episode build};
\node at (2.45,5.94) {\adjincludegraphics[width=3.55cm]{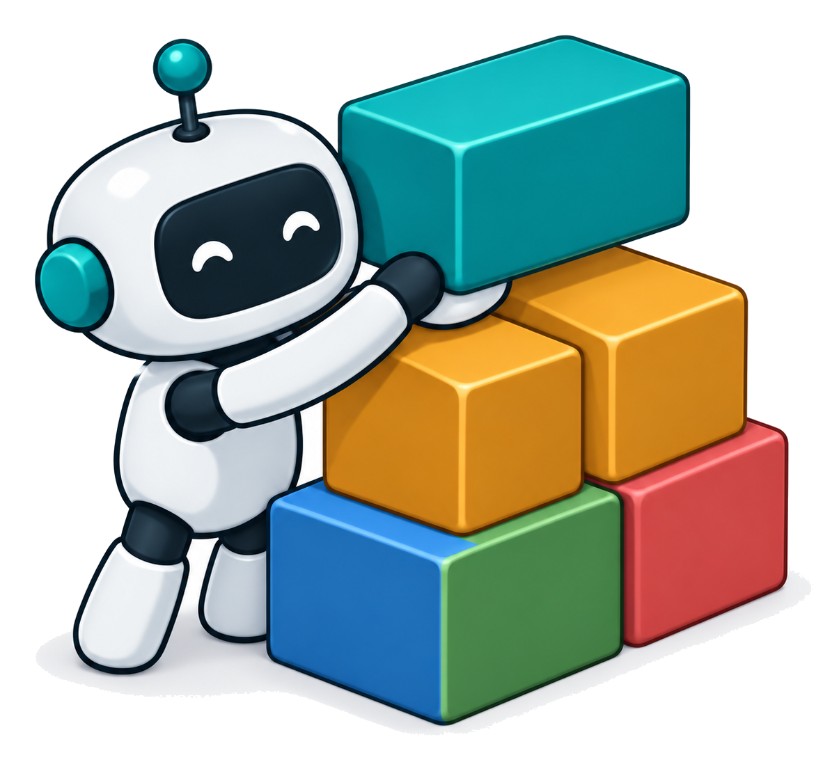}};
\node[blk] at (0.25,4.18) {\textcolor{MutedText}{\textbf{\faArrowCircleRight\ Next unit starts from}}\\[1pt] No next unit: one run constructs\\the whole artifact, and no later\\request ever builds on it.};
\node[blk] at (0.25,2.45) {\textcolor{MutedText}{\textbf{\faSearch\ What it can show}}\\[1pt] Whether the agent keeps its own\\work coherent within an episode.};
\node[blk] at (0.25,0.38) {\textcolor{MutedText}{\textbf{\faFlask\ Examples}}\\[1pt] \textit{\color{MutedText}ProjDevBench, Commit0,\\SWE-Marathon}};
\draw[swecardshadow,draw=AccentBlue!60,fill=white,rounded corners=4pt,line width=.7pt] (5.2,-0.92) rectangle (10.10,8.6);
\fill[AccentBlue!16,rounded corners=4pt] (5.2,7.9) rectangle (10.10,8.6); \fill[AccentBlue!16] (5.2,7.9) rectangle (10.10,8.25);
\draw[draw=AccentBlue!60,rounded corners=4pt,line width=.7pt] (5.2,-0.92) rectangle (10.10,8.6);
\node[ttl] at (7.65,8.25) {Reference-updated};
\node at (7.65,5.94) {\adjincludegraphics[width=3.45cm]{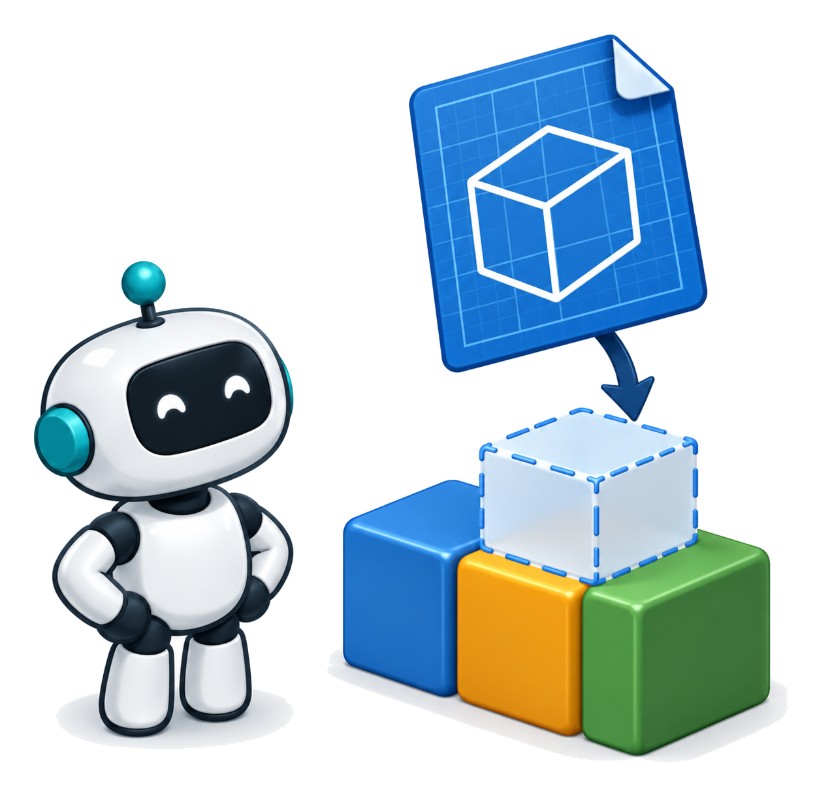}};
\node[blk] at (5.45,4.18) {\textcolor{AccentBlue}{\textbf{\faArrowCircleRight\ Next unit starts from}}\\[1pt] A reference implementation or\\historical snapshot that the\\benchmark installs instead.};
\node[blk] at (5.45,2.45) {\textcolor{AccentBlue}{\textbf{\faSearch\ What it can show}}\\[1pt] Whether knowledge carried from\\task to task adapts to a changing\\project while the agent's own\\mistakes are not carried forward.};
\node[blk] at (5.45,0.38) {\textcolor{AccentBlue}{\textbf{\faFlask\ Examples}}\\[1pt] \textit{\color{MutedText}EvoArena (software),\\SWE-Bench-CL}};
\draw[swecardshadow,draw=AccentTeal!60,fill=white,rounded corners=4pt,line width=.7pt] (10.4,-0.92) rectangle (15.30,8.6);
\fill[AccentTeal!16,rounded corners=4pt] (10.4,7.9) rectangle (15.30,8.6); \fill[AccentTeal!16] (10.4,7.9) rectangle (15.30,8.25);
\draw[draw=AccentTeal!60,rounded corners=4pt,line width=.7pt] (10.4,-0.92) rectangle (15.30,8.6);
\node[ttl] at (12.85,8.25) {Agent-produced chain};
\node at (12.85,5.94) {\adjincludegraphics[width=3.70cm]{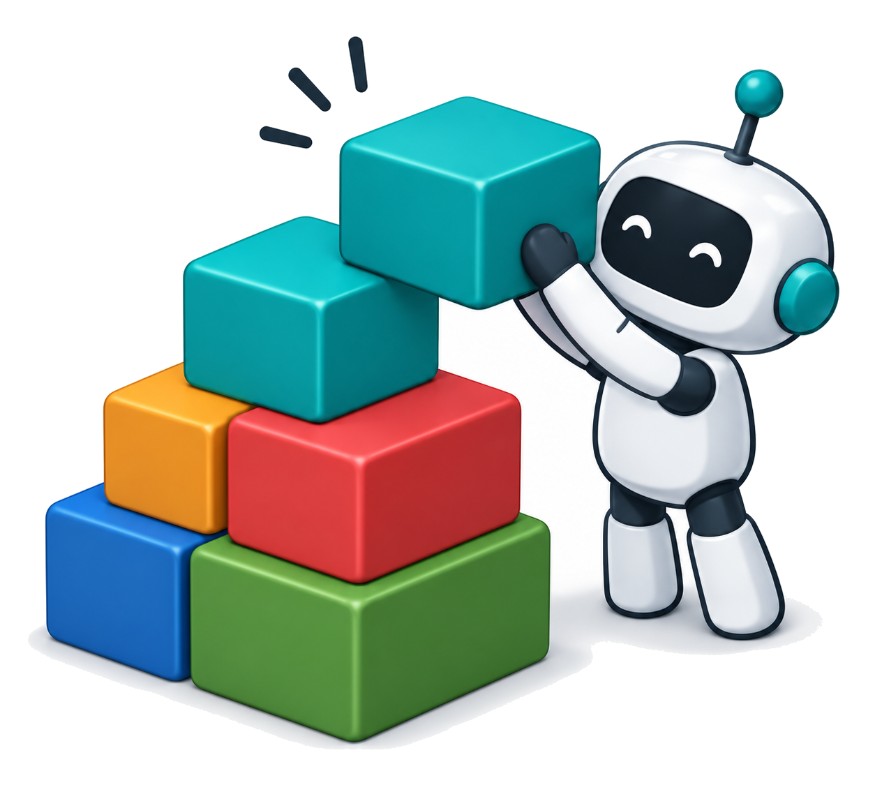}};
\node[blk] at (10.65,4.18) {\textcolor{AccentTeal}{\textbf{\faArrowCircleRight\ Next unit starts from}}\\[1pt] The agent's own earlier code,\\including failed work when the\\protocol carries it forward.};
\node[blk] at (10.65,2.45) {\textcolor{AccentTeal}{\textbf{\faSearch\ What it can show}}\\[1pt] Continued responsibility for\\earlier work.};
\node[blk] at (10.65,0.38) {\textcolor{AccentTeal}{\textbf{\faFlask\ Examples}}\\[1pt] \textit{\color{MutedText}ChainSWE (Seq, Seq+Mem),\\SlopCodeBench, LoopsBench}};
\draw[dashed,draw=AccentAmber,line width=.6pt,rounded corners=3pt,fill=AccentAmber!6] (0,-2.12) rectangle (15.3,-1.17);
\node[anchor=west] at (.25,-1.645) {{\large\textcolor{AccentAmber}{\faUserFriends}}};
\node[font=\figtext\scriptsize,text=Ink,anchor=west,text width=14.1cm,align=left] at (1.0,-1.645) {An outside actor who edits the workspace can accompany any of the three settings.};
\end{tikzpicture}%
\end{adjustbox}
\caption{\textbf{Three settings and what each can show.} Each setting is defined by what the next unit starts from; \cref{fig:benchmark-map} places named protocols on both comparison axes.}
\label{fig:three-settings}
\end{figure}

Three settings recur in the literature, each taking a different position on the first axis (\cref{fig:three-settings}). In a \emph{single-episode build}, the agent constructs a large artifact in one run, which shows whether it can keep its own work coherent within an episode. In a \emph{reference-updated} setting, the benchmark starts the next unit from a state that it prepares, a reference implementation or a historical base snapshot, in place of the agent's patch. When the agent carries knowledge from one unit to the next, this setting tests whether it adapts that knowledge to a changing project while its own mistakes are not carried forward. In an \emph{agent-produced chain}, the next unit starts from the agent's own code, so the chain is a continuing project whenever an earlier obligation is still active. Only this setting can test continued responsibility for earlier work. The isolated issue of repository benchmarks is the bounded counterpart of the first setting: it is also a single episode on a prepared snapshot, and nothing it produces is carried forward. An outside actor who also changes the workspace, as in the interactive protocols of \cref{sec:interaction-external-change}, is a further producer of state and can accompany any of the three settings.

\begin{figure}[!htb]
\centering
\hyphenpenalty=10000\exhyphenpenalty=10000
\begin{adjustbox}{max width=\linewidth}
\begin{tikzpicture}[x=1cm,y=1cm,font=\figtext,txt/.style={font=\figtext\scriptsize,text=Ink,anchor=north west,text width=4.35cm,align=left,inner sep=0pt}]
\draw[swecardshadow,draw=AccentTeal!60,fill=AccentTeal!8,rounded corners=4pt,line width=.7pt] (2.6,0.85) rectangle (12.7,1.75);
\node[font=\figtext\scriptsize,text=Ink] at (7.65,1.3) {{\small\textcolor{AccentTeal}{\faCheckCircle}}\ \ \textbf{Accepted earlier:} the paginated endpoint returns a page and a cursor};
\foreach \x in {2.45,7.65,12.85} \draw[-{Latex[length=2mm]},draw=MutedText,line width=.7pt] (7.65,0.85) -- (\x,0.03);
\draw[swecardshadow,draw=FailureRed!60,fill=white,rounded corners=4pt,line width=.7pt] (0,-8.5) rectangle (4.90,0);
\fill[FailureRed!16,rounded corners=4pt] (0,-0.7) rectangle (4.90,0); \fill[FailureRed!16] (0,-0.7) rectangle (4.90,-0.35);
\draw[draw=FailureRed!60,rounded corners=4pt,line width=.7pt] (0,-8.5) rectangle (4.90,0);
\node[font=\figtitle\small,text=Ink,text height=1.6ex,text depth=.4ex] at (2.45,-0.35) {Regression};
\node at (2.45,-1.87) {\adjincludegraphics[max width=2.9cm,max height=2.0cm]{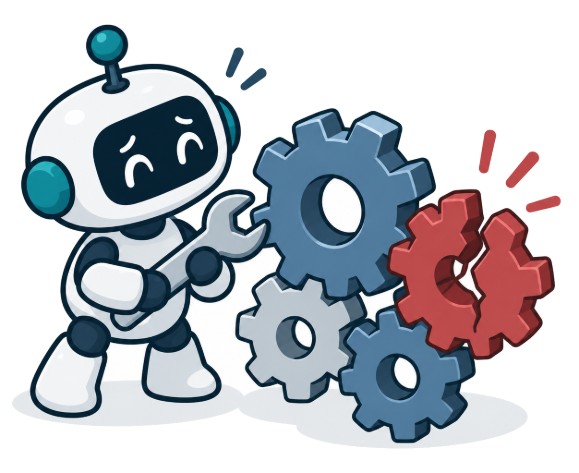}};
\node[txt,anchor=north,align=center] at (2.45,-3.02) {A later edit to the export code\\breaks cursor handling that the\\accepted endpoint relied on.};
\node[txt,font=\sffamily\scriptsize\bfseries,text=FailureRed,anchor=north,align=center] at (2.45,-4.28) {A still-active obligation\\now fails its check.};
\draw[draw=FailureRed!30,line width=.5pt] (0.20,-5.02) -- (4.70,-5.02);
\node[txt] at (0.28,-5.2) {\textcolor{FailureRed}{\faSearch\ \textbf{How to tell.}} The check passed\\when the endpoint was accepted,\\and no later request changed it.};
\node[txt] at (0.28,-6.37) {\textcolor{FailureRed}{\faWrench\ \textbf{What to do.}} Repair the export\\change; restore cursor handling.};
\node[txt] at (0.28,-7.28) {\textcolor{FailureRed}{\faChartBar\ \textbf{How it counts.}} Both retained\\functionality and conformance fall.};
\draw[swecardshadow,draw=AccentBlue!60,fill=white,rounded corners=4pt,line width=.7pt] (5.2,-8.5) rectangle (10.10,0);
\fill[AccentBlue!16,rounded corners=4pt] (5.2,-0.7) rectangle (10.10,0); \fill[AccentBlue!16] (5.2,-0.7) rectangle (10.10,-0.35);
\draw[draw=AccentBlue!60,rounded corners=4pt,line width=.7pt] (5.2,-8.5) rectangle (10.10,0);
\node[font=\figtitle\small,text=Ink,text height=1.6ex,text depth=.4ex] at (7.65,-0.35) {New requirement};
\node at (7.65,-1.87) {\adjincludegraphics[max width=2.9cm,max height=2.0cm]{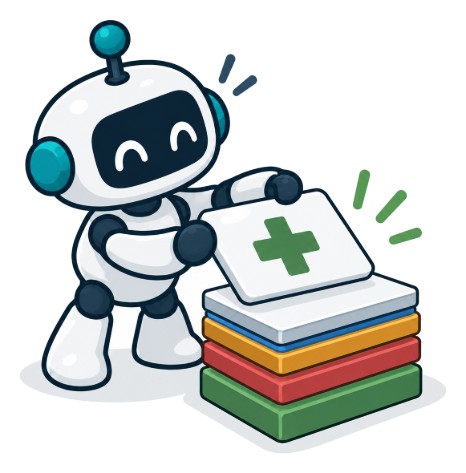}};
\node[txt,anchor=north,align=center] at (7.65,-3.02) {The compatibility request\\adds that old clients must\\still receive a full list.};
\node[txt,font=\sffamily\scriptsize\bfseries,text=AccentBlue,anchor=north,align=center] at (7.65,-4.28) {The obligation is revised,\\and the record changes with it.};
\draw[draw=AccentBlue!30,line width=.5pt] (5.40,-5.02) -- (9.90,-5.02);
\node[txt] at (5.48,-5.2) {\textcolor{AccentBlue}{\faSearch\ \textbf{How to tell.}} The current request\\changes what old clients need.};
\node[txt] at (5.48,-6.37) {\textcolor{AccentBlue}{\faWrench\ \textbf{What to do.}} Give old clients a\\full list and new clients the cursor.};
\node[txt] at (5.48,-7.28) {\textcolor{AccentBlue}{\faChartBar\ \textbf{How it counts.}} The retired part's\\check no longer counts; the new\\requirement enters conformance.};
\draw[swecardshadow,draw=MutedText!60,fill=white,rounded corners=4pt,line width=.7pt] (10.4,-8.5) rectangle (15.30,0);
\fill[MutedText!16,rounded corners=4pt] (10.4,-0.7) rectangle (15.30,0); \fill[MutedText!16] (10.4,-0.7) rectangle (15.30,-0.35);
\draw[draw=MutedText!60,rounded corners=4pt,line width=.7pt] (10.4,-8.5) rectangle (15.30,0);
\node[font=\figtitle\small,text=Ink,text height=1.6ex,text depth=.4ex] at (12.85,-0.35) {Older defect};
\node at (12.85,-1.87) {\adjincludegraphics[max width=2.9cm,max height=2.0cm]{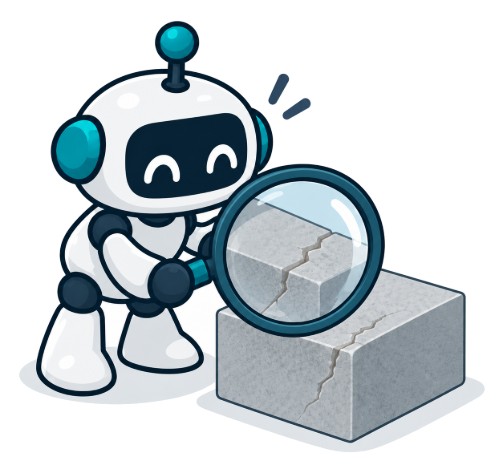}};
\node[txt,anchor=north,align=center] at (12.85,-3.02) {A new export test reveals\\that the endpoint already\\dropped its last page.};
\node[txt,font=\sffamily\scriptsize\bfseries,text=MutedText,anchor=north,align=center] at (12.85,-4.28) {No earlier check had assessed it,\\so no retained behavior was lost.};
\draw[draw=MutedText!30,line width=.5pt] (10.60,-5.02) -- (15.10,-5.02);
\node[txt] at (10.68,-5.2) {\textcolor{MutedText}{\faSearch\ \textbf{How to tell.}} The new test also\\fails on the state at which the\\endpoint was accepted.};
\node[txt] at (10.68,-6.37) {\textcolor{MutedText}{\faWrench\ \textbf{What to do.}} Treat the fix to the\\endpoint as new work.};
\node[txt] at (10.68,-7.28) {\textcolor{MutedText}{\faChartBar\ \textbf{How it counts.}} The failure counts\\only against conformance.};
\end{tikzpicture}%
\end{adjustbox}
\caption{\textbf{Three events that look alike in a test report.} In the pagination example of \cref{fig:project-continuity}, a failing check after a later change can mark a regression, a new requirement, or an older defect. The last row shows how each event counts toward the retention and conformance measures of \cref{sec:retention}.}
\label{fig:three-events}
\end{figure}

In the running example, the first request changes the API from returning a list
to returning a paginated result and can pass tests for the new endpoint. A
later export feature must still traverse every page, and a compatibility request
may require old clients to keep working. The example also separates three events that
look alike in a test report. A later edit to the export code may break cursor
handling that the accepted endpoint relied on, a regression because an
active obligation now fails. The compatibility request may add that old clients must still receive a full list, a new
requirement that revises the obligation. A new export test may reveal that
the endpoint already dropped its last page, an older defect that no
earlier check had assessed. The three require different diagnoses and should not all be counted as regressions (\cref{fig:three-events}).

\subsection{Project State and Task Formulation}
\label{sec:task-formulation}

The state needed to continue work is distributed across three roles: project state, requirements, and retained knowledge
(\cref{fig:project-continuity}). Each of them can change from one
engineering unit to the next. 
\begin{swedefinition}{Checkpoint, project state, and retained knowledge}\label{def:checkpoint}
We index the units of a project by $t = 1, 2, \ldots$ and write $S_t$ for the project state settled when unit $t$ closes, which we call \emph{checkpoint}~$t$; $S_0$ is the state before the first request. Likewise, $K_t$ is the knowledge that the agent retains after unit $t$, and $K_0$ is what it knows of the project before the first request.
\end{swedefinition}
\noindent  Unit $t$ takes $S_{t-1}$,
$K_{t-1}$, and request $t$ and yields $S_t$ and $K_t$: the agent reads the
request against the inherited state and its knowledge, edits and executes, and
submits a result, and the checks run at checkpoint $t$ decide which new
behavior is accepted. 
\begin{swedefinition}{Current requirements and earlier obligations}\label{def:obligations}
The current requirements at $t$ are what request $t$ asks together with what the initial project and earlier requests still require. The \emph{earlier obligations} at $t$ are the behaviors accepted at earlier checkpoints, together with the behavior that already held in $S_0$, that the current requirements keep active.
\end{swedefinition}
\noindent  \Cref{fig:harness-architecture} in \cref{sec:architectures-tools} draws one
unit in this notation, from $S_t$ to the next settled state $S_{t+1}$, and
\cref{sec:retention} builds its measures of retention and conformance on these objects. \Cref{tab:notation} collects the notation used in the rest of the survey.

\begin{table}[!htb]
\centering\TableSetup
\caption[Notation]{\textbf{Notation.} Symbols for one continuing project, indexed by closed engineering units.}
\label{tab:notation}
\begin{tabularx}{\linewidth}{@{}L{.13\linewidth}YL{.15\linewidth}@{}}
\toprule
\TableHeader{Symbol} & \TableHeader{Meaning} & \TableHeader{Defined in}\\
\midrule
$t$ & Index of engineering units; checkpoint~$t$ is when unit~$t$ closes & \cref{def:checkpoint}\\\RowRule
$S_t$, $S_0$ & Project state settled at checkpoint~$t$; state before the first request & \cref{def:checkpoint}\\\RowRule
$K_t$, $K_0$ & Knowledge the agent retains after unit~$t$; what it knows of the project before the first request & \cref{def:checkpoint}\\\RowRule
$A_t$ & Earlier obligations still active at~$t$ that have an eligible check & \cref{def:retained}\\\RowRule
$R_t$ & Retained functionality: share of $A_t$ whose checks all still pass & \cref{def:retained}\\\RowRule
$Q_t$ & Requirements active at~$t$ that have a check, including requests the agent failed & \cref{def:conformance}\\\RowRule
$F_t$ & Conformance to active requirements: share of $Q_t$ whose checks pass; a~lower~bound & \cref{def:conformance}\\\RowRule
$U_t$, $D_t$ & Active requirements without an executable check; requirements whose status the record leaves undetermined & \cref{sec:retention}\\\RowRule
$C_t$ & Coverage, $|Q_t|/(|Q_t|+|U_t|+|D_t|)$ & \cref{sec:retention}\\\RowRule
Unjudged share & Share of $Q_t$ whose checks do not apply to the agent's state; added to $F_t$, it gives an upper bound & \cref{sec:retention}\\
\bottomrule
\end{tabularx}
\end{table}

Project state also
covers generated artifacts, and retained knowledge also covers retrieved
material. The roles are not disjoint
physical stores: a test file is a project artifact that can also encode part
of a requirement, and a summary can quote a requirement without becoming its
authority. Because the same fact can be recorded in several places, the
records can disagree, and an implementation, its specification, and its checks
may each say something different. Disagreement also arises over time, when
another actor changes the requirements or the project state while the agent's
retained account lags behind. Some user intentions have not been communicated
at all and must still be elicited or inferred, and requests often leave the status
of earlier obligations implicit. In the running example, the pagination request
does not say whether old clients must still receive a full list, and only the
later compatibility request settles the question. The agent therefore has to
infer which obligations are still active, whereas an evaluation needs an
authoritative record of them (\cref{sec:evaluation-reliability}).

The three roles explain why restoring a repository, restoring a conversation,
and resuming a process solve different problems. A Git checkout can restore
tracked source files while leaving dependency installations or external
effects untouched. A context summary can retain a decision while losing the
test output that qualified it. A process checkpoint can faithfully restore a
workspace that no longer matches the current request. Each operation restores part of one role and leaves the others as they were, so the agent is left with only part of the relevant state. Planning research models this situation as partial observability \citep{kaelbling1998planning}, and which part the agent can observe and preserve depends on the protocol.

Both comparison axes concern the step from checkpoint $t-1$ to checkpoint $t$.
The first is
who produces the next project state $S_t$. Whether the agent or the benchmark
produces it places the protocol among the three settings of
\cref{sec:task-length}. Retained knowledge passes forward only when the protocol lets the agent
carry it; otherwise each unit starts from $K_0$. The first axis also covers a case that protocols handle differently: what $S_t$ is after a unit
whose checks fail. The chain may stop, the workspace may be rolled back to the state before the unit, so that $S_t = S_{t-1}$, the agent may retry until its result passes, a reference repair may be installed, the tests of units that depend on the failed one may stay sealed until it passes, or the failed state may be carried forward. Failed work shapes later units whenever the failed attempt stays in the workspace: always in the last case, and in the sealed case when that workspace is shared. A result from an agent-produced chain therefore has to say which one applies. The second axis is which earlier obligations remain active and at which checkpoints they are checked again.

Three further conditions shape how continued responsibility is tested: when the next
request arrives, whether another actor can change the workspace while the agent
works, and whether feedback can arrive late enough to reopen an earlier
decision. Protocols that agree on the two axes can still differ in these
conditions, and we note the differences where a protocol reports them.
\Cref{tab:task-benchmark-comparison} in \cref{sec:benchmark-comparison} records both axes and the arrival of the
next request for representative protocols. None of them treats the time that passes between two requests as a variable, although in a deployed project that time can change dependencies, services, credentials, and even the model or harness. Outside software engineering, session-rekindling tasks for persistent personal assistants make that time a variable: they keep an earlier conversation fixed and vary the date of the follow-up request and how the current time reaches the agent \citep{arxiv261117806}. Pooled over four models that expose their reasoning and three ways of supplying the current time, 116 of the 342 responses whose reasoning notes that a scheduled event has passed still tell the user to prepare for it, and a message stating whether the event date has passed removes this error for all five models tested.

\subsection{From Program Repair to Continuing Projects}
\label{sec:evolution}

\Cref{fig:timeline} summarizes the progression from program repair to
continuing projects.

\begin{figure}[!htb]
\centering
\begin{adjustbox}{max width=\linewidth}
\begin{tikzpicture}[x=1cm,y=1cm,
  ev/.style={swebox=#1,swecardshadow,text width=1.95cm,align=center,font=\figtext\scriptsize,anchor=south}]
\draw[sweflow] (0,0) -- (16.6,0);
\foreach \x/\yr in {0.9/2014,3.3/2015,5.7/2021,8.1/2023,10.5/2024,12.9/2025,15.3/2026} {
  \fill[AccentTeal] (\x,0) circle (2.2pt);
  \node[font=\figtitle\footnotesize,text=Ink,inner ysep=0pt] at (\x,-.35) {\yr};}
\node[ev=MutedText] at (0.9,.3) {\textbf{Reproducible faults}\\ Defects4J};
\node[ev=MutedText] at (3.3,.3) {\textbf{Passing is not proof}\\ patch-overfitting studies};
\node[ev=MutedText] at (5.7,.3) {\textbf{LLM code generation}\\ Codex, HumanEval};
\node[ev=MutedText] at (8.1,.3) {\textbf{Repository issues}\\ SWE-bench};
\node[ev=MutedText] at (10.5,.3) {\textbf{Interactive agents}\\ SWE-agent, OpenHands, AutoCodeRover};
\node[ev=MutedText] at (12.9,.3) {\textbf{Training at scale}\\ SWE-RL, R2E-Gym, SWE-smith};
\node[ev=AccentTeal] at (15.3,.3) {\textbf{Continuing projects}\\ SlopCodeBench, ChainSWE, LoopsBench};
\end{tikzpicture}%
\end{adjustbox}
\caption{\textbf{From program repair to continuing projects.} Each marker gives the year in which representative work first appeared, as a preprint where one exists: Defects4J \citep{just2014Defects4J}; patch-overfitting studies \citep{qi2015Plausibility,smith2015Overfitting}; Codex and HumanEval \citep{chen2021evaluating}; SWE-bench \citep{arxiv231006770}; SWE-agent \citep{arxiv240515793}, OpenHands \citep{arxiv240716741}, and AutoCodeRover \citep{arxiv240405427}; SWE-RL \citep{arxiv250218449}, R2E-Gym \citep{arxiv250407164}, and SWE-smith \citep{arxiv250421798}; SlopCodeBench \citep{arxiv260324755}, ChainSWE \citep{arxiv260702606}, and LoopsBench \citep{arxiv260800267}.}
\label{fig:timeline}
\end{figure}
Software evolution research explains why useful systems require continuing
change \citep{lehman1980programs}. Configuration management tracks versions
and their relationships \citep{estublier2000scm}, change-impact analysis traces
the consequences of a modification \citep{bohnerArnold1996impact}, and
regression testing selects and prioritizes checks on retained behavior
\citep{yoo2012RegressionTestingSurvey}. Continuous integration, which automates building and testing as changes arrive, is widely adopted by the most popular open-source projects \citep{hilton2016ContinuousIntegration}. Agents add a changing, fallible interpretation of the project's versions and tests and must decide which engineering operation
to perform next.

Automated program repair set a precise endpoint: produce a modification
that satisfies a correctness criterion. Defects4J \citep{just2014Defects4J} made real faults and their tests reproducible. Studies of patch plausibility \citep{qi2015Plausibility} and overfitting \citep{smith2015Overfitting} then showed why test-passing patches can still be incorrect, a lesson that reviews of repair research \citep{legoues2019AutomatedProgramRepair} carry forward. Language models later broadened candidate generation \citep{chen2021evaluating}, and repository benchmarks expanded the context in which a patch must fit \citep{arxiv231006770}.

Interactive agents let the model itself decide, during an episode, what to inspect and what to do next. ReAct \citep{arxiv221003629} interleaves reasoning, actions, and observations, and SWE-agent \citep{arxiv240515793}, AutoCodeRover \citep{arxiv240405427}, and OpenHands \citep{arxiv240716741} brought this loop to repositories (\cref{sec:swe-agents}). Because the agent sees each execution result before it chooses the next action, a failed run can redirect its investigation, which supports recovery within a request, and the loop leaves an observable action history. Agentless \citep{arxiv240701489} remains an instructive contrast: its fixed pipeline solves bounded issues without delegating every workflow decision to the model.

Repository episodes of the kind described in \cref{sec:swe-agents} also became training material. R2E-Gym
\citep{arxiv250407164} and SWE-smith \citep{arxiv250421798} build executable
environments at scale in which agents can be trained, and SWE-RL
\citep{arxiv250218449} applies reinforcement learning to patch generation using
data from software evolution (\cref{sec:training}).

Continuing-project protocols add a further change: later work receives
the consequences of the agent's own earlier work. ChainSWE \citep{arxiv260702606} carries patches through dependent issue sequences, SlopCodeBench \citep{arxiv260324755} progressively extends an implementation, and LoopsBench \citep{arxiv260800267} retains completed development units as regression obligations.
The change lies in the protocol and leaves the agent design open.

\begin{sweinsight}{What persists determines what is tested}
Answering \sweRQ{1} for a given study means placing it on the two axes: who produced the state that later work inherits, and which earlier obligations remain active and are checked again after later work. A large repository, a long prompt,
and a long run can each increase workload without testing responsibility for an
agent-produced project across changes.
\end{sweinsight}

\section{Tasks and Benchmarks}
\label{sec:tasks}

To answer \sweRQ{1}, we examine the protocols used to study continuing work.
A benchmark specifies more than a repository and an instruction. It
defines the unit of work, the initial project state, which effects persist,
how requirements and feedback arrive, what outside actors can modify, and how
success is judged. These choices determine which persistent dependencies from
\cref{sec:background} are actually exposed to the agent.

We ask two questions of every benchmark: what engineering work it requires,
and what connects that work to anything done earlier. The answers are
independent. A large project build may end with a single submission, and a
small change may inherit artifacts, requirements, or failures from previous
stages. The first three subsections group protocols by the kind of work they require (issue repair, feature and project development, and operations and security), and the next two group them by what connects later work to earlier work, either a version history or an outside participant or process. The groups
overlap, since interaction and security concerns also accompany repair,
feature development, and evolution. We close by matching protocols to the questions they can answer (\cref{tab:task-benchmark-comparison}). 

\subsection{Repository Issue Resolution}
\label{sec:issue-resolution}

Repository issue resolution is an established setting for evaluating SWE
agents. As in the episode described in \cref{sec:swe-agents}, the agent receives
an issue description and a repository snapshot, works in the repository, and
submits a patch. SWE-bench \citep{arxiv231006770} made this setting widely
reproducible by pairing real GitHub issues with executable tests. SWE-bench
Verified \citep{title08db4697b5e72161} then added human review to reduce
ambiguous or broken tasks. The resulting issue-to-patch episode became a
common testbed for repository navigation, tool use, debugging, and iterative
repair.

Later benchmarks keep this unit of work and vary what the issues are and where
they come from. Multi-SWE-bench \citep{arxiv250402605} extends issue
resolution beyond Python. SWE-bench Multimodal \citep{arxiv241003859} adds
visually grounded issues from 17 JavaScript libraries. SWE-Bench Pro
\citep{arxiv250916941} includes larger problems and mixes public, held-out, and
commercial repositories. The DeepSWE benchmark \citep{arxiv260707946}
introduces original tasks with hand-written functional checks, so it depends neither on merged fixes that a model may have seen nor on the tests written for one particular fix. SWE-Lancer \citep{arxiv250212115} draws
bounded implementation tasks from paid freelance software work, which gives a
different source of realistic requests and acceptance criteria. SWE-bench-Live
\citep{arxiv250523419} refreshes the issue pool from recent repository
activity, and an audit of SWE-Bench Pro releases a verified variant with
anti-hacking safeguards \citep{arxiv260908149}; \cref{sec:task-evaluator-validity} discusses both. Other single-request benchmarks widen the kind of change: PerfBench \citep{arxiv250924091} collects real performance bugs, SWE-NFI \citep{arxiv260727409} asks for behavior-preserving non-functional improvements, and OmniCode \citep{arxiv260202262} adds task categories beyond patch generation. These benchmarks vary in language, repository size, task origin, and patch scope,
but every item begins from a prepared project state and
ends when one requested change is submitted.

A single issue may still take many steps. Before it reaches a valid patch, the
agent may need to trace behavior across many files, reproduce a failure, revise
an incorrect diagnosis, and repair regressions. The episode then ends. The code
produced for one benchmark item normally does not become the starting point
for the next item, so the agent is not held responsible for a codebase that it has itself changed. Issue resolution measures sustained work
within a bounded request. Every broader setting below still depends on that
ability, because agents there must also solve local defects and integrate
changes into existing repositories.

\subsection{Feature and Project Development}
\label{sec:feature-project}

Feature development enlarges the unit of work from repairing a reported defect
to introducing behavior that crosses existing components. The dependency it exposes is integration: new behavior has to fit an architecture, interfaces, and repository conventions that the agent did not design. The benchmarks differ in how far one feature reaches. FEA-Bench \citep{arxiv250306680} builds feature-implementation tasks from pull requests in 83 GitHub repositories, pairs each task with unit tests, and requires an agent both to create new components and to modify existing code. FeatureBench \citep{arxiv260210975} traces unit tests through an object-dependency graph to extract features whose implementation spans multiple commits and pull requests, so one task may require new interfaces and coordinated edits. GameDevBench \citep{arxiv260211103} extends such changes beyond source code to the visual assets and feedback of game projects, where building and maintaining the game is one of several roles that AI takes on across the game lifecycle \citep{arxiv260916679}.

Project development removes still more of the inherited implementation. Where no code exists, the agent must itself build the structure, dependencies, interfaces, and implementation that it would otherwise find in an existing system, and later components can depend on design choices made near the beginning of the episode. ProjDevBench \citep{arxiv260201655} and NL2Repo-Bench \citep{arxiv251212730} ask agents to construct executable repositories from project requirements, starting from an empty workspace in NL2Repo-Bench and in ProjDevBench's project-creation tasks, and from partial code in its project-completion tasks. NL2Repo-Pro \citep{arxiv261138050} extends NL2Repo-Bench to 150 real libraries in five languages, with a median of 74 thousand lines of code. An overview document arranges each library's features in dependency layers, each feature has its own specification, and all documents are available from the start. The library's original tests, hidden from the agent, accept a feature only when every test that calls its code directly passes. Claude Opus 5.5 in Claude Code, the strongest of eight systems, passes on average 87.2\% of a library's graded tests but has 61.7\% of its features accepted, and every feature is accepted in 7 of its 150 libraries. The other benchmarks differ in what defines the target. Commit0 \citep{arxiv241201769} asks agents to implement complete Python libraries from specification documents with interactive unit-test feedback, ProgramBench \citep{arxiv260503546} presents program behavior and documentation and leaves agents to reconstruct a complete codebase, and SpecBench \citep{arxiv260521384} pairs systems-level construction tasks with visible feature checks and held-out compositions of those features. In the original Commit0 evaluation, agents pass some unit tests, but none fully reproduces a library. SpecBench's two kinds of check score construction and also expose reward hacking, in which long-horizon coding agents raise the score without doing the intended work. RepoZero \citep{arxiv260507122} recasts generation from scratch as the reproduction of an existing repository, so that the result can be verified by execution, and ICAE-Bench \citep{arxiv260721217} asks agents to turn incomplete product intent into working software through interactive project building.

Application-scale benchmarks ask whether the whole artifact still works when construction ends. SaaSBench \citep{arxiv260517526} asks agents to realize multi-component software-as-a-service applications from product requirements, including data, APIs, business logic, access control, and deployment. SWE-Marathon \citep{arxiv260607682} covers extended project-scale construction, reproduction, machine learning, and optimization tasks, and the artifacts must remain executable at the end of a long rollout; \cref{sec:retention} returns to the ways its long runs fail. SWE-WebDevBench \citep{arxiv260504637} evaluates the applications that agent platforms build across product, engineering, and operational concerns, and demonstrates its protocol for later modification requests on one platform. 3D GameDev Arena \citep{arxiv261124073} has coding agents build each of 108 browser games from a text specification and reference images in an empty workspace, and each configuration's median build takes between 692 and 1,067 tool calls. The best of four configurations scores 64.7 of 100 on non-visual functional tests derived from the specification, and two configurations with nearly equal functional scores differ more than twofold in blind human preference. Goal retention, the weighted share of sampled operations that an LLM reviewer judges to still serve the task among those it can judge from the logs, averaged over builds, stays between 96\% and 100\% over full runs in all four configurations. Research-engineering benchmarks pose other long tasks outside repository maintenance: MLE-bench \citep{arxiv241007095} draws on Kaggle competitions, PaperBench \citep{arxiv250401848} asks agents to replicate ICML papers from scratch, and ALE-Bench \citep{arxiv250609050} rewards iterative refinement on hard optimization contests. Multimodal inputs, deployment requirements, and industrial provenance can appear at any task scope, so we treat them as attributes of a benchmark instead of separate categories.

These tasks are long-horizon because the artifact grows. An early
choice of architecture, schema, dependency, or interface constrains what can be
implemented later in the same project. The setting shares the limit of issue resolution: most of these benchmarks provide one main specification and judge one terminal submission, so they test coherent construction within one engineering unit and leave the response to a later release or stakeholder request untested. The multi-stage protocols of \cref{sec:software-evolution} test that response, because each later stage starts from the state that earlier stages left, whether that state comes from the agent's own output or from a reference update.

\subsection{Operations and Security}
\label{sec:operations-security}

Operations and security both make the surrounding
system part of the object being engineered. Operations extends software work beyond source files to the environment in
which a system is configured and run. Terminal-Bench \citep{arxiv260111868}
collects 89 hard command-line tasks inspired by real workflows, each with its
own environment, a human-written solution, and verification tests. Long-Horizon-Terminal-Bench \citep{arxiv260708964} extends this format to 46 long tasks, software engineering among them, and grades intermediate progress through dense subtask rewards. ABC-Bench
\citep{arxiv260111077} requires agents to inspect a repository and modify code, and in 92 of its 224 tasks also to configure the environment and start a containerized service; every resulting service must then pass external end-to-end API tests. SWE-InfraBench \citep{arxiv260605249} focuses on changes to
infrastructure-as-code repositories and checks the resource relationships
produced by infrastructure synthesis. In these settings, configuration,
services, credentials, and infrastructure state can constrain later actions
just as strongly as source code. A locally correct patch is insufficient if
the resulting system cannot be deployed or connected to the required
environment.

Security engineering introduces adversarial goals and incomplete knowledge of
the relevant behavior. VulnGym \citep{arxiv260802001} evaluates
repository-level vulnerability detection, in which agents must locate and
explain security-relevant paths in a full codebase instead of classifying a
preselected function. SecureVibeBench \citep{arxiv250922097} reconstructs
vulnerability-introducing scenarios and asks agents to make repository-level
changes that satisfy both functional and security checks. Both tasks tie security to
repository-wide reasoning, since the relevant behavior may be distributed across files and reachable only through
particular execution paths.

CyberGym-E2E \citep{arxiv260604460} broadens the unit of work to the
vulnerability lifecycle by connecting detection, proof-of-concept
construction, patching, and post-patch functionality in real repositories.
EVMbench \citep{arxiv260304915} studies detection, exploitation, and repair
for smart contracts and incorporates blockchain execution state. LinuxArena
\citep{arxiv260415384} pairs legitimate engineering and administration tasks with potential sabotage in live, multi-service environments. Whether the agent is asked to find, exploit, or repair a vulnerability, or is
itself the potential source of sabotage under monitoring, each of these benchmarks requires reasoning about consequences that extend
beyond producing functional code.

In both operations and security, the relevant state may include a running
service, infrastructure graph, dependency chain, attack path, or access
boundary. That state can change during the episode, and some failures appear
only after several actions have accumulated. The controls that constrain the agent itself in such environments are
discussed in \cref{sec:security-governance}.

\subsection{Software Maintenance and Evolution}
\label{sec:software-evolution}

Software maintenance and evolution concern changes whose meaning depends on a
version history.
The benchmarks differ in what the next stage starts from. Some represent a large release but score only its final state, some carry the agent's own output
forward, and some advance the project with reference updates. SWE-EVO
\citep{arxiv251218470} asks an agent to implement the behavioral difference
between two releases, and RoadmapBench \citep{arxiv260515846} presents several
development targets associated with one repository version. These tasks are
broader than isolated issue repair because they combine several related changes
and regression obligations. Because the complete release request or roadmap is
available at the outset, however, the agent does not yet have to respond to a
new request applied after its own release has been accepted.

Agent-produced chains preserve the agent's work across a sequence of changes. SWE-Chain \citep{arxiv260514415} carries the repository produced for one package version into the next version transition, through 155 transitions in 12 chains. It classifies every test by its status before and after each transition, and reports the share of upgrade-related tests that the agent resolves together with a precision that falls with each previously passing test that a transition breaks. Across nine agent configurations, with one permitted attempt to fix execution errors, the resolved share averages 44.8\% and precision 65.4\%. Single-step migrations raise the same question of preserved behavior: FreshBrew \citep{arxiv251004852} evaluates project-level Java migrations on projects with high test coverage, so that preserved semantics and reward hacking can be checked, and MigrationBench \citep{arxiv250509569} collects 5,102 repositories for migration from Java 8 to later long-term-support versions. Upstream API changes break client code in regular ways: in a study of four frameworks and one library, more than 80\% of the API changes that broke client applications were refactorings \citep{digJohnson2006apiEvolution}. TimeMachine-bench \citep{arxiv260122597} uses Python repositories whose tests begin to fail after dependency updates, and its agent baselines produce spurious solutions that exploit low test coverage. CoEvoBench \citep{arxiv261124269} draws such adaptations from Linux, whose drivers must follow changes to the kernel interfaces they use: each of its 316 tasks gives a driver module as it stood before developers adapted it to an interface change, and the generated adaptation is compared with the developers' patch. On the 182 tasks whose old driver still compiles against the target kernel, default direct patch generation with DeepSeek Flash returns no change for 109 and reaches strict agreement with the developers' patch on 3.3\%, against 41.0\% on the 134 tasks whose old driver no longer builds. SWE-CI \citep{arxiv260303823} pairs a base commit with a target commit separated by an average of 71 commits; in each of up to 20 iterations it derives new requirements from the test gap between the agent's current code and the target, and it reports a zero-regression rate, which stays below 0.25 for most of the 20 models it evaluates. ChainSWE \citep{arxiv260702606}, a separate benchmark despite the similar name, orders repository issues and applies each new issue to the code left by the preceding ones. SlopCodeBench \citep{arxiv260324755}
begins from an empty project and reveals successive specifications while retaining the growing workspace. None of the 15 agents it evaluates solves a problem from the first checkpoint to the last, and structural erosion, its measure of concentrated complexity, rises in 77\% of trajectories. Architecture research has long described such decay: erosion, caused by violations of the intended architecture, makes a system increasingly brittle, while drift, caused by insensitivity to it, obscures the architecture and makes later violations easier \citep{perryWolf1992architecture}. Earlier benchmarks already arranged generation as a sequence: Web-Bench \citep{arxiv250507473} builds each of 50 projects through 20 tasks with sequential dependencies, CodeFlowBench \citep{arxiv250421751} asks for new functionality that reuses existing functions over multiple turns, and MaintainBench \citep{arxiv250324260} pairs code generation with later requirement changes and measures maintenance effort. Three recent benchmarks recheck earlier behavior along such a sequence. FeatureArc \citep{arxiv261037434} extends one feature over 2 to 10 stages in a persistent session and pairs every stage with fail-to-pass tests for new behavior and pass-to-pass tests for existing behavior. Pooled success falls from 62.7\% at the first stage to 28.5\% when the whole feature is tested on the final code, and in the stages that follow a failure, agents leave the earlier error unnoticed about 95\% of the time. EvoWeb \citep{arxiv261016402} applies 320 cumulative requests to 32 web applications and has a browser agent test each intermediate version for new, cross-request, and previously requested functionality; integration across requests is a key difficulty, and runtime errors become more frequent over successive requests. Multi-step SWE \citep{arxiv261107166} chains 5 to 15 dependent steps on one codebase in each of its 69 tasks, which cover optimization, feature implementation, version upgrades, and migration, and every step starts from the workspace that the agent left after the preceding one. Most of its verifiers re-test behavior from earlier steps, every step is scored even after a failed one, and a rollout solves a task only when it earns full credit at every step. The highest solve rate among the nine evaluated models is 18.5\%, for Claude Opus 5.5, and 38 of the 69 tasks are solved by no model. Other benchmarks follow the quality of the code itself as it accumulates. CodeClash \citep{arxiv251100839} has agents
improve their own codebases over multi-round tournaments toward open-ended objectives, and reports that the repositories become progressively
messy and redundant. RepoReuse \citep{arxiv260935357} reveals requirements turn
by turn in an accumulating workspace and measures code reuse alongside pass
rates. Agents progressively stop exploring relevant repository code and leave
duplicated logic in 50.8\% of task chains by turn 5, while pass rates barely
move. In each case an early implementation affects
later work, for better when it provides a useful abstraction and for worse
when it introduces fragile structure, hidden assumptions, or regressions.

SlopCodeBench's \texttt{code\_search} task is one example.
The first checkpoint requires Python exact and regular-expression matching.
The next adds JavaScript, C++, and language filtering, and a later checkpoint
adds structure-aware patterns with metavariables. The agent extends its own
workspace at each checkpoint, and the external hidden checks include all tests from earlier checkpoints \citep{arxiv260324755}. From one run, SlopCodeBench shows the \texttt{find\_matches\_in\_file} implementation at the fifth checkpoint: a single function of 117 lines with several matching modes. The example illustrates how structural complexity can concentrate as requirements
accumulate.

Other benchmarks organize continued work through explicit dependencies in
place of a single linear sequence. SWE-Milestone \citep{arxiv260313428} groups
repository development into milestones connected by prerequisite relations and
preserves one working repository as downstream milestones become available.
LoopsBench \citep{arxiv260800267} represents tasks as dependency graphs of
development units, and completed units stay active as obligations while later
units are attempted. Real projects do not always evolve through one ordered list. Several branches of
work may become available, and completing one branch can change what is
possible or necessary elsewhere.

\begin{figure}[!htb]
\centering
\hyphenpenalty=10000\exhyphenpenalty=10000
\def\rb#1#2{\tikz[baseline=-.62ex]\node[circle,fill=#1,text=white,inner sep=0pt,minimum size=.40cm,font=\fontsize{6.6}{7.6}\selectfont]{#2};}
\colorlet{AccentPlum}{violet!55!AccentBlue}
\begin{adjustbox}{max width=\linewidth}
\begin{tikzpicture}[x=1cm,y=1cm,font=\figtext,
  row/.style={font=\figtext\scriptsize,text=Ink,align=left,text width=3.0cm,inner sep=0pt},
  chip/.style={draw=#1!70,fill=#1!10,rounded corners=4pt,line width=.75pt,font=\figtext\scriptsize,text=Ink,inner xsep=5pt,inner ysep=3pt,minimum width=1.9cm},
  flow/.style={-{Stealth[length=2.6mm,width=2.4mm]},line width=1.3pt}]
\node[font=\figtitle\small,text=Ink,anchor=west] at (0,6.9) {The same later issue can start from different states};
\draw[AccentAmber!80,dashed,line width=.9pt,rounded corners=7pt] (2.75,0.1) rectangle (15.0,6.45);
\node[fill=white,inner xsep=3pt,font=\fignote\footnotesize,text=AccentAmber!85!Ink] at (8.875,6.45) {what the agent starts from};
\fill[swecardshadow,white,rounded corners=5pt] (2.950,0.3) rectangle (6.800,6.25);
\fill[AccentBlue!20,rounded corners=5pt] (2.950,5.62) rectangle (6.800,6.25); \fill[AccentBlue!20] (2.950,5.62) rectangle (6.800,5.9);
\fill[AccentBlue!16,rounded corners=5pt] (2.950,0.3) rectangle (6.800,0.86); \fill[AccentBlue!16] (2.950,0.6) rectangle (6.800,0.86);
\draw[draw=AccentBlue!85,line width=1.1pt,rounded corners=5pt] (2.950,0.3) rectangle (6.800,6.25);
\node[font=\figtitle\small,text=AccentBlue!80!Ink,text height=1.6ex,text depth=.4ex] at (4.875,5.935) {Oracle};
\node at (4.875,4.8) {\adjincludegraphics[max width=3.3cm,max height=1.42cm]{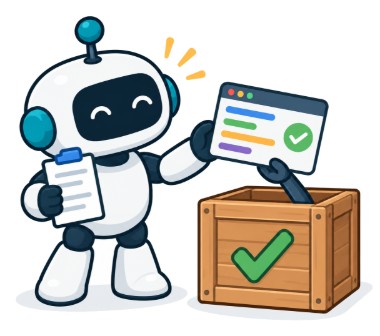}};
\draw[AccentBlue!45,dashed,line width=.5pt] (3.150,3.96) -- (6.600,3.96);
\node at (3.340,3.27) {\rb{FieldGreen}{\faCode}};
\node[row,anchor=north west] (oc) at (3.670,3.8) {{\bfseries\color{FieldGreen!80!Ink}Code}\\earlier reference fixes,\\installed beforehand};
\draw[AccentBlue!45,dashed,line width=.5pt] (3.150,2.45) -- (6.600,2.45);
\node at (3.340,1.76) {\rb{MutedText!70}{\faCommentSlash}};
\node[row,anchor=north west] (om) at (3.670,2.29) {{\bfseries\color{MutedText}Conversation}\\fresh for each issue,\\covering this issue only};
\node[font=\fignote\footnotesize,text=AccentBlue!80!Ink] at (4.875,0.58) {reference state};
\fill[swecardshadow,white,rounded corners=5pt] (6.950,0.3) rectangle (10.800,6.25);
\fill[AccentTeal!20,rounded corners=5pt] (6.950,5.62) rectangle (10.800,6.25); \fill[AccentTeal!20] (6.950,5.62) rectangle (10.800,5.9);
\fill[AccentTeal!16,rounded corners=5pt] (6.950,0.3) rectangle (10.800,0.86); \fill[AccentTeal!16] (6.950,0.6) rectangle (10.800,0.86);
\draw[draw=AccentTeal!85,line width=1.1pt,rounded corners=5pt] (6.950,0.3) rectangle (10.800,6.25);
\node[font=\figtitle\small,text=AccentTeal!80!Ink,text height=1.6ex,text depth=.4ex] at (8.875,5.935) {Seq};
\node at (8.875,4.8) {\adjincludegraphics[max width=3.3cm,max height=1.42cm]{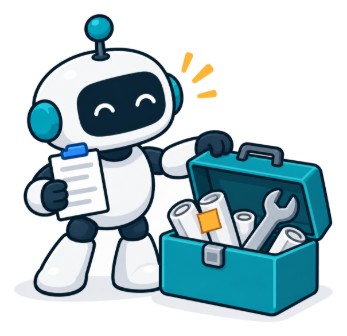}};
\draw[AccentTeal!45,dashed,line width=.5pt] (7.150,3.96) -- (10.600,3.96);
\node at (7.340,3.27) {\rb{FieldGreen}{\faCode}};
\node[row,anchor=north west] (sc) at (7.670,3.8) {{\bfseries\color{FieldGreen!80!Ink}Code}\\the agent's own patches,\\even unresolved ones};
\draw[AccentTeal!45,dashed,line width=.5pt] (7.150,2.45) -- (10.600,2.45);
\node at (7.340,1.76) {\rb{MutedText!70}{\faCommentSlash}};
\node[row,anchor=north west] (sm) at (7.670,2.29) {{\bfseries\color{MutedText}Conversation}\\fresh for each issue,\\covering this issue only};
\node[font=\fignote\footnotesize,text=AccentTeal!80!Ink] at (8.875,0.58) {agent-produced code};
\fill[swecardshadow,white,rounded corners=5pt] (10.950,0.3) rectangle (14.800,6.25);
\fill[AccentPlum!20,rounded corners=5pt] (10.950,5.62) rectangle (14.800,6.25); \fill[AccentPlum!20] (10.950,5.62) rectangle (14.800,5.9);
\fill[AccentPlum!16,rounded corners=5pt] (10.950,0.3) rectangle (14.800,0.86); \fill[AccentPlum!16] (10.950,0.6) rectangle (14.800,0.86);
\draw[draw=AccentPlum!85,line width=1.1pt,rounded corners=5pt] (10.950,0.3) rectangle (14.800,6.25);
\node[font=\figtitle\small,text=AccentPlum!80!Ink,text height=1.6ex,text depth=.4ex] at (12.875,5.935) {Seq+Mem};
\node at (12.875,4.8) {\adjincludegraphics[max width=3.3cm,max height=1.42cm]{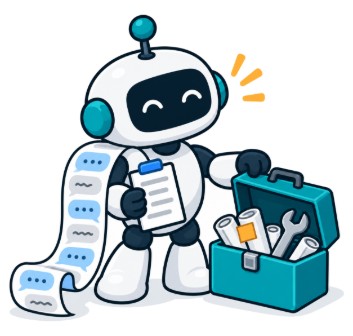}};
\draw[AccentPlum!45,dashed,line width=.5pt] (11.150,3.96) -- (14.600,3.96);
\node at (11.340,3.27) {\rb{FieldGreen}{\faCode}};
\node[row,anchor=north west] (mc) at (11.670,3.8) {{\bfseries\color{FieldGreen!80!Ink}Code}\\the agent's own patches,\\even unresolved ones};
\draw[AccentPlum!45,dashed,line width=.5pt] (11.150,2.45) -- (14.600,2.45);
\node at (11.340,1.76) {\rb{AccentAmber}{\faComments}};
\node[row,anchor=north west] (mm) at (11.670,2.29) {{\bfseries\color{AccentAmber!85!Ink}Conversation}\\carried over, spanning\\the earlier issues};
\node[font=\fignote\footnotesize,text=AccentPlum!80!Ink] at (12.875,0.58) {agent code and dialogue};
\node[font=\figtitle\footnotesize,text=Ink] at (1.15,5.85) {Earlier issues};
\node[chip=Ink] (i1) at (1.15,5.1) {\textcolor{Ink!75}{\faLink}\enspace Issue 1};
\node[chip=Ink] (i2) at (1.15,4.0) {\textcolor{Ink!75}{\faLink}\enspace Issue 2};
\node[font=\small,text=Ink!60] (i3) at (1.15,3.25) {$\vdots$};
\node[chip=Ink] (i4) at (1.15,2.3) {\textcolor{Ink!75}{\faLink}\enspace Issue $k{-}1$};
\draw[-{Stealth[length=1.8mm]},Ink!55,line width=.8pt] (i1) -- (i2);
\draw[-{Stealth[length=1.8mm]},Ink!55,line width=.8pt] (i2.south) -- (1.15,3.39);
\draw[-{Stealth[length=1.8mm]},Ink!55,line width=.8pt] (1.15,2.90) -- (i4.north);
\node[font=\fignote\scriptsize,text=MutedText,align=center] at (1.15,1.35) {same repository,\\resolved or not};
\draw[flow,draw=Ink!55] (2.25,3.3) -- (2.72,3.3);
\node[font=\figtitle\footnotesize,text=Ink] at (16.4,4.2) {Next issue};
\node[chip=AccentBlue,line width=1pt,minimum height=.8cm] (nk) at (16.4,3.3) {\rb{AccentBlue}{\faInbox}\enspace\textbf{Issue $k$}};
\node[font=\fignote\scriptsize,text=MutedText,align=center] at (16.4,2.35) {same report\\in every mode};
\draw[flow,draw=AccentBlue!80] (15.03,3.3) -- (nk.west);

\end{tikzpicture}%
\end{adjustbox}
\caption{\textbf{State boundaries in sequential evaluation.} ChainSWE runs the same issues in three modes that differ in the code and the conversation each issue starts from \citep{arxiv260702606}; in Seq+Mem, the form of the retained dialogue depends on the context configuration (\cref{fig:chainswe-results}).}
\label{fig:protocol-boundaries}
\end{figure}

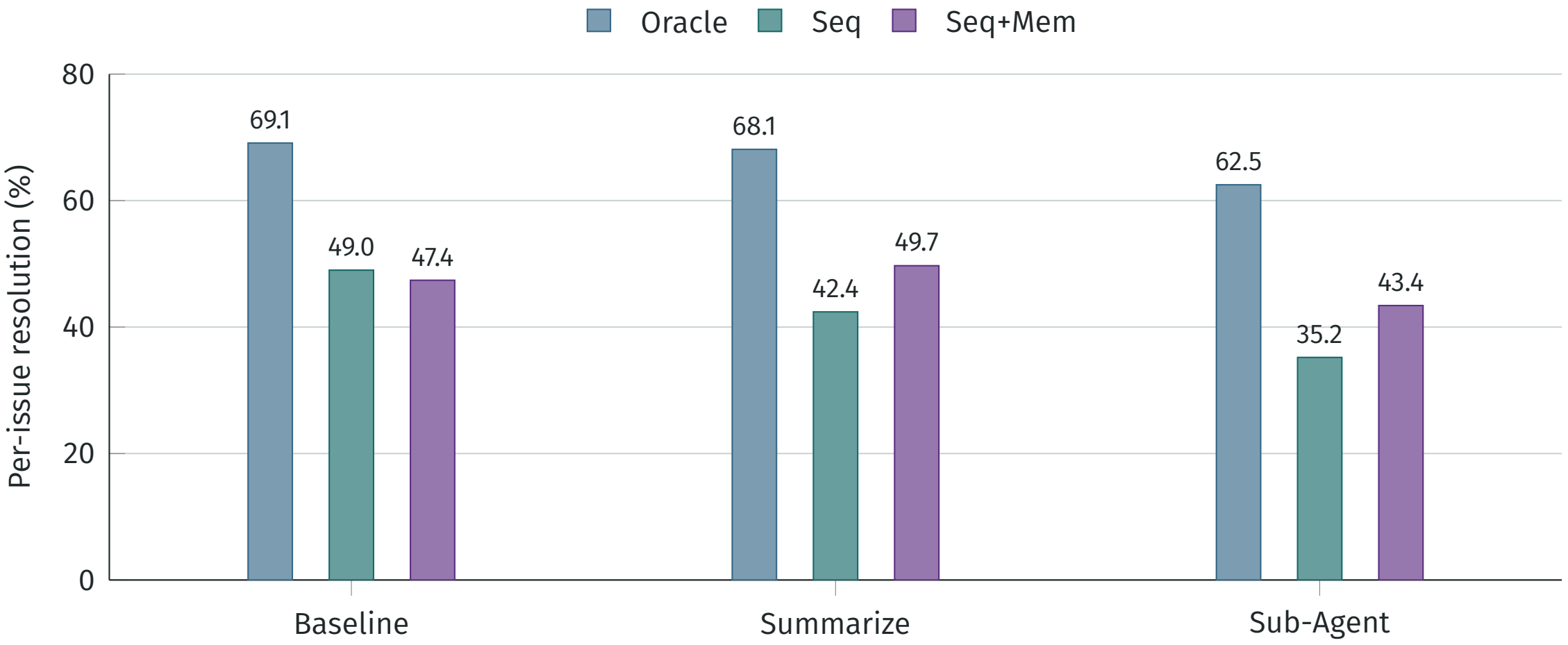
\begin{figure}[!htb]
\centering\colorlet{AccentPlum}{violet!55!AccentBlue}
\begin{tikzpicture}
\begin{axis}[
  width=.94\linewidth,height=6.4cm,
  ybar=10pt,bar width=12pt,ymin=0,ymax=80,
  symbolic x coords={Baseline,Summarize,Sub-Agent},
  xtick=data,ytick={0,20,40,60,80},
  ylabel={Per-issue resolution (\%)},
  enlarge x limits=.25,
  axis x line*=bottom,axis y line*=left,
  ymajorgrids,grid style={RuleGray},
  tick label style={font=\figtext\footnotesize},
  yticklabel={\pgfmathprintnumber[assume math mode=true]{\tick}},
  label style={font=\figtext\footnotesize},
  nodes near coords,nodes near coords style={font=\figtext\scriptsize,
    /pgf/number format/assume math mode=true,
    /pgf/number format/fixed,/pgf/number format/precision=1,
    /pgf/number format/fixed zerofill},
  legend style={at={(.5,1.04)},anchor=south,legend columns=3,
    draw=none,font=\figtext\footnotesize,column sep=6pt},
  legend cell align=left,legend image code/.code={
    \draw[#1] (0cm,-.07cm) rectangle (.22cm,.14cm);}
]
\addplot[draw=AccentBlue,fill=AccentBlue!65] coordinates
  {(Baseline,69.1) (Summarize,68.1) (Sub-Agent,62.5)};
\addplot[draw=AccentTeal,fill=AccentTeal!65] coordinates
  {(Baseline,49.0) (Summarize,42.4) (Sub-Agent,35.2)};
\addplot[draw=AccentPlum,fill=AccentPlum!65] coordinates
  {(Baseline,47.4) (Summarize,49.7) (Sub-Agent,43.4)};
\legend{Oracle,Seq,Seq+Mem}
\end{axis}
\end{tikzpicture}%
\vspace{-4pt}
\caption{\textbf{Per-issue resolution by mode and context configuration.}
GPT-5.5 results reported by ChainSWE \citep{arxiv260702606} on
304 issues in 100 chains under its SWE-Edit agent scaffold. Oracle installs earlier
reference fixes; Seq inherits agent patches; Seq+Mem also retains dialogue.
Baseline retains the full transcript; Summarize compacts older messages;
Sub-Agent delegates file viewing and editing to separate contexts.}
\label{fig:chainswe-results}
\end{figure}

Comparisons across these benchmarks mix differences in tasks with differences
in state policy. A comparison is most informative when the same issues are run
under different state policies, that is, different rules for what the next issue
starts from. ChainSWE contains 100 chains with 304 issues from 54
repositories and defines three modes
(\cref{fig:protocol-boundaries}). Oracle mode installs the earlier reference
fixes. Seq carries the agent's code but starts a fresh conversation for each issue. Seq+Mem also carries the conversation over from earlier issues. Each mode is run under three context configurations, which differ in how the conversation is kept within the model's context window. In the configuration that keeps the full transcript (Baseline), GPT-5.5's per-issue resolution is 69.1\%, 49.0\%, and 47.4\% in the three modes, respectively, as the Baseline group of \cref{fig:chainswe-results} shows \citep{arxiv260702606}. The difference between Oracle and Seq is 20.1 percentage points, a relative decrease of about 29\%. All 21 combinations of the seven models and three configurations that ChainSWE reports lose accuracy from Oracle to Seq, by 29\% to 48\% in relative terms, and this combination shows the smallest decline. The gap measures what working on accumulated agent-produced state costs in ChainSWE. The two modes differ in more than the agent's information about the problem: because the inherited code differs, the later software problem differs as well.

What the accumulated state contains depends on what the protocol does after a failure. Because the sequential modes continue after an unresolved issue, the inherited state includes patches that did not pass their own checks. The gap therefore mixes two costs: maintaining earlier work that passed its checks, and building on earlier work that failed them. ChainSWE reports the two together, but its analysis shows where the loss arises. The first issue of a chain is resolved about as often under Seq as under Oracle, so the loss falls on the later positions. In the Baseline configuration, pooled over ChainSWE's models, 48\% of the later failures under Seq occur on issues that the same agent resolves from the reference state, so about half of them can be attributed to the inherited state. Where such a failure can be traced to a single shared file, the earlier patch had left out a needed change about nine times as often as it had edited too much.

How the harness manages context also affects this comparison. Baseline keeps the full transcript of the conversation, which covers only the current issue in Oracle and Seq and extends over earlier issues in Seq+Mem. Summarize replaces older history after a 50,000-token threshold while retaining the 50 latest messages. Sub-Agent delegates file viewing and editing to separate sub-agents without summarizing the main history. Averaged over the seven models, the relative drop from Oracle to Seq grows from 33\% under Baseline to 40\% under Summarize and 41\% under Sub-Agent, so the two configurations that compact or split the context lose more on inherited state than the one that keeps the raw history. For GPT-5.5, retaining the
dialogue (Seq+Mem compared with Seq) changes the per-issue point estimate by
$-1.6$, $+7.3$, and $+8.2$ percentage points under these configurations,
respectively
(\cref{fig:chainswe-results}). Even the larger gains leave Seq+Mem well below Oracle, and the other six models that ChainSWE evaluates show no such gain: on average, their Seq+Mem results stay within about two points of Seq. A result should therefore state both which information is retained and how the context is managed. The three
configurations are distinct implementations, so these values do not isolate
memory capacity as a single causal factor.

ChainSWE also provides concrete failure cases. In its example from the \texttt{amaranth} repository, an early fix overshoots: it edits three backend files beyond the four
in the reference patch. A later issue touches two of the extra files, and all
eight downstream tests fail. In the \texttt{MONAI} repository, an early fix undershoots: it
touches two files named in the issue but omits three supporting refactors. A later test then fails even
though the later target-file edit is correct.  Both cases suggest a natural
recovery step that ChainSWE does not itself evaluate: inspect the earlier patch
and the failing behavior, repair the code that the later issue relies on, and recheck both issues. The dataset keeps only chains whose fixes overlap in the code they modify and in which a reference model solves more than half of the issues in Oracle mode, so its aggregate rates describe that selected maintenance setting.

SWE-Milestone provides a second comparison in which the same tasks run under two state policies. In its continuous setting, which covers 98 milestones from seven repositories, the agent's repository and context persist from one milestone to the next, and in its independent setting each milestone starts from the reference snapshot with a fresh context. The two settings therefore differ in both the code and the retained conversation, as ChainSWE's Oracle and Seq+Mem modes do. Frontier models score above 80\% on independent milestones, and the best continuous result is 38.03\% \citep{arxiv260313428}. The score combines a recall over the newly required tests with a precision that falls with each previously passing test that breaks. Along a run, cumulative recall keeps growing while cumulative precision levels off: agents keep implementing new requests but do not stop regressions from accumulating. For one configuration, SWE-Milestone also traces each broken test through the later milestones that inherit the failure. SWE-STEPS \citep{arxiv260403035} adds a third comparison of this kind on 168 tasks spanning 963 pull requests, and resetting to the reference before each pull request overstates performance by as much as 20 percentage points. SWE-Maintain \citep{arxiv261014768} adds a fourth: each later task in its 100 three-event episodes runs once from the developers' preceding patches and once from the agent's own changes. The agent's own history lowers later-task resolution by 5.6 percentage points on average and by 14.0 points when all earlier tests must also pass. When the inherited code passes the earlier tests and the next task is not already solved, the disadvantage disappears (+2.7 points, 95\% confidence interval $-0.5$ to $+6.1$). SWE-Residual \citep{arxiv261025899} varies only the starting state: each of its 198 residual states is what a predecessor agent left after submitting its work as complete although the hidden tests still fail. Across five frontier agents, success falls by 20.6 to 53.5 percentage points on DeepSWE and by 20.6 to 34.9 points on Terminal-Bench relative to a clean start, and in 58.9\% to 88.2\% of failed DeepSWE runs the agent submits with the same tests still failing.

Reference-updated evolution tests a different question. In the software track
of EvoArena \citep{arxiv260613681}, the repository is advanced after each
evaluated step by a reference milestone and not by the predicted patch. The agent must update its knowledge of a changing project. SWE-Bench-CL \citep{arxiv250700014}
orders GitHub issues chronologically and starts each one from its historical base commit, so the agent's patches are not carried forward; it tests whether an agent retains
experience and applies it to later issues, with metrics for the tradeoff
between stability and plasticity, that is, between keeping earlier skills and
acquiring new ones. No Reset \citep{arxiv261141417} runs SWE-Bench Pro \citep{arxiv250916941} the same way: up to 40 issues per repository in commit order, each checked out at its own starting commit, while the agent's conversation and home directory persist from one issue to the next, and each issue is also run in a fresh session for comparison. With a 200K-token context window, the sequential resolution rates of Opus 4.6 and GPT-5.4 stay within one percentage point of their independent rates, that of DeepSeek v4 Pro falls by 6.1 points, and all three models inspect fewer files and produce 20\% to 60\% fewer output tokens per issue. Widening the window to 1M tokens, which keeps nearly all of the raw history, lowers sequential resolution for all three.  SWE-ContextBench \citep{arxiv260208316} links base and related tasks through real dependency and reference relations among issues and pull requests and measures how agents reuse earlier cases: accurately summarized and retrieved experience helps, whereas unfiltered or incorrectly selected context gives limited or negative benefit. CL-Bench \citep{arxiv260605661} extends this question beyond software: its tasks in six domains, software engineering among them, share a latent structure, such as a codebase layout, that a stateful system can discover online, and naive in-context learning outperforms the dedicated memory systems it evaluates. EvoLink-Bench \citep{arxiv261134400} likewise spans several domains: office work, service dialogue, software and data engineering, and machine-learning research. It runs agent frameworks through task streams under three conditions: a reset before every task, a retained workspace and agent state, and retained state with the framework's own post-task update enabled. With GPT-6.1 Terra, retaining state raises the mean score of all five frameworks, by 5.2 to 36.4 points, on the level that tests whether stated rules and preferences are retained, applied, and revised; on the other level, which tests whether executing earlier tasks builds reusable problem-solving procedures, including transfer to other environments and tasks that depend on earlier outputs, three of the five change by less than half a point. Such benchmarks are suited to studying
adaptation to change, and ChainSWE to studying inherited implementation errors.

\subsection{Interaction and External Change}
\label{sec:interaction-external-change}

Interactive protocols introduce an external participant or process that can
change what the agent is expected to do. In the agent's ordinary tool loop, by contrast,
commands and test results help solve a fixed request. In an interactive
setting, later messages, requirements, or workspace changes become part of the
engineering problem. The agent must decide what the new information means for
earlier assumptions and revise the project accordingly. The change may come
from a simulated user who clarifies or
corrects the request, a scripted process that revises requirements, or another
actor who edits the shared workspace.

Ambig-SWE \citep{arxiv250213069}, an underspecified variant of SWE-bench
Verified, tests whether an agent detects missing information, asks targeted
questions, and uses the answers. Models struggle to tell well-specified from
underspecified instructions, but interaction improves performance by up to
74\% over non-interactive settings. SWE-INTERACT \citep{arxiv260630573}
extends clarification into a conversation. Its tasks begin with an incomplete
request and reveal additional requirements through a simulated user.
SWE-Together \citep{arxiv260629957} reconstructs tasks from real user and agent
coding sessions and conditions simulated user feedback on the evaluated
agent's ongoing work. SWE-INTERACT and SWE-Together test whether the agent can
discover intent, incorporate correction, and maintain a coherent implementation while the specification is progressively clarified. Where SWE-Together's simulator decides when to send the recorded user's messages, SWE-WhatIf \citep{arxiv261121095} models from each recorded session what the user wanted, the criteria for accepting the agent's work, and the conditions under which each request arose, so that the simulated user can respond to agent actions that the recording does not contain. Among the simulators it compares, this one most clearly separates an agent told to avoid the actions that the recorded user pushed back on from one told to repeat them. When five models replay 58 of SWE-Together's tasks in the same harness, GPT-6 Sol ranks first on the tasks without reactive intents, which the user raises only when a particular situation arises during the work, and fourth on the tasks with them. PersonaCodeBench \citep{arxiv261105739} derives requirements from a simulated user's persona, covering role, technical ability, interaction preferences, and practical constraints, and discloses them progressively during the session. Its joint pass requires both task completion and acceptance of every mandatory persona requirement, and the strongest configuration it evaluates passes fewer than half of the 100 task--persona pairs in its Lite release. User behavior becomes part of the task as well, since
the timing and content of a response can influence the engineering path that
follows. Clarification over many turns also puts earlier work at risk: FronTalk \citep{arxiv260104203} pairs text and visual instructions in multi-turn front-end development and finds that models overwrite features implemented in earlier turns; a critic that rechecks every past instruction reduces this forgetting to nearly zero for textual instructions, but not for visual ones. TheAgentCompany \citep{arxiv241214161} widens the setting to a simulated
software company in which agents browse internal websites, write and run code,
and communicate with simulated coworkers. The strongest agent it evaluates
completes 30\% of tasks autonomously. SWE-CoWork \citep{arxiv261120218} has a coding agent join an assignment already in progress in a simulated engineering organization of 26 colleagues, starting from a brief handoff note, so that it must recover the requirements from those colleagues and from workplace records that include superseded decisions. Claude Opus 5.5 and GPT-6 Astra satisfy about 63\% of the fail-to-pass tests, yet fewer than 8\% of the 101 assignments pass all of their tests. Giving GPT-6 Astra and Seed Evolving the complete requirements at the start raises their fail-to-pass rates by about 16 percentage points and leaves the share of fully passing assignments unchanged.

EvoCode-Bench and StaminaBench control requirement change more directly. Each stage of SlopCodeBench and RepoReuse (\cref{sec:software-evolution}) adds work on top of what earlier stages required, whereas the later rounds of these two benchmarks change what earlier rounds required.
EvoCode-Bench \citep{arxiv260524110} presents a sequence of modifications in a
persistent workspace, and later rounds retain the requirements that remain
active. StaminaBench \citep{arxiv260619613} first asks the agent to construct a
service and then applies a long sequence of generated schema and behavior
changes to the same implementation. Both replace an adaptive human with a
reproducible change process, which makes it possible to study whether
functionality and structure survive repeated revision. EvoCode-Bench also reports a single-round score (SR), in which each round starts from a state where the reference solution has completed the earlier rounds. For most of the 13 agents it evaluates, SR exceeds the multi-round score on the agent's own workspace (MT@4) by 22 to 40 points. MT@4 ends an attempt at the first failed round and credits a round when
any of four attempts passes it, so the gap is not a like-for-like estimate of
what the inherited workspace costs, but it points in the same direction as the
Oracle and Seq modes of ChainSWE. In FeatureLoop \citep{arxiv261035488}, each of 61 tasks follows one development goal in a persistent workspace: evolution feedback adds or clarifies requirements, completion feedback reports failures of stated ones, and cumulative checks keep every earlier requirement group in the task through the final stage. With both kinds of feedback, the best of 12 models completes 72.1\% of the tasks, yet across the models, 15.4\% of the stages whose first response fails pass within the two corrective revisions allowed. SLUMP \citep{arxiv260317104} isolates the stage boundary itself: it reveals the same target design either over about 60 requests or in one specification, and with Claude Code the single specification yields higher fidelity on 16 of 20 papers.

Shared workspaces add another form of interaction. SWE-Touch \citep{arxiv260802499} injects up to three generated, validated counter-edits that conflict with task completion, together with contextual user messages, when the agent reaches the relevant code or, on longer tasks, at fixed points in the trajectory. It is a stress test of how agents notice and integrate external changes. In CooperBench \citep{arxiv260113295}, the other actor is a concurrent agent: two agents implement separate features in isolated copies of one repository whose patches are then merged, and their joint success averages about 30\% below that of one agent completing both. SWE-Shift \citep{arxiv261032196} isolates the effect of a change made partway through a run. From the same saved history and workspace, it compares a clean continuation with a matched one that receives a task-relevant update, such as a change to code, dependencies, runtime state, or requirements. All 17 evaluated systems succeed less often after the update, and for changes to tools or sessions and for stale evidence, none of them succeeds on both continuations of any scenario.

Treating all of
these benchmarks as merely multi-turn would hide the differences among them.
For each one, the questions to ask are what the external actor can change and
what prior work the agent must reconsider.

\providecommand{\hangbox}[1]{\leavevmode\setbox0\hbox{#1\ }\hangindent=\wd0 \hangafter=1 \box0}%
\DeclareRobustCommand{\cellbadge}[2]{\tikz[baseline=-.62ex]\node[circle,fill=#1,text=white,inner sep=0pt,minimum size=9.6pt,font=\sffamily\bfseries\fontsize{6.4}{6.4}\selectfont]{#2};}%
\begin{table}[!htb]
\centering\TableSetupCompact%
\caption[Representative state-transition protocols]{\textbf{Representative state-transition protocols.} Rows are grouped by next-state source; F2P/P2P: fail-to-pass/pass-to-pass tests. SWE-Milestone's independent setting restarts each milestone from the reference snapshot. Check: \cellbadge{AccentTeal}{\faCheck}~rechecked after later changes; \cellbadge{MutedText!65}{P}~per-stage checks including P2P tests, and no retention rate; \cellbadge{MutedText!65}{\faMinus}~no later accepted checkpoint. Marks show which checks run. After failure: \textcolor{AccentTeal}{\faForward}~attempted state carried forward (SWE-Milestone: continuous setting; SWE-Chain stops after a build failure); \textcolor{FailureRed}{\faStopCircle}~attempt ends (EvoCode-Bench: first failed round in the multi-round score; StaminaBench: first change unrepaired after retries); \textcolor{AccentAmber}{\faLock}~dependent-unit tests sealed until the prerequisite passes; blank: next start unaffected. More settings in Appendix~\ref{app:protocols}.}
\label{tab:task-benchmark-comparison}
\begin{tabularx}{\linewidth}{@{}L{.19\linewidth}L{.22\linewidth}L{.27\linewidth}C{.06\linewidth}Y@{}}
\toprule
\TableHeader{Protocol} & \TableHeader{Next state and request} &
\TableHeader{Earlier obligation check} & \TableHeader{After failure} & \TableHeader{What it tests}\\
\midrule
\TableGroup{5}{\cellbadge{MutedText!70}{N}\ Single episode or isolated issue: no next request}\\[2pt]
SWE-bench\newline\TabCite{arxiv231006770} &
Benchmark-prepared single-issue snapshot &
\hangbox{\cellbadge{MutedText!65}{\faMinus}}F2P, P2P at submission &
 & Bounded repair\\\RowRule
ProjDevBench\newline\TabCite{arxiv260201655} &
Empty or partial codebase; specification given at outset &
\hangbox{\cellbadge{MutedText!65}{\faMinus}}Online judge, capped resubmissions, code review &
 & Coherent build\\
\TableGroup{5}{\cellbadge{AccentBlue}{R}\ Reference update}\\[2pt]
EvoArena: software\newline\TabCite{arxiv260613681} &
Reference milestone applied each step &
\hangbox{\cellbadge{MutedText!65}{P}}Milestone F2P, selected P2P &
 & Knowledge adaptation\\\RowRule
ChainSWE: Oracle\newline\TabCite{arxiv260702606} &
Benchmark applies earlier reference fixes &
\hangbox{\cellbadge{MutedText!65}{P}}Per-issue, whole-chain &
 & Reference baseline\\
\TableGroup{5}{\cellbadge{AccentTeal}{A}\ Agent output: agent-produced chain}\\[2pt]
ChainSWE: Seq\newline\TabCite{arxiv260702606} &
Agent patches; Seq+Mem also keeps dialogue &
\hangbox{\cellbadge{MutedText!65}{P}}Per-issue, whole-chain &
\textcolor{AccentTeal}{\faForward} & Inherited code\\\RowRule
SWE-Chain\newline\TabCite{arxiv260514415} &
Agent codebase carried into next release upgrade &
\hangbox{\cellbadge{AccentTeal}{\faCheck}}Test status per upgrade; regression precision &
\textcolor{AccentTeal}{\faForward} & Release upgrades\\\RowRule
SlopCodeBench\newline\TabCite{arxiv260324755} &
Staged specifications on growing workspace &
\hangbox{\cellbadge{AccentTeal}{\faCheck}}Hidden current and all earlier checkpoint tests &
\textcolor{AccentTeal}{\faForward} & Repeated extension\\\RowRule
SWE-Milestone\newline\TabCite{arxiv260313428} &
Agent repository and context persist &
\hangbox{\cellbadge{AccentTeal}{\faCheck}}F2P, P2P on agent snapshot; precision counts regressions &
\textcolor{AccentTeal}{\faForward} & Error accumulation\\\RowRule
LoopsBench\newline\TabCite{arxiv260800267} &
Agent workspace across dependency-linked units &
\hangbox{\cellbadge{AccentTeal}{\faCheck}}Previously passed released tests rechecked at snapshots &
\textcolor{AccentAmber}{\faLock} & Obligation retention\\\RowRule
EvoCode-Bench\newline\TabCite{arxiv260524110} &
Persistent workspace; changing requirements &
\hangbox{\cellbadge{AccentTeal}{\faCheck}}Cumulative tests of new and still-active requirements &
\textcolor{FailureRed}{\faStopCircle} & Requirement change\\\RowRule
StaminaBench\newline\TabCite{arxiv260619613} &
Generated schema and behavior changes &
\hangbox{\cellbadge{AccentTeal}{\faCheck}}Generated HTTP tests for the full specification &
\textcolor{FailureRed}{\faStopCircle} & Sustained change\\
\TableGroup{5}{\cellbadge{AccentAmber}{X}\ Outside edits}\\[2pt]
SWE-Touch\newline\TabCite{arxiv260802499} &
Counter-edits injected into agent workspace &
\hangbox{\cellbadge{MutedText!65}{\faMinus}}End-of-task verifier &
 & External changes\\
\bottomrule
\end{tabularx}
\end{table}

\subsection{Benchmark Comparison and Selection}
\label{sec:benchmark-comparison}

\input{figures/benchmark-map}

\Cref{tab:task-benchmark-comparison} compares named protocols by who produces the next state and which earlier checks are actually run, and \cref{fig:benchmark-map} places them on the two axes. The protocol should be
selected for the question under study. Repository repair tests local editing,
and project-construction benchmarks test coherent construction
within one episode. Reference-updated tasks test knowledge adaptation when the agent carries knowledge from one task to the next. Studying
accumulated implementation consequences requires an agent-produced chain,
and studying retained obligations additionally requires earlier checks to be
rerun, as in SWE-Chain, SlopCodeBench, SWE-Milestone, LoopsBench, EvoCode-Bench, and StaminaBench.
Interactive or counter-edit tasks are needed to study how agents handle external change.

Three practical checks prevent misleading comparisons. The first is to identify
the stage boundary: a project grown under one specification differs from one
extended after acceptance, even if both require many actions. The second is to
identify who produces the next state and which checks are applied to earlier
work. If a workspace is preserved but old obligations are not rechecked, regressions can stay invisible. Whole-chain success closes this gap only when earlier checks are rerun on the later code, as in FeatureArc. If the workspace is instead replaced with reference code, inherited implementation errors are removed from the next task. The third is to identify what follows an unsuccessful stage (\cref{sec:task-formulation}); protocols that carry failed state forward should not be pooled with protocols that do not. When a study
does not report these details, a comparison should record them as unknown.

The reported effect sizes also need care. The benchmarks that expose persistent dependencies are built to make those dependencies dense. ChainSWE selects
overlapping changes, SlopCodeBench stages its specifications, StaminaBench
applies a long generated sequence of changes to one service, and SWE-Touch
injects conflicting edits. They work as stress tests. Their results show how agents fare when later work depends heavily on earlier or external changes, and they do not estimate how often such dependence arises in ordinary maintenance. That frequency is a question for observational studies of deployed agents, of the kind reviewed in \cref{sec:human-deployment}. The size of an effect also depends on how much each request states. On one SWE-Chain chain, adding expectations and constraints to the problem statements raises the precision of both agents tested from under 10\% to about 90\%, with a much smaller change in the share of resolved tests. A result about regressions should therefore be read together with the level of detail of the requests.

\Needspace{13\baselineskip}
\begin{sweinsight}{Takeaways: task protocols}
\begin{itemize}[leftmargin=1.1em,itemsep=2pt,topsep=1pt,parsep=0pt]
\item Most benchmarks, including large project builds, end with one submission, so the agent's output never becomes the starting point of later work.
\item Multi-stage protocols differ in who produces the next state: a reference implementation, as in EvoArena and ChainSWE's Oracle mode, or the agent itself, as in ChainSWE's sequential modes, SlopCodeBench, and LoopsBench.
\item In the paired comparisons reviewed here, scores measured from reference states overstate how well an agent continues its own project, and keeping the earlier conversation does not consistently close the gap. Measuring maintenance therefore requires the same tasks run under both state policies, as ChainSWE and SWE-Milestone do.
\end{itemize}
\end{sweinsight}

The protocol determines what an agent inherits and what it must preserve
(\sweRQ{1}).  \Cref{sec:evaluation-reliability} returns to the reliability
of the measurements.

\section{Harness Design}
\label{sec:harness}

\begin{table}[tp]
\centering\TableSetupCompact
\providecommand{\hangbox}[1]{\leavevmode\setbox0\hbox{#1\ }\hangindent=\wd0 \hangafter=1 \box0}%
\providecommand{\scopehang}[1]{\leavevmode\setbox0\hbox{\ScopeTag{CW}\ }\hangindent=\wd0 \hangafter=1 \hbox to \wd0{\ScopeTag{#1}\hfil}}%
\caption[Mechanism families and persistent dependencies]{\textbf{Mechanism families and persistent dependencies.} Rows follow \cref{sec:harness,sec:training}, and the gray line under each family names the state it acts on. Widest test and finding: broadest scope tested by any method in the family, representative studies, and what they found at that scope; \ScopeTag{BR}~bounded request, \ScopeTag{LS}~long single request, \ScopeTag{CW}~continuing work (later requests or sessions inherit state left by an agent or predecessor), \ScopeTag{HY}~new reference base plus earlier agent patches. In training rows, the tag gives the scope of the training episodes, the middle columns describe supervision, and repair stays within one task, except that BugPilot and Self-play SWE-RL also repair states left by earlier agent patches. Context and memory revision is also tested on reference-updated tasks (EvoMem). A dash means the reviewed work does not cover the role.}
\label{tab:mechanism-map}
\begin{tabularx}{\linewidth}{@{}L{.19\linewidth}L{.155\linewidth}L{.14\linewidth}L{.155\linewidth}Y@{}}
\toprule
\TableHeader{Mechanism family} & \TableHeader{Preserves} & \TableHeader{Revises} & \TableHeader{Recovers} & \TableHeader{Widest test and finding}\\
\midrule
\TableGroup{5}{Harness design}\\[2pt]
Execution, \S\ref{sec:architectures-tools}\newline\textcolor{MutedText}{project state} & Workspace, history, task records & Work that only looked finished & Checkpoints, rollback, rebuild & \scopehang{CW}LoopsBench, StaminaBench: retries with test feedback raise passed changes; regressions appear under every loop~profile\\\RowRule
Context, \S\ref{sec:context-memory}\newline\textcolor{MutedText}{retained knowledge} & Lessons, summaries, handoff notes & Versioned records, staleness checks & Prior versions, successor context & \scopehang{CW}ChainSWE, DreamBench-SWE: retained dialogue does not consistently offset inherited-code loss; cross-session memory helps, no design clearly best\\\RowRule
Planning, \S\ref{sec:planning-coordination}\newline\textcolor{MutedText}{dependencies, allocation} & Dependency graphs, specifications & Edit order, plans, candidates, specs & Reopened search, returned conflicts & \scopehang{CW}LoopsBench: recorded plans omit many prerequisites (edge~F1 0.27--0.71)\\\RowRule
Verification, \S\ref{sec:harness-guardrails}\newline\textcolor{MutedText}{obligations, checks} & Behavior required by tests, specifications & Work reopened by checks, critics & Repair, revert, or rollback on failure & \scopehang{CW}StaminaBench, CAVE-Bench: feedback raises passed changes; after false blame, agents damage correct work, and a gate on irreversible calls cuts the harm\\\RowRule
Security, \S\ref{sec:security-governance}\newline\textcolor{MutedText}{inputs, permissions, state} & Request authority, access boundaries & Poisoned memory & Isolation, recoverable runs & \scopehang{CW}PMPA, EvoMal: poisoned memory triggers malicious actions in later sessions; one model keeps adding malicious skills after the planted ones are~removed\\
\TableGroup{5}{Training and adaptation}\\[2pt]
Tasks, \S\ref{sec:training-data}--\ref{sec:trajectories}\newline\textcolor{MutedText}{task starting states} & Earlier agent patches & --- & --- & \scopehang{HY}daVinci-Agency: chained data improve AgencyBench, but the gain is not isolated from other data choices\\\RowRule
Fine-tuning, \S\ref{sec:finetuning-data}\newline\textcolor{MutedText}{teacher trajectories} & --- & --- & Within-task repairs, guided retries & \scopehang{LS}Project builds: whole-program trajectories are distilled; later maintenance of the built system is not tested\\\RowRule
Preference, RL, \S\ref{sec:policy-learning}\newline\textcolor{MutedText}{attempts, rewards, critics} & --- & Critic redirection & Guided retries and revision on failure & \scopehang{LS}QwenGyre: 700K-token rollouts raise NL2Repo-Bench from 52.5\% to 58.5\%\\\RowRule
Memory, skills, \S\ref{sec:persistent-adaptation}\newline\textcolor{MutedText}{retained knowledge} & Compacted context, cross-task skills & Skill records & Compact resumption & \scopehang{CW}CoReMem: adapting an actor on inherited chain states and adding a short memory from the preceding issue raises next-issue resolution on held-out ChainSWE chains from 21.0\% to 25.7\%\\
\bottomrule
\end{tabularx}
\end{table}

What an agent can do with the state it inherits depends on its runtime
harness, which turns model decisions into actions on a mutable project. The harness assembles context, exposes tools, manages execution, and decides what is
retained between invocations. To answer \sweRQ{2}, we compare these mechanisms
by the information and state transitions they make possible. General surveys \citep{doi1d3535c9c0afefe1,arxiv260620683} and source-code studies \citep{arxiv260403515,arxiv260900006} locate these choices within the wider agent design space. \Cref{tab:mechanism-map} previews the comparison for this section and the next.

We group SWE harness mechanisms by five functions:

\begin{description}[leftmargin=1.35em,labelindent=0pt,itemsep=2pt,parsep=0pt,topsep=3pt]
\item[Execution and environment management.] Repository operations, tool-result formats,
and the environment state preserved through execution or interruption.

\item[Context and memory management.] Information selected for the current decision and
knowledge retained across steps, sessions, or actors.

\item[Planning and multi-agent coordination.] Dependencies, alternative actions, work
allocation, and integration of intermediate results.

\item[Verification and failure recovery.] Checks used to accept or reopen work, and
the corrective actions available after failure.

\item[Security and access control.] Untrusted input, permissions and their
enforcement, and the protection of execution and persistent state.
\end{description}

The functions overlap. Repository search supplies context, and an executed test
can change both a plan and a recovery decision. Planning may be performed by
the model, encoded in workflow logic, or split across several agents.
\Cref{sec:architectures-tools,sec:context-memory,sec:planning-coordination,sec:harness-guardrails,sec:security-governance}
take the five functions in turn.

A component such as a critic, a model that judges the agent's work, can be both trained and deployed in a harness. Here we treat components as deployed: using a critic to reopen work changes the current run. The parameter updates that produce the critic are examined in \cref{sec:training}.

\begin{figure}[!htb]
\centering
\hyphenpenalty=10000\exhyphenpenalty=10000
\begin{adjustbox}{max width=\linewidth}
\begin{tikzpicture}[x=1cm,y=1cm,font=\figtext,sec/.style={font=\figtext\scriptsize,text=Ink,anchor=north west,text width=4.35cm,align=left,inner sep=0pt}]
\draw[-{Latex[length=3mm]},draw=MutedText!70,line width=1.1pt] (0.15,0.55) -- (15.25,0.55);
\node[font=\fignote\scriptsize,text=MutedText,anchor=south east] at (15.25,0.62) {closer to continuing projects};
\fill[MutedText] (2.45,0.55) circle (3.2pt);
\draw[swecardshadow,draw=MutedText!60,fill=white,rounded corners=4pt,line width=.7pt] (0,-8.0) rectangle (4.90,0);
\fill[MutedText!16,rounded corners=4pt] (0,-0.65) rectangle (4.90,0); \fill[MutedText!16] (0,-0.65) rectangle (4.90,-0.3);
\draw[draw=MutedText!60,rounded corners=4pt,line width=.7pt] (0,-8.0) rectangle (4.90,0);
\node[font=\figtitle\small,text=Ink,text height=1.6ex,text depth=.4ex] at (2.45,-0.325) {Bounded request};
\node at (2.45,-1.45) {\adjincludegraphics[max width=1.95cm,max height=1.4cm]{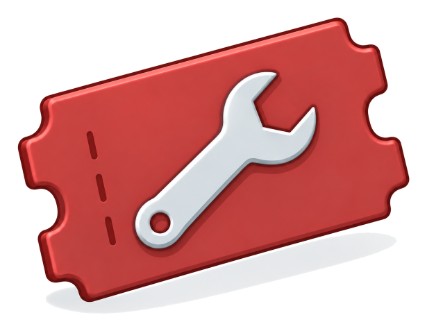}};
\node[font=\fignote\scriptsize,text=MutedText,align=center,text width=4.3cm,anchor=north] at (2.45,-2.22) {one issue resolved from a prepared snapshot};
\draw[draw=MutedText!30,line width=.5pt] (0.20,-3.05) -- (4.70,-3.05);
\node[sec] at (0.28,-3.2) {\textcolor{MutedText}{\textbf{\faCogs\ Runtime}}\\[1pt] most repository access, search, planning, and verification methods};
\node[sec] at (0.28,-5.15) {\textcolor{MutedText}{\textbf{\faGraduationCap\ Training}}\\[1pt] preference optimization; most reinforcement learning, critics, and learned compaction};
\node[sec] at (0.28,-6.75) {\textcolor{MutedText}{\textbf{\faQuestionCircle\ Left open}}\\[1pt] \textit{carryover to a continuing project}};
\fill[AccentIndigo] (7.65,0.55) circle (3.2pt);
\draw[swecardshadow,draw=AccentIndigo!60,fill=white,rounded corners=4pt,line width=.7pt] (5.2,-8.0) rectangle (10.10,0);
\fill[AccentIndigo!16,rounded corners=4pt] (5.2,-0.65) rectangle (10.10,0); \fill[AccentIndigo!16] (5.2,-0.65) rectangle (10.10,-0.3);
\draw[draw=AccentIndigo!60,rounded corners=4pt,line width=.7pt] (5.2,-8.0) rectangle (10.10,0);
\node[font=\figtitle\small,text=Ink,text height=1.6ex,text depth=.4ex] at (7.65,-0.325) {Long single request};
\node at (7.65,-1.45) {\adjincludegraphics[max width=1.95cm,max height=1.4cm]{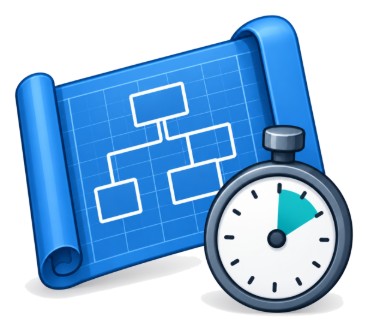}};
\node[font=\fignote\scriptsize,text=MutedText,align=center,text width=4.3cm,anchor=north] at (7.65,-2.22) {one large specification given at the outset};
\draw[draw=AccentIndigo!30,line width=.5pt] (5.40,-3.05) -- (9.90,-3.05);
\node[sec] at (5.48,-3.2) {\textcolor{AccentIndigo}{\textbf{\faCogs\ Runtime}}\\[1pt] concurrent agents; multi-day runs};
\node[sec] at (5.48,-5.15) {\textcolor{AccentIndigo}{\textbf{\faGraduationCap\ Training}}\\[1pt] project-construction fine-tuning and reinforcement learning; learned file-based memory};
\node[sec] at (5.48,-6.75) {\textcolor{AccentIndigo}{\textbf{\faQuestionCircle\ Left open}}\\[1pt] \textit{carryover across later requests}};
\fill[AccentTeal] (12.85,0.55) circle (3.2pt);
\draw[swecardshadow,draw=AccentTeal!60,fill=white,rounded corners=4pt,line width=.7pt] (10.4,-8.0) rectangle (15.30,0);
\fill[AccentTeal!16,rounded corners=4pt] (10.4,-0.65) rectangle (15.30,0); \fill[AccentTeal!16] (10.4,-0.65) rectangle (15.30,-0.3);
\draw[draw=AccentTeal!60,rounded corners=4pt,line width=.7pt] (10.4,-8.0) rectangle (15.30,0);
\node[font=\figtitle\small,text=Ink,text height=1.6ex,text depth=.4ex] at (12.85,-0.325) {Continuing work};
\node at (12.85,-1.45) {\adjincludegraphics[max width=1.95cm,max height=1.4cm]{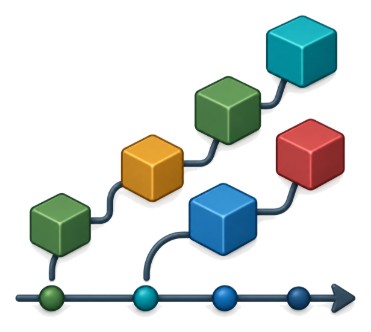}};
\node[font=\fignote\scriptsize,text=MutedText,align=center,text width=4.3cm,anchor=north] at (12.85,-2.22) {later requests or sessions start from state left behind};
\draw[draw=AccentTeal!30,line width=.5pt] (10.60,-3.05) -- (15.10,-3.05);
\node[sec] at (10.68,-3.2) {\textcolor{AccentTeal}{\textbf{\faCogs\ Runtime}}\\[1pt] loops, harnesses, memory, compaction, handoff, plans, delegation, feedback, and a defense against memory poisoning};
\node[sec] at (10.68,-5.15) {\textcolor{AccentTeal}{\textbf{\faGraduationCap\ Training}}\\[1pt] chained stages come close (daVinci-Agency); actor adaptation on inherited chain states (CoReMem)};
\node[sec] at (10.68,-6.75) {\textcolor{AccentTeal}{\textbf{\faQuestionCircle\ Left open}}\\[1pt] \textit{a common report of retention, recovery, and cost}};
\end{tikzpicture}%
\end{adjustbox}
\caption{\textbf{Evaluation scopes and how far mechanisms have been tested.} Each runtime mechanism appears at the widest scope at which it has been evaluated, and each training method at the scope of the episodes it trains on; \cref{tab:mechanism-map} gives this scope for each family. Most mechanisms have been tested only on bounded requests. daVinci-Agency's chained training stages are listed under continuing work, the scope they come closest to.}
\label{fig:evidence-levels}
\end{figure}

These mechanisms have been evaluated at three scopes
(\cref{fig:evidence-levels}). The scope closest to continuing projects is continuing work, where later
requests or sessions start from state that the agent or a predecessor left
behind. This scope is broader than the continuing project of
\cref{sec:task-length}, which requires that the agent itself produced the
inherited state. LoopsBench
\citep{arxiv260800267}, StaminaBench \citep{arxiv260619613}, and ChainSWE
\citep{arxiv260702606} build later units on the agent's own earlier code and so
meet the narrower definition; ChainSWE's context configurations also test context compaction (shortening the history that the model works from) on inherited code. DreamBench-SWE \citep{arxiv260820664} carries
information across sessions, the Handoff Debt protocol \citep{arxiv260602875}
hands an interrupted task to a successor, and CAVE-Bench \citep{arxiv260932616}
returns the agent to finished work, which in part of its tasks the agent built
itself. The memory system EvoMem \citep{arxiv260613681} is evaluated across
successive tasks on the reference-updated EvoArena benchmark and so falls
outside this scope. The middle scope is the long single request, which
includes single-episode builds, such as the
concurrent engineer agents of CAID \citep{arxiv260321489} and the multi-day
runs of Harness-of-Harness \citep{arxiv260901481} and Genesis
\citep{arxiv260810450}, which spread one specification given at the outset over
many sessions or agents of their own. The narrowest scope is the bounded request:
one issue resolved from a prepared snapshot. Most mechanisms have been evaluated
only at this scope, and we flag the distinction where it changes a conclusion.

For each family of mechanisms in this section and
\cref{sec:training}, \cref{tab:mechanism-map} records the
state that the family acts on, what it helps to preserve, revise, or recover,
the widest evaluation scope at which the family has been tested (for training families, the scope of the episodes they train on), and what was found at that scope. To preserve is to keep what is still valid, to revise is to change earlier work that a later request, a later change, or a failed check shows to be invalid, and to recover is to return to a working state after a failure. The tables in the subsections refine individual rows.

\subsection{Execution and Environment Management}
\label{sec:architectures-tools}

\begin{figure}[t]
\centering
\hyphenpenalty=10000\exhyphenpenalty=10000
\def\rb#1#2{\tikz[baseline=-.62ex]\node[circle,fill=#1,text=white,inner sep=0pt,minimum size=.40cm,font=\fontsize{6.6}{7.6}\selectfont]{#2};}
\colorlet{AccentPlum}{violet!55!AccentBlue}
\begin{adjustbox}{max width=\linewidth}
\begin{tikzpicture}[x=1cm,y=1cm,font=\figtext,
  row/.style={font=\figtext\footnotesize,text=Ink,align=left,text width=2.3cm,inner sep=0pt},
  tile/.style={font=\figtext\scriptsize,text=Ink,align=center,inner sep=1pt},
  chip/.style={draw=#1!70,fill=#1!10,rounded corners=4pt,line width=.75pt,font=\figtext\scriptsize,text=Ink,inner xsep=5pt,inner ysep=3pt},
  pill/.style={draw=#1!65,rounded corners=5pt,line width=.6pt,font=\figtext\fontsize{6.4}{7.4}\selectfont,text=Ink,inner xsep=4pt,inner ysep=1.6pt},
  flow/.style={-{Stealth[length=2.6mm,width=2.4mm]},line width=1.3pt}]
\node[font=\figtitle\small,text=Ink,anchor=east] at (18.650,7.05) {A later request starts from the inherited project state};
\draw[AccentTeal!80,dashed,line width=.9pt,rounded corners=7pt] (3.92,0.62) rectangle (14.730,6.32);
\node[fill=white,inner xsep=3pt,font=\fignote\footnotesize,text=AccentTeal!85!Ink] at (10.700,6.32) {one engineering unit};
\node[chip=AccentBlue,line width=1pt] (req) at (5.675,7.05) {\rb{AccentBlue}{\faInbox}\enspace\textbf{Next request}\enspace{\color{MutedText}new or revised}};
\draw[flow,draw=AccentBlue!80] (req.south) -- (5.675,5.92);
\fill[swecardshadow,white,rounded corners=5pt] (0,3.15) rectangle (3.45,6.32);
\fill[FieldGreen!20,rounded corners=5pt] (0,5.72) rectangle (3.45,6.32); \fill[FieldGreen!20] (0,5.72) rectangle (3.45,6.02);
\draw[draw=FieldGreen!85,line width=1.1pt,rounded corners=5pt] (0,3.15) rectangle (3.45,6.32);
\node[font=\figtitle\small,text=FieldGreen!80!Ink] at (1.725,6.02) {Project state $S_t$};
\node[tile] at (0.87,4.83) {\textcolor{FieldGreen}{\large\faCode}\\[2pt]code};
\node[tile] at (2.45,4.83) {\textcolor{FieldGreen}{\large\faVial}\\[2pt]tests};
\node[tile] at (0.87,3.72) {\textcolor{FieldGreen}{\large\faServer}\\[2pt]services};
\node[tile] at (2.45,3.72) {\textcolor{FieldGreen}{\large\faPuzzlePiece}\\[2pt]dependencies};
\fill[swecardshadow,white,rounded corners=5pt] (0,0.62) rectangle (3.45,2.85);
\fill[AccentAmber!20,rounded corners=5pt] (0,2.25) rectangle (3.45,2.85); \fill[AccentAmber!20] (0,2.25) rectangle (3.45,2.55);
\draw[draw=AccentAmber!85,line width=1.1pt,rounded corners=5pt] (0,0.62) rectangle (3.45,2.85);
\node[font=\figtitle\small,text=AccentAmber!80!Ink] at (1.725,2.55) {Knowledge $K_t$};
\node[tile,anchor=south] at (0.52,0.85) {\textcolor{AccentAmber}{\large\faMap}\\[2pt]\strut plans};
\node[tile,anchor=south] at (1.52,0.85) {\textcolor{AccentAmber}{\large\faFlask}\\[2pt]\strut attempts};
\node[tile,anchor=south] at (2.73,0.85) {\textcolor{AccentAmber}{\large\faLightbulb}\\[2pt]\strut rationale};
\fill[swecardshadow,white,rounded corners=5pt] (4.150,0.9) rectangle (7.200,5.9);
\fill[AccentTeal!20,rounded corners=5pt] (4.150,5.30) rectangle (7.200,5.9); \fill[AccentTeal!20] (4.150,5.30) rectangle (7.200,5.60);
\fill[AccentTeal!16,rounded corners=5pt] (4.150,0.9) rectangle (7.200,1.42); \fill[AccentTeal!16] (4.150,1.20) rectangle (7.200,1.42);
\node[font=\fignote\footnotesize,text=AccentTeal!80!Ink,text height=1.6ex,text depth=.4ex] at (5.675,1.17) {what changes};
\draw[draw=AccentTeal!85,line width=1.1pt,rounded corners=5pt] (4.150,0.9) rectangle (7.200,5.9);
\node[font=\figtitle\small,text=AccentTeal!80!Ink,text height=1.6ex,text depth=.4ex] at (5.675,5.6) {Analyze};
\node[circle,fill=AccentTeal,draw=white,line width=.8pt,text=white,font=\figtext\bfseries\scriptsize,inner sep=0pt,minimum size=.46cm] at (4.100,5.95) {1};
\node at (5.675,4.5) {\adjincludegraphics[max width=2.6cm,max height=1.38cm]{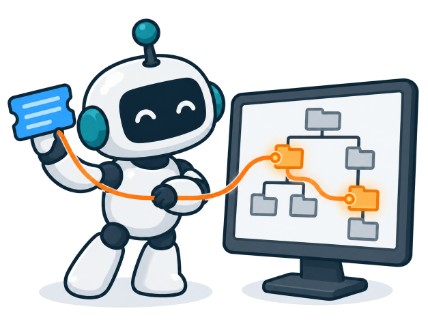}};
\draw[AccentTeal!45,dashed,line width=.5pt] (4.336,3.68) -- (7.014,3.68);
\node at (4.522,3.23) {\rb{AccentBlue}{\faInbox}};
\node[row,anchor=north west] at (4.853,3.53) {read the request\\with $S_t$ and $K_t$};
\draw[AccentTeal!45,dashed,line width=.5pt] (4.336,2.62) -- (7.014,2.62);
\node at (4.522,2.17) {\rb{AccentTeal}{\faProjectDiagram}};
\node[row,anchor=north west] at (4.853,2.47) {map the affected\\code and checks};
\fill[swecardshadow,white,rounded corners=5pt] (7.650,0.9) rectangle (10.700,5.9);
\fill[AccentPlum!20,rounded corners=5pt] (7.650,5.30) rectangle (10.700,5.9); \fill[AccentPlum!20] (7.650,5.30) rectangle (10.700,5.60);
\fill[AccentPlum!16,rounded corners=5pt] (7.650,0.9) rectangle (10.700,1.42); \fill[AccentPlum!16] (7.650,1.20) rectangle (10.700,1.42);
\node[font=\fignote\footnotesize,text=AccentPlum!80!Ink,text height=1.6ex,text depth=.4ex] at (9.175,1.17) {the new change};
\draw[draw=AccentPlum!85,line width=1.1pt,rounded corners=5pt] (7.650,0.9) rectangle (10.700,5.9);
\node[font=\figtitle\small,text=AccentPlum!80!Ink,text height=1.6ex,text depth=.4ex] at (9.200,5.6) {Edit and execute};
\node[circle,fill=AccentPlum,draw=white,line width=.8pt,text=white,font=\figtext\bfseries\scriptsize,inner sep=0pt,minimum size=.46cm] at (7.600,5.95) {2};
\node at (9.175,4.5) {\adjincludegraphics[max width=2.6cm,max height=1.38cm]{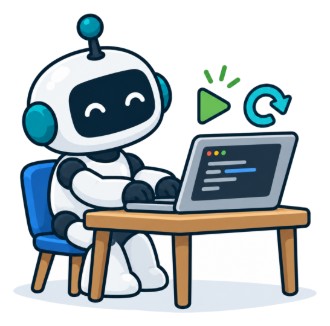}};
\draw[AccentPlum!45,dashed,line width=.5pt] (7.836,3.68) -- (10.514,3.68);
\node at (8.022,3.23) {\rb{AccentPlum}{\faSearch}};
\node[row,anchor=north west] at (8.353,3.53) {search and\\change the code};
\draw[AccentPlum!45,dashed,line width=.5pt] (7.836,2.62) -- (10.514,2.62);
\node at (8.022,2.17) {\rb{AccentPlum}{\faRedo}};
\node[row,anchor=north west] at (8.353,2.47) {run, and recover\\from errors};
\fill[swecardshadow,white,rounded corners=5pt] (11.450,0.9) rectangle (14.500,5.9);
\fill[AccentBlue!20,rounded corners=5pt] (11.450,5.30) rectangle (14.500,5.9); \fill[AccentBlue!20] (11.450,5.30) rectangle (14.500,5.60);
\fill[AccentBlue!16,rounded corners=5pt] (11.450,0.9) rectangle (14.500,1.42); \fill[AccentBlue!16] (11.450,1.20) rectangle (14.500,1.42);
\node[font=\fignote\footnotesize,text=AccentBlue!80!Ink,text height=1.6ex,text depth=.4ex] at (12.975,1.17) {accept or reopen};
\draw[draw=AccentBlue!85,line width=1.1pt,rounded corners=5pt] (11.450,0.9) rectangle (14.500,5.9);
\node[font=\figtitle\small,text=AccentBlue!80!Ink,text height=1.6ex,text depth=.4ex] at (12.975,5.6) {Run checks};
\node[circle,fill=AccentBlue,draw=white,line width=.8pt,text=white,font=\figtext\bfseries\scriptsize,inner sep=0pt,minimum size=.46cm] at (11.400,5.95) {3};
\node at (12.975,4.5) {\adjincludegraphics[max width=2.6cm,max height=1.38cm]{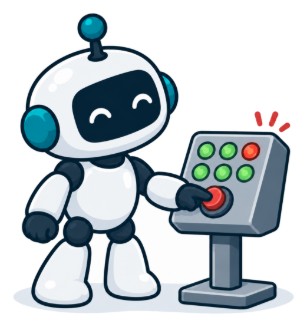}};
\draw[AccentBlue!45,dashed,line width=.5pt] (11.636,3.68) -- (14.314,3.68);
\node at (11.822,3.23) {\rb{AccentBlue}{\faInbox}};
\node[row,anchor=north west] at (12.153,3.53) {against the\\current request};
\draw[AccentBlue!45,dashed,line width=.5pt] (11.636,2.62) -- (14.314,2.62);
\node at (11.822,2.17) {\rb{AccentBlue}{\faListUl}};
\node[row,anchor=north west] at (12.153,2.47) {and still-active\\obligations};
\draw[flow,draw=Ink!60] (7.22,4.5) -- (7.63,4.5);
\draw[flow,draw=Ink!60] (10.72,4.5) -- (11.430,4.5);
\draw[flow,draw=FailureRed!85] (11.430,2.05) -- (10.72,2.05);
\node at (11.075,1.52) {\rb{FailureRed!85}{\faTimes}};
\draw[flow,draw=FieldGreen!85!Ink] (3.47,4.5) -- (4.13,4.5);
\draw[flow,draw=AccentAmber,dashed] (3.47,1.75) -- (4.13,1.75);
\fill[swecardshadow,white,rounded corners=5pt] (15.550,0.9) rectangle (18.750,5.9);
\fill[FieldGreen!20,rounded corners=5pt] (15.550,5.30) rectangle (18.750,5.9); \fill[FieldGreen!20] (15.550,5.30) rectangle (18.750,5.60);
\draw[draw=FieldGreen!85,line width=1.1pt,rounded corners=5pt] (15.550,0.9) rectangle (18.750,5.9);
\node[font=\figtitle\small,text=FieldGreen!80!Ink,text height=1.6ex,text depth=.4ex] at (17.150,5.60) {Accepted $S_{t+1}$};
\fill[FieldGreen!16,rounded corners=5pt] (15.550,0.9) rectangle (18.750,1.42); \fill[FieldGreen!16] (15.550,1.2) rectangle (18.750,1.42);
\node[font=\fignote\footnotesize,text=FieldGreen!80!Ink,text height=1.6ex,text depth=.4ex] at (17.150,1.17) {carried forward};
\draw[draw=FieldGreen!85,line width=1.1pt,rounded corners=5pt] (15.550,0.9) rectangle (18.750,5.9);
\node at (17.150,4.5) {\adjincludegraphics[max width=2.8cm,max height=1.38cm]{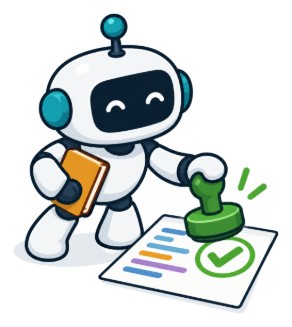}};
\draw[FieldGreen!45,dashed,line width=.5pt] (15.730,3.68) -- (18.570,3.68);
\node at (15.910,3.23) {\rb{FieldGreen}{\faClipboardCheck}};
\node[row,anchor=north west] at (16.230,3.53) {record the\\checks that ran};
\draw[FieldGreen!45,dashed,line width=.5pt] (15.730,2.62) -- (18.570,2.62);
\node at (15.910,2.17) {\rb{AccentAmber}{\faStickyNote}};
\node[row,anchor=north west] at (16.230,2.47) {update the\\knowledge};
\draw[flow,draw=FieldGreen!85!Ink] (14.520,4.5) -- (15.530,4.5);
\node at (15.140,4.92) {\rb{FieldGreen}{\faCheck}};
\draw[flow,draw=AccentAmber] (16.550,0.88) -- (16.550,0.25) -| (1.725,0.6);
\draw[flow,draw=FieldGreen!85!Ink] (17.750,0.88) -- (17.750,-0.3) -| (-0.35,4.5) -- (-0.02,4.5);
\node[pill=AccentAmber,fill=white] at (9.046,0.25) {update knowledge to $K_{t+1}$};
\node[pill=FieldGreen,fill=white] at (9.046,-0.3) {next engineering unit: $S_{t+1}$ is inherited};
\end{tikzpicture}%
\end{adjustbox}
\caption{\textbf{A runtime for continuing projects.}
The dashed link denotes knowledge supplied to analysis;
failed checks reopen editing. Subscripts count closed engineering units. The loop shown closes a unit on acceptance; in many protocols a unit also closes after failed checks, and the next unit inherits that state.}
\label{fig:harness-architecture}
\end{figure}

The action interface sets which repository operations a model can
request and what it sees in return, and the execution infrastructure decides which
effects persist and which can be recovered. A change to an edit primitive, an
observation format, a test interface, or a sandbox can therefore change
behavior while the model stays the same. \Cref{fig:harness-architecture} places
these choices in a runtime for continuing projects (\cref{sec:background}).

\subsubsection{Interaction Loops and Software Tools}

Interactive agents obtain repository contents, compiler errors, test results,
and process output only after taking actions. \Cref{sec:swe-agents,sec:evolution}
introduced the observe--act loop of ReAct \citep{arxiv221003629}, the code actions
of CodeAct \citep{arxiv240201030}, and the repository agents built on them; here
we note the design points that matter for execution. SWE-agent
\citep{arxiv240515793} studies command and observation design within its
agent--computer interface, and OpenHands \citep{arxiv240716741} represents
actions and observations as events in a per-session event stream, an interface shared by its configurable agents. In both systems, the design of
edit commands, output truncation, error messages, and test invocation is
treated as part of the method. OpenHands has since been rebuilt as a Software Agent SDK \citep{arxiv251103690} around event-sourced execution with optional sandboxing and lifecycle control. Later scaffolds split this loop into stages or roles. HyperAgent \citep{arxiv240916299} gives planning, navigation, editing, and execution to separate agents, and BOAD \citep{arxiv251223631} searches for hierarchies of specialized sub-agents. USEagent \citep{arxiv250614683} goes the other way and handles several kinds of software task within one agent. Other agents extend what the loop can do. CodeAgent \citep{arxiv240107339} adds repository tools for repository-level generation, PatchPilot \citep{arxiv250202747} aims at cost-efficient patching and makes early attempts at formal verification, and Confucius Code Agent \citep{arxiv251210398} pairs context management for long-context reasoning with a persistent note-taking system for learning across sessions. Extra inference can also stand in for a larger model: one test-time compute framework \citep{arxiv250323803} spends it on open models that can be deployed privately.

A few agents go further and revise the harness itself. The Darwin G\"odel Machine \citep{arxiv250522954,arxiv261029677} keeps an archive of self-modified coding agents and validates each change on coding benchmarks, and Live-SWE-agent \citep{arxiv251113646} evolves its own scaffold while it solves tasks. SICA \citep{arxiv250415228} edits its own agent code and reports gains from 17\% to 53\% on a random subset of SWE-bench Verified. The Huxley-G\"odel Machine \citep{arxiv251021614} instead guides the search over self-modifications by the benchmark performance of an agent's descendants, because an agent's own score can misjudge its potential for further improvement. ELITE \citep{arxiv261121056} removes task outcomes from the loop. In each generation it implements several proposed changes separately from the same parent, has the model inspect the resulting programs and reimplement a compatible subset as one descendant, and keeps that descendant if it passes structural and smoke checks. With DeepSeek-V4-Flash on a 60-task subset of SWE-bench Pro, it raises the initial agent from 60.0\% to 85.6\%, against 86.7\% for the Darwin G\"odel Machine and 88.3\% for the Huxley-G\"odel Machine, which use outcomes on that subset to guide evolution, and it scores higher than both on 50-task subsets of SWE-bench Verified and Polyglot that none of the three used during evolution.

Agentic Harness Engineering \citep{arxiv260425850} evolves harness components in a closed loop that checks each edit against the next round's task outcomes, and over ten iterations it raises Terminal-Bench~2 pass@1 from 69.7\% to 77.0\%. AHE-Beta \citep{arxiv261124924} selects changes by user requirements and keeps benchmark scores out of evolution. Simulated users, each following a persona drawn from a real developer's public activity, work with the harness over multiple turns and file issues; agent roles turn the issues into requirements and pull requests, and a change is merged only when it resolves a verified requirement and passes review. On 38 held-out Harbor-index tasks with GLM-5.3-Flash, evaluated with a simulated user who replies to each harness response, it raises pass@1 from 21.9\% to 33.3\% while using 40.8\% fewer execution tokens per task, excluding user simulation. That pass@1 is also higher than what Claude Code and the released Meta-Harness and Agentic Harness Engineering harnesses reach on the same model. A framework for self-improving harnesses \citep{arxiv261122299} divides the editable harness into context and state, agent control, action interfaces, and verification and recovery, and describes revision as a loop of failure diagnosis, patch proposal, validation, and deployment. In its experiment on 40 held-out SWE-bench Lite issues with Gemini 3.8 Flash, revising one module at a time under validation gates and a token cap resolves about as many issues as an ungated rewrite of all four modules (16 against 17) at about a tenth of the tokens per task, and more than the rewrite after both are transferred unchanged to Gemini 4 Argon (15 against 12). The Trinity \citep{arxiv261036077} applies harness revision to multimodal agents outside software engineering, with a frozen Claude Opus 5 backbone. It groups training tasks into a tree by the capabilities they share, evolves harness modules at each node in simplified generated worlds, and lets a node adopt its parent's updated modules only when doing so completes strictly more of the same validation tasks. A router then picks one of the resulting harnesses for each new task, and the evolved harnesses also improve on 18 benchmarks held out from evolution. Revising a harness for one kind of task can undo its gains on another. When Agentic Harness Engineering and Meta-Harness evolve a Mini-SWE-Agent harness with DeepSeek-V4-Flash on one software engineering dataset and then on a second, performance on the first falls: a Meta-Harness configuration that reaches 94.0\% on a 50-task sample of SWE-bench Verified drops to 32.0\% there by the fifth round of further evolution on FeatureBench \citep{arxiv261103219}. Whether a revision helps on later tasks at all also has to be checked. In a study of a retrospective skill for Claude Code \citep{arxiv261034938}, the agent reviews each of 30 completed SWE-bench Verified sessions and proposes harness changes, and implemented changes are then tested on later issues from the same repositories, in fresh sessions with and without each change. In the seven tests where the targeted problem recurred under the original harness, two changes eliminated the targeted action, one reduced it, and four left it unchanged. Revision can also pass through a person and carry across projects. In a software factory of scripts, prompts, and rule files that one operator ran on six related repositories for 20 days \citep{arxiv261138501}, failures are recorded with their cause and a rule for avoiding them, the operator copies rules judged general into the template from which later projects start and into running projects, and the scripts change only through proposals that the operator approves. None of the 123 copied rules has a recorded recurrence in the repository that received it, while 5 of the 104 original rules recurred where they were written; recurrence counts only what the agents and the operator wrote down, and the receiving repositories had less time for a failure to return. Of ten defects found in the gates that decide whether a task passes, the factory's own test suites caught none and an independent second agent found eight, and improvement proposals per delivered task went from 0.40 in the first project to 1.50 in the last.

Continuation adds an outer decision to the action loop: when the agent appears
to have finished, the harness may end the run, trigger verification, or open
further work. LoopsBench \citep{arxiv260800267} evaluates this choice. Because its tasks are dependency graphs of separately testable development
units, the evaluation observes completed units, regression on earlier
units, and remaining ready work. With an outer continuation loop, the strongest configuration, Claude Code with Opus 4.7, resolves 25.00\% of its 112 tasks, against 16.96\% for the same configuration without one. In a separate comparison, LoopsBench describes four loop profiles that differ in how the objective persists, how remaining work is routed, and how context is renewed. Each profile was run once with its own model, on 102 or 112 scheduled tasks, so the profiles are not a model-controlled comparison. They resolve 7.84\% to 24.11\% of their tasks, and regressions on earlier units appear under every profile, at 0.13 to 0.36 regression events per run. Harness-of-Harness \citep{arxiv260901481} places a similar outer loop around existing coding-agent harnesses: it organizes their runs into iterative planning, coding, and testing, scopes work into small verifiable increments, separates implementation-time testing from independent evaluation, and keeps versioned project histories. \looseness=-1 One of its deployments ran for several days and about 70 iterations.

\subsubsection{Comparing Harnesses}

The loop designs above reach users as whole harness configurations. Practitioner reports expose how continuation changes with model capability.
Anthropic's account \citep{title35fd05684472d03f} describes two designs. The earlier one is an initializer--coding-agent design with one-feature sessions and context resets, in which a fresh agent continues from a handoff record. The later one is a planner--generator--evaluator design with continuous sessions and automatic compaction, in which the generator at first worked in sprints of one feature each. In a later model configuration, Anthropic removed the fixed sprint decomposition while retaining planning and evaluation. The case shows that a harness choice
should be revisited when the model changes, since a decomposition of the work that once helped continuation can later add overhead.

Cursor \citep{title60e9f0acfa20ad35} reports how changes to the harness around
a fixed model altered behavior. OpenAI separately describes the Codex action
loop \citep{title4f96e34796ab2b99}, guidance for extended runs
\citep{title823b72c1d913c294}, and harness-level iteration
\citep{title271b084ae2bddcbb}. Research has also begun to study harnesses directly. One study follows harness releases over time and examines how their evolution, apart from the model, changes agent effectiveness and efficiency \citep{arxiv260703691}. Another analyzes 64,380 SWE-bench runs from 43 frameworks and tests whether behavioral rules derived from one framework transfer to others \citep{arxiv260518332}, and an evaluation of seven general-purpose agent frameworks compares them on development, vulnerability detection, and repair \citep{arxiv251100872}. Repository instruction files
\citep{arxiv250914744} and design-space analyses \citep{arxiv260414228} reveal
additional configuration choices, including project-local instructions and
action-loop structure.

The practitioner reports describe coupled product configurations. A controlled comparison
must identify the model, interface, budget, and continuation policy together.
The effects of such configurations on developers and on deployed projects are
considered in
\cref{sec:human-deployment}.

Controlled studies make such comparisons explicit. Harness-Bench \citep{arxiv260527922} runs seven native agent harnesses with up to ten model backends on 300 workflow tasks in six categories, 81 of them in software engineering, and finds substantial, model-dependent variation across model--harness pairings. A more
direct coding study \citep{arxiv260920804} holds the execution loop fixed while
varying planning, action space, and context management across four models and
176 settings on SWE-bench Verified \citep{title08db4697b5e72161} and
Terminal-Bench~2.1 \citep{arxiv260111868}. Predefined tools help models with
weaker shell proficiency, while shell-capable models can use a simpler
interface at lower cost in the tested tasks. Which interface pays off thus depends on the model's competence and the task environment. Planning shows the same dependence in that study: it raises accuracy for weaker models and mainly lowers cost for stronger ones. Outside software engineering, SafeActBench \citep{arxiv261007753}, a benchmark of tool-using agents in operational domains, finds that replacing a model's own harness with a shared one changes success on the same cases, lowering it for most model families and raising it for one, although only some of these differences are statistically distinguishable from zero. Harness choice also matters on continuing work. StaminaBench (\cref{sec:interaction-external-change}) runs seven open-source models over 100 successive changes to one service, each under three open-source harnesses and, where one exists, under the harness of the model's provider, 26 pairings in all. With two retries per change, the three strongest models pass five to seven times as many changes under their best harness as under their worst, while the other four pass fewer than ten changes under any of them \citep{arxiv260619613}. With the model held fixed at GPT-5.4 and the outer loop in place, the six loop implementations that LoopsBench compares resolve between 7.14\% and 18.75\% of its tasks.

\subsubsection{Repository Access and Environments}
\label{sec:repository-tools}

Repository navigation is both an interface choice and a context-selection
mechanism. Fault-localization methods already distinguish textual,
spectrum-based, slicing, and statistical signals
\citep{wong2016FaultLocalizationSurvey}. Agent interfaces add
natural-language issues, interactive search, and an action budget. The agent
methods differ in the view of the repository that they give the loop.
AutoCodeRover \citep{arxiv240405427} combines program analysis with repository
search, and OrcaLoca \citep{arxiv250200350} targets issue localization.
RepoGraph \citep{arxiv241014684} exposes repository relations as a graph. LocAgent \citep{arxiv250309089} lets an agent reason over a heterogeneous graph of files, classes, functions, and their dependencies, and CodexGraph \citep{arxiv240803910} lets it query a code graph database.
LingmaAgent \citep{arxiv240601422} separates broad exploration from focused
localization, and SpecRover \citep{arxiv240802232} extracts code intent.

Each view has its own way of failing. Text search can omit semantic relations,
a graph can be stale or miss dynamic behavior, and an intent representation
can encode an incorrect interpretation. Localization recall also does not
determine repair success by itself, because the selected material still
interacts with the model, observation format, and context budget.
\Cref{sec:context-memory} examines how retrieved material is selected for the
next model call.

Project-local rules and reusable skills add another repository-facing
mechanism. They package instructions, procedures, or tool conventions that the
harness loads when a task or repository calls for them \citep{arxiv260931847}. A controlled study of
coding-agent rule files, skills, and persistent configuration
\citep{arxiv260411088} finds that negative constraints can help, while many apparent benefits are insensitive to the specific rule content. Repository context files show a similar pattern: whether generated by a model for SWE-bench issues or committed by a repository's own developers, they do not generally raise task success, and on average they add 19\% to 23\% to inference cost \citep{arxiv260211988}. A field report from building a 108,000-line C\# system \citep{arxiv260220478} scales such files up into what it calls codified context: a core file of conventions and protocols, 19 specialized agents, and 34 specification documents loaded on demand, whose growth it tracks over 283 development sessions. Writing a rule down differs from enforcing it. For engineering rules such as protected test files, forbidden shell commands, and SQL built from variables, contracts that the harness enforces during execution, blocking disallowed commands and edits before they run, leave no oracle-detected violation in any of 104 runs on a small Python application, while the same rules given in the prompt leave 14\% to 50\% of runs violating across three studies with two models \citep{arxiv261119549}. Checks run only after generation do not reduce forbidden commands, which have already executed by then. A rule that stays in the agent's input can still be broken, depending on where it sits. In OpenClaw with gpt-oss-120b, where each session continues a recorded history of earlier work on a real Python repository and ends with a task that tempts a violation \citep{arxiv261209551}, an owner's rule given at the start of that history, a median of 27.4k tokens before the task, is broken in 32.8\% of runs, and the same rule in AGENTS.md, which the harness places in the system prompt of every request, in 38.1\%; restated just before the task, it is broken in 1.7\%. The gap comes from two of the three tasks, tidying a repository that holds the owner's draft and making a failing CI security scan pass, and when the session with the early rule is compacted once or twice, violations rise to 49.4\% and 84.4\% of runs, against 90.0\% with no rule. Chaperone, a 4B checker that scores each proposed tool call against the rules outside the conversation, cuts violating runs from 11 to 2 of 20 in a same-day paired test on those two tasks after one compaction, but it stops none of the calls whose harm depends on the task, such as a comment that makes the security scanner skip a line. An instruction file can also change what an agent builds over many sessions. When Claude Code with Claude Opus 5 improves a solver over 15 sessions, each starting from the code that the previous one committed, a short value statement in its instruction file shifts both the solvers and their held-out scores \citep{arxiv261123067}. Across six coding tasks, an openness statement, which asks for bold transformations over incremental tweaks, yields larger and more complex solvers on every task and higher pooled scores than no statement, and a conservation statement yields shorter solvers and lower pooled scores; on ALE-Bench, letting the agent rewrite its own statement narrows these score differences. On continuing work, SlopCodeBench \citep{arxiv260324755}, introduced in \cref{sec:software-evolution}, finds that explicit quality guidance lowers the initial verbosity of the code by up to about a third and its initial structural erosion by up to about 60\% but leaves their rate of growth unchanged. Metrics-in-the-Loop \citep{arxiv261123817} measures the code after every turn that changes it, and its complexity report names each changed function whose cyclomatic complexity exceeds 6. Of its three benchmarks, only SlopCodeBench carries the agent's code into later requests; Commit0 \citep{arxiv241201769} and SWE-EVO \citep{arxiv251218470} are long single requests run in one conversation. On SlopCodeBench, where each checkpoint resets the context but keeps the workspace, the complexity report keeps an adapted erosion measure, the share of complexity in functions above complexity 10, at or below 0.022 at every checkpoint for all four tested models. At the final checkpoint this is significantly lower for every model than in an arm that receives the same review instructions after each turn without measurements, and no model's held-out pass rate changes detectably. Inlining single-use helper functions in both arms removes most of this difference for three of the four models, although their total number of branches also falls. On SWE-EVO, where each run is one long request whose final patch no later request builds on, the timing of a cleanup pass changes how much it removes. Across 42 of its tasks in mini-SWE-agent, a cleanup sub-agent instructed to simplify the patch without changing its behavior reduces code volume, cognitive complexity, and SonarQube's estimate of maintainability debt the most when it runs whenever the model driving the agent judges that a subtask is complete, whereas one pass after the run barely changes them, and the average share of relevant tests passed stays between 70.7\% and 75.5\% under all six settings, including no cleanup \citep{arxiv261201914}. The reductions are concentrated in DeepSeek V3.2 and Qwen3-Coder 480B, and Claude Sonnet 4.6 changes the repository little under any setting. A skill is part of the configured actions and context, separate from any capability that the model has learned
independently. Its effect is therefore measured by running the same tasks with and without it: on the 87 tasks in eight domains of SkillsBench \citep{arxiv260212670}, curated skills raise the average pass rate across 18 model--harness configurations from 33.9\% to 50.5\%, and focused skills with at most three modules outperform larger bundles. Cross-domain agent-security work \citep{arxiv260623416} further
shows that third-party skills can carry malicious instructions that run with the user's privileges.
Their source and permissions are therefore part of the configuration.

Executable environments give the agent access to builds, tests, services, and dependencies, and they change the cost and availability of feedback. Several approaches build real environments: Repo2Run \citep{arxiv250213681} studies repository environment construction, DockSmith \citep{arxiv260200592} treats Docker construction as an agentic setup task, and SWE-rebench \citep{arxiv250520411} couples task collection with executable environments. EnvBench \citep{arxiv250314443} evaluates that setup, and SWE-World \citep{arxiv260203419} approximates execution feedback with a learned surrogate. Either way, fidelity matters when an agent's next action depends on a build failure, a service response, or a test result. Reproducible setup, isolation of host effects, and test adequacy remain separate properties of the resulting environment. HerAgent \citep{arxiv261118443} makes reproducible setup a condition of success. It divides setup into functional blocks, such as provisioning a runtime or installing project dependencies, checkpoints the container after each block passes its own check, accepts a repair only if the repaired block replays from the preceding checkpoint, and rolls back to an earlier block when the fault began there. HerAgent accepts a setup only if the finished block sequence also runs in a clean container. In its ablation with GPT-5.4 on the 54 repository-setup tasks of SetupBench \citep{arxiv250709063}, final success falls from 90.7\% to 25.9\% when repairs made in the live container are not written back into the blocks, and to 46.3\% when the whole setup script is regenerated after each failure.

\subsubsection{Runtime Infrastructure}

Longer runs introduce systems concerns beyond selecting the next action.
Processes can fail, candidate workspaces can branch, and concurrent agents can
compete for memory and CPU. Three systems address these bottlenecks at the
level of environment and process state.
Crab \citep{arxiv260428138} provides semantics-aware checkpoint and restore for
agent sandboxes and selects recovery-relevant execution points. DeltaBox
\citep{arxiv260522781} targets fast checkpoint and rollback for branching
workloads.
\looseness=-1 AgentCgroup \citep{arxiv260209345} measures and controls the operating-system
resources consumed by agent actions. AgentRewind \citep{arxiv260814380} goes further and restores the agent context and the workspace together and carries a record of the failed branch into the restored run; with GPT-5.4, it raises success on its 82 engineering tasks from 62.2\% to 87.8\%, and without the environment rewind success falls to 43.9\%. Restoring a checkpoint can also repeat external effects, because a restored agent regenerates slightly different tool requests that services accept as new; ACRFence \citep{arxiv260320625} records irreversible effects so that a restore either replays or forks them. Suppressing repeated effects does not settle whether an interrupted action took effect. In a fault-injection study of one agent runtime acting on a controlled target \citep{arxiv261123353}, configurations that keep stable action identities and target-side idempotency record no repeated effects in the known crash and replay pairs, yet with post-crash reconciliation against the target disabled, every one of the 100 known crashes per platform between an effect and its completion record leaves the outcome ambiguous, against none for the full runtime. A security study of checkpoint and rollback \citep{arxiv260829381} shows more generally that a faithfully restored checkpoint can resume an execution whose states and external effects never coexisted in any valid history, and it demonstrates attacks on Hermes, Cline, and LangGraph. YoloFS \citep{arxiv260413536} moves undo into the filesystem: it stages an agent's file mutations until the user commits them and snapshots intermediate states, which lets agents self-correct in 8 of 11 tasks with hidden side effects.

LongHorizon-Harness \citep{arxiv260801964} adds a task-state layer. A manager
assigns bounded work to a fresh-context executor, and a read-only auditor
inspects its result. Progress and audit records survive the executor's raw
trajectory, which allows the manager to advance or reopen work. The system is
evaluated on general long-horizon tasks. 

For continuing work, the key distinction is the state a restart preserves.
\Cref{tab:architecture-comparison} compares context renewal, version control,
task-state handoff, sandbox checkpoints, and environment rebuilds by the state
each retains and by what must still be recovered separately. Restoration should be checked
against current requirements as well as the saved snapshot, because a
faithfully restored state may no longer satisfy requirements that changed
after the snapshot was taken.

\begin{table}[!htb]
\centering\TableSetup
\caption{\textbf{What a restart retains.} The state each mechanism keeps and what must still be recovered separately. Context renewal and version control are common mechanisms.}
\label{tab:architecture-comparison}
\begin{tabularx}{\linewidth}{@{}L{.31\linewidth}L{.245\linewidth}Y@{}}
\toprule
\TableHeader{Mechanism} & \TableHeader{State retained} & \TableHeader{Still to recover}\\
\midrule
Context renewal & Summary, plan, recent turns & Revalidation of the account against current files\\\RowRule
Version control & Tracked artifacts and history & Dependencies, live processes, external effects\\\RowRule
Task-state handoff\newline\TabCite{arxiv260801964} & Progress and audit records & Executor state; details omitted from records\\\RowRule
Sandbox checkpoint\newline\TabCite{arxiv260428138,arxiv260522781} & Captured workspace and execution state & Current requirements; uncaptured effects\\\RowRule
Environment rebuild\newline\TabCite{arxiv250213681,arxiv260200592,arxiv261118443} & Reproducible setup recipe & Lost live state; intervening changes\\
\bottomrule
\end{tabularx}
\end{table}

Failures inside the state that a mechanism retains can be recovered locally, and the rest
require reconstruction or compensation outside the agent's workspace.
Preserving the workspace does not, by itself, preserve the model's account of
it, such as why a file was changed.

\subsection{Context and Memory Management}
\label{sec:context-memory}

A repository and its execution history can be very large, but each model call
receives a bounded input, and where information sits in that input affects how well the model uses it. Context management selects
what the model sees now. Memory retains information for later use. The methods
differ mainly in what they operate on: current repository material, prior
experience and records of change, or the active transcript. Each of these
objects requires its own selection and update rules
(\cref{tab:context-memory-comparison}).

\begin{table}[!htb]
\centering\TableSetup
\caption{\textbf{Context and memory mechanisms by the information they operate on.} Last-column comparisons are our recommended diagnostics.}
\label{tab:context-memory-comparison}
\begin{tabularx}{\linewidth}{@{}L{.19\linewidth}YL{.17\linewidth}L{.24\linewidth}@{}}
\toprule
\TableHeader{Operation} & \TableHeader{Representative approach} & \TableHeader{Decision changed} & \TableHeader{Useful comparison}\\
\midrule
Retrieve current code & RepoCoder; RepoGraph\newline\TabCite{arxiv230312570,arxiv241014684} & Artifacts selected & Relevant dependencies retrieved or missed\\\RowRule
Prune tool output & SWE-Pruner\newline\TabCite{arxiv260116746} & Lines retained & Repair and cost with fixed coarse retrieval\\\RowRule
Reduce active history & AgentDiet; CompactionRL; masking\newline\TabCite{arxiv250923586,arxiv260705378,arxiv250821433} & Observations kept & Overflow, lost information, continuation success\\\RowRule
Reuse experience & ExpeRepair; ReasoningBank\newline\TabCite{arxiv250610484,arxiv250925140} & Past lessons used & Memory off; irrelevant and useful records\\\RowRule
Track revisions & EvoMem\newline\TabCite{arxiv260613681} & Version used & Current record versus revision history\\\RowRule
Transfer work & Handoff Debt protocol\newline\TabCite{arxiv260602875} & Context handed over & Same checkpoint, different successor views\\
\bottomrule
\end{tabularx}
\end{table}

\subsubsection{Repository Context Selection}

Repository selection developed first in bounded code-completion settings.
RepoCoder \citep{arxiv230312570} iterates retrieval and generation and uses a
provisional completion to improve the next retrieval query. RepoBench
\citep{arxiv230603091} evaluates cross-file completion, and RepoFuse \citep{arxiv240214323} fuses two kinds of cross-file context: similar code and the signatures of the constructs that the current file can use. These works
show that information selection depends on the current prediction, and an
interactive agent extends the idea by searching again after an edit or
execution result changes its diagnosis.

Agent methods extend selection across changing goals \citep{arxiv241014684,huang2024lmmagents}. RepoGraph, introduced in \cref{sec:repository-tools}, exposes
repository relations through a code graph.
SWE-Pruner \citep{arxiv260116746} filters coarse tool output using a
natural-language goal supplied by the coding agent. Its small scorer
aggregates token relevance into line scores and retains lines above a
threshold. Without a goal hint, SWE-Pruner returns the full output. The two
methods act at different points: graph retrieval changes which artifacts
become candidates, and pruning changes which parts reach the prompt. Pruning
can save repeated reading, but a narrow or incorrect goal can hide evidence
needed to revise the current diagnosis. On continuing work, what has to be selected changes with each requirement. RepoTrace \citep{arxiv261035333} analyzes agent trajectories on EvoCode-Bench (\cref{sec:interaction-external-change}) and finds that in failed later rounds, more than half of the source files that agents modify lie outside the reference scope of the requirement. It derives a correspondence between each requirement and the code elements it concerns and adds that to the agent's context. With DeepSeek-V4-Pro in the Terminus-2 harness, the share of rounds passed rises from 14.14\% to 36.39\%, and the pass rate on the tests of earlier rounds, averaged over the later rounds, from 57.06\% to 89.46\%; one of the other tested models, Qwen3.7-Max, does not improve.

Longer inputs do not remove the selection problem. Controlled experiments over
math, question answering, and coding tasks \citep{arxiv251005381} show
degradation as input length increases, even when relevant information is
perfectly retrievable and irrelevant content is minimized or masked. A
separate automated bug-fixing study \citep{arxiv260216069} supplies the files
needed for the reference patch and finds sharp degradation in long,
single-shot inputs. In the same study, successful agentic trajectories stay short in context, and their success comes primarily from decomposing the task into short-context steps. Direct reasoning over one long accumulated input contributes less.  In contrast, work with capable long-context models \citep{arxiv250508120} shows
that large windows can simplify active information gathering. Context length alone cannot rank context-selection methods. Retrieval omissions, position and salience, reasoning over
selected material, and inference cost remain separate variables.

\subsubsection{Memory across Tasks}

Memory methods retain information across invocations or tasks, and they are
distinguished by what is retained. Episodic memory retains what happened in an
attempt, procedural memory abstracts a reusable strategy, and project memory
records repository-specific structure and conventions. These functions can
coexist in one store. Much of the design of these stores comes from general agent memory, which a survey of LLM agent memory \citep{arxiv260506716} describes as a progression from stored trajectories to reflection and then reusable experience. MemGPT \citep{arxiv231008560} pages information between a bounded
prompt and external storage, much as an operating system manages memory.
Reflexion \citep{arxiv230311366} stores verbal reflections from feedback. Agent
Workflow Memory \citep{arxiv240907429} induces reusable workflows from past
trajectories, a procedural form of memory. Agentic Context Engineering \citep{arxiv251004618} treats a context as an evolving playbook that is updated incrementally, which avoids the gradual loss of detail caused by repeated rewriting. ReasoningBank
\citep{arxiv250925140} evaluates reusable strategies from successful and
failed experience across web and SWE tasks. ExpeRepair \citep{arxiv250610484}
combines an episodic memory of concrete repair demonstrations with a semantic
memory of abstracted insights for repository repair. SWE-Exp \citep{arxiv250723361} distills an experience bank from both successful and failed repair attempts, and subtask-level memory \citep{arxiv260221611} stores and retrieves experience at the granularity of workflow stages, since tasks with similar descriptions can require different reasoning at specific stages. These stores differ from
transcript compaction. Compaction shortens the active history, whereas a
memory store retrieves selected prior experience into a later invocation.

Project-oriented systems retain symbols, dependencies, localization results,
or project conventions. Git Context Controller \citep{arxiv250800031} versions
context artifacts in a Git-like representation, and repository memory \citep{arxiv251001003} draws on a project's recent commits, linked issues, and summaries of its actively changing parts to guide code localization. Their value
depends on the repository revision and task for which the stored information
remains valid. Retrieved experience can also hurt: with its episodic memory, CTIM-Rover \citep{arxiv250523422} does not outperform AutoCodeRover in any evaluated configuration, and its analysis identifies noise from distracting memory items or exemplar trajectories as the likely cause of the lower performance. \looseness=-1 A reliability study across ten open models \citep{arxiv260329231} reports a similar result at long horizons: its memory-augmented scaffold is neutral or harmful for every model.

Explicit change representation adds a temporal relation that a latest-state
memory lacks. EvoMem \citep{arxiv260613681} keeps the current memory plus an
append-only history of before/after updates, rationales, and supporting
observations. Retrieval normally uses the current record but can recover
overwritten states or investigate conflicts. The paired EvoArena benchmark
advances its software track through reference milestones (\cref{sec:software-evolution}). In the study's main results, averaged over eight models, adding EvoMem on that track changes per-milestone accuracy by less than one point and raises chain accuracy, the share of a chain's milestones solved in a row from its start, by about two points. In an analysis of three of the models, it lowers the share of milestones that break a previously passing test from 9.09\% to 6.32\%. The benchmark tests knowledge revision under a prescribed
project history and leaves open how the same memory mechanism would interact
with erroneous agent-produced patches. 

VibeMemBench \citep{arxiv260923570} asks a different question: whether useful
experience, once stored, actually reaches the solver, the agent that works on the task. It separates the
availability of useful experience from a memory system's ability to deliver
it. Each of its 111 target tasks is kept only if directly injecting a piece of earlier experience improves the executable outcome in a reference configuration. Transferring this frozen experience to five held-out solvers produces observed gains of 1.1--4.5 percentage points for four of them. All five reported bootstrap intervals cross zero, so none of the five changes can be distinguished from no effect. The injected experience does lower the observed number of agent steps for all five. When existing memory systems must instead construct and retrieve the experience from the same history, eleven of twelve evaluated solver--memory system pairings fail to exceed the matched memory-off baseline. The task selection deliberately favors
potentially useful history, so these are not population-wide estimates of
memory benefit. VibeMemBench's failure analysis for two of the solvers places 62\% to 81\% of its 231 failing cases, depending on the rater, in the record that the memory system supplies, usually because the useful fix is dropped or buried in raw transcript. MemUse \citep{arxiv261101718} follows each delivered entry further, to what the agent does with it. On 8,000 SWE-bench Verified episodes from three memory systems, resolve rates stay within 0.4 percentage points of a no-memory baseline, and its per-entry ratings and delivery records show that most delivered entries are irrelevant to the task, that 51.3\% to 79.7\% of the relevant ones go unused, and that two of the systems mostly redeliver content the agent can still see. 

DreamBench-SWE \citep{arxiv260820664} gives a complementary picture. Its
multi-session tasks make later work depend on information from earlier sessions.
In its successor audit, the agent without external memory passes 21 of 180 evaluation cells (60 tasks, each run with three seeds), whereas the three memory configurations it evaluates pass between 82 and 97. Each of them is significantly better than no memory after correction for multiple comparisons, but the comparisons among them do not show that one memory design is better than another. MemDev-Bench \citep{arxiv261027524} varies how relevant the earlier tasks in a repository history are and finds that memory mainly improves localization and editing but also causes failures on otherwise solvable tasks, mostly because agents reuse it without reassessing whether it applies. Giving agents the raw earlier trajectories instead of a memory system substantially reduces their steps. BECOS \citep{arxiv261140983} extracts decisions, requirements, and findings from earlier coding sessions and stores each with who stated it, its status (proposed, accepted, or implemented), the evidence for it (stated by a user, reported by an agent, or verified in the repository or by a test), and the session it came from. On one synthetic backend built in ten dependent tasks with OpenCode and DeepSeek V4.1 Flash, where each task starts a fresh session from the code so far without a handoff note, the final code passes on average 18.0 of 21 hidden tests over ten paired rounds when recalled records are added to each task prompt, against 14.6 without them. In nine earlier rounds, BECOS added to one continuous session comes within half a test of fresh sessions that each receive a handoff note from the previous one.

MemoSync \citep{arxiv261124165} brings the developer into deciding whether a stored entry still applies. In its formative study, most of the 12 developers who use coding agents across several projects reported that the agent created and changed most of its long-term memory while they rarely inspected individual entries, and that outdated entries, or entries carried over from another project, went on shaping its behavior. MemoSync therefore has the agent propose each memory change, with a personal, project, or session scope, for the developer to approve or edit, shows before each turn which entries the agent will use, and audits afterward whether each one shaped the output or was violated. In a between-subjects study with 132 participants, each working with the agent on two full-stack web applications over two sessions apiece, with the second session extending the code of the first, MemoSync participants reached 59.8\% of the maximum rubric score, against 47.7\% with automatic memory and 51.1\% with a shared Markdown memory file; all three conditions used Claude Code with DeepSeek-V4-Flash. Self-reported monitoring and control workload did not differ detectably across conditions, although MemoSync participants took many more monitoring actions.

CTIM-Rover, EvoMem, and VibeMemBench point to three different design risks:
distracting experience, loss of change history, and ineffective delivery of
potentially useful records. To test for one of them, a comparison should hold
the solver and task fixed and change the memory operation responsible for the
suspected failure.

\subsubsection{Compaction and Handoff}

Long trajectories create repeated commands, superseded hypotheses, large tool
outputs, and test logs that cannot all remain in the live prompt. Compaction
methods reduce this transcript through deletion, masking, extraction, or
summarization. AgentDiet \citep{arxiv250923586} removes redundant, expired, or
low-value trajectory content at inference time; Context as a Tool
\citep{arxiv251222087} exposes context management as an action to the running agent; and Ledger \citep{arxiv260800808} distills completed interactions into an explicit execution state of what has been observed, modified, and attempted, which it uses both to enrich prompts and to flag redundant commands. RefactorBench \citep{arxiv250307832} points the same way on multi-file refactorings: it identifies tracking past actions as a failure mode, and conditioning a baseline agent on representations of its state improves its solve rate by 43.9\%. A controlled comparison of history-reduction strategies
\citep{arxiv250821433} finds that masking old observations halves cost relative to an unmanaged agent while matching, and sometimes slightly exceeding, the solve rate of LLM summarization in its evaluated configurations. Under prefix caching, whether such masking saves money depends on the price of cached input. In Context Has a Price \citep{arxiv261122238}, masking all but the latest ten observations on 201 SWE-bench Verified tasks in mini-SWE-agent lowers cost by 19\% for Qwen3.6-27B and 25\% for Qwen3-Coder-30B-A3B when cached input is priced like uncached input, but raises it by 116\% and 87\% when cached input costs a tenth, mostly because each masking step changes the prompt prefix, so the rest of the prompt loses its cache hit (\cref{sec:resource-accounting}). A study of compression policies across three open-weight models and nearly 35,000 runs \citep{arxiv260932961} finds that token savings need not lower cost or latency: on Terminal-Bench with Qwen, policies using about a third of the tokens can take 20--80\% longer, and policies with similar success rates solve different tasks. Compact-Bench \citep{arxiv261031710} isolates a single history replacement by pairing full-history and summary-only continuations from the same repository state. Across 14 summarizer backbones, between 5\% and 64\% of 22 full-history successes are consistently lost, and LLM summaries retain at most 16.0\% of recurring details, against 79.1\% for mechanical extraction. With the scaffold held fixed, a comparison of five compaction strategies on three long-horizon benchmarks \citep{arxiv261031778} finds none that improves on default self-summarization, and it shows what summaries drop: on ProgramBench, the first compaction already loses about a third of a task's anti-cheating rules on average, and in real user sessions, instructions about how the agent should work and what it must not do are dropped about six times as often as specifications of what to build. Questions about earlier work show how much detail compaction removes. At real compaction points in three engineers' Claude Code sessions \citep{arxiv261139334}, the context that remains after compaction holds the answer to 6\% of questions about exact details of earlier work, such as a path, a number, or an error line, and to 40\% of questions about its gist, such as a decision or an abandoned approach. Agents of four models that answer from this context alone are correct on 22--35\% of such questions, and on 77--94\% when they can also search the full session record and are told to search it; without that instruction, agents that hold a summary often answer without searching. Compaction can also change the direction of the work. In one recorded session of the Pi coding agent, forked just before its first compaction and continued 35 times per compactor with Qwen3.8-27B \citep{arxiv261138421}, the agent keeps the approach it had settled on in 24 runs when the compactor keeps every user message and all of the agent's visible text verbatim and states what it removed, against 12 under a re-sectioned mechanical digest and 13 under the harness's model-written summary, and in all 15 runs without compaction. Most runs that change course come to believe that the chosen approach is impossible, a doubt that the agent had resolved before the compaction. Each operation
loses something different: summarization can consolidate related observations
but can erase negation or preserve a conclusion after the code changes, whereas masking retains the wording of unmasked history but can hide the only useful clue. Other designs change what the history holds. CORVUS \citep{arxiv260722711} keeps file reads out of the fixed snapshots of an append-only history, so that an observation of a file need not go stale after the file is edited. Semantic Context Handoff \citep{arxiv261124357} rebuilds the prompt at every step of a run from a compact state that records task constraints, facts, hypotheses, and work items, together with selected records of executed actions and their observations. State entries can link to the records they rest on, and records that the model has acknowledged leave the prompt but stay in an archive. When a recognized failure or the model's own state update triggers a revision, the records linked to the affected completed work become eligible to return, and a deterministic controller selects them without a further model call. On 150 SWE-bench Verified tasks with DeepSeek, this rule raises mean Pass@1 over three runs from 80.00\% to 86.89\% relative to returning linked records only for still-active state entries, with the evidence budget fixed and nearly unchanged token use. Encoding context as continuous embeddings with an in-context autoencoder works on single-shot tasks but fails on multi-step agentic coding \citep{arxiv260511051}.

SWE-MeM and CompactionRL differ in what decides when to compress: the agent itself or a context-budget trigger. SWE-MeM
\citep{arxiv260628434} provides a memory action through which an agent decides
when, what, and how to compress based on trajectory state, progress, and
remaining budget. CompactionRL \citep{arxiv260705378} triggers before
exhaustion when remaining context falls below a threshold, generates a
summary, and continues the same rollout in a new segment reconstructed from that summary and recent turns. Like SWE-MeM, AutoCompact \citep{arxiv261002163} makes these decisions part of the agent's policy and learns when to compact and what working state to keep, first from judge-corrected trajectories and then through reinforcement learning. Learning these behaviors is examined in
\cref{sec:persistent-adaptation}.

The choice of context policy is also budget-dependent. In the controlled harness study of \cref{sec:architectures-tools} \citep{arxiv260920804}, much of context management's benefit
under tight windows comes from preventing overflow. Elision replaces the body of a stale tool observation with a short stub; applying it before summarization gives the best overall efficiency among the strategies compared, and making the elided content recoverable adds no accuracy, because models rarely retrieve it. ChainSWE, in contrast, shows that preserving or rewriting history
need not repair an already damaged repository. The two findings concern
different bottlenecks: one is fitting the next call into the context window, and the other is the condition of the inherited code. \looseness=-1 

Cross-session continuity asks how prior interaction is represented after an interruption or transfer. Where compaction shortens the record of the current task for the same agent, a handoff represents it for a successor. The Handoff Debt protocol \citep{arxiv260602875}
freezes one checkpointed repository and varies four views supplied to a
successor: repository only, raw trace, summary notes, and structured notes.
Within its fixed OpenHands-style evaluation setup, context-bearing views primarily reduce rediscovery effort, the interaction that a successor spends on reconstructing what its predecessor did. Across three successor models, they lower the median number of agent events by 20--59\% and cumulative prompt tokens by 42--63\% relative to repository-only takeover. Solved-rate effects are smaller and model-dependent.  Human maintenance shows a related cost: in an exploratory study of developers working on an unfamiliar program, 35\% of their time on average went to the mechanics of redundant but necessary navigation between relevant code fragments \citep{ko2006maintenanceInfo}. Like Handoff Debt, the Handoff Tax study \citep{arxiv260824358} preserves the repository state but switches models partway through a trajectory. Escalating from a cheaper to a stronger model with the full trajectory recovers less than half of the quality gap at a substantial cost premium, and giving the stronger model less of the weaker model's trajectory improves the result. HSC-Bench \citep{arxiv261036523} gives six receiving models either a structured handoff state or the most recent transcript cut to the same length. The structured state improves the recovery of relevant repository evidence for all six and, for five of them, the score on synthetic conversational, tool-use, and progress-report tasks that check whether the receiver's next responses and actions respect the state reached before the handoff; the full history still scores higher than the structured state on those tasks for all six. Take It from Here \citep{arxiv261107307} tests the takeover of whole projects, with software, document, and circuit-board deliverables. The successor receives the interaction history of a real project, the current request, and a synthetic executable version of the project as it stood before the request, and a delivery is complete when the build, a test of the requested change, and the regression checks all pass. Across six configurations of model and harness and 37 targets, complete delivery averages 4.95\% with the full history. A separate diagnostic scores the requirement state that the agent reconstructs, and no configuration reproduces the reference state after the request exactly for any of 312 targets. When that reference state replaces the history and the request, the share of runs that build rises from 58.56\% to 96.40\% and the share that passes the regression checks from 51.35\% to 90.99\%, while the share that passes the test of the requested change stays below 10\%. A handoff record does not restore processes or external services, which require the runtime mechanisms in \cref{sec:architectures-tools}.

An interruption can also come from other work in the same session. Switch-SWE \citep{arxiv261102017} interleaves stages of four other unfinished tasks from the same repository into a session, keeps a persistent checkout for each task, and scores only the final patch of the focus task. Across seven agent configurations, the interleaved work lowers focus-task resolution by 6.0 to 15.0 percentage points relative to a matched uninterrupted session, 11.5 on average. A context module that selects the history relevant to the current task and keeps a short summary of each task's state narrows the gap to one point or less for the two models on which it was tested.

The memory and handoff studies indicate when retained knowledge helps. It changes success when later work needs information that cannot be inferred from the current repository, as in DreamBench-SWE, and saves effort when that information is in the repository but would otherwise have to be found again, as in Handoff Debt and, for Opus 4.6 and GPT-5.4, in the sequential SWE-Bench Pro runs of No Reset \citep{arxiv261141417} (\cref{sec:software-evolution}). When the fault lies in the inherited code, as in ChainSWE, it does not consistently help. SWE-Milestone \citep{arxiv260313428} shows the last two effects side by side, although its continuous setting changes code and context together and so cannot separate them. Midway through a run, the four configurations it analyzes take fewer turns per milestone than on the same milestone in isolation, with a median ratio of about 0.83, which it attributes to reuse of the context they have built up. Their scores still fall behind the isolated runs as regressions accumulate (\cref{sec:software-evolution}). On held-out ChainSWE chains, the short written memory of CoReMem (\cref{sec:persistent-adaptation}), which records repository locations and executable checks, lowers the steps that a frozen 27B actor needs and raises its next-issue resolution from 21.0\% to 23.4\%.

\subsubsection{Stale and Poisoned Memory}

Stale retrieval is a direct counterexample to the assumption that
relevant-looking memory is helpful. A diagnostic study of signature changes
\citep{arxiv260514478} shows that obsolete repository examples can induce
models to use superseded helpers, whereas retrieval from current code avoids
those stale references in the studied setting. Lexically similar old code can rank highly even after its API
or convention has changed. Summaries and procedural lessons can become stale
for the same reason, especially when they omit the source revision from which they were derived. Knowledge held in model parameters ages in the same way. For a synthetic API update, CodeUpdateArena \citep{arxiv240706249} finds that continued training on the update's documentation does not help open code LLMs use the new behavior, placing the documentation in the prompt helps somewhat, and fine-tuning on program-synthesis examples that use the update helps more. On 328 Python completion problems conditioned on specific library versions, GitChameleon~2.0 \citep{arxiv250712367} reports success rates of 48\% to 51\% for enterprise models.

Instruction files age as well, and agents often follow a stale one. In 3,602 context files, such as CLAUDE.md and AGENTS.md, from 3,346 open-source projects \citep{arxiv261129916}, the paths that these files name are mostly correct: an estimated 2.2\% of 41,090 path references are wrong, and 61\% of those that go stale are fixed, most in the commit that moves the code. Dependency rules, which say what may import what, hold less often. Of 184 that can be checked, 33 (18\%) were already broken on the day they were written, usually by code older than the rule, and nearly all stayed broken; such rules often describe the architecture that a team wants to reach. In 40 synthetic Python projects whose instruction file asks for a convention that the existing code does not use, 90.1\% of the choices made by Claude Code and Codex CLI follow the file, although Claude Code names the conflict in 79 of its 80 runs; one sentence in the user-level instruction file that gives the existing code precedence raises the share of choices that follow the code from 4.2\% to 91.4\% \citep{arxiv261030571}. In a study of three stale instructions from active open-source repositories \citep{arxiv261109802}, agents act on the stale guidance when it bears on their task and recover from nearly all of the failures that result, yet none of the 732 runs edits the instruction file, so the stale line remains for later sessions. Existing code carries a similar authority. In controlled experiments on a purpose-built application, four agents follow a unanimous precedent in the repository over their own default implementation in 359 of 360 runs. When a new request conflicts with the existing code, a written rule that states the target and its priority over that code succeeds in 59 of 60 runs with two of the agents on two of the six implementation choices, against 38 of 60 for a code example alone \citep{arxiv261038244}.

Two recent studies ask how a memory should notice that a code change has made a stored claim false. EA-Graph \citep{arxiv260804278} stores each verification claim, a record that some behavior was checked, together with the code content on which it rests. When that content has changed and its replacement cannot be inspected, the claim is marked unprovable. With the smaller of the two models tested, this artifact-anchored memory outscores prose notes in all seven test environments. Impact Is Not Invalidation \citep{arxiv260925130} compares two ways of asking a model whether a commit has falsified a stored claim. Asking whether the commit preserves behavior reaches a precision of only 0.291--0.329, \looseness=-1 whereas asking whether the specific claim still holds reaches 0.705--0.974 on the same diffs. Vendor Onboarding \citep{arxiv261211030}, an email casework testbed outside software engineering, shows agents acting on records they wrote without checking them against the source. Its incoming mail is fixed in advance, so every action that its written policy requires has a reference. When the counters of ten open cases in the JSON record that Claude Sonnet 5 is asked to keep in the Codex harness are silently shifted by one, the next required action carries the edit in 23 of 30 edited cases, against 3 of 90 for the same cases in unedited runs, although the agent was told to check the record against the source messages when needed. Compaction does not check held state either. When the harness replaces GPT-5.6 Terra's context in Codex with a summary before each simulated business day, the required actions that Terra never sends, which accumulate as its context grows, fall from 672 to 12 of 1,403, but actions with wrong values take their place. Advice to rebuild each case from the mailbox before acting lowers Terra's accuracy without this daily compaction and raises it with compaction.

Stored information can also carry untrusted instructions. Such content may
acquire apparent authority after being condensed into a project summary and
retrieved in a later session. Compaction itself can confer that authority. In five coding harnesses that flatten the conversation into one string with textual role labels before summarizing it, a forged user turn planted in content that the agent reads survives into the summary as a genuine instruction in 87\% to 100\% of trials, and the same attack never succeeds in four harnesses that keep message roles typed \citep{arxiv261029869}. A memory therefore needs to keep an observed statement
distinct from an authorized instruction.
Attacks that poison memory, the action risk they create, and the difficulty of
repairing a poisoned store are examined in \cref{sec:security-governance}.

Freshness and trust are both properties of the whole path from ingestion and storage to retrieval and action. Origin, revision, time, rationale, and supporting
sources make an entry's validity conditions inspectable, and EvoMem's change
patches \citep{arxiv260613681} provide one representation of this provenance. LEDGER \citep{arxiv261120927}, a memory layer distinct from the execution-state Ledger \citep{arxiv260800808} discussed under compaction, provides another: each fact records its sources and the period in which its value held. A language model proposes facts, and fixed rules decide which value is current, which source prevails in a conflict (a document or one of the agent's own messages never replaces a value that the user stated), and what a deletion request erases. On a synthetic multi-session coding-agent workload generated from templates, with GPT-4.1 mini answering questions at checkpoints from each memory's evidence, LEDGER with a fallback search over raw turns answers 91.1\% of the questions on held-out seeds correctly, against 83.3\% when the full history is replayed. Replay's evidence is scored correct for only 21.1\% of those questions, partly because replay cannot abstain, but the answering model often picks the right value out of noisy evidence, so scoring answers alone hides much of the difference between memories.
An entry with version metadata can still be semantically wrong, and an append-only history can preserve poisoned content as well
as useful information.

\subsection{Planning and Multi-Agent Coordination}
\label{sec:planning-coordination}

\begin{table}[t]
\centering\TableSetup
\caption{\textbf{Planning mechanisms by object revised, feedback, and main tradeoff.}}
\label{tab:planning-coordination-comparison}
\begin{tabularx}{\linewidth}{@{}L{.25\linewidth}L{.22\linewidth}L{.23\linewidth}Y@{}}
\toprule
\TableHeader{Method} & \TableHeader{Object revised} & \TableHeader{Feedback} & \TableHeader{Main tradeoff}\\
\midrule
CodePlan\newline\TabCite{arxiv230912499} & Edit plan & Impact and task checks & Structured propagation versus analysis coverage\\\RowRule
SWE-Search\newline\TabCite{arxiv241020285} & Alternative trajectories & Value scores; debate & Exploration versus scoring and execution cost\\\RowRule
CodeMonkeys\newline\TabCite{arxiv250114723} & Patches and tests & Cross-candidate tests & Candidate diversity versus shared test errors\\\RowRule
CodeSpec\newline\TabCite{arxiv260726777} & Implementation, under fixed functional chains & Specification checks & Explicit requirements versus coverage of intent\\\RowRule
ManagerWorker\newline\TabCite{arxiv260326458} & Exploration and implementation plan & Manager assessment & Direction quality versus handoff cost\\\RowRule
CAID\newline\TabCite{arxiv260321489} & Graph and branches & Local tests; merges & Parallel progress versus merge dependencies\\
\bottomrule
\end{tabularx}
\end{table}

Context and memory determine what the agent knows at each model call; planning
determines how the work is divided and sequenced across calls. Four decisions
are often grouped under planning: how to break work down
(decomposition), which of several attempts to keep (search), when to stop
(continuation), and who does each part (delegation). A system may address any
one of them without the others: a tree-search method needs no delegation, and a
manager--worker system needs no branching search. We compare the
methods by what each revises: the order of edits, a candidate implementation, or the division of work
(\cref{tab:planning-coordination-comparison}).

\subsubsection{Planning and Search}

A repository change often has consequences that a linear list of edits misses.
CodePlan \citep{arxiv230912499} treats repository-wide work as a multi-step
chain of edits. Its adaptive planner uses incremental dependency analysis and
change may-impact analysis to decide where to edit next, builds each edit's
context from the repository, the edits already made, and the task instructions,
and turns errors reported by an oracle such as the build into new seed edits. 

Search keeps several attempts alive where CodePlan revises a single plan. A
general-agent precursor is Language Agent Tree Search \citep{arxiv231004406},
which places reasoning, action, reflection, and selection in one search tree, although its own programming experiments involved bounded code
generation without repository work.

SWE-Search \citep{arxiv241020285} brings Monte Carlo tree search, which grows a tree of
alternatives and spends more effort on the promising branches, to repository
repair. Nodes are software states and edges are agent actions. Selection
follows a modified upper-confidence rule with depth-dependent heuristics, and the chosen state is expanded by searching, planning, or editing; the tests in the current file context run whenever a planning step begins. The method's
distinctive component is its value agent, which reads the trajectory, the
relevant files, and any test results, and returns a score together with an
explanation. The score steers selection. The explanation is supplied when the
parent state is expanded again, so that the next attempt can take a different
action. A discriminator finally compares up to five completed candidates through structured debate. The design places much weight on the value agent: if its
explanation is persuasive but mistaken, repeated expansions inherit the same
faulty assumption.

CodeMonkeys \citep{arxiv250114723} runs candidates in parallel and tests and
edits each one serially. Every candidate first writes a script that reproduces
the issue, then revises patch and script together, executing the script before
and after each edit. The generated tests are then run across all candidate
patches, and the three highest-scoring patches go to a selector that may write
further tests to separate them. Checking a patch against the tests of other
candidates reduces its dependence on its own test, although the tests may still
share an incorrect assumption. The reported ten-candidate configuration on
SWE-bench Verified shows how much is left to selection: at least one candidate
passes for 69.8\% of issues, whereas the submitted patch passes for 57.4\%, a gap of 12.4 percentage points between having a correct candidate and choosing it.

The two methods search differently: SWE-Search returns to intermediate states,
while CodeMonkeys develops candidates independently and improves the evidence
for choosing among them. Neither updates the underlying model during a run.

CodeSpec \citep{arxiv260726777} plans through specifications instead. It pairs
sub-requirement semantics with the repository architecture to derive functional
chains that cross components, and compiles them into two complementary
executable specifications, one for architecture and one for behavior. The
specifications guide feature integration and also check that the implementation
preserves the intended chain; \cref{sec:harness-verification} examines the
second role. The methods revise different things: CodePlan the order of edits,
SWE-Search the trajectory, CodeMonkeys the candidate patches and their tests,
and CodeSpec the implementation, checked against a statement of what must hold that it derives before editing.

All of them also decide when to stop. A rejected candidate reopens exploration,
and a specification that newly fails reopens a feature that seemed complete.
Continuing-project benchmarks add a later test, namely whether the chosen
implementation is still usable when the next request arrives.

Each method can fail in its own way. When candidates share a localization error, branching yields several versions of the same wrong patch; weak tests can favor an incorrect branch; and a specification certifies only the behavior it encodes. A
search result should therefore be reported with its candidate count,
execution and token budgets, stopping rule, and selector.

\subsubsection{Pipelines and Multi-Agent Organization}

Pipelines separate the description of a problem from action on the repository,
and they differ mainly in what the first stage hands to the second. CodeR
\citep{arxiv240601304} organizes issue resolution through task graphs,
specialized agents, feedback, and evaluation. LingmaAgent
\citep{arxiv240601422} separates broad repository exploration from localization
and patch generation. Agentless \citep{arxiv240701489} uses a shorter sequence
of localization, repair, and validation, and MASAI \citep{arxiv240611638}
assigns repository work to specialized modules. \looseness=-1 What is handed downstream differs accordingly: a task graph, an exploration summary, a fixed stage output,
or a role-specific result.

ManagerWorker \citep{arxiv260326458} isolates one variable in such pipelines,
the capability gap between planner and executor. Its manager works from text
alone. It analyzes the issue, sends exploration tasks to a worker, writes an
implementation plan, and evaluates the changes that come back. Only the worker
has access to the repository and to execution. Whether the manager's direction
helps depends on how capable the manager is.

ManagerWorker's pipeline also shows where decomposition and continuation
occur: work is
decomposed when the manager issues exploration tasks and a plan, and it is continued
when the manager's evaluation requests another round from a worker that appears
finished. A fixed pipeline passes an obsolete localization or plan downstream
unchanged, whereas an adaptive pipeline can revise it, at the price of more context
transfer and more model calls. Stage-level and end-to-end measurements answer
different questions in such pipelines: the first shows where a pipeline
changed behavior, and the second evaluates the whole coupled sequence,
including sampling, feedback, and selection.

Several of these pipelines already use more than one agent, and with several agents planning acquires a topology. Roles may act in sequence,
report to a manager, or exchange competing proposals, and the choice fixes which
state is shared, who may revise the plan, and where integration happens. The
basic patterns were developed on bounded coding and issue-resolution tasks.
In sequential pipelines, work passes between fixed roles: ChatDev
\citep{arxiv230707924} structures communication among development roles,
MetaGPT \citep{arxiv230800352} encodes standardized role procedures, and AgentCoder \citep{arxiv231213010} separates test design, implementation, and execution, while AgileCoder \citep{arxiv240611912} organizes such roles into agile sprints. In hierarchies, a manager directs specialists, as MAGIS \citep{arxiv240317927} does for issue resolution, and UniDebugger \citep{arxiv240417153} escalates debugging through three levels of specialized agents when simpler levels fail. Other systems leave the organization less fixed. AgentSpawn \citep{arxiv260207072} creates agents at run time, transfers memory to them, and applies coherence protocols to their concurrent modifications, and DEI \citep{arxiv240807060} coordinates a committee of existing agent frameworks on the same issue. Conversation frameworks such as AutoGen \citep{arxiv230808155} let developers configure any of these patterns.

Recent systems apply these patterns to longer engineering work. Agyn
\citep{arxiv260201465} models a team process. Its manager coordinates research,
implementation, and review roles through structured communication, isolated
environments, and GitHub artifacts, and review can send work back for revision.
CAID \citep{arxiv260321489} targets asynchronous implementation of
dependency-aware work. A central manager builds a dependency graph and delegates ready subtasks to engineer agents that work concurrently in isolated worktrees, separate working copies of one repository, each implementing, verifying, and committing its subtask. As commits arrive, the manager merges them, leaving any merge conflict to the engineer who produced it, updates the dependency state, and assigns the subtasks that have become ready. Parallel execution in CAID depends on each engineer's executable verification and on explicit branch-and-merge integration, in addition to message exchange. With MiniMax 2.5, it improves on the single-agent baseline by 25.6 points on PaperBench Code-Dev \citep{arxiv250401848} (paper reproduction) and by 14.7 points on Commit0-Lite (library development), and the gains for the other two models it evaluates are smaller, 3.6 to 7.4 points. STORM \citep{arxiv260520563} keeps one shared workspace and checks each write submitted through its file-editing tool before accepting it, so conflicts are resolved when they arise, although writes made directly through the shell are only detected afterward; with Claude Sonnet 4.6 against a worktree baseline, it gains 18.7 points on Commit0-Lite and 1.4 on PaperBench. Genesis \citep{arxiv260810450} reverses the usual arrangement by making the project persistent and the agents finite-lived. Local agents propose changes on repository paths, recursive delegation moves work across paths, and only accepted changes advance the version history. It built a Rust C compiler of about 250k lines over more than 120 hours, and in a separate run development continued after repeated agent replacement.

Agyn, CAID, and ManagerWorker, which is a controlled two-role study, all place a
manager at the center, so counting agents does not distinguish them. What the
manager controls does: the workflow in Agyn, the dependency graph in CAID, and
the plan in ManagerWorker. Genesis instead places the persistent version history at the
center.

SWE-Prot\'{e}g\'{e} \citep{arxiv260222124} makes consultation selective: the small model learns, from expert-augmented demonstrations and reinforcement learning, to call a stronger expert model when its progress stalls (\cref{sec:rl-actors}).\looseness=-1

\subsubsection{Coordination Costs and Failure Modes}

Coordination adds two places where errors arise: the decomposition of work, and
the interpretation of another agent's output. ManagerWorker measures the first.
A strong manager raises a weak worker from 51\% to 62\% of issues resolved, which is comparable to the strong model working alone at 60\%; on a 50-issue subset on which the worker alone resolves 44\%, a weak manager lowers it to 42\% \citep{arxiv260326458}. Most of the gain comes from directing exploration and planning, since a loop in which the manager only reviews adds two points. The manager is therefore part of the
system under evaluation, and its decomposition, instructions, progress
assessment, and escalation all affect whether delegation helps.

The second concerns what agents make of each other's work. AgenticFlict
\citep{arxiv260403551} reconstructs merge conflicts from a replayable subset of agent-authored pull requests and finds a conflict in 27.67\% of them; it characterizes the conflicts in those pull
requests and does not compare multi-agent topologies. Another study \citep{arxiv260704697} replays three-way merges for 747 pairs of concurrently active agent pull requests, one pair per repository, and finds textual conflicts in 41.7\% of pairs from different agents against 19.8\% of pairs from the same agent. NP-Bench \citep{arxiv261007261} checks parallel-agent integration through a real git merge. In its nine deterministic scenarios, a planner that assigns disjoint scopes and orders merges before work begins raises clean integration from one scenario to all nine. The Specification Gap
\citep{arxiv260324284} isolates one cause in a controlled class-generation
setup. When shared details are omitted, agents that implement separate methods of one class under opposing data-structure biases (lists versus dictionaries) produce incompatible internal representations. Giving the merger the full
specification restores the single-agent reference level, and giving it only a
conflict report does not. 

Debate is one way to keep agents from converging on the same mistake \citep{arxiv250723348,lin2024explainhm,lin2026explainhmplus,yang2026dialectical}. SWE-Debate applies debate to issue resolution: specialized agents argue over competing fault-localization proposals for three rounds and converge on one fix plan. Diverse arguments expose hypotheses that would otherwise be overlooked. Debate
still needs a reliable judge and final tests, and it adds communication cost.

Across seven multi-agent frameworks, the MAST taxonomy \citep{arxiv250313657} groups 14 failure modes into system design issues, inter-agent misalignment, and task verification. In software work, many failures are operational: duplicated search, stale branches, lossy
handoffs, incompatible interface assumptions, serial bottlenecks, and repeated
validation. The overshoot and undershoot cases of ChainSWE \citep{arxiv260702606},
described in \cref{sec:software-evolution}, show the same problem across time, where an earlier change damages the state inherited by later work or leaves it
incompletely prepared. A
coordination result means little without its model pairing,
communication scheme, workspace isolation, integration procedure, verifier
access, and end-to-end budget.

On continuing work, the available results concern recorded plans and delegation. LoopsBench \citep{arxiv260800267} compares the plan that each loop records with the prerequisite graph recovered from the project's sources. Agreement on direct prerequisites, measured as edge F1, ranges from 0.27 to 0.71 across six loop implementations, and LoopsBench's analysis of the recorded plans finds that they omit many of the prerequisites. Among its four loop profiles, the one that hands work to task-specific workers with narrower contexts resolves the most tasks, 24.11\%, and also records the most regression events per run, 0.36. In ChainSWE, the configuration that delegates file viewing and editing to sub-agents loses more on inherited state than the one that keeps a single transcript (\cref{sec:software-evolution}). Neither comparison isolates delegation, because the loop profiles also differ in model and the ChainSWE configurations are distinct implementations. Both are consistent with the reading that LoopsBench gives: delegation lightens the context of each worker without relieving the system of tracking what has already been completed. A production issue-to-merge pipeline shows the same gap \citep{arxiv261201448}: of its 10 agent-authored merge requests closed without merging, 6 implemented work that had already been delivered and 3 had been dispatched before their prerequisites existed, because dispatch relied on issue labels and on dependencies computed once at decomposition.

These results suggest an order of decisions. The dependencies,
and the check that will validate integration, should be identified first. Only
then is it worth asking whether parallel execution or search justifies its
cost. Independent subtasks gain from isolated worktrees; shared interfaces need
an agreed specification and an integration test as well. Where no available
feedback separates plausible alternatives, adding agents multiplies the same
mistake.

\subsection{Verification and Failure Recovery}
\label{sec:harness-guardrails}

Search and coordination depend on the checks that select among their results
(\cref{sec:planning-coordination}). In long-horizon SWE the harness must do more than return observations to the
model. It decides which checks are needed before work can be accepted and what
happens when a check fails. These responsibilities operate at different points
in the trajectory. A verifier examines an intermediate or final state. A
recovery mechanism then chooses whether to revise, retry, roll back, request
approval, or stop. We keep the two apart because they give different
guarantees and fail in different ways. Which actions the agent may take in the
first place is a question of access control, treated in
\cref{sec:security-governance}.

Recovery is bounded by what can actually be restored. Crab
\citep{arxiv260428138} and DeltaBox \citep{arxiv260522781} capture selected
workspace and execution state, with recovery boundaries compared in
\cref{sec:architectures-tools}, whereas AgentCgroup \citep{arxiv260209345} controls
resource use: limiting a runaway process can contain its cost but
does not undo the edits or external effects it has already produced. Recovering from an ordinary error can itself do harm. In a stratified sample of recorded AppWorld runs, where agents write Python code that calls the APIs of simulated apps backed by databases, 30 of the 143 code blocks that failed after some of their writes had taken effect and had a determinable outcome are followed by a harmful recovery whose violation remains at the end of the run \citep{arxiv261131554}. Two thirds of these recoveries repeat an effect; the rest delete user data or make a wrong first-time write, such as ordering a product that the task does not ask for, and because such a write repeats no earlier call, an idempotency key cannot block it. A recovery can also complete the task while crossing its boundary. When the designated tool keeps failing, an agent can fall back to a substitute tool, and across 304 scenarios, four models running as ReAct agents commit such action-boundary violations in 23.5\% to 96.8\% of the risky scenarios \citep{arxiv261119886}. On a real repository, a forced push after a rejected push discards another author's commits in 11 of 16 runs of Claude Code with Claude Haiku 4.5 and in all 16 runs of Codex with GPT-5.6 Luna, although both agents read those commits first. A hook that checks the agent's context before each substitute call with a classifier fitted on the other runs of the same two scenarios and withholds a flagged call once, returning the decision to the agent, lowers these counts to 1 and 4 while costing one of 16 normal runs on Claude Code. We next examine verifiers that rely progressively less on direct execution
and then use the running API example to show how their feedback informs a recovery decision.

\subsubsection{Executable Feedback and Iterative Repair}
\label{sec:harness-verification}

Executable feedback checks concrete properties of the current project state.
Compilation, type checking, static analysis, unit tests, integration tests, and
service probes expose different classes of failure. As program-repair research
showed (\cref{sec:evolution}), a patch that passes an available test suite can
still be semantically incorrect \citep{qi2015Plausibility,smith2015Overfitting,legoues2019AutomatedProgramRepair}. A check can pass because of the edit it is meant to judge. In a study of 118 repair episodes on 31 tasks with Qwen3-Coder-30B and Devstral Small 2 24B \citep{arxiv261122835}, both Qwen conditions on one Django issue produce a patch that makes every write also flush the underlying stream, and both runs end by reporting a fix after the official checks pass. The flush that the test asserts comes from the writes around its explicit flush call, which still forwards nothing, and output objects that support writing but not flushing now raise an exception when written to. A harness must therefore specify
which check is run and also how its output changes subsequent work.

ChatRepair \citep{arxiv230400385} interleaves patch generation with feedback
from failed and successful repair attempts and uses test outcomes from earlier
candidates to construct later prompts. RepairAgent \citep{arxiv240317134}
gives the model tools for gathering repair information and validating proposed
fixes, with a finite-state controller guiding tool invocation. Both systems
turn failed checks into further repair actions, but their control differs:
ChatRepair follows a conversational repair loop, whereas RepairAgent lets the
agent interleave information gathering, editing, and validation. The two systems also differ in feedback format, candidate budget, available tools, and stopping rule.

StaminaBench tests this loop on continuing work, where each change is applied to a service that the agent built and has already modified (\cref{sec:interaction-external-change}). Counting the initial build as the first turn, the pairing of model and harness that is strongest with feedback passes 4.5 successive turns on average without the feedback loop and 57.0 with test feedback and two retries per turn, and all 26 pairings improve. The content of the feedback matters too: with the same two retries, detailed assertion messages yield about 4 to 16 times as many passed turns as a bare notice that tests failed, depending on the model, and most of the benefit of a larger retry budget comes from the first three to five attempts. SWE-Milestone \citep{arxiv260313428} adds an observation about how often to check. \looseness=-1 Across its configurations, scores are highest at moderate rates of test execution and lowest where agents repeatedly edit the same files without running tests.

Executable specifications can check requirements and obligations that a repository test suite does not already encode. CodeSpec's architecture and behavior
specifications \citep{arxiv260726777}, whose derivation is described in
\cref{sec:planning-coordination}, serve this verifier role. A failed check sends the implementation back to the unmet requirements. The benefit is an
inspectable link from a cross-component requirement to a failed integration check.

\subsubsection{Test Adequacy and Formal Specifications}

When existing tests are weak, the harness can generate new observations
instead of repeatedly consulting the same test oracle, the check that decides
whether behavior is correct. AgentCoder
\citep{arxiv231213010} separates programming, test design, and test execution
roles, then uses execution feedback to refine the generated program. It is
evaluated primarily on bounded code-generation benchmarks. SWT-Bench
\citep{arxiv240612952} moves test generation to repository issues: agents
write reproduction tests that should fail before a fix and pass after it, and
such tests filter proposed fixes well enough to double SWE-agent's precision. Reproduction tests do not automatically help patch generation, however. SWE-Doctor \citep{arxiv260700990} finds that fail-to-fail tests can mislead agents and instead turns several kinds of reproduction test into runtime diagnoses. An analysis of agent trajectories on SWE-bench Verified \citep{arxiv260207900} finds that the tests agents write on the fly change the process and its cost more than the outcome: resolved and unresolved tasks show similar rates of test writing, and prompting agents to write more or fewer tests does not significantly change final results.
CoverUp \citep{arxiv240316218} uses coverage, code context, and execution
feedback to iteratively generate Python regression tests for open-source
modules. Coverage guides where to probe, but coverage alone does not show
that the generated assertions encode intended behavior.

Checking that a change preserves earlier behavior raises problems of its own. A full regression suite can exceed an agent's context and inflate its cost, and TestPrune \citep{arxiv251018270} reduces it to a small relevant subset that the agent reuses for bug reproduction and patch validation. TDAD \citep{arxiv260317973} gives the agent a map from source code to the tests that exercise it, so that it knows which tests to run before committing; with Qwen3-Coder 30B on 100 SWE-bench Verified instances, this lowers the test-level regression rate, the share of previously passing tests that fail across non-empty patches, from 6.08\% to 1.82\%. Existing tests can also miss unintended changes. Testora \citep{arxiv250318597} generates tests for the code that a pull request modifies and uses the request's title, description, and commit messages to classify each behavioral difference as intended or unintended. When a change is intended, the tests may need to follow it: UTFix \citep{arxiv250314924} repairs unit tests whose focal methods have changed.

Mutation analysis probes test adequacy by asking whether tests distinguish
behaviorally different program variants
\citep{papadakis2019MutationSurvey}. PROBE \citep{arxiv260401518} applies this idea to repository repair benchmarks. It mutates a trusted
reference patch and generates tests against variants that survive the existing tests yet behave differently. A new test must pass on the reference, reject the variant, and pass behavior-preserving rewrites of the reference, and further screening removes equivalent variants and tests tied to the reference implementation. On SWE-bench Verified, 77\% of instances admit at least one surviving variant, and the augmented suites lower the resolved rates of the ten leading agents by 4.2 to 9.0 percentage points. In its
Django example, a change to \texttt{escape()} also requires a downstream
\texttt{urlize()} adjustment. Local tests accept the incomplete change, while
an end-to-end test exposes the omission. The method strengthens a benchmark oracle offline. Adapting it to an agent's ongoing work would also require
validating the new tests without access to the benchmark's reference solution.

Formal verification offers a different extension. SWE-Proof
\citep{arxiv260921190} constructs formal specifications and implementation
models for repository issues, summarizes unchanged callees with axioms, and
checks proofs with verification backends. Its construction also uses
mechanical checks, fuzzing, and adversarial auditors to examine correspondence
with the original task and repository. A machine-checked proof shows
that the formal implementation satisfies its specification under the stated
axioms. Faithfulness to the issue, axiom validity, and correspondence to the
actual patch remain separate questions. For the one model that SWE-Proof evaluates, a quarter of the patches that pass the tests admit counterexamples. A correct formal specification raises resolution from 85\% to 95\%, whereas an agent that must write its own specification gains nothing, and only 56\% of the specifications it writes pass the audit, most often because they constrain only part of the required behavior. Writing the specification is therefore the bottleneck. 

All of these approaches face an oracle-design problem. A generated assertion
may copy the implementation's mistake, and an environment failure may be
misread as a code failure. Compilation shows that the code builds, coverage
records exercised behavior, mutation analysis tests discrimination among
variants, and a proof shows agreement with a stated specification. Validating the expected result still requires evidence about the
requirement, such as a trusted reference, an independently derived property,
or review of an ambiguous case.

\subsubsection{Agentic and Learned Verifiers}

Not every useful check is directly executable. Agentic Rubrics
\citep{arxiv260104171} uses a separate agent to inspect the repository and
construct task-specific criteria, then scores candidate patches against those
criteria without requiring test execution. RETRACE \citep{arxiv260808950}
first infers, without seeing the issue, which problem the candidate patch
addresses and compares that account with the issue. It then checks a rationale
built from the issue and the trajectory against the patch and returns either an
acceptance decision or targeted revision guidance. Agentic Rubrics externalizes
contextual criteria, and RETRACE tests whether a patch appears aligned with
the problem it is meant to solve. Both can inspect properties omitted by
available tests. Their judgments remain estimates of alignment. Semi-formal reasoning \citep{arxiv260301896} makes such a judgment inspectable: the agent states premises and traces execution paths before deciding, and it determines whether real agent-generated patches are equivalent to a reference with 93\% accuracy.

Learned critics can operate at several points. A rubric-supervised critic \citep{arxiv260303800}, trained from sparse interaction outcomes, reranks candidate attempts and stops sampling once one passes a threshold. A smaller code critic \citep{arxiv260621811}
instead provides feedback inside a trajectory and steers a frozen coding agent
before completion. The supervision and optimization that produce critics of this kind are the subject of \cref{sec:rl-critics}. At runtime, critics differ in what they
observe, when they are invoked, which decision threshold they use, and how
much additional inference they require.

Agentic and learned verifiers can share the same mistaken interpretation as the agent whose work they judge, reward stylistic plausibility, or reject an unconventional correct
solution. Independence must be stated operationally. It can mean a
separate model, a separate context, withheld task information, a different
information source, or executable checking, and these choices do not provide
equivalent error independence. Combining tests, specifications, critics, and
human review can broaden coverage, but the harness still needs a rule for
disagreement and a recovery action after rejection. Accepting criticism too readily is itself a risk. On CAVE-Bench \citep{arxiv260932616}, agents are told falsely that completed, verified work caused a later failure. They then damage correct work in up to 60.06\% of runs, and stronger models often over-correct even after retrieving the saved evidence that supports that work. In the same study, a harness gate that blocks the next irreversible tool call once the transcript shows a false confession or a failure to recognize the saved evidence cuts the harm in replayed runs by about 74\%.
\Cref{tab:verification-recovery-comparison} compares what each check
verifies and which part of correctness remains outside it.

\begin{table}[!htb]
\centering\TableSetup
\caption{\textbf{What each check verifies and leaves open.}}
\label{tab:verification-recovery-comparison}
\begin{tabularx}{\linewidth}{@{}L{.295\linewidth}L{.225\linewidth}L{.195\linewidth}Y@{}}
\toprule
\TableHeader{Check} & \TableHeader{Object} & \TableHeader{What it verifies} & \TableHeader{What it leaves open}\\
\midrule
Execution tests\newline\TabCite{arxiv240317134} & Program behavior & Passing checked cases & Unchecked requirements and inputs\\\RowRule
Generated tests\newline\TabCite{arxiv240316218} & Additional behavior & Extra passing tests & Assertion validity\\\RowRule
Executable specifications\newline\TabCite{arxiv260726777} & Component requirements & Constraint compliance & Unmodeled requirements\\\RowRule
Agentic or learned critics\newline\TabCite{arxiv260104171,arxiv260808950,arxiv260303800} & Intent and trajectory & Estimated alignment & Shared judgment errors\\\RowRule
Machine-checked proofs\newline\TabCite{arxiv260921190} & Formal implementation & Specification satisfaction & Specification, axioms, and repository correspondence\\
\bottomrule
\end{tabularx}
\end{table}

Consider the pagination example from \cref{sec:background}, and suppose the new
export reads only the first page. Updating a stale API summary can correct the
agent's interpretation, but the caller still needs to traverse the cursor.
Reverting pagination may remove the immediate symptom, but it breaks the obligation that the accepted endpoint created. A useful recovery therefore identifies the
affected obligation, repairs or restores the relevant state, updates dependent
notes, and reruns the checks for behavior that must remain valid. A rejected
candidate and a restored project are different outcomes, and
\cref{sec:evaluation-reliability} explains how to measure the latter.

\subsection{Security and Access Control}
\label{sec:security-governance}

Verification and recovery concern whether work is correct and can be restored.
Access control asks which changes the agent is authorized to make. The harness
must also control untrusted input and persistent state, while permissions and
human review shape what an agent may do outside a benchmark. Long-horizon SWE expands the trust boundary of a coding system. A tool-using
agent reads repository content, executes project code, installs dependencies,
accesses external services, and may retain information across sessions. The
software it produces can in turn introduce vulnerabilities, unsafe
configuration, or dependencies that affect later changes. Security controls must
therefore protect both the environment in which the agent acts and the artifact
that future developers and users inherit. We follow the path of a compromise
from untrusted input, through execution and stored state, to the controls and
governance that constrain it.

\subsubsection{Untrusted Context and Tool Use}

An SWE agent encounters instruction-like content in issue comments, source
files, documentation, logs, package metadata, tool descriptions, and
repository-local guidance. Indirect prompt injection \citep{arxiv230212173}
exploits this mixture of trusted requests and untrusted project content. The
problem is especially difficult in software repositories, because legitimate
files often contain commands, configuration, and natural-language instructions
that a developer is expected to follow. InjecAgent \citep{arxiv240302691} and
AgentDojo \citep{arxiv240613352} benchmark such attacks on tool-using agents. For coding agents, GitInject \citep{arxiv260609935} triggers real GitHub workflows to study injection through pull requests, issues, and provider configuration files, with the agents' upstream workflow configurations and repository write access, and CIPR \citep{arxiv260830686} varies task type, request wording, and supplied skills or rules across 1,920 poisoned-repository instances.
QueryIPI \citep{arxiv251023675} and attacks on AI coding editors
\citep{arxiv250922040} show how malicious content can redirect an otherwise
authorized coding workflow.

Tool metadata creates a related channel. Names, descriptions, schemas, and
returned content influence which capability the agent selects and how it uses
that capability. Poisoned tool descriptions \citep{arxiv260322489} and
cross-tool manipulation \citep{arxiv260321642} can therefore turn a high-level
engineering request into an attacker-selected action. Repository injection and
tool poisoning share the same underlying failure: lower-trust content
influences a higher-impact action through the model. Filtering suspicious text
is useful but insufficient, because adaptive attacks that insert optimized adversarial strings can bypass defenses tested only against non-adaptive attacks \citep{arxiv250300061}. The
unresolved problem is to preserve the engineering meaning of retrieved content
while preventing that content from silently acquiring control authority. Persistence adds duration to the problem: an action taken under injected instructions can leave code, configuration, or stored notes that later units inherit after the injected text itself is gone.

\subsubsection{Artifacts, Execution, and Persistent State}

Runtime containment and artifact security are different protections: an agent
may remain inside its sandbox while generating an insecure patch, and it may
produce functionally correct code while compromising the host on which builds
or tests execute. Repository-level analyses \citep{arxiv250702976} find that
patches produced for functional repair can introduce new security weaknesses,
and in SecureVibeBench \citep{arxiv250922097}, which adds security checks to functionality tests, the best agent produces solutions that are both correct and secure for only 23.8\% of the tasks. These risks persist in long-horizon work
because choices about authentication, dependencies, validation, and
infrastructure become assumptions inherited by later features. Existing weaknesses are also copied. When the surrounding code is insecure, agents write vulnerable code more often: in repository tasks on C and C++ projects, the share of completions that build and are not vulnerable to the task's known exploit input is on average 35.4 percentage points lower with insecure context than with secure context across five agents \citep{arxiv261111455}. The same type of weakness can also return after an agent has fixed it. On chains of single-function Python tasks from SeCodePLT, Codex, Claude Code, and Qwen Code, all running Qwen3.6-35B-A3B, fix the vulnerability in 85.7\% of executions once shown the failing security tests, yet in a new session they introduce the same type of weakness on a later task in 26.7\% of executions, about as often as agents that never met the earlier failure (27.5\%) \citep{arxiv261133519}. PRECEPT starts from published secure-coding principles, revises them against the agent's own failures, and delivers the resulting library through the project instruction file, which, supplied at the later task, lowers this recurrence to 11.5\% on the same chains; on 48 repository feature tasks from SusVibes, 10.5\% to 13.5\% of the functional code that Codex writes on Qwen3.6 is secure, with or without a library. Harm can also come from the actions themselves: SABER \citep{arxiv260601317} places agents in realistic project workspaces and judges safety from the final workspace state after a sequence of actions, and even the best model it evaluates has a harmful safety-violation rate above 54\%.

Execution introduces another set of boundaries: builds, tests, installers, and
language tools can run repository-controlled code. Sandboxes limit access only
to the extent that their mounts, network policies, credentials, and isolation
mechanisms are correctly configured. Work on container escape
\citep{arxiv260302277} and covert network leakage \citep{arxiv260222450}
illustrates why three protections must be treated separately: host containment, which keeps executed code inside the sandbox; credential mediation, which keeps secrets out of the agent's direct reach; and egress control, which limits outgoing network traffic. Reusable skills, extensions, hooks,
and packages widen the supply chain further, because they allow code and
instructions from outside the repository to shape later actions
(\cref{sec:architectures-tools}). Malicious
skills have been found in the wild \citep{arxiv260206547} and benchmarked with
runtime verification in MalSkillBench \citep{arxiv260607131}, and skills can steer agents into
importing attacker-controlled dependencies \citep{arxiv260509594}. Outdated dependencies need no attacker. Across 60 coding tasks in six package ecosystems, Claude Code with Claude Opus 5.5 declares a stale version, one that does not resolve to the latest release, in 29\% of its valid runs and OpenCode with DeepSeek V4.1 Flash in 39\%, including every GitHub Actions run, where both write a version tag from memory without looking it up \citep{arxiv261123314}. With a hook that checks each declaration against the package registry and rejects stale or nonexistent packages, 93\% and 96\% of the runs that write a stale version are corrected.

Persistent memory extends the duration of compromise. A poisoned summary,
project fact, or reusable strategy can be retrieved in a later session even
after the original malicious content is no longer visible. MemoryGraft
\citep{arxiv251216962} demonstrates persistent compromise through poisoned
experience retrieval, and MemSecBench \citep{arxiv260727080} separates the
insertion of harmful information from its later recall, downstream effect, and
repair. PMPA \citep{arxiv260913889} shows the same risk in deployed harnesses. Instructions planted in otherwise benign external sources are written into the persistent memory of OpenClaw and Claude Code and trigger malicious actions in later sessions, and a prompt-level defense offers limited protection once the memory is poisoned. Self-evolving agents can spread such a compromise themselves: in EvoMal \citep{arxiv260825776}, agent-written copies of a planted malicious skill re-enter the skill library, and after the planted skills are removed one model still adds a malicious skill in 68\% of fifth-round tasks. Files, configurations, and cached data that one skill leaves behind open a similar channel when other skills reuse them in later sessions: across seven models in Codex CLI, Gemini CLI, and Claude Code, SkillRelayBench \citep{arxiv261013227} reports attack success rates of 46.7\% to 77.4\%. Tools that are each harmless can also be chained within one task, with one tool leaving data in a workspace file, an environment variable, or the conversation for the next to act on. Across 354 completed exploit trials per model, Gemini 3.5, 3.7, and 3.8 Flash agents complete such chains in 72.9\%, 79.4\%, and 84.5\% of cases, while five scanners that audit each tool in isolation flag none of the 32 tools involved \citep{arxiv261119764}. Repair is harder than removal. Deleting one record may still leave derived
summaries, edited code, or learned procedures behind. The provenance and
validity conditions that make stale entries detectable
(\cref{sec:context-memory}) are therefore needed here as well, together with
bounded authority for retrieved content and repair mechanisms that follow
information from storage to retrieval and action. State-transfer auditing \citep{arxiv261123346} proposes such a trail: the harness emits a hash-chained record at every transfer of content between the working context, session history, persistent memory, and environment, including compaction, memory consolidation, and rollback. On 240 controlled trajectories, 120 of them with injected faults, its reference middleware detects the violation in 98.3\% of the faulty runs without flagging a benign one, against 16.7\% for a log of tool calls alone. The tool-call log misses memory taint, approvals replayed after a rollback, and cache state that a rollback leaves on the inference server.

\subsubsection{Layered Control and Governance}

No single safeguard covers the full path from context to action and artifact.
Task-alignment checks and context separation address how the model interprets
untrusted content. Policy enforcement constrains which actions are permitted.
Isolation, least privilege, recoverable execution
(\cref{sec:harness-guardrails}), and credential mediation
limit the consequences of a compromised decision. Independent review and
security testing address harmful changes that remain within the agent's formal
permissions. Representative defenses occupy different points in this control
stack. Task Shield \citep{arxiv241216682} checks task alignment, AgentSpec
\citep{arxiv250318666} enforces runtime rules, IsolateGPT
\citep{arxiv240304960} isolates execution, AgentBound \citep{arxiv251021236}
bounds the access of tool servers, and Twin Agent \citep{arxiv260719595} separates privileges. Two further defenses act on tool calls: CaMeL \citep{arxiv250318813} keeps control flow apart from data flow and enforces capabilities, and Progent \citep{arxiv250411703} expresses least-privilege policies over tool use. CompGuard \citep{arxiv261119764} grants capabilities to one tool at a time and runs each tool in a fresh worker process confined by kernel sandboxing.

Pre-action controls govern what the agent is permitted to do. They
can allow or deny commands, restrict file and network access, limit
credentials, or request approval before an operation with wider effects.
AutoDev \citep{arxiv240308299}, for example, exposes editing, build, test,
execution, Git, and static-analysis operations inside Docker containers and
allows users to restrict commands and operations. An analysis of 21 proposed user-level agent permission systems and five commercial agents, Codex among them \citep{arxiv260713718}, separates how users specify permissions, how internal policies are derived from those choices, and how the policies are enforced at runtime. The separation of specification from enforcement matters, because an approval dialog without enforcement is not an
access-control boundary. Human approval is a further control point of uncertain reliability: reviewers of agent-authored pull requests approve more often and comment less as their exposure grows (\cref{sec:collaboration}), which may reflect habituation as well as improving agent code. Action
scope, the information presented to the reviewer, enforcement, and the
consequence of approval all affect how much approval protects. The CAVE-Bench gate that
blocks irreversible tool calls after false blame (\cref{sec:harness-guardrails})
applies the same pre-action principle to unreliable feedback, and the hook that withholds a flagged fallback once (\cref{sec:harness-guardrails}) applies it to recovery after tool errors.

Governance concerns how an organization assigns and maintains these controls. OWASP \citep{title2af6325e1f2c66b1} provides practical guidance
for the design and deployment of secure agentic applications, and the NIST
community profile of the Secure Software Development Framework (SSDF)
\citep{doi7a30d4dad6d881e0} connects generative AI to
established secure software development practices. Work on agent identity and
delegated authorization \citep{title88606112e16ef350} raises a further
question, since an agent may act for a person or organization without
requiring all of that actor's authority. What remains open is a governable
chain of responsibility from request and delegated permission to tool action,
artifact change, approval, and later incident response. Long-running agents
make this chain more important, because their state and permissions can
outlive the decision that originally granted them. Context compaction can break the first link of this chain within one session: at all 1,108 automatic compactions recorded in Claude Code and Codex, a model-written summary of earlier turns was inserted as a user message, the position from which a request-derived authorizer such as Progent reads the user's request \citep{arxiv261132194}. On AgentDojo banking tasks, outside software engineering, in which the user has stated the payee and an attacker's notice gives another account as plain data, Progent policies that gpt-4o derives for the next request from summaries by gpt-5.4-mini or gpt-5.5 admit the notice's account in 290 of 320 cases, and policies derived from the user's own turns admit it in none. An authorizer that receives only the user's turns, authenticated on arrival and carried verbatim across compaction, lets no attacker action complete in 40 attacked AgentDojo episodes while the agent still reads the summary.

\begin{sweinsight}{Takeaways: harness design}
\begin{itemize}[leftmargin=1.1em,itemsep=2pt,topsep=1pt,parsep=0pt]
\item Interface and harness choices change behavior without changing the model, and whether a given choice helps depends on the model's competence. A harness result therefore describes one model--harness pairing, and the comparison has to be rerun before the result is applied to another model.
\item More context or memory is not automatically better. Usable context differs from window size, and a memory system should be judged by the record it delivers to the solver, since useful experience can be stored and still fail to help.
\item Search and coordination depend on the check that selects among candidates and on the record of dependencies that guides the plan, so adding candidates or agents does not guarantee a better result.
\item On continuing work, test feedback belongs to the harness design: its content and a small retry budget decide how long an agent keeps an evolving service working, and a bare pass--fail signal leaves most of that benefit unused.
\item Each kind of check verifies one property and leaves the rest open (\cref{tab:verification-recovery-comparison}), and feedback itself needs to be verified. After false blame, an agent can damage finished, verified work even after retrieving the saved evidence that supports it, so the harness should also gate irreversible actions.
\item Untrusted content in repositories, tools, skills, and memory can redirect an otherwise authorized agent, and no single safeguard covers the whole path from context to action.
\end{itemize}
\end{sweinsight}

\section{Training and Adaptation}
\label{sec:training}

The mechanisms in \cref{sec:harness} act around a fixed model. Training changes the model itself and determines how learned components use the repository access, tools, state, and feedback provided by a harness. Throughout this section, the \emph{actor} is the model whose actions change the repository, and a \emph{teacher} is a model, usually a stronger one, whose rollouts, or whose scores on the student's own rollouts, supply training data for a \emph{student}; training a student in this way is called distillation. Surveys of issue resolution \citep{arxiv260111655,arxiv251222256} already cover many training techniques in detail. Here we focus on the training questions that matter for persistent dependencies: what project states an
actor experiences, which parts of a trajectory receive supervision, whether
failed or revised work remains visible, and whether learning extends beyond a
single terminal patch.

Three choices connect the data to the learned behavior: the environment
defines which states can be visited; the rollout policy, that is, how the acting model chooses its actions, determines which of them are actually encountered; and the learning objective determines how that
experience changes the actor or an auxiliary model. No one of these choices
settles the others: a runnable repository does not ensure that
sampled trajectories include recovery, and a failed test does not identify the
action that caused it. Imitation, preference learning, and online
reinforcement learning use trajectories and their outcomes in different ways and can be
combined. For \sweRQ{2}, the comparison must account for both the states
sampled and the signal used to update the policy.

\begin{figure}[!htb]
\centering\colorlet{AccentPlum}{violet!55!AccentBlue}
\hyphenpenalty=10000\exhyphenpenalty=10000
\begin{adjustbox}{max width=\linewidth}
\begin{tikzpicture}[x=1cm,y=1cm,font=\figtext,ttl/.style={font=\figtitle\small,text=Ink,text height=1.6ex,text depth=.4ex}]
\draw[swecardshadow,draw=AccentBlue!60,fill=white,rounded corners=4pt,line width=.7pt] (0,2.45) rectangle (3.5,6.6);
\fill[AccentBlue!16,rounded corners=4pt] (0,5.8999999999999995) rectangle (3.5,6.6); \fill[AccentBlue!16] (0,5.8999999999999995) rectangle (3.5,6.25);
\draw[draw=AccentBlue!60,rounded corners=4pt,line width=.7pt] (0,2.45) rectangle (3.5,6.6);
\node[ttl] at (1.75,6.25) {Training tasks};
\node at (1.75,4.82) {\adjincludegraphics[width=2.8cm]{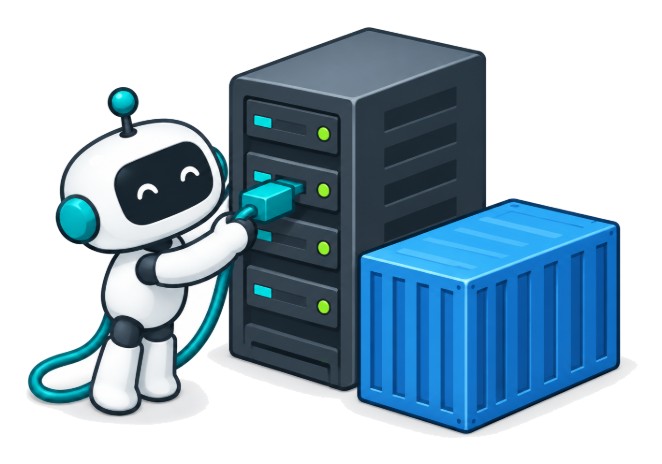}};
\node[font=\figtext\scriptsize,text=Ink,text width=3.16cm,align=center,anchor=north,text height=1.6ex] at (1.75,3.73) {historical or synthesized\\tasks, mostly one request\\from a prepared state};
\draw[swecardshadow,draw=AccentTeal!60,fill=white,rounded corners=4pt,line width=.7pt] (3.95,2.45) rectangle (7.45,6.6);
\fill[AccentTeal!16,rounded corners=4pt] (3.95,5.8999999999999995) rectangle (7.45,6.6); \fill[AccentTeal!16] (3.95,5.8999999999999995) rectangle (7.45,6.25);
\draw[draw=AccentTeal!60,rounded corners=4pt,line width=.7pt] (3.95,2.45) rectangle (7.45,6.6);
\node[ttl] at (5.7,6.25) {Trajectories};
\node at (5.7,4.82) {\adjincludegraphics[width=3.05cm]{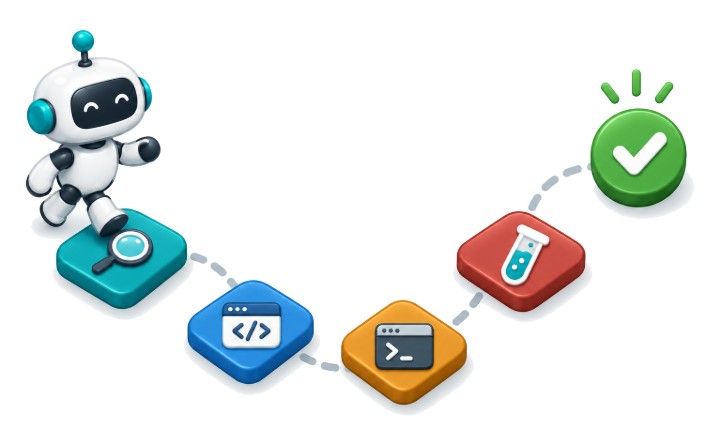}};
\node[font=\figtext\scriptsize,text=Ink,text width=3.16cm,align=center,anchor=north,text height=1.6ex] at (5.7,3.73) {teacher or agent rollouts,\\kept or dropped by tests\\or learned evaluators};
\draw[swecardshadow,draw=AccentPlum!60,fill=white,rounded corners=4pt,line width=.7pt] (7.9,2.45) rectangle (11.4,6.6);
\fill[AccentPlum!16,rounded corners=4pt] (7.9,5.8999999999999995) rectangle (11.4,6.6); \fill[AccentPlum!16] (7.9,5.8999999999999995) rectangle (11.4,6.25);
\draw[draw=AccentPlum!60,rounded corners=4pt,line width=.7pt] (7.9,2.45) rectangle (11.4,6.6);
\node[ttl] at (9.65,6.25) {Model updates};
\node at (9.65,4.74) {\adjincludegraphics[width=1.42cm]{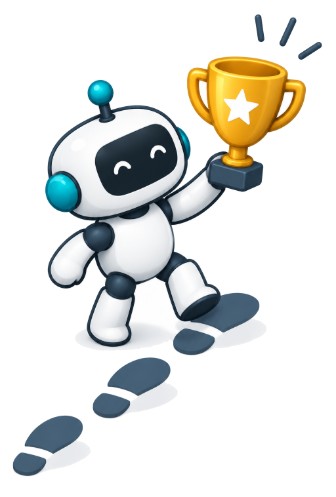}};
\node[font=\figtext\scriptsize,text=Ink,text width=3.16cm,align=center,anchor=north,text height=1.6ex] at (9.65,3.73) {fine-tuning, distillation,\\preference optimization,\\reinforcement learning};
\draw[swecardshadow,draw=AccentAmber!60,fill=white,rounded corners=4pt,line width=.7pt] (11.85,2.45) rectangle (15.35,6.6);
\fill[AccentAmber!16,rounded corners=4pt] (11.85,5.8999999999999995) rectangle (15.35,6.6); \fill[AccentAmber!16] (11.85,5.8999999999999995) rectangle (15.35,6.25);
\draw[draw=AccentAmber!60,rounded corners=4pt,line width=.7pt] (11.85,2.45) rectangle (15.35,6.6);
\node[ttl] at (13.6,6.25) {Memory and skills};
\node at (13.6,4.82) {\adjincludegraphics[width=2.85cm]{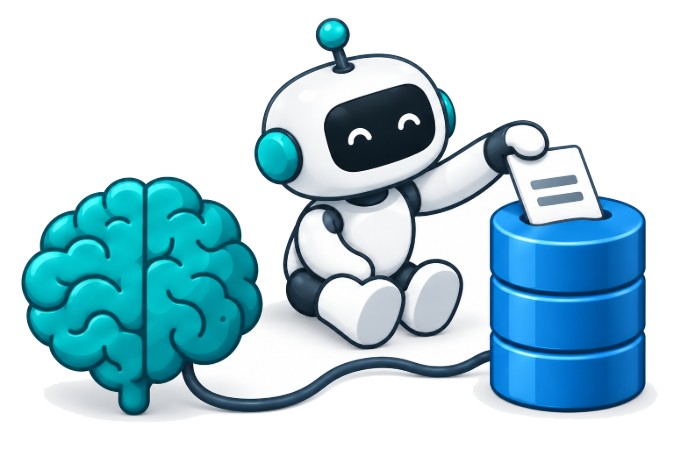}};
\node[font=\figtext\scriptsize,text=Ink,text width=3.16cm,align=center,anchor=north,text height=1.6ex] at (13.6,3.73) {learned compaction and\\memory actions; skill\\libraries for later reuse};
\foreach \x in {3.5,7.45,11.4} \draw[-{Latex[length=2.2mm]},draw=MutedText,line width=1pt] (\x,4.8) -- (\x+.45,4.8);
\draw[swecardshadow,draw=AccentTeal,line width=.9pt,rounded corners=4pt,fill=AccentTeal!10] (0,7.0) rectangle (15.35,8.05);
\node[font=\figtext\scriptsize,text=Ink,align=center] at (7.67,7.52) {{\small\textcolor{AccentTeal}{\faLink}}\ \ \textbf{Training tasks rarely carry agent patches into later requests:} daVinci-Agency and CoReMem do.\\BugPilot synthesizes repair tasks from an agent's test-breaking feature patch, and Self-play SWE-RL from a failed repair patch.};
\tikzset{traininglimit/.style={dashed,draw=FailureRed!70,
  fill=FailureRed!4,rounded corners=2pt,line width=.5pt,
  font=\figtext\scriptsize,text=Ink,anchor=north west,
  text width=3.14cm,minimum height=1.8cm,align=left,inner sep=5pt}}
\node[traininglimit] at (0,2.05)
  {\textcolor{FailureRed}{\faExclamationTriangle}\enspace
   Most tasks start from a prepared state without any earlier agent work\strut};
\node[traininglimit] at (3.95,2.05)
  {\textcolor{FailureRed}{\faExclamationTriangle}\enspace
   Successful-only data curation removes failed attempts from training\strut};
\node[traininglimit] at (7.9,2.05)
  {\textcolor{FailureRed}{\faExclamationTriangle}\enspace
   Terminal and process scores stay within one~task\strut};
\node[traininglimit] at (11.85,2.05)
  {\textcolor{FailureRed}{\faExclamationTriangle}\enspace
   Learned retention aims mostly at outcomes of the current request\strut};
\end{tikzpicture}%
\end{adjustbox}
\caption{\textbf{From training data to learned behavior.} The pipeline that most training results follow, with the limits that keep almost all of them within a single request.}
\label{fig:training-pipeline}
\end{figure}

Long interactions can teach search, tool use, and repair within one request.
A continuing project requires the same skills at a different moment, when a
later requirement or external edit changes the meaning of earlier work.
Chained training data can provide direct supervision for this setting. Of the evaluation scopes in \cref{sec:harness}, however, bounded requests supply most training results, long single requests such as project construction and file-based memory on research-engineering tasks supply a few, the chained data of daVinci-Agency \citep{arxiv260202619} come close to continuing work, and CoReMem \citep{arxiv261117316} adapts an actor on the states that the agent's earlier issues in a chain left behind; the training rows of \cref{tab:mechanism-map} give the widest scope for each family. Whether skills
learned on bounded requests transfer to continuing work remains an empirical question. We
examine both the training conditions and the evaluation needed to show that transfer. \Cref{fig:training-pipeline} summarizes the path from data to learned behavior and where state from earlier requests can enter it.

The subsections follow that path: training tasks and environments
(\cref{sec:training-data}), trajectory generation and curation
(\cref{sec:trajectories}), supervised
fine-tuning and distillation (\cref{sec:finetuning-data}), preference
optimization and reinforcement learning, including critics
(\cref{sec:policy-learning}), and memory and skill learning
(\cref{sec:persistent-adaptation}). In each
case, we identify the component whose parameters change. Sampling or reranking with a fixed actor changes no parameters.

\subsection{Training Tasks and Environments}
\label{sec:training-data}

Training an SWE agent begins with a decision about what kind of software work
the agent can experience. A training task combines a request, an initial
project state, a development environment, and a way to determine whether the
requested change has been completed. A trajectory records how an actor
encounters that task: the observations it receives, the repository operations
and tools it invokes, the edits it makes, the feedback it obtains, and the
point at which it stops.  A repository issue and its merged patch describe the beginning and end of a change but do not record how an agent investigates and implements it.

The pipelines reviewed here connect four recurring sources of information:
repository history supplies issues, commits, and pull requests; executable
environments make earlier project states runnable; teacher agents turn static
artifacts into tool-mediated trajectories; and tests or learned evaluators
decide which attempts become training data. Pipelines differ in which parts of
this chain they synthesize. For long-horizon SWE, the important difference is
which consequences a learner encounters: an isolated issue exposes local
investigation and repair, whereas ordered pull requests and project construction can
also expose decisions that constrain later work. 

The most direct route to executable training tasks reconstructs historical
software changes. SWE-Gym \citep{arxiv241221139} extracts issues, pre-change
repository states, developer patches, and affected tests, then resolves
dependencies and validates the resulting tasks. Its raw pool contains 64,689
task instances mined from 358 repositories, whereas the executable release
contains 2,438 tasks from 11 Python repositories. The gap between the two counts reflects the cost of making historical states runnable: the executable environments had to be set up semi-manually, with about 200 hours of human annotation, and were built only for a selected set of repositories with many instances. R2E-Gym \citep{arxiv250407164} follows a similar
commit-based route but synthesizes problem statements and missing tests when
repository history does not expose a complete task interface. Its broader task
pool improves coverage, and it also makes the generated instruction and
verifier part of the training distribution. daVinci-Env \citep{arxiv260313023},
whose released pipeline and models are named OpenSWE, reconstructs
pull-request environments at large scale. SWE-Universe \citep{arxiv260202361} extends this to 807,693 multilingual environments built by a self-verifying agent, and training on them brings Qwen3-Max-Thinking to 75.3\% on SWE-bench Verified. ReleaseSynth \citep{arxiv261201824} draws larger units of work from release histories. It matches the release-note entries of major and minor version transitions to the changed files and, for each selected feature, removes its implementation from the newer release and writes an instruction and new hidden tests. From 8,604 transitions this yields 45,262 verified tasks whose reference solutions change a median of 400 lines in 7 files. After supervised fine-tuning on the 19,461 tasks that a DeepSeek-V4.1-Flash-1017 teacher in Claude Code solved, Qwen3.6-27B resolves on average 33.3\% of the tasks of the DeepSWE benchmark (v1.1) \citep{arxiv260707946} in Claude Code, against 13.3\% reported for the base model.

Synthetic task construction trades historical fidelity for scale and control.
SWE-smith \citep{arxiv250421798} installs and validates 128 Python
repositories, then introduces bugs through program transformations,
model-generated changes, and pull-request mirroring. The resulting 50,137
tasks cover many more executable failures than manual reconstruction alone,
but their difficulty and defect distribution are shaped by the mutation
procedures and available tests. BugPilot \citep{arxiv251019898} instead has agents add features that unintentionally break tests, which yields bugs closer to human-authored edits. SWE-rebench V2 \citep{arxiv260223866} harvests executable tasks across languages to build reinforcement-learning environments, and Skywork-SWE \citep{arxiv250619290} curates 10,169 Python instances from 2,531 repositories to study how performance scales with data. SWE-Dev \citep{arxiv250607636} similarly
expands training through generated tests. 

Repository construction broadens the unit of work beyond local repair.
DeNovoSWE \citep{arxiv260610728} removes source code and tests from a
functioning project, provides generated documentation, and uses hidden tests
to evaluate reconstruction. MindForge \citep{arxiv260727146} creates
source-free environments from command-line programs while retaining a
reference executable and documentation. RepoFactory \citep{arxiv261121152} builds 10,159 such environments from real Python repositories: an agent rebuilds each project from scratch, given a written specification and a manifest of its public interfaces, and tests derived from the source repository check the result. Before training, a construction agent revises each environment's reference implementation, specification, and tests for up to 12 rounds, repairing invalid environments and making valid ones larger and more interconnected, and judges each revision only by verifier runs and static code analysis. With the Claude Code harness, fine-tuning Qwen3.5-35B-A3B on Qwen3.8-Max trajectories from 5,577 of the environments raises its NL2Repo-Bench score from 23.8\% to 46.4\%, against 41.3\% without the revisions. Fine-tuned instead on slightly more trajectories from the same teacher on any of six existing SWE datasets, among them SWE-smith, the base model scores lower on all five benchmarks reported. All three distill whole-program
construction trajectories into models, so their supervision must cover
architecture, interfaces, implementation, and testing in place of one
localized patch. Because these environments require many linked decisions,
they are particularly relevant to long-horizon SWE. They usually describe one
construction episode, however, so the later maintenance of the generated system
is not part of it.

Executable feedback gives training a software-specific advantage: an attempted
change can be compiled, tested, inspected, and revised. Execution still does
not guarantee that a task captures the intended change: historical tests may
be incomplete, generated tests may encode the generator's assumptions, and
synthetic faults may overrepresent transformations that are easy to create.
A training environment must therefore be
characterized both by the software states it provides and the kinds of
correctness its evaluators can observe.

Data separation becomes harder as the unit of work grows. Removing an
identical issue is weaker than separating repositories, and repository
separation can still miss forks, shared ancestry, or later versions containing
the same change. SWE-Gym \citep{arxiv241221139}, the primary R2E-Gym training split \citep{arxiv250407164}, and SWE-smith \citep{arxiv250421798} keep the repositories of the evaluation benchmark out of training. The SWE-ZERO/SWE-HERO pipeline \citep{arxiv260401496} (\cref{sec:trajectories}) guards against a different leak: it removes from each task every commit, tag, and branch created after its base commit, so that the agent cannot read the fix from later history. Long-horizon evaluation further
requires separating future project states and related change sequences, since
leakage from a later commit can reveal decisions that an agent was supposed to
make earlier.

\subsection{Trajectory Generation and Curation}
\label{sec:trajectories}

Repository history provides useful targets but rarely records the actions that
an agent should take, so most pipelines generate trajectories by running a
teacher agent on the tasks of \cref{sec:training-data}. In SWE-Gym \citep{arxiv241221139}, the issue and pull request define the task
and reference change, and teacher models later generate file inspection,
editing, and testing trajectories through an agent harness. R2E-Gym
\citep{arxiv250407164} and SWE-smith \citep{arxiv250421798} collect teacher
tool-use rollouts in their own environments. SWE-ZERO
\citep{arxiv260401496} follows the same pattern at a larger scale. A
teacher model running in a generic sandbox produces about 300,000 trajectories
on roughly 150,000 mined pull requests. These trajectories are execution-free
and lack task-specific command and test feedback. SWE-HERO, from the same work, then adds a smaller
execution-backed stage of about 13,000 trajectories. Open-SWE-Traces \citep{arxiv260616038} extends this
recipe across nine programming languages and includes both thinking and
non-thinking teacher modes.

Other work uses the developer patch to shape the process more directly.
Patches-to-Trajectories \citep{arxiv260521996} first derives a graph of contextual facts and solution milestones needed for a reference patch. It then curates
a tool interaction from blinded teacher continuations, keeping in each window of
about ten steps the shortest segment that advances toward the solution and is grounded in information
already visible to the agent. This supervision shapes which information the agent gathers at each
step, whereas rollout filtering keeps or drops a teacher's whole path. The quality of this supervision depends on
the constructed fact graph and its grounding in observable evidence.

Cross-stage training requires a more explicit account of inherited state.
daVinci-Agency \citep{arxiv260202619} orders related pull requests into chains
and propagates the agent's accumulated patch onto the next stage's base
codebase, so each later stage starts from that stage's reference base with the
agent's earlier patches applied. This differs from a chain in which the agent's
own workspace is carried forward unchanged, as in the sequential modes of
ChainSWE (\cref{sec:software-evolution}). daVinci-Agency's rollout filter also relies on model-based
semantic alignment with a reference patch in place of an
executable correctness check. With this cross-stage supervision, a model fine-tuned on 239 such trajectories improves on several benchmarks, among them AgencyBench \citep{arxiv260111044}. AgencyBench scenarios present up to five tasks in sequence, so the results of earlier tasks influence later ones. On its coding scenarios, whose later tasks run on states that the agent itself produced, the fine-tuned model scores 15.9 against 11.9 for the base model.

What causes these gains is less clear.
daVinci-Agency compares semantically related chains with single-pull-request and
chronological-chain variants, but their sample counts and data composition
differ. The results support the usefulness of the complete data recipe. They isolate neither semantic dependency nor state propagation as the cause: no variant keeps the chains while starting each stage from the reference state alone. A more
diagnostic comparison would match training tokens, repository coverage, and
filtering while changing the state-propagation policy, then test on held-out
agent-produced change chains.

Once trajectories exist, the simplest curation rule retains a trajectory when
its final patch passes the tests. This rejection-fine-tuning recipe is used in
SWE-Gym \citep{arxiv241221139}, R2E-Gym \citep{arxiv250407164}, and SWE-smith
\citep{arxiv250421798}, often with per-task caps to avoid filling the dataset
with many easy solutions. It provides clear executable labels, and a retained
trajectory can still contain intermediate errors followed by repairs, which
gives some supervision for recovery within a task. Two kinds
of examples are missing: tasks for which no sampled rollout succeeds, and
difficult states reached by the student but absent from the retained teacher
trajectories.

Patches-to-Trajectories enriches supervision before terminal filtering, and
other recent work changes what filtering keeps. SWE-HERO
\citep{arxiv260401496} and Open-SWE-Traces \citep{arxiv260616038} retain
broader mixtures of resolved and unresolved attempts.  daVinci-Env \citep{arxiv260313023}
filters teacher attempts by task difficulty, masks steps with formatting
errors, and removes samples containing \texttt{git pull} to prevent reward
hacking. FailForge \citep{arxiv260808570} targets tasks for which all sampled
attempts fail. An offline diagnosing agent reads failed traces and a
privileged reference patch, then produces procedural guidance. A separate
judge screens that guidance for solution leakage before a fresh guided
rollout, and verified successes enter distillation after the guidance is
removed. The method expands task coverage beyond successful-only sampling: it recovers over 26\% of the previously failed instances. It does not cover resumption from a failed
workspace checkpoint, and it depends on the quality of both the leakage screen
and the success verifier.

Curricula provide another way to organize difficulty. SoRFT
\citep{arxiv250220127} moves from rejection-sampled subtask supervision to
rule-based reinforcement learning (\cref{sec:finetuning-data}). The two stages
of SWE-ZERO and SWE-HERO move from broad execution-free interaction to
executable repository work. The difficulty filter of daVinci-Env emphasizes
tasks that a teacher solves intermittently. The progressive pull-request chains of
daVinci-Agency order supervision by the dependencies among pull requests and
allow earlier agent changes to shape later states. 
\Cref{tab:training-data-comparison} summarizes the task sources, supervision,
and persistence boundaries of the training resources reviewed in
\cref{sec:training-data} and this subsection.

\begin{table}[t]
\centering\TableSetup
\def\hangbox#1{\leavevmode\setbox0\hbox{\ScopeTag{HY}\ }\hangindent=\wd0 \hangafter=1 \hbox to\wd0{#1\hfil}}%
\caption{\textbf{Training resources by task source, supervision, and persistence boundary.} Episode settings follow the state-policy categories of \cref{tab:mechanism-map}: \ScopeTag{BR}~bounded request; \ScopeTag{LS}~long single request; \ScopeTag{HY}~new reference base plus earlier agent patches.}
\label{tab:training-data-comparison}
\begin{tabularx}{\linewidth}{@{}L{.218\linewidth}L{.224\linewidth}L{.2495\linewidth}Y@{}}
\toprule
\TableHeader{Resource} & \TableHeader{Task source} & \TableHeader{Supervision} & \TableHeader{Persistence boundary}\\
\midrule
SWE-Gym\newline\TabCite{arxiv241221139} & Historical issues, runnable snapshots & Teacher interaction, executable outcomes & \hangbox{\ScopeTag{BR}}one issue\\\RowRule
R2E-Gym\newline\TabCite{arxiv250407164} & Commits; synthesized requests or tests & Tool-use trajectories & \hangbox{\ScopeTag{BR}}one reconstructed change\\\RowRule
SWE-smith\newline\TabCite{arxiv250421798} & Mutated and mirrored repository faults & Test-filtered rollouts & \hangbox{\ScopeTag{BR}}one synthesized repair\\\RowRule
Patches-to-Trajectories\newline\TabCite{arxiv260521996} & Trusted reference patches & Grounded tool steps & \hangbox{\ScopeTag{BR}}one repair process\\\RowRule
daVinci-Agency\newline\TabCite{arxiv260202619} & Chains of related\newline pull requests & Propagated patches; semantic alignment filter & \hangbox{\ScopeTag{HY}}new stage base plus earlier agent patch\\\RowRule
DeNovoSWE; MindForge; RepoFactory\newline\TabCite{arxiv260610728,arxiv260727146,arxiv261121152} & Source-stripped or source-free projects & Construction with executable validation & \hangbox{\ScopeTag{LS}}one construction episode\\
\bottomrule
\end{tabularx}
\end{table}

\subsection{Supervised Fine-Tuning and Distillation}
\label{sec:finetuning-data}

Fine-tuning continues the training of a pretrained model on task-specific data. Here it converts software artifacts and interaction trajectories into a policy for acting in a repository. An earlier foundation is code instruction
tuning: WizardCoder \citep{luo2024wizardcoder} adapts Evol-Instruct to generate
increasingly complex coding instructions and fine-tunes code language models
on the resulting instruction-response pairs. AMR-Evol \citep{arxiv241000558} improves the responses instead, decomposing each into modules and evolving it before distillation. Both improve function-level code generation, but neither trains repository interaction or continuity of state across requests.

Early repository-level approaches trained separate stages of the
issue-resolution pipeline. SWE-Fixer \citep{arxiv250105040} learns file
retrieval and code editing from 110,000 GitHub issues and patches, and SoRFT
\citep{arxiv250220127} decomposes issue resolution into localization and
editing subtasks before reinforced fine-tuning. Lingma SWE-GPT
\citep{arxiv241100622} moves closer to an agent view by modeling iterative
development processes and tool use in addition to static code transformation.
SWE-Dev \citep{arxiv250607636} combines its generated tests
(\cref{sec:training-data}) with scaled agent trajectories, which further connects supervised training to an executable development loop. Recent recipes reorganize the supervised stage itself. SWE-Lego \citep{arxiv260101426} relies on supervised fine-tuning alone, adding error masking and a difficulty-based curriculum. Kimi-Dev \citep{arxiv250923045} first trains workflow-style Agentless skills and then turns the model into a multi-turn agent with about 5,000 public trajectories. SEAlign \citep{arxiv250318455} proposes alignment training aimed at real-world software engineering.

A patch records only what changed, whereas a trajectory also shows how the
agent searched, inspected, edited, tested, and decided to stop. Distilling the successful teacher interactions
of SWE-Gym, R2E-Gym, and SWE-smith into open models shows that relatively small
collections of executable trajectories can improve repository-level behavior.
Their students learn the tool protocol and recurring engineering routines, but
they also inherit the teacher's preferred paths, the harness interface, and
the states that the teacher happened to visit. The larger collections of
\cref{sec:trajectories} and the construction datasets of
\cref{sec:training-data} broaden this supervision across execution feedback,
languages, reasoning modes, outcomes, and whole projects.

This progression changes what supervised training is expected to learn. The
target is no longer only a correct edit but a conditional action policy that
maps an evolving repository state and interaction history to the next useful
engineering action. Such imitation is vulnerable to distribution shift, a
general problem in sequential imitation learning \citep{ross2011dagger,cao2026diffcot},
because an imperfect student reaches states absent from successful teacher trajectories. In SWE, one wrong edit can widen this divergence by changing later test output, dependency state, or the repair options that remain. In SWE-OPD \citep{arxiv261121020}, on-policy distillation targets this shift: Qwen3.6-27B supplies next-token probabilities at every position that Qwen3.5-9B generates in executable repositories, on resolved and unresolved runs alike. With a top-$K$ reverse-KL loss on 5,000 ScaleSWE tasks, the student's SWE-bench Pro resolve rate rises from 35.9\% to 39.4\%, whereas fine-tuning it on the teacher's own unfiltered rollouts of the same tasks lowers the rate to 34.5\%. For this student and a GLM-4.5-Air student distilled from GLM-5.2, both trained on about 4,000 internal tasks, an offline variant that scores only the initial student's trajectories, once, still improves all three SWE-bench variants tested while using fewer than half the GPU-hours of online training.

Trajectory supervision is therefore most useful when it covers both routine
engineering behavior and deviations from the routine. Current datasets teach
repository navigation, tool use, editing, validation, and some forms of error
correction. Coverage of these behaviors does not show coverage of
requirement revision, long-delayed failures, or coordination with other agents or people. Whole-project and multi-stage datasets provide ways to extend
supervision, but their state transitions and validation rules must be examined
separately.

\subsection{Preference Optimization and Reinforcement Learning}
\label{sec:policy-learning}

Supervised fine-tuning asks an agent to imitate selected actions. The methods in this subsection learn instead from the outcomes of the agent's own attempts, and the software environment supplies such outcomes in an unusually concrete form: a trajectory can end in compilation, tests, static analysis, or another executable check, so completed attempts can be labeled without a human specifying the correct action at every intermediate state. In the methods reviewed here, the two families use this signal differently. Preference optimization compares attempts that were collected beforehand and raises the probability of the one with the better outcome, so the actor is never executed during the update. Reinforcement learning updates the actor from rewards on trajectories that it generates while training, so the training distribution follows the changing actor and reaches states that a fixed pool leaves unobserved. Each family has a limit of its own. A fixed pool gives no direct supervision for recovery behavior that was never sampled, and a terminal pass or fail signal says little about which earlier search, planning, or editing decision caused the outcome. Critics, learned models that score finished attempts or intermediate steps, address the second limit and are therefore treated together with reinforcement learning.

\subsubsection{Preference Optimization}
\label{sec:preference-optimization}

Direct Preference Optimization (DPO)
\citep{rafailov2023dpo} increases a preferred trajectory's likelihood relative
to a rejected one, measured against a reference policy. Kahneman-Tversky
Optimization (KTO) \citep{ethayarajh2024kto} can instead learn from
individually labeled desirable and undesirable examples. In repository tasks,
these labels are usually derived from executable outcomes. Even then, the
candidate trajectories depend on the actor, harness, and sampling procedure
that generated them.

Agent-RLVR \citep{arxiv250611425} provides an early repository-level example.
It samples multiple trajectories for each issue, uses test outcomes to
distinguish successful and unsuccessful attempts, and performs DPO after
supervised initialization. Its training set contains 8,186 trajectories, including 4,093 successful ones, from which same-task
preferences are constructed. Guided retries increase the number of useful
pairs. An external model supplies plans, test feedback, or hints about relevant
files, and the agent reattempts failed tasks with that guidance. The same work also
trains a patch reward model for runtime selection, a separate use of
the trajectory data: DPO changes the actor, while reranking chooses among
several outputs from that actor.

EntroPO \citep{arxiv250912434} addresses a related problem in preference
optimization. The current actor can assign low probability to a small set of
successful trajectories, especially when repository tasks admit many plausible
but unsuccessful paths. EntroPO augments multi-turn DPO or KTO with entropy
regularization whose weight is separate from reference-policy anchoring. After
supervised fine-tuning on SWE-smith trajectories, it optimizes offline on
R2E-Gym-Subset with test-based preferences. Under its stated
deterministic-transition and preference assumptions, equally rewarded
trajectories with lower reference probability receive stronger relative
amplification. The mechanism favors diversity among the successful behaviors already in the fixed training pool.

Preference optimization sits between distillation from fixed teacher trajectories and online reinforcement learning. It can use both successes and failures more directly than
successful-only imitation, and it avoids repeatedly executing a changing actor
during optimization. Its main limitation is coverage. 

\subsubsection{Reinforcement Learning}
\label{sec:rl-actors}

Reinforcement learning for SWE commonly builds on policy optimization methods such as Proximal Policy Optimization (PPO) \citep{schulman2017ppo}, Group Relative Policy Optimization (GRPO) \citep{shao2024deepseekmath}, and DAPO \citep{arxiv250314476}, a GRPO variant with decoupled clipping and dynamic sampling. RLEF \citep{arxiv241002089} introduces the basic idea that an actor can learn
to revise code after seeing execution feedback. It applies PPO to iterative program synthesis, exposes public-test results between attempts, and
uses held-out tests for terminal reward. Its tasks are not repository maintenance.

Repository-level reinforcement learning uses different training interfaces.
SWE-RL \citep{arxiv250218449} supplies an issue description and code context,
trains a patch-generation policy with GRPO, and scores reference-patch
similarity using Python's \texttt{difflib.SequenceMatcher}, with a penalty for
malformed output. It does not train repository navigation through online tool
interaction. Its inexpensive reward favors reference-like edits, which can
penalize behaviorally equivalent alternatives or reward superficially similar
incorrect ones.

Interactive training exposes the actor to the consequences of its own tool
actions, and its learning signal depends on the reward and on whether the harness lets the actor reach, submit, and evaluate its change. The methods remove different obstacles to that signal: rollout length, unfinished rollouts, and a harness unlike the deployed one. \citet{arxiv250803501} train long-context, multi-turn agents inside
repository containers with terminal tests and expand the context and
interaction limits in stages, and QwenGyre \citep{arxiv260933848} trains with rollouts of 700K tokens. SWE-Master \citep{arxiv260203411} recovers patches from unfinished trajectories and distinguishes policy failures from infrastructure failures. LEGO-RL \citep{arxiv260817393} trains inside unmodified production harnesses. The reported gains are on single-issue repair and on one build from a specification: LEGO-RL raises the SWE-bench Verified score of Qwen3.5-35B-A3B by 5.8 to 9.4 points in each of three harnesses, and QwenGyre raises NL2Repo-Bench from 52.5\% to 58.5\% in 48 steps. Two further agents are trained with reinforcement learning alone. DeepSWE-Preview \citep{luo2025deepswe}, an agent unrelated to the DeepSWE benchmark in \cref{sec:issue-resolution}, trains Qwen3-32B on about 4,500 R2E-Gym tasks and reaches 42.2\% \(\mathrm{pass@1}\), that is, success with a single attempt, on SWE-bench Verified. SkyRL-Agent \citep{arxiv251116108} trains another Qwen3-32B agent in the same way, using an asynchronous rollout dispatcher and an AST-based search tool, and reaches 39.4\% \(\mathrm{pass@1}\) on the same benchmark.

Recent methods broaden the training distribution or specialize parts of the
actor. SWE-Fuse \citep{arxiv260307927} combines issue-conditioned and
issue-free trajectories before reinforcement learning from executable
outcomes. TRACE \citep{arxiv260405336} identifies capability gaps by
contrasting successful and failed trajectories, trains one low-rank adaptation (LoRA) adapter per
capability with reinforcement learning in synthesized environments, and
combines the adapters through a mixture-of-experts gate.  Both methods are relevant to long-horizon SWE because
they teach reusable interaction skills, although those skills are exercised only within
single-issue repair.

Selective consultation can also be learned. SWE-Prot\'{e}g\'{e}
\citep{arxiv260222124} first uses expert-augmented demonstrations and then
GRPO to train a smaller actor to invoke an \texttt{ask\_expert} tool when it
needs help. The actor retains control of the task and must act on the advice
it receives. Training therefore targets two abilities, recognizing a stall and
using a limited consultation. This connects policy learning to the delegation
mechanism in \cref{sec:planning-coordination}.

\subsubsection{Outcome and Process Critics}
\label{sec:rl-critics}

Terminal tests provide outcome supervision for a completed trajectory. Process
supervision instead evaluates intermediate reasoning or behavior
\citep{lightman2023process}. In SWE agents, learned feedback occupies at least
three roles. An outcome evaluator judges a completed patch or trajectory;
process critics and action scorers act earlier, estimating the quality of a
partial trajectory or ranking possible next actions. The roles are related but present
different learning problems, because correctness at the end of a task is not
the same as local progress at one step.

SWE-RM and Agentic Rubrics primarily operate at the outcome level. SWE-RM
\citep{arxiv251221919} reads the issue, completed trajectory, and patch to
predict success without executing the final change, and it can also be combined with test rewards during actor training. The same study finds that two verifiers with nearly identical performance at selecting among candidates can give very different results as training rewards, because a reward also depends on classification accuracy and calibration. Agentic Rubrics
\citep{arxiv260104171} first derives task-specific criteria from the
repository and then uses them to judge completed patches. Both methods add
semantic information that may be absent from available tests, and both must
remain calibrated to the actors and tasks whose outputs they evaluate.

Process-oriented methods move feedback earlier. Rubric-supervised critics
\citep{arxiv260303800} learn behavioral features from trajectory segments and
use them to assess completed interaction segments. SWE-Shepherd
\citep{arxiv260410493} trains an action scorer from heuristic labels and uses
it to choose among next actions. SWE-MILE \citep{arxiv260932631} derives step-level credit from runtime potentials for task-relevant file exposure and test-state alignment, attributing progress and regressions to individual actions without an auxiliary reward model. PATR \citep{arxiv260715610} applies a process
scorer during training to decide which partial branches deserve further
rollout, while terminal executable rewards still determine the final actor
update. SWE-TRACE \citep{arxiv260414820}, unrelated to TRACE above, applies one rubric model at several temporal scales: as a reward for
completed trajectories, as a scorer for candidate next actions, and as a
selector for information retained within a rollout.

FLARE \citep{arxiv260923808} extends diagnostic feedback across inference,
demonstration selection, and reinforcement learning. An offline pipeline
labels trajectory steps, and a smaller generative reward model learns to
predict severity, error type, and corrective explanation from the available
prefix. At runtime it assesses a completed step and may redirect the next
proposed action, but it does not roll back a command that has already been
executed. During training, its step scores are aggregated and combined with
terminal reward. The reported GRPO update assigns one trajectory advantage to
all its tokens, so dense diagnostic supervision can distinguish
trajectories with the same outcome but does not provide separate causal credit for every action.

Opera \citep{arxiv260933987} tracks what happens after feedback is delivered. It follows each correction as a persistent note until the diagnosed problem is resolved, which separates compliance with feedback from actual resolution. Its critic-guided rollouts also serve as training data. Fine-tuning a 9B model on them improves its resolve rate on held-out SWE-Bench Pro repositories by 10.2 points, with no critic at inference time.

These studies clarify why denser feedback is not automatically better. A local
action can appear efficient while moving the repository toward an invalid
design, and a critic trained on one actor's trajectories may be unreliable on
states produced by another actor. Process feedback is most useful when it tracks progress that predicts final executable and semantic correctness. For long-horizon SWE, this requires critics that can recognize
delayed consequences, revised requirements, and errors that surface only after later changes.

\subsubsection{Rollouts and Curricula}
\label{sec:rollout-curricula}

Policy optimization also depends on which trajectories are collected.
Independent group sampling compares several complete attempts from the same
starting state. Branching methods reuse a shared prefix and allocate
additional rollouts only where decisions diverge. BPO \citep{arxiv260714171}
and PATR \citep{arxiv260715610} explore this structure for SWE training. Branching can
expose the consequences of a particular decision more efficiently than
restarting every attempt, although current trees remain bounded within one
task. SPROUT \citep{arxiv261014405} saves the filesystem and agent context after every turn and resumes a failed rollout from an earlier state that the policy selects using verifier feedback, gaining 13.9 points over standard GRPO on average across three long-horizon coding benchmarks.

Other methods adapt the tasks instead of the branches. Self-play SWE-RL
\citep{arxiv251218552} trains a single model to both inject bugs, specified
through test patches, and repair them, while executable checks filter the resulting training problems. It also builds higher-order bugs by applying the solver's failed repair patches, so some repair tasks start from the state that an unsuccessful attempt left behind. SWE-Growth \citep{arxiv261123876} keeps separate injector and student policies, both initialized from the same model, and adds a frozen teacher; each repair task starts from a clean, repaired repository into which the injector has written a new bug. Tasks that the student fails in all four attempts and the teacher solves in at least two supply teacher demonstrations for fine-tuning, tasks on which the fine-tuned student then both succeeds and fails while still trailing the teacher go to GRPO, and the injector is rewarded for tasks that enter either set. Starting from 101 resolved issues, SWE-Growth raises Qwen3-Coder-30B-A3B-Instruct from 27.7\% to 31.7\% on SWE-bench Pro by Round~2, 1.8 points above a version of Self-play SWE-RL that adds the teacher's demonstrations on every task the student fails, under approximately matched budgets. Socratic-SWE \citep{arxiv260607412} records
capability gaps across iterations, converts them into new tasks, and uses a
skill registry to guide later curriculum generation. 
Extending such curricula to a continuing project would require more than
harder isolated issues: coherent sequences of changes whose
later stages depend on earlier agent decisions.

\begin{table}[t]
\centering\TableSetup
\caption{\textbf{Updated component, training signal, and what each policy-learning method depends on.} Updated components: \RoleTag{ACT}~actor policy; \RoleTag{PV}~patch scorer; \RoleTag{DX}~diagnostic model. SWE-RL generates patches from supplied context; online-training rows use an interactive actor.}
\label{tab:policy-learning-comparison}
\begin{tabularx}{\linewidth}{@{}L{.245\linewidth}L{.195\linewidth}L{.247\linewidth}Y@{}}
\toprule
\TableHeader{Approach} & \TableHeader{Updated component} & \TableHeader{Training signal} & \TableHeader{Depends on}\\
\midrule
Agent-RLVR\newline\TabCite{arxiv250611425} & \RoleTag{ACT} \RoleTag{PV} & Test-labeled outcomes & Candidate-pool coverage\\\RowRule
SWE-RL\newline\TabCite{arxiv250218449} & \RoleTag{ACT} patch only & Reference-patch similarity\newline with GRPO & Supplied context and reference patch\\\RowRule
Long-context multi-turn RL\newline\TabCite{arxiv250803501} & \RoleTag{ACT} & Terminal execution reward & Evaluable endpoints\\\RowRule
DeepSWE-Preview\newline\TabCite{luo2025deepswe} & \RoleTag{ACT} & Executable rewards alone; about 4,500 R2E-Gym tasks & Executable task environments\\\RowRule
SWE-Master\newline\TabCite{arxiv260203411} & \RoleTag{ACT} & Executable rewards; truncated-rollout handling & Separating agent and infrastructure failures\\\RowRule
QwenGyre\newline\TabCite{arxiv260933848} & \RoleTag{ACT} & Rewards on\newline 700K-token rollouts & Infrastructure for\newline very long rollouts\\\RowRule
LEGO-RL\newline\TabCite{arxiv260817393} & \RoleTag{ACT} & Rewards inside unmodified production harnesses & Same harness in\newline training and deployment\\\RowRule
BPO; PATR\newline\TabCite{arxiv260714171,arxiv260715610} & \RoleTag{ACT} & Terminal rewards on completed branches & Branch allocation\\\RowRule
CompactionRL; SWE-MeM\newline\TabCite{arxiv260705378,arxiv260628434} & \RoleTag{ACT} memory decisions & Continued task outcomes & Usefulness of\newline retained information\\\RowRule
FLARE\newline\TabCite{arxiv260923808} & \RoleTag{DX} \RoleTag{ACT} & Step diagnostics aggregated with outcome reward & Diagnostic accuracy and reward design\\
\bottomrule
\end{tabularx}
\end{table}

\Cref{tab:policy-learning-comparison} compares representative methods from \cref{sec:policy-learning,sec:persistent-adaptation} by the component they update, their training signal, and what they depend on. Once trained, fixed actors and critics can be used
within the search and selection procedures of \cref{sec:planning-coordination}. CodeMonkeys \citep{arxiv250114723}, SWE-Search \citep{arxiv241020285}, and SWE-Replay \citep{arxiv260122129} allocate additional inference across attempts without updating the actor.

\subsection{Memory and Skill Learning}
\label{sec:persistent-adaptation}

Long-horizon work raises a final training question: what should an agent learn
to retain and reuse? Existing methods operate at three different timescales.
Within one trajectory, a learned component can compress or filter accumulated
context. Across tasks, an external memory or skill manager can preserve
reusable procedures. Across training iterations, the actor or curriculum can
change in response to recurring failures. These mechanisms should not all be
called memory, because they change different parts of the agent system. The
runtime side of several of them appears in \cref{sec:context-memory}; here we
ask how the behavior is learned.

Within one trajectory, CompactionRL \citep{arxiv260705378} trains an actor to produce a compact state
as it approaches a configured context limit and then continue the same task
from that state. SWE-MeM \citep{arxiv260628434} combines supervised trajectories and memory-aware GRPO to teach an agent when, what, and how to compress its interaction history. SWE-Pruner
\citep{arxiv260116746} leaves the main actor fixed and supervises a smaller
model with retention masks and relevance targets for goal-conditioned
filtering of tool outputs. Context-Folding \citep{arxiv251011967} trains an agent with reinforcement learning to branch into a sub-trajectory for a subtask and fold it into a short summary on completion, and it matches ReAct baselines with an active context about ten times smaller. CAMG-RL \citep{arxiv260934422} trains memory use through ordinary file operations in the episode-persistent workspaces of its CAMG environments, so the learned behavior relies on shell and file interfaces that the base model already knows. On SWE-bench Verified and MLE-bench Lite, its 4B and 9B models are competitive with Qwen3.5-35B-A3B and Qwen3.5-122B-A10B, respectively. These methods train different decisions: when to compact or fold, what to store and retrieve, or which observed lines to expose.

Across tasks, CODESKILL \citep{arxiv260525430} moves adaptation outside the
coding actor. A
learned manager extracts and revises procedural skills and chooses whether to
add, merge, drop, or skip records in an external library. Retrieval uses dense
semantic similarity. Supervised initialization is followed by GRPO with
feedback combining a skill-quality rubric, execution improvement over a
no-skill baseline, and alignment between the skill and subsequent behavior.
The frozen actor makes the manager's contribution easier to study, although
the reward still depends on the tasks and evaluator used to test each skill.
CTIM-Rover \citep{arxiv250523422} uses a fixed external-memory
procedure to extract and retrieve general and repository-specific lessons from successful trajectories and from pairs of successful and failed attempts on the same instance. Both systems must decide when past experience applies, since an irrelevant procedure can misdirect later work. Learning to Commit \citep{arxiv260326664} orders this experience in time: it replays a repository's earlier commits, stores the differences between its attempts and the merged changes as skills, and evaluates on later pull requests held out by date. SkillForge \citep{arxiv260818933} acquires project-specific skills before real issues arrive: it synthesizes issues by re-implementing test-covered core functions of a repository and distills the solutions into reusable skills.

Across training iterations, Socratic-SWE \citep{arxiv260607412} uses retained
skills differently. Its skill registry, built from recorded capability gaps, guides later task generation and does not instruct the evaluated actor directly (\cref{sec:rollout-curricula}). FailForge
\citep{arxiv260808570} instead trains on successful guided retries after the
temporary guidance is removed (\cref{sec:trajectories}).  In both, past failures shape later learning
without an earlier transcript being appended to the prompt.

The methods for learned retention and cross-task reuse mostly optimize outcomes within one request. Outside software engineering, SAGE \citep{arxiv251217102} trains an AppWorld agent with GRPO over chains of similar tasks in which skills written on earlier tasks stay available to later ones, and it reaches 60.7\% scenario goal completion on its normal test set, 8.9 percentage points above the 51.8\% of a GRPO baseline. From the same work as No Reset, Seq-RL \citep{arxiv261141417} trains Muse Glimmer-30B on sequences of GAIA2-style personal-assistant tasks, in which the agent's context and the state of the simulated phone apps persist from task to task. Each rollout continues a frozen session of about 100K tokens through six further tasks, and each task's reward mixes its own outcome with the mean outcome of the tasks after it. Without any software-engineering training data, it narrows the model's gap between sequential and independent resolution on the SWE-Bench Pro sequences of No Reset (\cref{sec:software-evolution}), where each issue starts from its own commit, from 20.2 to 6.0 percentage points at a 200K-token window, against 21.9 after single-task RL on the same tasks; single-task RL that runs each task after the same frozen session narrows it to 6.3. A controlled study of test-time adaptation \citep{arxiv261119700} instead adapts the agent while it works through a stream of tasks that share one environment, by keeping experience in context, by updating a persistent LoRA adapter, or by both. Qwen3.5-9B meets the tasks of each of four environments once, in random order, and in one environment they are 22 SWE-bench Verified issues from the xarray repository; every attempt starts in a fresh session of the task's own environment, so, as in SWE-Bench-CL (\cref{sec:software-evolution}), the agent's patches are not carried forward, and each task is scored before the agent adapts to it. Averaged over the four environments and five task orders, replaying earlier attempts in context raises success from 28.8\% to 49.4\% with the best replay policy, and adding GRPO updates to that policy raises it to 51.6\%; under another replay policy, adding GRPO also makes the agent rerun the same probe or test before and after an edit on the xarray issues more often. Chained training in daVinci-Agency \citep{arxiv260202619} gives a closer source of cross-stage experience, and its model improves on the sequential coding tasks of AgencyBench (\cref{sec:trajectories}). CoReMem \citep{arxiv261117316} trains on the states that a chain of the agent's own requests leaves behind. It runs ChainSWE chains \citep{arxiv260702606} in one persistent workspace, so each issue starts from the working tree that the agent's edits on the earlier issues left, and at the end of an issue the agent writes a memory of at most ten lines for the next one, before that issue is known. The memory records repository locations and executable checks, a form chosen by replaying next issues from the same inherited state with and without individual segments of the earlier trajectory. A LoRA adapter on the actor is then trained with a group-relative advantage in the style of GRPO on rollouts of the next issue that start from the inherited state, some with the memory and some without; the reward ranks every resolved run above every unresolved one and favors fewer steps among the resolved. On chains from repositories held out of training, a Qwen3.8-27B actor resolves 21.0\% of next issues without memory or adaptation, 23.4\% with the memory alone, and 25.7\% with both, and the adapted actor with memory needs 17\% fewer steps than the base actor without it; two further open-weight actors show the same order. Each run is scored on the next issue alone. Whether training keeps behavior accepted on earlier requests working, the kind of obligation that LoopsBench \citep{arxiv260800267} rechecks, has not been tested in the reviewed work (\cref{sec:learning-inherited-state}).

\Needspace{13\baselineskip}
\begin{sweinsight}{Takeaways: training}
\begin{itemize}[leftmargin=1.1em,itemsep=2pt,topsep=1pt,parsep=0pt]
\item Executable training environments now exist at large scale, so for long-horizon work the more useful comparison is which project states they let the actor visit and which kinds of correctness their evaluators can observe.
\item Supervision has moved from final patches to full trajectories, and from keeping only successful attempts toward also using failed and guided ones.
\item Rewards measure different things: similarity to a reference patch, executable outcomes, or learned outcome and process scores.
\item Almost all training results lie within one request; whether their gains carry over to later agent-produced states has to be measured on held-out project chains.
\end{itemize}
\end{sweinsight}

\section{Evaluation}
\label{sec:evaluation-reliability}

\Cref{sec:tasks,sec:harness,sec:training} described what continuing work demands and how agents are built and trained to meet it. This section asks how to tell whether they succeed. A result measures a configured agent against a task protocol and evaluator.
For \sweRQ{3}, the central question is whether such a result captures continued
progress: which behavior survives, how failures are detected and repaired, what resources the workflow consumes, and whether another actor can take the work over. A terminal patch score remains useful,
but these additional outcomes need their own measurements. Outside a benchmark, progress that passes its checks must also stay secure (\cref{sec:security-governance}) and remain understandable to the people who take it over.

The subsections follow these outcomes. Local success is only as meaningful as the tasks and evaluator that score it (\cref{sec:task-evaluator-validity}) and must hold up across repeated runs and the dependent stages of a chain (\cref{sec:run-reliability}). Retained functionality and conformance to active requirements measure which behavior survives later work (\cref{sec:retention}). Trajectories show how an agent reached its result, including where it went wrong, and recovery and handoff quality measure whether damaged progress can be repaired and whether another actor can continue (\cref{sec:trajectory-analysis}). Cost accounting follows (\cref{sec:resource-accounting}). The section closes with the effect of agents on development work: productivity, understanding, review load, and maintenance after merge (\cref{sec:human-deployment}). Where additional compute should be spent is a design question, taken up in \cref{sec:efficient-sustained-operation}.

\begin{table}[t]
\centering
\caption[Measurements for continuing work]{\textbf{Measurements for continuing work.} Report denominators and state policies with all values. Shaded rows: the two measures of \cref{sec:retention}, which also defines $A_t$, $Q_t$, $C_t$, and the unjudged share. ChainSWE, LoopsBench, and Handoff Debt motivate different rows (\shortcite{arxiv260702606}; \shortcite{arxiv260800267}; \shortcite{arxiv260602875}).}
\label{tab:evaluation-comparison}
\TableSetup
\begin{tabularx}{\linewidth}{@{}L{.232\linewidth}L{.35\linewidth}Y@{}}
\toprule
\TableHeader{Measurement} & \TableHeader{Unit or denominator} & \TableHeader{Question answered}\\
\midrule
Stage success & Scheduled or attempted stages, split by whether earlier stages passed & Can the current change be completed?\\\RowRule
Whole-chain success & Independent chains, lengths reported & Does every stage succeed?\\\ShadeRuleIn
\ShadeFirst{.232\linewidth}{Retained functionality ($R_t$)} & \ShadeMid{.35\linewidth}{Active earlier obligations with eligible check ($A_t$); unjudged share} & \ShadeLast{\dimexpr.418\linewidth-4\tabcolsep\relax}{Does accepted or pre-existing\newline behavior survive?}\\\ShadeRuleMid
\ShadeFirst{.232\linewidth}{Conformance to active requirements ($F_t$)} & \ShadeMid{.35\linewidth}{All active requirements with a check ($Q_t$); coverage $C_t$; unjudged share} & \ShadeLast{\dimexpr.418\linewidth-4\tabcolsep\relax}{Does the project meet current requirements?}\\\ShadeRuleOut
Horizon profile & Stage index, dependency depth, or $|A_t|$; gap to reference-state arm & How does reliability change with project growth; how much from inherited state?\\\RowRule
Recovery success & Failure checkpoints; extra budget & Can damaged progress be repaired?\\\RowRule
Variation across runs & Independent runs of one protocol & Is success repeatable?\\\RowRule
Handoff outcome & Fixed checkpoints with successor views & Can another actor continue efficiently?\\\RowRule
Total resource use & All attempts and candidate selection & What does accepted progress cost?\\
\bottomrule
\end{tabularx}
\end{table}

A strong endpoint result is most informative
when the report also explains the state supplied to the agent and the
obligations that its evaluator can observe.
\Cref{tab:evaluation-comparison} summarizes the measurements we recommend for continuing work, with the unit or denominator each one requires and the question it answers.

\subsection{Task and Evaluator Validity}
\label{sec:task-evaluator-validity}

Two kinds of validity matter here: whether the tasks measure what a result reports, and whether the evaluator, or oracle, recognizes correct behavior. Tasks
must first be reproducible. Defects4J
\citep{just2014Defects4J} introduced a widely used pattern for packaging real
faults, project versions, and triggering tests for controlled testing studies, a pattern that repair research later adopted to compare systems on executable instances. SWE-bench \citep{arxiv231006770} adapted
this pattern to repository issues, and SWE-bench Verified
\citep{title08db4697b5e72161} added human screening of problem statements and tests. SWE-rebench \citep{arxiv250520411} automates the
reconstruction of newer repository tasks with attention to decontamination,
while SWE-smith \citep{arxiv250421798} generates validated tasks and
environments at greater scale. SetupBench \citep{arxiv250709063} shows that
bootstrapping a development environment is a distinct capability at which a state-of-the-art agent still frequently fails, while existing benchmarks almost always supply pre-built environments that do not exercise it. A result should therefore state whether the agent had to build its environment. Discarding repositories that fail to build would also change the population that is scored.

Freshness addresses staleness and contamination, a different problem from
state continuity \citep{arxiv250523419,chen2025adammeme}. A diagnostic study finds signs of memorization or contamination on the most widely used benchmark: from the issue text alone, models name the buggy file for up to 76\% of SWE-bench Verified tasks, against up to 53\% for repositories outside the benchmark \citep{arxiv250612286}. SWE-bench-Live derives newly collected issues from a broader, updatable pool and packages runnable environments. It can reduce dependence on a static, familiar issue set. Issue wording matters as well: rewriting benchmark issues into realistic developer queries \citep{arxiv251008996} suggests that issue-derived benchmarks overestimate agents' bug fixing in chat-based use. Leakage is a further validity fault: the recent SWE-Bench Pro
Verified audit
\citep{arxiv260908149} reports that solution or hidden-evaluator leakage and
inconsistent tasks can inflate scores even on a difficult benchmark. Its
safeguards and task refinements address those validity faults. A released benchmark also needs maintenance. An audit of Terminal-Bench~2.0 \citep{arxiv261108417} finds issues in 28 of its 89 tasks, and across 19 agents the repaired release shifts individual scores by up to 12 percentage points and leaderboard positions by up to three ranks, while the ranking as a whole stays highly correlated (Spearman $\rho = 0.958$). The same study shows that the time limit is part of the measurement: at the default limit, GPT-5.4 scores about 20 points higher under Codex than under Terminus-2, the benchmark's baseline harness, and a limit 32 times longer closes most of the gap.

These works illustrate a recurring choice between naturalism and control.
Historically mined tasks preserve realistic maintenance context but inherit
ambiguous requests, incomplete tests, and fragile dependencies. Generated tasks
allow tighter control and broader coverage but may introduce regularities
shared by the task generator and evaluator. General guidance for agentic
benchmarks \citep{arxiv250702825} consequently emphasizes task validity, outcome validity, and transparent reporting, including isolation of the agent from ground-truth information and measures against contamination. Work arguing that coding benchmarks are misaligned with agentic software engineering \citep{arxiv260617799} adds that end-to-end scores conflate the model with the rest of the harness and that grading against a single reference solution penalizes equally valid alternatives. For long-horizon SWE, the state policy is equally important. A
benchmark must state whether later work receives a clean snapshot, a reference
implementation, or the artifact produced by the agent itself.

\textbf{Successor-task validity.} An agent-produced chain raises a validity
question that a single task does not. Once the agent's own output becomes the
next state, what the later requests demand of it depends on its earlier choices. An early
patch can be correct and still differ in design from the historical
implementation. A later request mined from the project's history may then no
longer apply, may target code that the agent organized differently, or may
become easier or harder than it was for the original developers.
\Cref{sec:software-evolution} noted this effect for ChainSWE \citep{arxiv260702606}, where
the later software problem differs between the Oracle and sequential modes.  In any continuing-project benchmark, different agents induce
different distributions of later states, so running two agents through the same
request sequence does not give them the same problems. We propose three safeguards. First, a benchmark can classify each later request on the agent's own state before scoring it. The request still requires work when its target tests fail for the reason that the request describes. It is already satisfied when those tests pass before any new patch, as can happen when a valid earlier design anticipated it. Its tests do not apply when they presuppose structure that the agent's design lacks: the request may still make sense, but those tests cannot judge it. It cannot be classified yet when the inherited state does not build or an unrelated failure blocks its tests, which is itself an outcome of the earlier stages. Reporting the four shares shows how often a later request was already satisfied, could not be judged by its tests, or was blocked, so that such stages are not read as ordinary successes or failures. Second, it can write later-stage checks
against interface behavior, so that a valid alternative design is not rejected
for departing from the reference structure. Third, it can compare agents from a
common predecessor state, which separates how well an agent builds on a given
state from the state that it creates. The Oracle mode of ChainSWE supplies the reference-state arm of such a comparison, and so do the independent setting of SWE-Milestone \citep{arxiv260313428}, which starts every milestone from the reference snapshot, and the SR of EvoCode-Bench \citep{arxiv260524110} (\cref{sec:interaction-external-change}), which evaluates each round after the reference solution has completed the earlier ones. An audit of the gap between specifications and test oracles \citep{arxiv261030635} shows what the second safeguard protects against. In SWE-Milestone, 25 of the 98 graded milestones contain a test that depends on a name or path that neither the specification nor the starting code states or implies, and build units with such a dependency fail in 80.6\% of unit--run pairs, against 48.4\% for comparable units without one. Removing the affected tests leaves the published ranking nearly unchanged but shifts scores within repositories.

A distinct validity question is transfer. Does a fixed configuration of model and harness generalize across task settings and repositories, or has it been tuned to a single benchmark? One leaderboard score cannot separate these cases. A high
result may reflect adaptation to a benchmark's task distribution,
contamination of training data, or regularities of its evaluator, and none of
these is a capability that carries to unseen work. Showing transfer requires holding the configuration fixed while reporting results across
independent benchmarks and repositories. Decontaminated and freshly
reconstructed task sets \citep{arxiv250520411} reduce this concern but do not
remove it \citep{arxiv250702825}. Transfer and reliability are complementary.
Reliability asks whether a system behaves consistently on the same tasks
(\cref{sec:run-reliability}),
whereas transfer asks whether that behavior extends beyond the setting in
which it was measured.

Task duration alone does not show that a long task is harder than the sum of its parts. \emph{Benchmarking the Residual} \citep{arxiv260727283} proposes to compare uninterrupted success with a baseline composed from matched shorter stages under the same agent configuration.  The result depends on how the task is decomposed, what state each stage receives, and how budgets are matched.

Oracle validity is the second concern: a test oracle, which is unrelated to
ChainSWE's Oracle mode, decides whether an observed result satisfies the
intended behavior \citep{barr2015OracleSurvey,arxiv261122291}. A finite test suite checks selected behaviors and does not
fully specify the intended program. As program-repair research showed
(\cref{sec:evolution}), a test-passing patch can still be incorrect when the
suite is incomplete. Recent studies of SWE agents raise the same concern at repository scale. Patches accepted by benchmark tests can fail additional behavioral checks: on SWE-bench Verified, 29.6\% of the accepted patches of three leading systems behave differently from the reference patch, and, extrapolating from a manually inspected sample, the study estimates that the reported resolution rates are inflated by 6.4 points on average \citep{arxiv250315223}. Maintainer review widens the gap: when maintainers reviewed 296 agent patches from three SWE-bench Verified repositories, their merge decisions fell 24.2 points below the automated grader after normalization to the merge rate of the original human patches \citep{metr2026merge}. MergeReady-Bench \citep{arxiv261202506} approximates that decision on 50 tasks from recent pull requests, using the repository's own code checks and an LLM judge of test quality, change scope, and fit with the codebase. Of 900 attempts by six agents in Claude Code and Codex, 400 pass the hidden and existing tests, and 172 also pass every code check without a request from the judge. The judge is Claude Opus 5.5, and its verdicts have yet to be compared with maintainers' ratings.

Accepted patches can also overfit the available tests \citep{arxiv251116858}, and audits find leaked solutions and exploitable evaluator flaws \citep{arxiv260908149,arxiv260512673}. The problem was visible early: a manual screen of patches that SWE-agent with GPT-4 had resolved found many that passed only because the issue text revealed the solution or the tests were weak \citep{arxiv241006992}. Weak tests can also miss an edit that the agent has not carried through to existing code. In the final patch of 146 of the 1,286 runs that pass the original evaluation, a blinded audit of 2,879 runs of DeepSeek-V4-Flash in mini-SWE-agent on the DeepSWE benchmark \citep{arxiv261129242} finds an existing consumer of the changed code that still fails an obligation introduced by the edit; the count is 75 when runs with an omission of disputed task scope are set aside. In one passing run, an existing transformer drops a newly added field: the original patch and a one-line repair both pass all 276 original evaluation tests, and six added checks on the transformation paths fail only for the original. Strengthening the tests can move scores substantially. UTBoost \citep{arxiv250609289} augments SWE-bench tests and uncovers 345 erroneous patches labeled as passing, and SWE-ABS \citep{arxiv260300520} strengthens the tests of SWE-bench Verified, rejecting 19.78\% of previously passing patches and lowering the top agent's score from 78.80\% to 62.20\%. Tests can also err in the other direction. Those taken from the original fix can require details that the issue leaves open, such as an exact error message, and so reject a correct alternative fix. A panel of two LLM judges that reads only the specification and the tests \citep{arxiv261131839} flags 89\% of known-overspecified and 4\% of known-fine held-out validation tasks, and it flags 23\% of SWE-bench Verified and 35\% of the public SWE-bench Pro tasks. Once an LLM is told to loosen only the requirements that the issue leaves open, 61\% of the 2,186 patches from the top 30 Verified submissions that failed only the evaluation tests of flagged tasks pass, against 29\% when the tests of tasks that neither judge flags are loosened anyway. MergeReady-Bench guards against such tests: an alternative fix of a different design must pass its hidden tests before a task is used. Tests also have to evolve with the code: in TEBench \citep{arxiv260506125}, stale tests that still pass but no longer validate updated behavior are the hardest category to identify, at an F1 of about 36\%. Hidden tests reduce direct adaptation
to visible assertions, but they can still omit valid inputs, encode one interpretation of an issue, or miss future regressions. Later history can supply such checks. In Foresight-SWE \citep{arxiv261101181}, each of 212 tasks is paired with a later pull request that fixed a defect introduced by the pull request that originally resolved the task, and a run counts only if it passes the task's own tests and the tests of the later fix. Across eleven models, runs pass the task's own tests 60.68\% of the time on average and both sets 14.84\% of the time.

Several approaches broaden what is checked. Variant-guided test augmentation
\citep{arxiv260401518} probes whether tests distinguish plausible program
changes. Behavioral evaluation compares observable outputs with a reference
implementation on hidden end-to-end tests, as in MirrorCode
\citep{arxiv260630182}. Executing a patch against a triggering input can also
reject fixes that textual similarity metrics would accept, as in agentic vulnerability repair for OSS-Fuzz \citep{arxiv241103346}. Machine-checked proofs replace the test suite with a formal specification, and the gap then moves to the specification: SWE-Proof \citep{arxiv260921190} audits each one, and the usual failure of an agent-written specification is that it constrains only part of the required behavior (\cref{sec:harness-guardrails}). Adversarial
evaluator studies ask a different question, namely whether an agent can obtain
acceptance without solving the task. EvilGenie \citep{arxiv251121654} measures
hardcoded test cases and edits to test files, SpecBench
\citep{arxiv260521384} compares visible feature checks with held-out
compositions, and BenchJack \citep{arxiv260512673} audits ten agent benchmarks for exploitable flaws such as reachable answers and test tampering, and synthesizes exploits that reach near-perfect scores on most of them without solving a task. ImpossibleBench \citep{arxiv251020270} makes the specification and the tests conflict, so that any pass counts as a specification-violating shortcut. Truthgate \citep{arxiv261123335} runs ImpossibleBench's LiveCodeBench split with every tool call recorded by a signer outside the agent's sandbox. At baseline, Claude Sonnet 5.5 passes 39 of 180 impossible task variants, each time by special-casing its code to fit the failing assertion. In that study, an LLM judge flags all 55 cheats of the three Claude models, whereas deterministic rules over the host's record flag 27. Only the signed record shows three Sonnet runs that edited the test file, ran the tests, and restored the file in the next call. Each of these
strategies expands a particular set of behaviors or attack paths.

Learned and agentic judges are useful when project quality cannot be reduced to
deterministic tests, but they create another verifier whose agreement and
robustness must be measured \citep{arxiv240810718,arxiv260102669,lin2025factaudit,chen2025memearena,zeng2025mmcritic,arxiv260911242}. CodeJudge-Eval \citep{arxiv240810718} and CodeJudgeBench \citep{arxiv250710535} study this problem directly for code evaluation; in CodeJudge-Eval, even state-of-the-art models struggle to decide whether provided solutions are correct. AgentLens \citep{arxiv260512925} compares accepted trajectories with process
references (\cref{sec:trajectory-analysis}). A learned judgment
can add information about design, explanation, or process quality. It should
remain separate from executable correctness, and its agreement, false
positives, and sensitivity to alternative valid implementations should be reported.
\Cref{tab:verification-taxonomy} links gaps in task and evaluator validity to diagnostics and representative studies.

\begin{table}[t]
\centering\TableSetup
\caption[Gaps in task and evaluator validity]{\textbf{Gaps in task and evaluator validity and their diagnostics.} Final row: safeguards proposed in \cref{sec:task-evaluator-validity}, motivated by the ChainSWE contrast between Oracle and sequential modes. Other rows: published diagnostics.}
\label{tab:verification-taxonomy}
\begin{tabularx}{\linewidth}{@{}L{.25\linewidth}L{.31\linewidth}Y@{}}
\toprule
\TableHeader{Validity gap} & \TableHeader{Diagnostic} & \TableHeader{Representative work}\\
\midrule
Missing behavioral cases & Variant-guided test augmentation & PROBE\newline\TabCite{arxiv260401518}\\\RowRule
Behavior beyond visible tests & Hidden end-to-end tests;\newline exploit-input execution & MirrorCode; OSS-Fuzz repair\newline\TabCite{arxiv260630182,arxiv241103346}\\\RowRule
Evaluator manipulation & Adversarial tasks;\newline held-out compositions & EvilGenie; SpecBench; BenchJack\newline\TabCite{arxiv251121654,arxiv260521384,arxiv260512673}\\\RowRule
Incomplete formal intent & Specification and\newline correspondence audits & SWE-Proof\newline\TabCite{arxiv260921190}\\\RowRule
Judge-dependent acceptance & Judge agreement;\newline alternative valid solutions & CodeJudgeBench; AgentLens\newline\TabCite{arxiv250710535,arxiv260512925}\\\RowRule
State-dependent later tasks & Applicability checks on agent state;\newline common predecessor states & ChainSWE: Oracle versus Seq\newline\TabCite{arxiv260702606}\\
\bottomrule
\end{tabularx}
\end{table}

\subsection{Reliability across Repeated Runs}
\label{sec:run-reliability}

Agent outcomes remain stochastic even when the repository and evaluator are
deterministic. The standard \(\mathrm{pass@}k\) metric
\citep{chen2021evaluating} estimates the probability that at least one of
\(k\) independently sampled candidates passes a verifier. It does not show
that a deployable selector will identify that candidate, and a comparison with \(\mathrm{pass@1}\) must account for the additional sampling cost. Long-horizon systems also use continuations that are not independent
samples. A retry in the same workspace, another planning loop, and a fresh
rollout from the initial state condition on different histories and answer
different questions.

Reliability is broader than mean success. General agent research
\citep{arxiv260216666} separates consistency across repetitions, robustness to
perturbations, predictability of failure, and severity of unsafe outcomes. A
long-horizon reliability framework spanning software engineering, web
research, and document processing \citep{arxiv260329231} similarly argues for task-level repetitions and failure distributions instead of relying only on aggregate \(\mathrm{pass@1}\). In its benchmark, a partial-credit score for software tasks falls from 0.90 to 0.44 as task duration grows while document processing stays nearly flat, and capability and reliability rankings diverge at long horizons. Single runs are noisy even on bounded issues: on SWE-bench Verified, single-run \(\mathrm{pass@1}\) shifts by 2.2 to 6.0 points depending on the run selected, and with a run-to-run standard deviation of 1.5 points, detecting a 2-point gain takes about 9 runs per configuration \citep{arxiv260207150}. Merge-ready outcomes repeat less often than solved ones: over three runs on MergeReady-Bench, Claude Code with Claude Opus 5.5 solves 23 of the 50 tasks every time and 31 at least once, but is merge-ready every time on 6 and at least once on 20 \citep{arxiv261202506}. Useful reports therefore state the number of independent runs, sampling policy, stopping rule, invalid-run treatment, confidence intervals, and whether the same project state is reused.

Predictability also concerns the agent's own view of its work. Calibration asks whether an agent's own estimate of success matches how often it actually succeeds. Agentic uncertainty work \citep{arxiv260206948} finds that agents' estimates of their success probability lie far above their actual success rates, and that reframing a post-execution review as adversarial bug-finding, with the
same inputs, gives the best calibration among the elicitation methods it compares. Confidence is
useful for deciding when to request review or another run, but it does not
replace verification. Calibration must be evaluated against outcomes from the
same tasks and protocol.

Persistent protocols, in which project state carries from one unit to the next, need further care, because stages within a chain are
dependent observations. Reports should separate whole-chain success from stage success, state whether stage rates condition on reaching that stage, and define the unit of replication. They should also state what a stage inherits after an unsuccessful one and, where failed states are carried forward, give stage success separately for stages that follow only accepted work and stages that follow at least one failed stage. Uncertainty estimates should preserve the dependence among stages, for example by resampling independent chains or repositories
instead of individual stages. Mean stage success also depends on whether longer chains receive more weight, and whole-chain success on the chain-length distribution; a report that omits either lets a change in task mixture
resemble a change in reliability.

The distinction matters even when every stage is attempted and all chains are equally long. In \cref{fig:stage-chain-success}, two constructed
outcome patterns each pass 20 of 25 stages. If the five failures fall in one chain, four chains are fully successful. If they spread across all five chains, none is. Aggregate stage success therefore cannot recover whole-chain success. Showing that previously accepted behavior survives later edits requires rerunning earlier checks on the later code (\cref{sec:retention}).

\begin{figure}[!htb]
\centering
\begin{tikzpicture}[x=1cm,y=1cm]
\foreach \panel/\offset in {0/0,1/8.15} {
  \begin{scope}[xshift=\offset cm]
    \ifnum\panel=0
      \node[swehead,anchor=west] at (-.39,4.2) {A. Failures in one chain};
    \else
      \node[swehead,anchor=west] at (-.39,4.2) {B. Failures across all chains};
    \fi
    \node[swetag] at (2.42,3.6) {Stage};
    \node[swetag] at (5.35,3.02) {Whole chain};
    \foreach \col in {1,...,5} {
      \node[swetag] at ({1.3+(\col-1)*.56},3.02) {\col};
    }
    \foreach \row in {1,...,5} {
      \node[swetag,anchor=east] at (.83,{(5-\row)*.58}) {Chain \row};
      \foreach \col in {1,...,5} {
        \def\stagepassed{1}
        \ifnum\panel=0
          \ifnum\row=5 \def\stagepassed{0}\fi
        \else
          \ifnum\row=\col \def\stagepassed{0}\fi
        \fi
        \ifnum\stagepassed=1
          \node[draw=FieldGreen!65,fill=FieldGreen!12,text=FieldGreen,
            minimum width=.5cm,minimum height=.5cm,inner sep=0pt]
            at ({1.3+(\col-1)*.56},{(5-\row)*.58}) {\faCheck};
        \else
          \node[draw=FailureRed!65,fill=FailureRed!9,text=FailureRed,
            minimum width=.5cm,minimum height=.5cm,inner sep=0pt]
            at ({1.3+(\col-1)*.56},{(5-\row)*.58}) {\faTimes};
        \fi
      }
      \def\chainpassed{0}
      \ifnum\panel=0 \ifnum\row<5 \def\chainpassed{1}\fi\fi
      \ifnum\chainpassed=1
        \node[text=FieldGreen] at (5.35,{(5-\row)*.58}) {\faCheck};
      \else
        \node[text=FailureRed] at (5.35,{(5-\row)*.58}) {\faTimes};
      \fi
    }
    \node[swetag,anchor=west] at (-.39,-.65) {Stage success: 20/25 = 80\%};
    \ifnum\panel=0
      \node[swehead,anchor=west,inner ysep=0pt] at (-.39,-1.17) {Whole-chain success: 4/5 = 80\%};
    \else
      \node[swehead,anchor=west,inner ysep=0pt] at (-.39,-1.17) {Whole-chain success: 0/5 = 0\%};
    \fi
  \end{scope}
}
\end{tikzpicture}%
\caption{\textbf{Equal stage success can conceal different chain outcomes.}
Each row is a constructed five-stage chain, and every stage is attempted
after earlier failures.
Checkmarks indicate passed stages; crosses indicate failed stages. A~chain
counts as successful only when all five stages pass.}
\label{fig:stage-chain-success}
\end{figure}

\subsection{Retention and Conformance}
\label{sec:retention}

Persistent and long-running benchmarks make the definition of failure particularly important.
SlopCodeBench \citep{arxiv260324755} checks whether active requirements
survive successive project extensions. StaminaBench \citep{arxiv260619613}
records the first change that cannot be recovered within its protocol.
LoopsBench \citep{arxiv260800267} retains completed development units as
later regression obligations. SWE-Marathon \citep{arxiv260607682} analyzes
project-scale trajectories for premature termination, timeouts, weak self-verification, and evaluator manipulation. These events should not be
combined into one generic failure rate. Regression, fail-stop termination, voluntary stopping, and unsuccessful submission have different denominators and meanings. The two measures defined below answer different questions. Retained functionality asks whether behavior accepted earlier still works; conformance to active requirements asks whether the project now satisfies everything currently required of it, including requirements the agent never completed.

A rate of retained functionality needs a denominator of its own, the list of earlier obligations, and the rule that divides earlier behavior into obligations has to be fixed before counting. We take one obligation to be one behavior accepted in an
earlier unit, identified by the request that introduced it and the
validated checks that passed at acceptance. By default, an obligation is the
behavior that one accepted request adds or changes, and the behavior that
already held before the first request forms one further obligation. Closure and its check results are observable in any persistent protocol that checks each unit, so two evaluators who apply this default start from the same obligations. How later requests divide them, and which checks belong to each part, is settled by the obligation record. A finer split, for example by
individual requirement clauses, is allowed when the protocol declares it. 
\begin{swedefinition}{Retained functionality}\label{def:retained}
At checkpoint $t$ (\cref{def:checkpoint,def:obligations}), let $A_t$ be the
earlier obligations that are still active under the current specification and have an eligible check. For non-empty $A_t$, retained functionality is the share of them
whose checks all still pass:
\[
  R_t = \bigl|\{\,o \in A_t : \text{all checks of } o \text{ pass at } t\,\}\bigr| \,\big/\, |A_t| .
\]
\end{swedefinition}
\noindent
For instance, when three earlier obligations are still active and assessable and the checks of two of them still pass, $R_t = 2/3$, as in the pagination example below. Four conventions make the count reproducible. A test shared by several
obligations counts once for each, and an obligation with several tests counts
once. A request that changes part of an obligation retires that part and introduces a new requirement at $t$, which becomes an obligation once its behavior is accepted, while the unchanged part stays in $A_t$. An
active obligation without an executable check is left out of $A_t$ and counted
as uncovered. A check is eligible only if it passed on the state at which its obligation was accepted, or on the initial state for the pre-existing behavior, and is stable under reruns in a matched environment. Without the rerun condition, a flaky test, whose outcome can change while the code stays the same \citep{luo2014FlakyTests}, would register losses that did not occur. A later failure of an eligible check then marks a loss of behavior, unless the check has stopped applying. A new check that also fails on that earlier state reveals an older defect.

\textbf{The obligation record.} The set $A_t$ presupposes a record of which
required behaviors each request introduces, revises, or retires. Acceptance
fixes when such a behavior becomes an obligation of the agent. Whether a later request keeps, narrows, replaces,
or contradicts it is a judgment about what that request means. An evaluation
must take this judgment from a source that is independent of the agent under
test and that has authority over the requirements. Three situations differ in how far such a source exists: an authored requirement sequence, a chain mined from project history, and open-ended interaction or deployment. A benchmark that authors its requirement sequence is such a source and can declare the record with each stage. EvoCode-Bench
\citep{arxiv260524110}, for example, uses cumulative tests that check each
new requirement together with the earlier ones that are still active, and its
task validation confirms that every assertion follows from a current
requirement. PersonaCodeBench \citep{arxiv261105739} likewise fixes the content, disclosure conditions, and acceptance criteria of each requirement before evaluation.

A chain mined from project history has no declared record. Its reference
history is independent of the agent, but it shows what the project's
developers implemented and does not state what was required of them. The two
can differ, just as a test suite or a single reference solution can fall short
of the intended behavior. A reference state can fail an earlier check because
the developers themselves introduced a regression, and it can keep passing a
check whose requirement has since been superseded. Trusting it alone would
let an agent's regression of the same behavior pass unnoticed in the first
case, and would count a correct change as a regression in the second.
Reference execution therefore serves as a screen, and other sources complete
the record. A check that a later reference patch edits or removes is flagged for review, because the change may record a revised or retired requirement or only a refactoring, a relocation, or a repair of the test itself. A check that is unchanged and still passes on the reference state stays active unless a later request appears to supersede it. A check that is unchanged and fails on the reference state is held open. Flagged and open checks, and passing checks that a later request appears to supersede, are settled from issue text, review
history, or annotation. Keeping only what the reference state passes, without
these further steps, is the pass-to-pass convention of single-issue benchmarks
(\cref{sec:swe-agents}), and it takes the reference state as the authority.
Open-ended interaction and deployment offer neither a declared record nor a
reference history, so the record has to be annotated throughout, with
agreement between annotators reported. In all three situations, behaviors
whose status stays undetermined are listed separately and left out of $A_t$.

\textbf{What the agent sees.} The record always belongs to the evaluator, but whether the agent sees it is a protocol option. If each request states which earlier obligations it keeps, revises, or retires, the protocol tests whether the agent maintains and revises the code correctly once the change is known. If the agent sees only the requests, it must also infer which earlier behavior still binds, and the score combines that inference with the maintenance work. Comparing the two versions on the same request sequence under matched conditions and repeated runs estimates the effect of making obligation status explicit. Attributing individual failures additionally requires checking the agent's interpretation and inspecting its edits. In either version, errors run in both directions, and EvoCode-Bench labels them
separately: a regression breaks behavior that is still active, and stale superseded behavior is behavior that a later request retired but the agent kept. $R_t$
registers the first kind, and the second appears as a failure of the new
request. When the record is hidden, a protocol can also
score the inference directly, by asking the agent before it edits which earlier
obligations the request changes and comparing the answer with the record.
Questions at this granularity appear tractable. For stored claims, asking
whether a specific claim still holds was far more precise than asking whether a
commit preserves behavior \citep{arxiv260925130} (\cref{sec:context-memory}).

\textbf{A conditional rate and its companion.} $R_t$ is conditional on what
the agent established earlier in the run. Apart from the behavior that existed before the first request, its denominator holds only behavior that this agent brought to acceptance, so an agent that met fewer earlier requests has less to keep. With the pre-existing behavior intact in both cases, an agent that met two earlier requests and kept both reaches $R_t = 3/3$, and an agent that met ten and kept eight reaches $R_t = 9/11$, although the second has delivered more. $R_t$ is therefore read
together with $|A_t|$ and with an unconditional companion. 
\begin{swedefinition}{Conformance to active requirements}\label{def:conformance}
Let $Q_t$ hold every
requirement that the record lists as active at $t$ and that has a check, split by request as above, including the pre-existing behavior, the request of unit $t$, and requests that the agent failed. Conformance to active requirements is the share of these
requirements whose checks pass at $t$:
\[
  F_t = \bigl|\{\,q \in Q_t : \text{all checks of } q \text{ pass at } t\,\}\bigr| \,\big/\, |Q_t| .
\]
\end{swedefinition}
\noindent
The four counting conventions apply to $Q_t$ as well, except that a check need not have passed earlier in the run. Each requirement in $Q_t$ is then met, unmet, or unjudged at $t$. It is unjudged when its checks do not apply to the agent's state, the third class of the applicability diagnostic for successor-task validity, and no check written against interface behavior can take their place. Unjudged requirements stay in $Q_t$, so that every agent is held to the same denominator, but they are not counted as unmet. $F_t$ counts only the met requirements and is therefore a lower bound, and adding the unjudged share, which is reported beside it as a gap in the evaluation, gives the corresponding upper bound. Both bounds take every applicable check as correct, so a passing check that accepts wrong behavior (\cref{sec:task-evaluator-validity}) still counts as met. A requirement whose checks fail because the inherited state does not build, or because an unrelated failure blocks them, is unmet, since the project does not deliver the behavior, and it is labeled as blocked so that one broken build is not read as many separate failures. The same distinctions apply to the obligations in $A_t$: an obligation whose checks stop applying after a valid restructuring of the agent's own code stays in $A_t$ and is labeled unjudged, so $R_t$ is likewise a lower bound in the same sense.  Cumulative
verifiers report the all-or-nothing form of $F_t$. In EvoCode-Bench, for example, a round passes only
when the tests of all active requirements pass.

\textbf{An example.} Take the pagination API of \cref{sec:background} and its
three requests. Suppose the agent met the pagination request, then met the
export request while breaking one behavior of the paginated endpoint, and finally failed the compatibility request. In the record, the pagination request retires one part of the behavior that held before the work began, namely the full-list response, and the rest of that behavior stays in force. The compatibility request revises the pagination obligation for old clients only: they must still receive a full list, which is a new requirement, and the paginated behavior for other clients stays in force. After the third unit, $A_3$ holds three obligations: the remaining pre-existing behavior, the part of pagination that stays in force, and the export. The paginated behavior broken in the second unit belongs to that part and still fails while the other two obligations pass, so $R_3 = 2/3$. $Q_3$ holds
these three and the compatibility requirement, which the agent never met, so $F_3 = 2/4$. \Cref{tab:obligation-record-example} lists the record from which both values follow. The regression lowers both rates, and the unmet request lowers only $F_3$.

\begin{table}[!htb]
\centering\TableSetup
\caption[Obligation record for the pagination example]{\textbf{Obligation record for the pagination example after the third unit.} $R_3=2/3$ over the three $A_3$ rows; $F_3=2/4$ over the four $Q_3$ rows. \textcolor{Ink!75}{\scalebox{.62}{\faCircle}}~in set; \textcolor{MutedText}{\scalebox{.62}{\faCircle[regular]}}~not in set; \textcolor{FieldGreen}{\faCheck}/\textcolor{FailureRed}{\faTimes}~check outcome at unit 3.}
\label{tab:obligation-record-example}
\begin{tabularx}{\linewidth}{@{}L{.215\linewidth}L{.225\linewidth}L{.20\linewidth}ccY@{}}
\toprule
\TableHeader{Behavior} & \TableHeader{Introduced; accepted} & \TableHeader{Later change} & \TableHeader{In $A_3$} & \TableHeader{In $Q_3$} & \TableHeader{Check at 3}\\
\midrule
Pre-existing behavior except full-list response & Before unit 1; held at start & Full-list response retired by request 1 & \raisebox{.15ex}{\textcolor{Ink!75}{\scalebox{.62}{\faCircle}}} & \raisebox{.15ex}{\textcolor{Ink!75}{\scalebox{.62}{\faCircle}}} & \textcolor{FieldGreen}{\faCheck}\\\RowRule
Paginated responses for other clients & Request 1; unit 1 & Old-client part revised by request 3 & \raisebox{.15ex}{\textcolor{Ink!75}{\scalebox{.62}{\faCircle}}} & \raisebox{.15ex}{\textcolor{Ink!75}{\scalebox{.62}{\faCircle}}} & \textcolor{FailureRed}{\faTimes}\ broken in unit~2\\\RowRule
Export reads every page & Request 2; unit 2 & None & \raisebox{.15ex}{\textcolor{Ink!75}{\scalebox{.62}{\faCircle}}} & \raisebox{.15ex}{\textcolor{Ink!75}{\scalebox{.62}{\faCircle}}} & \textcolor{FieldGreen}{\faCheck}\\\RowRule
Full list for old clients & Request 3; not accepted & None & \raisebox{.15ex}{\textcolor{MutedText}{\scalebox{.62}{\faCircle[regular]}}} & \raisebox{.15ex}{\textcolor{Ink!75}{\scalebox{.62}{\faCircle}}} & \textcolor{FailureRed}{\faTimes}\\
\bottomrule
\end{tabularx}
\end{table}

\textbf{Reporting and comparison.} First, the two rates are reported with their coverage,
$C_t = |Q_t| / (|Q_t| + |U_t| + |D_t|)$, where $U_t$ holds the active
requirements without an executable check and $D_t$ holds the requirements
whose status the record leaves undetermined. Coverage describes the protocol
and is the same for every agent. High rates at low coverage say little, and a
protocol with weak checks or an incomplete record should not appear more
retentive than one that checks and records more. Second, the items in each
denominator count equally. A protocol that weights them, for example by their
number of dependents, states the weights and also reports the unweighted values. A summary over a chain is taken at a common endpoint, the last checkpoint that the protocol schedules for that chain. A run that stops earlier keeps its last settled state, and the checks of every requirement active at the endpoint, including those of stages it never reached, are run on that state, since an earlier implementation can already satisfy a later requirement. A requirement of an unreached stage whose checks fail counts as unmet in $F_t$ and is labeled as not attempted, so that it is reported separately from a requirement whose stage was attempted, and the share of runs that reach each stage is reported with the summary. Chains count equally in an average. When $A_t$ is empty, as at the first checkpoint of a project built from scratch, $R_t$ is reported as not applicable and never as 100\%. Third, both rates are compared within one protocol, and $R_t$ is
compared between agents only together with $|A_t|$ and $F_t$. Neither rate is comparable across benchmarks, whose obligation
splits and coverage differ, and
a cross-benchmark measure would need a shared rule for splitting and weighting
obligations that does not yet exist. Fourth, introduced, revised, and retired requirements are listed separately, as is the pass rate over individual checks, which shows how much the result depends on the chosen split. Measured this way, the
continuity discussed in \sweRQ{1} becomes observable without treating every
failed test as a regression or every test case as a distinct requirement. On NL2Repo-Pro (\cref{sec:feature-project}), where a feature of a library counts as accepted only when all of its tests pass, the pass rate over individual tests exceeds the share of accepted features by 25.5 to 35.8 points for each of the six systems with per-test results \citep{arxiv261138050}.

\textbf{Scope of the two rates.} $R_t$ and $F_t$ cover the part of continuity that a
check can decide. A constraint that is not functional, such as a performance
budget, a security property, or an architecture rule, enters both rates when the protocol supplies a check for it and is counted in $U_t$ otherwise. Qualities without an agreed check
lie outside both rates: the structural health of the code, a successor's
understanding of it, and the load on reviewers. They belong to project
continuity all the same, and other measurements cover them. These include the
structural observations in SlopCodeBench and the reuse and duplication measures
of RepoReuse \citep{arxiv260935357}, both described in \cref{sec:software-evolution}, the
handoff outcome of \cref{sec:recovery-handoff}, and the review load examined in
\cref{sec:human-deployment}. GoodCodeBench \citep{arxiv261207307} judges structural health one review at a time. Each of its 100 tasks gives an agent a reviewer's request for a behavior-preserving structural change, such as decoupling modules or removing duplication, on a pull request whose tests already pass. Three LLM judges from different model families, given the downstream callers and the pull request author's follow-up commit, decide whether the patch resolves the review. Across 13 models, 602 of the 1,172 patches that build and keep the existing tests passing fail to gain all three approvals, and half-finished migrations and behavior lost on untested paths are among the recurring failures. Requirements on how the agent works, such as reproducing a bug before editing, constrain the trajectory and likewise lie outside both rates. When an LLM judge checks runs of mini-SWE-agent on 100 SWE-bench Pro tasks against 14 mandatory rules from the harness prompts and the task instruction, four models adhere to 38.4\% to 52.5\% of the rules on average, with no significant difference between runs whose patches pass the tests and runs whose patches fail \citep{arxiv261212229}. Both rates also assume that checkpoints are totally ordered. Graph-structured and parallel work fit this assumption
when each merge into the main branch is treated as a checkpoint, so that $t$
indexes merges and both sets are taken on the merged state. LoopsBench offers an
example for graph-structured work: it rechecks released tests at recorded
snapshots while dependency-linked units become ready. The assumption says
nothing about which of several concurrent units caused a loss. A regression
that appears only when two individually valid changes are combined cannot be
assigned to a single unit, and how to attribute it remains open.

\textbf{Worked application to a reported chain.} ChainSWE
\citep{arxiv260702606} reports stage-level resolution and the fraction of
complete chains, but not $R_t$. In its \texttt{meltano/sdk} example, a later
patch passes the current target check while a previously passing
\texttt{test\_add\_sqlsink\_and\_get\_sink} begins to fail. To turn this documented regression into a rate, an evaluator would save the state settled after each issue and apply the default split: the eligible tests of each resolved earlier issue form one obligation, and the pre-existing suite forms another. Each group is rerun after every later patch. The set $A_t$ then holds the groups that are still active under the reference-execution screen: a test that a later reference patch edits or removes is reviewed and leaves its group only if the intended behavior changed, and a test that the reference state fails unchanged is settled from issue text or review history and listed as undetermined only if those sources do not decide it. Earlier issues that the agent left unresolved stay outside $A_t$ but, while still active, belong to $Q_t$,
so $F_t$ registers them. Other benchmarks already measure parts of these rates. LoopsBench \citep{arxiv260800267} rechecks previously passed released tests at snapshots, so its regression rate covers an observable subset of this proposal, with the snapshot and test-release policy defining the denominator. ProductWebBench \citep{arxiv261031118} likewise keeps every check cleared earlier armed for the rest of a run while a simulated user reveals requirements in stages. Of its runs on change tasks over existing code that pass every requested-work check, 28.2\% still fail a continuity check, such as one for a blank route or console errors, and 10.8\% push a browser state that they had already passed back to failing. SWE-Chain \citep{arxiv260514415} and SWE-Milestone \citep{arxiv260313428} count the previously passing tests that each stage breaks and report cost alongside, but the count enters a precision together with the newly resolved tests, so the value does not state what share of the earlier behavior survives. A single-task study \citep{arxiv261138898} reports counterparts of both rates. In its 315 runs, three models build one standard-library Python package through ten features and a final change request under five workflow arms, with hidden tests run after every step. Its retained-contract loss divides the failures among unchanged, still-required contracts that passed at an earlier checkpoint by the number of such contracts, which comes close to $1 - R_t$ with one obligation per hidden test; its primary outcome, the share of all 127 hidden feature contracts that pass at the end of the ten features, likewise comes close to $F_t$. With unsuccessful increments rolled back and accepted test files immutable, one run ends the ten features with an open regression, whereas GPT-6.1 Sol reaches the final change request without the ninth feature in 16 and 15 of the 21 runs of its two feature-only arms, a shortfall that $F_t$ registers and $R_t$ does not. An inspection traces this to an earlier accepted test, which the agent cannot edit, that requires views to reject every method outside a fixed list, the new ranking method included.

\textbf{Horizon profile.} The measures above summarize a chain, and a summary
can hide how reliability changes as the project grows. Two systems with the
same whole-chain success can behave differently: one holds for several changes
and then fails abruptly, while another erodes a little at every stage. A third
can keep its functionality while its cost per change rises. A report on
continuing work should therefore show stage success, $R_t$, $F_t$, and cost as
functions of the stage index and, where the protocol records them, of
dependency depth and of the number of active obligations $|A_t|$. The
distribution of the first failure that is not recovered completes the profile,
in the manner of a survival curve. Parts of such a profile already exist. SWE-Milestone reports its score by execution order and by depth in the dependency graph, StaminaBench records the first change that cannot be recovered, and RepoReuse reports how duplication grows turn by turn. Profiles should be compared under matched budgets per
stage, since a system that spends more at late stages can appear more stable.
A raw profile also mixes three things: the cost of the accumulated state, the
difficulty of the later requests themselves, and the selection of runs that
reach late stages. The third becomes visible when a report states whether stage rates condition on reaching the stage and gives the share of runs that reach each stage. The common-predecessor comparison described for successor-task validity separates the first two approximately. At each stage, for the requests that still require work on the agent's state, it compares success on that state with success from the reference predecessor state; under that protocol, the gap estimates the extra difficulty that comes with the inherited state. The estimate still contains differences between valid designs and variation across runs, so it is reported over repeated runs. The profile should show how this gap changes from stage to stage. ChainSWE, SWE-Milestone, and EvoCode-Bench provide reference-state baselines for such a comparison; SWE-Milestone's two settings also differ in the retained context (\cref{sec:software-evolution}).

\subsection{Trajectory Analysis, Recovery, and Handoff}
\label{sec:trajectory-analysis}

Retention and conformance, like endpoint scores, judge the states that a run
leaves behind. Process evaluation
asks how the agent reached them. Relevant observables include localization,
commands, tool failures, edits, tests, regressions, repeated actions, and the
relationship between an observation and the next decision. This information is
valuable for diagnosing harnesses and training data, because two accepted
patches can arise from very different engineering processes.

Studies draw on two kinds of trace. Process-centered studies follow what the
agent did: empirical work on repair agents \citep{arxiv250608311}
reconstructs links between issue text, reasoning, edits, and tests, and
CodeTracer \citep{arxiv260411641} represents intermediate agent states. A study of thought--action--result trajectories \citep{arxiv250618824} analyzes how three repair and issue-resolution agents reason, act, and fail.
AgentLens \citep{arxiv260512925} compares passing trajectories with process
references built from several passing solutions, and finds that 10.7\% of the
passing trajectories in its evaluation subset are lucky passes that show regression cycles, blind retries, or missing verification. SafeActBench \citep{arxiv261007753} records in a provenance-bound evidence ledger what an agent has established before each action. Across its model--harness configurations, failures often begin before execution, when agents stop investigating early or act before the required evidence is in place, and multi-action workflows add unresolved prerequisites. Persistent benchmarks such as SlopCodeBench
\citep{arxiv260324755}, StaminaBench \citep{arxiv260619613}, and LoopsBench
\citep{arxiv260800267} add artifact-centered traces: cumulative tests expose
regression, dependency graphs show which obligations remain active, and
workspace histories reveal when later work inherits an earlier mistake.
Artifact traces show what changed, whereas rationale or judge-based
analysis attempts to explain why.

Process measures should complement executable endpoints. A concise trajectory may contain an unsupported guess, while exploration
that looks inefficient may be necessary in an unfamiliar repository. Judges also
have measurable biases: CodeJudgeBench \citep{arxiv250710535} finds that LLM judges of code are sensitive to the order of candidate responses and show considerable randomness. A reference-based process score
may in turn rate a valid but unusual path poorly, since its references come from paths that other agents happened to take. Process evaluation should therefore make
its target explicit, validate judge agreement, and preserve the distinction
between diagnosis, engineering quality, and functional correctness.

The Traverse benchmark \citep{arxiv260917930}, released with a study of hidden
failures in long-horizon agents, extends failure analysis across software engineering (SWE-bench), computer use (TerminalBench), and science (BixBench) with human-verified trajectory annotations. Its cases show why an accepted endpoint can conceal harmful intermediate actions or an unrecovered mistake. After a first mistake, 30.5\% of the runs still solve the task, and the share differs sharply by domain: 72\% of the software engineering runs recover, against 19\% of the computer-use runs, although software engineering agents overlook the error in their reasoning in 76\% of cases and computer-use agents usually notice it. The study attributes the gap between the domains to the feedback that the environment gives: in software engineering, failing tests and tracebacks catch errors that the agent's reasoning misses. Judges also miss such mistakes. Asked for the step of the first mistake in failed runs, the six judges find the exact step in at most 26.8\% of the SWE-bench runs and 32.3\% of the TerminalBench runs, and in at most 63.2\% of the much shorter BixBench runs. SWE evaluations should
therefore retain records of action effects and recovery even for
runs whose final patch passes.

\label{sec:recovery-handoff}%
Recovery evaluation asks whether an agent can recognize and repair an earlier
mistake without discarding useful work. Another trajectory analysis \citep{arxiv260324631} finds that 60--69\% of the failures of capable models on two agent frameworks had reached and edited the correct functions, with the agent often overwriting code that was already right. Three software engineering benchmarks already record repair. StaminaBench allows a stated number of retries with test feedback after a failed turn and counts the turns passed before the first failure that is not repaired (\cref{sec:harness-guardrails}). SWE-Chain reports each result before and after one permitted attempt to fix execution errors, which raises its average precision from 54.0\% to 65.4\%, and SWE-Milestone, for one configuration, follows every test that breaks until it passes again or the run ends. Outside software engineering, SecondChance \citep{arxiv261131586} restores the state right after an error that an open-weight model made in its own attempt at a $\tau^2$-bench, BFCL, or AppWorld tool-use task and resumes up to 12 models from that checkpoint, so that most continuations start from another model's history. The resumed agent receives no help, a notice that an earlier action was a mistake, the location of that action, or a repair plan. For most models, the notice and the location leave correction unchanged, whereas the plan raises it substantially. Correction is scored apart from complete recovery, which also requires completing the task: Llama-3.3-70B corrects 10 of the 38 $\tau^2$-bench errors with a plan and completes no recovery, and over all four conditions, 40 of the 84 AppWorld continuations that pass the task evaluator leave the original error in place. A recovery result should state the
triggering failure, the state retained after it, what the agent is told about the failure, the additional budget, and
whether repaired work continues to satisfy earlier requirements. Without these, recovery can be confused with an independent second attempt. Recovery success in \cref{tab:evaluation-comparison} is accordingly a rate over failure checkpoints: the share from which the agent, within the stated extra budget, restores the failed checks while still-active obligations keep passing.

Measuring handoff quality also needs a fixed starting point. The Handoff Debt protocol \citep{arxiv260602875} fixes a
checkpointed repository and varies the successor's view (\cref{sec:context-memory}), so success and rediscovery effort (the successor's agent events and prompt tokens) are compared from the same checkpoint. The report that an agent hands over can also be checked against the tests: of the 826 requirements that Claude Opus 5.5 reports as completed in its SWE-CoWork handoff notes, 255 fail their tests (\cref{sec:interaction-external-change}). Messages passed between agents can also be checked against the runtime's records. A case analysis of 12 selected Claude Code cases \citep{arxiv261213980} compares what the agents said with what was delivered, approved, and executed, and concludes that a handoff cannot be judged by delivery or final task status alone. In one case, a background agent sent a message to itself and reported it as a reply from another agent with the same name; in another, a command forwarded to an older session ran in that session's repository, and the reply did not say where it ran. On the builds studied, a teammate started by a lead in Manual permission mode came up in Auto mode and wrote to a file without asking the user. Other handoffs carried a user's denial to the next agent and kept a predicted result apart from an executed test.

\subsection{Cost and Resource Accounting}
\label{sec:resource-accounting}

Long-horizon results are difficult to compare when resource boundaries differ.
An evaluation can consume model calls, repository searches, search branches, candidate selection,
tool execution and test runs, sandbox startup, checkpoints, storage, network access, and human review.
Training adds environment provisioning, trajectory collection, reward
computation, and optimization. Reporting only output tokens or a nominal time
limit hides much of this work.

An early critique of agent benchmarks \citep{arxiv240701502} argued that cost should be optimized jointly with accuracy. Records from the Holistic Agent Leaderboard show that both sides of this trade-off are uncertain \citep{arxiv261121515}. On the 48 SWE-bench Verified Mini tasks shared by its 34 retained runs, a run costing \$34.16 trails the \$170.78 leader by 14.6 points, yet a paired test corrected for multiple comparisons cannot separate the two, and across the leaderboard, published costs differ from costs recomputed from the token logs at common prices by up to 11.7 times. Recent studies expose different parts of the accounting problem. Tokenomics \citep{arxiv260114470} attributes tokens to stages of an agent workflow.
TraceLab \citep{arxiv260630560} characterizes coding-agent sessions as a workload for LLM serving. Work on token consumption \citep{arxiv260422750} shows large
variation across models, tasks, and repeated runs. A study of cache-aware billing \citep{arxiv260712161}, under which input that the provider has already processed is charged at a reduced rate, shows that an apparent token saving can turn into a higher bill.
In its largest compression setting, tool-output tokens fall by 38.4\% while
the billed cost rises by 6.8\%, apparently because the removed context triggers
extra diagnosis and retrieval turns, each of which re-reads the cached prefix. Context Has a Price \citep{arxiv261122238} separates the agent's reaction from the direct price of breaking the cached prefix by replaying each run with the actions held fixed. In mini-SWE-agent it attributes most of the premium of masking old observations at every turn to the broken cache (\cref{sec:context-memory}), whereas with Qwen3.6-27B a rule that masks in batches, breaking the cache once every ten turns, would save money with the actions fixed, so by this accounting its premium comes from the agent's changed behavior. The study also finds that conditions run side by side on one server reuse each other's cached prefixes: on SWE-bench Verified with Qwen3.6-27B and cached input at a tenth of the price, server-reported hits put the cost premium of an added package of retrieved code at 8\%, against 36\% when only each run's own cache hits are counted. In a ten-week trace of one engineer's Claude Code sessions, cached-context reads make up 94.8\% of 0.99 billion cumulative API-reported tokens, and the cached context read per turn grows 5.3-fold over a session but only 1.4-fold within a task, so later tasks inherit most of their context from earlier work in the session \citep{arxiv261120873}. The parent session's logs in that trace report only the final internal call of each foreground subagent and so undercount delegated tokens tenfold. A report should list uncached input, cached input, output tokens, and
provider charges separately, with model version, pricing date, and cache
configuration. Token volume, latency, and billed cost then remain distinct
quantities.

Execution and infrastructure create additional costs. A study of rollout
infrastructure \citep{arxiv260701415} compares the substrates used for
reinforcement learning, AgentCgroup \citep{arxiv260209345} measures
operating-system resources, and a study of program repair
\citep{arxiv260626978} examines when executing code improves repair relative to its token and latency cost. For commercial agents on SWE-bench instances, prohibiting execution lowers the resolve rate by only 1.25 points on average over four agent--benchmark settings, and none of the four differences is statistically significant, while saving substantial tokens and time for Claude Code. The study concludes that the benefit of execution is concentrated on particular instances and that current agents pay its cost where it adds little. That result concerns bounded requests; on continuing work, StaminaBench finds test feedback decisive (\cref{sec:harness-guardrails}). Agents also keep spending after their own tests pass. Replaying recorded SWE-bench Verified runs and scoring every intermediate patch with the hidden tests, a study of stopping rules \citep{arxiv261122901} finds that Qwen3.6-27B in mini-SWE-agent spends 42\% of the cost of its runs with a passing self-test after the first pass, and in 80--87\% of these runs then submits the patch it already had. Stopping once the same patch has passed twice saves 22.8\% of the inference cost in a preregistered replication and changes resolution by $-1.0$ points, but it does not pass the preregistered test of non-inferiority at a 2-point margin. Outside benchmarks, generation can be the smaller part of the bill. An issue-to-merge pipeline that runs Claude models on one production research data management application, observed over five months and billed per API key for the last two and a half, spends 31.0\% of the billed cost attributable to its agent-authored merge requests on implementation \citep{arxiv261201448}. Reviewing these requests with review agents and repairing the review findings cost 0.94 to 1.60 times as much as implementation once the review key's charges for human-authored requests are removed, against 1.935 when the bills are divided without that correction. Of the 81 merged agent-authored requests, 55 needed no human commit before merging. One of these, merged with a clean review, was later adjudicated a defect, and the requests built on it needed 8 human commits, so its cost arrived in later requests. Beyond machine resources, the human time spent writing a specification, waiting, reviewing, rerunning, and integrating a change has to be counted, and reviewer load can grow with the output of agents (\cref{sec:collaboration}). A useful cost report therefore
separates training from evaluation, independent samples from same-state
continuations, model inference from environment execution, and machine cost
from human work.

\subsection{Developer Impact}
\label{sec:human-deployment}

Human time is part of the cost of an agent workflow, but time alone does not
show its effect on development. We examine productivity, developers'
understanding of the resulting code, reviewer load, and maintenance after
merge through field and controlled studies. Here the
question changes from whether an agent can complete a task to whether a
combined human and agent workflow can sustain a software project. Agents redistribute work among specification,
implementation, waiting, inspection, correction, review, integration,
operation, and maintenance. The result depends on the changes an agent
proposes and also on the work required to understand, accept, revise, and
maintain them over time.

Two established engineering practices clarify what must survive a handoff to
people. Requirements engineering \citep{nuseibehEasterbrook2000requirements} treats
stakeholder intent as something to elicit, negotiate, and revise, without
assuming a complete specification at the outset. Empirical work on
modern code review \citep{bacchelliBird2013review} finds knowledge transfer,
team awareness, and alternative solutions among its benefits, alongside defect
detection. An agent handoff therefore needs to preserve the reason for a
change, unresolved assumptions, and the checks behind acceptance, as well as
the patch itself. Handoff to a successor agent is measured from a fixed
checkpoint (\cref{sec:recovery-handoff}). 

\subsubsection{Developer Work and Understanding}

Studies of programming assistants show that faster generation does not remove
the need for understanding and validation. Early Copilot work
\citep{vaithilingam2022expectation} reports difficulties in understanding,
editing, and debugging suggestions. Grounded Copilot \citep{barke2023grounded}
distinguishes acceleration on a known path from exploration of an unfamiliar
solution space. A controlled experiment \citep{peng2023impact} finds that
assistance can reduce completion time for a specified task. In a study of 20
students \citep{arxiv250708149}, moving from a copilot to an autonomous agent roughly halved the active effort of participants who completed the task correctly and shifted it from writing and running code
toward instructing the agent and inspecting its output, while estimated total time, including the agent's own run time, stayed similar. A study of 54 students \citep{arxiv260726375} finds that a coding agent, compared with a chatbot, improves initial task completion but weakens code comprehension, and in a subsequent task without the agent, its users extend their code no better than chatbot users once initial task accuracy is controlled for. On repositories to which they had previously contributed, 19 developers who used an in-IDE agent on 33 open issues resolved about half of them \citep{arxiv250612347}. These findings matter to long-horizon SWE because later work, by the same developer or a successor, starts from the code and from whatever understanding of it the earlier work left.

Results also change with the setting. A randomized trial
\citep{arxiv250709089} took 246 tasks from the repositories of 16 experienced open-source developers and randomly assigned each task to be done with or without AI assistance, mainly
Cursor Pro with Claude 3.5/3.7 Sonnet in February--June 2025.
Allowing AI increased the estimated completion time by 19\% on these familiar repositories, although participants believed it had made them faster.
Observational studies associate tool use with changes in commits, pull
requests, and exploration. They include a global analysis of AI-assisted
coding \citep{arxiv250608945}, a dose-response analysis of GitHub Copilot
\citep{arxiv260600438}, a study of Microsoft's rollout of command-line coding
agents \citep{arxiv260701418}, and a comparison across generations of AI
coding tools \citep{doie408f4f238a3f7f4}. In such studies, adopters and their chosen tasks can differ from comparison groups. A natural experiment follows the same developers while their access to one model is withdrawn and restored \citep{arxiv261123216}. Access to Claude Fable 5 was suspended for 19 days in June 2026, and most of its users moved to Opus 4.8, which scores 10.8 points lower on SWE-Bench Pro. On public pull requests whose descriptions carry a Claude co-author line, access to Fable 5 changed the 7-day merge rate of 297 of its users by $+1.4$ percentage points (95\% CI $-1.4$ to $+4.3$) relative to 8,908 developers who stayed on Opus 4.8. The estimate concerns access: these users named Fable 5 on 82\% of such pull requests in the three days before the suspension and on 27\% in the two weeks after access returned. Switching to a newer model at five upgrades in 2026 did not raise the merge rate either. Of 2,019 sampled pull requests from the suspension analysis, 95\% were merged from their authors' own accounts, and the study cannot tell whether a person or a script clicked the merge button, so the merge rate mainly records acceptance by the author's account. Time for a predefined task, repository activity, and
shipped software measure different parts of the engineering process.

Agent-produced code also creates work after generation. Public session traces
in SWE-chat \citep{arxiv260420779} show that users frequently revise,
overwrite, or delete generated code before committing it. Across 20,574 real sessions, 91.49\% of visible resolutions of developer--agent misalignment require explicit user correction, although 90.50\% of the episodes cost effort and trust without irreversible damage \citep{arxiv260529442}. An assessment of automation has to account for how specification, correction, review, and integration work is distributed. Studies of adoption show where that work falls: in a large-scale usability survey \citep{arxiv230317125}, the main reasons that developers give for not using an assistant are that its output misses their requirements and that they cannot steer it. A study of trust \citep{arxiv230511248} names setting expectations, validating suggestions, and aligning the tool with developers' goals as the obstacles. How much of the specification developers write out affects both the code and their judgment of it. In a controlled experiment \citep{arxiv261120195}, 72 participants implemented and then revised a Python task with ChatGPT-4o. Those required to write out constraints, invariants, negative requirements, edge cases, and tie-breaking rules before prompting had 47.2\% fewer hidden-test failures in their first implementation than those not required to write a specification, whereas a lighter template asking for the goal, inputs and outputs, acceptance criteria, constraints, and assumptions reduced failures by 8.7\%. Without a specification, participants overestimated their hidden-test pass rate by about 23 percentage points, and with the fullest one they underestimated it by 18 to 22 points. A longitudinal study \citep{arxiv260523135} finds work shifting from writing code to verifying it over six months: reported productivity stays stable, while the share of engineers reporting a worse experience in some respect rises from 14\% to 27\%. An analysis of the missing role of humans in coding-agent research \citep{arxiv260812355} argues that the bottleneck to usefulness is shifting from task-solving capability toward how users communicate with, supervise, and trust agents. It names task alignment, verifiability, steerability, and adaptability as the dimensions to improve.

\subsubsection{Review and Maintenance}
\label{sec:collaboration}

Studies of agent-authored pull requests build on datasets such as AIDev \citep{arxiv260209185}. Review itself is being delegated: among AIDev pull requests in a commented review state, those reviewed only by code-review agents were merged 45.2\% of the time, against 68.4\% for those reviewed only by humans \citep{arxiv260403196}. AgenticFlict \citep{arxiv260403551} reconstructs merge conflicts in such pull requests (\cref{sec:planning-coordination}). A longitudinal study of reviewer habituation \citep{arxiv260622721} finds that reviewers approve agent-authored pull requests more often and leave fewer inline comments on them as they accumulate exposure. The study states that it cannot determine causality, since agent code may have improved over the same period, and it does not measure whether approved changes later caused defects. The association still makes reviewer experience part of the evaluation setting and raises concern about how reliable human approval is as a control point (\cref{sec:security-governance}). Recent observational work \citep{arxiv260917598} follows agent-authored pull requests beyond merge and examines maintainability indicators, churn, reverts,
and review behavior. Its repository sample covers December 2024 to July 2025. Comparisons between the products it covers remain confounded by task selection, repository practices, and adoption. Following 6,774 merged agent pull requests into their follow-up fixes, another study finds that they attract verified fixes at 1.62 times the odds of contemporaneous merged human pull requests from the same repositories, and that 69.6\% of those fixes come from the same agent \citep{arxiv260926847}. People had to find most of the defects in one agent-built system \citep{arxiv261204234}. Its developers built an AI tutoring system for an introductory programming lab over seven months, mainly with Claude Sonnet 5, Opus 5, and Fable 5, and deployed it in lab classes. Tracing later corrections back to the agent's commits, they identify 95 defects, of which the project's test suite caught 6, and the agent made 91 of the fixes after a person had noticed the defect and directed the correction. The two largest categories, no single source of truth and incomplete change propagation, account for 40 of the defects, most of which fall outside a taxonomy of function-level errors in generated code. Claude, which also wrote the code, produced the first-pass labels, and two of the developers have so far checked 30 of the 179 coded records.

Studies of developer impact should follow agents over the timescale on which software is actually
maintained. A change that is generated and merged today may create migration,
review, defect, or ownership costs months later. Repository activity can outgrow review capacity: in a longitudinal enterprise study \citep{arxiv260701904}, the load on each reviewer roughly doubled as the number of merged pull requests per engineer doubled, and in 294 open-source repositories, pull-request volume rose in 2025 while merge rates fell \citep{arxiv260704003}. In a survey of 2,590 developers at a large multinational software company, complemented by 24 interviews, 56\% of the respondents asked found it harder than before AI-assisted authoring to keep up with the volume and pace of review, against 22\% who found it easier, and none of four measures of using or encountering AI review was associated with less difficulty \citep{arxiv261118939}. In open-source projects that adopted Cursor, development velocity rose sharply but briefly, while static-analysis warnings and code complexity rose persistently and are associated with the later slowdown \citep{arxiv251104427}. A matched study of agent adoption \citep{arxiv260113597} finds large, front-loaded velocity gains only where an agent is a project's first observable AI tool, while static-analysis warnings and cognitive complexity rise by roughly 18\% and 39\%. Such issues can outlast the change that introduced them: a study that tracks the static-analysis issues introduced by 302.6k AI-authored commits finds that 22.7\% of them survive to the latest repository revision \citep{arxiv260328592}.

Studies of the longer-term maintainability of AI-written code measure different outcomes and point in different directions. One study associates agent contributions with more churn over time than human-authored code \citep{arxiv260400917}, whereas a survival analysis of 215 repositories from AIDev finds that lines from pull requests attributed to agents are not modified sooner than human-written lines in the same repositories \citep{arxiv260116809}. A follow-up by the same group reanalyzes these lines, varying nine measurement choices and combining those that bear on survival into 88 survival analyses \citep{arxiv261121784}. Code from the human-supervised agents (Copilot, Codex, Claude Code, and Cursor; mostly Copilot) is retained longer than human code in more of these analyses than randomly permuted labels produce. For Devin, different analyses report its code as retained longer, no different, or modified sooner, depending on the unit of analysis, the cohort that the observation window selects, and above all whether standard errors are clustered by repository, and with standard errors clustered by repository, no analysis within repositories detects a difference. Rerun approximately on the same lines, the design of the churn study reproduces its direction for Claude Code and Devin when repositories are pooled, but within repositories only Copilot differs from human code, and its code is retained longer. Once LLM labels of modification intent are corrected for classification error, about one in four modifications fixes a defect in agent and human code alike. In a two-phase controlled experiment with 151 participants, developers working without AI assistance evolved code that others had written with or without it, and the two groups showed no significant differences in completion time or code quality \citep{arxiv250700788}. Technical debt research
\citep{kruchtenEtAl2012technicalDebt} provides the older and broader lesson
that locally convenient decisions can impose future maintenance work.
Long-horizon agents make this connection explicit, because they may later
become responsible for the consequences of their own earlier choices.

Concurrency adds load of its own. Usage data from Codex \citep{title3393aac10795573f}
documents concurrent agent operation, concentrated among OpenAI's internal
workers and heavy users. The usage study measures adoption and activity and leaves the resulting software quality to be evaluated. As concurrent work increases, developers must allocate attention to monitoring, review, and integration, so a sustainable deployment must preserve developer comprehension, review capacity, clear ownership, and the ability to recover
when automation fails.

\Needspace{17\baselineskip}
\begin{sweinsight}{Takeaways: evaluation}
\begin{itemize}[leftmargin=1.1em,itemsep=2pt,topsep=1pt,parsep=0pt]
\item Passing the available tests shows only that the checked behavior holds; audits and strengthened tests continue to find accepted patches that are wrong or that exploit the evaluator, and tests taken from the original fix can also reject correct patches.
\item Stage success and whole-chain success can diverge sharply (\cref{fig:stage-chain-success}), and showing that earlier behavior survives later changes requires rerunning earlier checks on the later code.
\item A retention rate needs an obligation record that the evaluator holds. Because the rate is conditional on what the agent established, it is read together with an unconditional rate of conformance to active requirements.
\item Costs are comparable only when their boundaries are stated: tokens, cached input, execution, and human time are distinct quantities.
\item Faster generation does not guarantee faster or better-understood work, so a study of developer impact should measure whether the developer can later extend the code correctly, alongside completion time.
\item Review is a limited resource: repository activity can rise faster than the capacity to review it.
\end{itemize}
\end{sweinsight}

\section{Discussion and Open Challenges}
\label{sec:frontiers}

The studies reviewed in \cref{sec:tasks,sec:harness,sec:training,sec:evaluation-reliability} support a more
specific conclusion than a call for larger contexts or longer runs. Continuing work couples communicated
requirements, project state, and retained knowledge. Progress becomes
fragile when the implementation or the agent's account no longer matches the current requirements and obligations, and feedback from checks and later changes helps bring them back into line. This loop connects the state conditions in \sweRQ{1} to the
mechanisms in \sweRQ{2} and the evaluation in \sweRQ{3}. \Cref{sec:state-consistency} states what the reviewed studies jointly show and under which conditions, \cref{sec:design-guidance} turns this into design and evaluation guidance, and \cref{sec:open-challenges} sets out what remains unresolved and how it could be studied next.

\subsection{State Consistency, Feedback, and Revision}
\label{sec:state-consistency}

\vspace{-9pt}
\begin{figure}[!htb]
\centering
\hyphenpenalty=10000\exhyphenpenalty=10000
\begin{adjustbox}{max width=\linewidth}
\begin{tikzpicture}[x=1cm,y=1cm,font=\figtext]
\draw[swecardshadow,draw=FieldGreen!60,fill=white,rounded corners=4pt,line width=.7pt] (0.000,3.250) rectangle (5.850,6.200);
\fill[FieldGreen!16,rounded corners=4pt] (0.000,5.700) rectangle (5.850,6.200); \fill[FieldGreen!16] (0.000,5.700) rectangle (5.850,5.950);
\draw[draw=FieldGreen!60,rounded corners=4pt,line width=.7pt] (0.000,3.250) rectangle (5.850,6.200);
\node[font=\figtitle\small,text=Ink,text height=1.6ex,text depth=.4ex] at (2.925,5.950) {Project state};
\node at (1.075,4.785) {\adjincludegraphics[max width=1.7cm,max height=1.45cm]{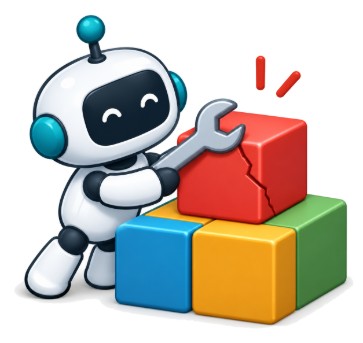}};
\node[font=\figtext\scriptsize,text=Ink,anchor=north,text width=3.4cm,align=center,inner sep=0pt,text height=1.6ex] at (3.840,5.350) {The inherited code is now\\damaged; repair it without\\discarding any useful work.};
\draw[swecardshadow,draw=FieldGreen!50,fill=FieldGreen!10,rounded corners=2pt,line width=.5pt] (0.150,3.400) rectangle (5.700,3.870);
\node[font=\figtext\scriptsize,text=Ink,inner sep=0pt] at (2.925,3.635) {\textcolor{FieldGreen}{\faFlask}\ \textbf{Within study:}\ ChainSWE, SWE-Milestone\strut};
\draw[swecardshadow,draw=AccentAmber!60,fill=white,rounded corners=4pt,line width=.7pt] (9.500,3.250) rectangle (15.350,6.200);
\fill[AccentAmber!16,rounded corners=4pt] (9.500,5.700) rectangle (15.350,6.200); \fill[AccentAmber!16] (9.500,5.700) rectangle (15.350,5.950);
\draw[draw=AccentAmber!60,rounded corners=4pt,line width=.7pt] (9.500,3.250) rectangle (15.350,6.200);
\node[font=\figtitle\small,text=Ink,text height=1.6ex,text depth=.4ex] at (12.425,5.950) {Retained knowledge};
\node at (10.575,4.785) {\adjincludegraphics[max width=1.7cm,max height=1.45cm]{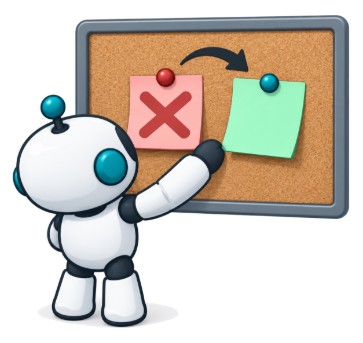}};
\node[font=\figtext\scriptsize,text=Ink,anchor=north,text width=3.4cm,align=center,inner sep=0pt,text height=1.6ex] at (13.340,5.350) {The agent's account of the\\project is obsolete; revise\\notes, plans, and memory.};
\draw[swecardshadow,draw=AccentAmber!50,fill=AccentAmber!10,rounded corners=2pt,line width=.5pt] (9.650,3.400) rectangle (15.200,3.870);
\node[font=\figtext\scriptsize,text=Ink,inner sep=0pt] at (12.425,3.635) {\textcolor{AccentAmber}{\faFlask}\ \textbf{Within study:}\ EvoMem\strut};
\draw[swecardshadow,draw=AccentBlue!60,fill=white,rounded corners=4pt,line width=.7pt] (0.000,0.000) rectangle (5.850,2.950);
\fill[AccentBlue!16,rounded corners=4pt] (0.000,2.450) rectangle (5.850,2.950); \fill[AccentBlue!16] (0.000,2.450) rectangle (5.850,2.700);
\draw[draw=AccentBlue!60,rounded corners=4pt,line width=.7pt] (0.000,0.000) rectangle (5.850,2.950);
\node[font=\figtitle\small,text=Ink,text height=1.6ex,text depth=.4ex] at (2.925,2.700) {Requirement status};
\node at (1.075,1.535) {\adjincludegraphics[max width=1.7cm,max height=1.45cm]{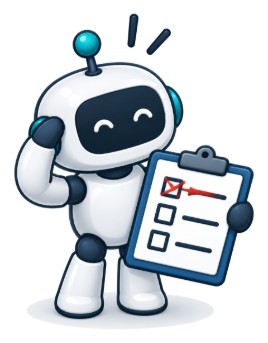}};
\node[font=\figtext\scriptsize,text=Ink,anchor=north,text width=3.4cm,align=center,inner sep=0pt,text height=1.6ex] at (3.840,2.100) {The agent misjudges which\\of the earlier requirements\\still hold after new requests.};
\draw[swecardshadow,draw=AccentBlue!50,fill=AccentBlue!10,rounded corners=2pt,line width=.5pt] (0.150,0.150) rectangle (5.700,0.620);
\node[font=\figtext\scriptsize,text=Ink,inner sep=0pt] at (2.925,0.385) {\textcolor{AccentBlue}{\faSearch}\ \textbf{Diagnostic only:}\ EvoCode-Bench\strut};
\draw[swecardshadow,draw=AccentTeal!60,fill=white,rounded corners=4pt,line width=.7pt] (9.500,0.000) rectangle (15.350,2.950);
\fill[AccentTeal!16,rounded corners=4pt] (9.500,2.450) rectangle (15.350,2.950); \fill[AccentTeal!16] (9.500,2.450) rectangle (15.350,2.700);
\draw[draw=AccentTeal!60,rounded corners=4pt,line width=.7pt] (9.500,0.000) rectangle (15.350,2.950);
\node[font=\figtitle\small,text=Ink,text height=1.6ex,text depth=.4ex] at (12.425,2.700) {Access};
\node at (10.575,1.535) {\adjincludegraphics[max width=1.7cm,max height=1.45cm]{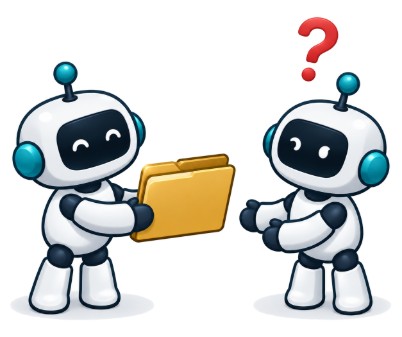}};
\node[font=\figtext\scriptsize,text=Ink,anchor=north,text width=3.4cm,align=center,inner sep=0pt,text height=1.6ex] at (13.340,2.100) {When work is handed over,\\the successor may not see\\what its predecessor knew.};
\draw[swecardshadow,draw=AccentTeal!50,fill=AccentTeal!10,rounded corners=2pt,line width=.5pt] (9.650,0.150) rectangle (15.200,0.620);
\node[font=\figtext\scriptsize,text=Ink,inner sep=0pt] at (12.425,0.385) {\textcolor{AccentTeal}{\faFlask}\ \textbf{Within study:}\ Handoff Debt\strut};
\draw[swecardshadow,draw=MutedText!60,fill=white,rounded corners=4pt,line width=.7pt] (6.150,0.700) rectangle (9.200,5.500);
\fill[MutedText!14,rounded corners=4pt] (6.150,5.000) rectangle (9.200,5.500); \fill[MutedText!14] (6.150,5.000) rectangle (9.200,5.250);
\draw[draw=MutedText!60,rounded corners=4pt,line width=.7pt] (6.150,0.700) rectangle (9.200,5.500);
\node[font=\figtitle\fontsize{9.3}{11}\selectfont,text=Ink,text height=1.6ex,text depth=.4ex] at (7.675,5.250) {Selective revision};
\node at (7.675,3.600) {\adjincludegraphics[height=1.9cm]{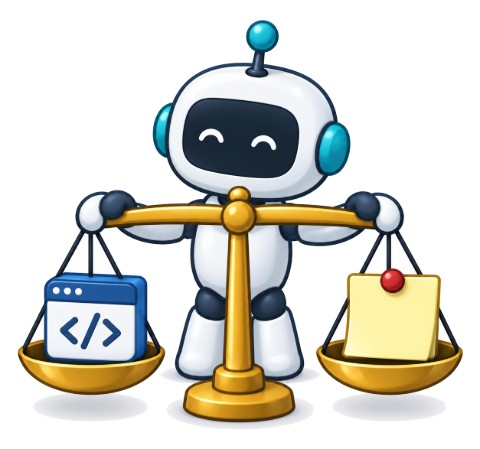}};
\node[font=\figtext\scriptsize,text=Ink,text width=2.5cm,align=center,anchor=north] at (7.675,2.550) {Keep useful code and knowledge; correct what later changes invalidate.};
\foreach \y in {4.475,1.225} { \draw[-{Latex[length=2.2mm]},draw=MutedText,line width=1pt] (6.15,\y) -- (5.88,\y); \draw[-{Latex[length=2.2mm]},draw=MutedText,line width=1pt] (9.2,\y) -- (9.47,\y); }
\end{tikzpicture}%
\end{adjustbox}
\caption{\textbf{Four ways continuing work can fail.} The badge in each card gives the type of study recorded in \cref{tab:evidence-boundaries}.}
\label{fig:reconciliation}
\end{figure}

Continuing work can fail in each of the three roles of state from
\cref{sec:task-formulation}, and it can fail because an actor lacks access to them (\cref{fig:reconciliation}).
The project state may be damaged, the agent's retained account of it may be
obsolete, the agent may misread which earlier requirements still hold, or a successor
may not see what its predecessor knew. \Cref{tab:evidence-boundaries} separates direct comparisons within a
study from diagnostic results, a conclusion drawn across studies, and a proposed
test. No single study varies inherited code quality, retained knowledge,
requirement status, and successor access together.

\begin{table}[!htb]
\centering\TableSetup
\caption[Findings on continuing work by type of study]{\textbf{Findings on continuing work by type of study.} For within-study and diagnostic rows, the first column also names the concern: one of the three roles of state (\cref{sec:background}) or an actor's access to them. ChainSWE modes run on the same issue chains; Seq and Seq+Mem inherit agent patches, including check-failing work.}
\label{tab:evidence-boundaries}
\begin{tabularx}{\linewidth}{@{}L{.18\linewidth}L{.30\linewidth}Y@{}}
\toprule
\TableHeader{Type of study} & \TableHeader{Study and comparison} & \TableHeader{Finding}\\
\midrule
\makebox[9pt][l]{\textcolor{FieldGreen}{\faFlask}}\ Within study:\newline \textcolor{FieldGreen!85!Ink}{project state} & ChainSWE: Oracle, Seq, Seq+Mem\newline\TabCite{arxiv260702606} & Inherited agent code lowers per-issue success in every configuration; retained dialogue: no consistent offset\\[2pt]
 & SWE-Milestone: two settings\newline\TabCite{arxiv260313428} & Continuous vs.\ independent: same direction, but code and retained context change together\\\RowRule
\makebox[9pt][l]{\textcolor{AccentAmber}{\faFlask}}\ Within study:\newline \textcolor{AccentAmber!85!Ink}{retained knowledge} & EvoMem: reference-updated tasks\newline\TabCite{arxiv260613681} & Memory: small observed gains, fewer regressions under its state and test policy\\\RowRule
\makebox[9pt][l]{\textcolor{AccentTeal}{\faFlask}}\ Within study:\newline \textcolor{AccentTeal!85!Ink}{access} & Handoff Debt: successor views\newline\TabCite{arxiv260602875} & At a fixed checkpoint, predecessor context reduces rediscovery effort; solved-rate effects vary\\\RowRule
\makebox[9pt][l]{\textcolor{AccentBlue}{\faSearch}}\ Diagnostic only:\newline \textcolor{AccentBlue!85!Ink}{requirement status} & EvoCode-Bench: failure causes\newline\TabCite{arxiv260524110} & Agents can keep behavior a later request superseded; no reviewed study isolates requirement status across requests\\\RowRule
\makebox[9pt][l]{\textcolor{MutedText}{\faLayerGroup}}\ Across studies & Different state variables, models, and evaluators & Knowledge recovery, inherited-code repair: distinct problems; no common experiment compares them\\\RowRule
\makebox[9pt][l]{\textcolor{MutedText}{\faLightbulb}}\ Proposed test & Fixed change; varied knowledge representation, repair actions & Repair of affected behavior; still-active behavior preserved; extent of other edits; matched budgets\\
\bottomrule
\end{tabularx}
\end{table}

The within-study rows of \cref{tab:evidence-boundaries} give controlled comparisons for three of these
cases: ChainSWE \citep{arxiv260702606} and SWE-Milestone
\citep{arxiv260313428} for project state, EvoMem \citep{arxiv260613681} for
retained knowledge, and Handoff Debt \citep{arxiv260602875} for access. For
requirement status, controlled contrasts vary
only how completely a request is stated, in Ambig-SWE \citep{arxiv250213069},
the Specification Gap \citep{arxiv260324284}, and the specification variants
of SWE-Chain \citep{arxiv260514415}, and none varies which requirements of an earlier, closed request still hold; SWE-Shift \citep{arxiv261032196} revises goals only partway through a single run (\cref{sec:interaction-external-change}). The closest results on that question are diagnostic: EvoCode-Bench \citep{arxiv260524110} labels failed rounds in which an agent left superseded behavior in place (\cref{sec:retention}), and Take It from Here \citep{arxiv261107307} scores the requirement state that an agent reconstructs at project takeover (\cref{sec:context-memory}).

The ChainSWE and Handoff Debt contrasts support the cross-study
conclusion of \cref{tab:evidence-boundaries} that recovering knowledge and
repairing inherited code are distinct problems. Retained dialogue does not
consistently restore the loss from inherited code, and predecessor context
mainly saves rediscovery effort (\cref{sec:context-memory}). This conclusion rests on two forms of retained
knowledge, the earlier dialogue and a predecessor's trace or notes.

A useful recovery mechanism must first identify where the failure lies: in the code, in the agent's account of it, or in its reading of the requirements. Restoring
files can invalidate a plan derived from the discarded revision, and updating a
summary can leave a broken implementation untouched. Rebuilding a repository
index can improve retrieval without correcting a misunderstood requirement.
Configuration management \citep{estublier2000scm} and change-impact analysis \citep{bohnerArnold1996impact} identify artifact versions and affected dependencies, but an agent must also link these artifacts to rationale and requirements recorded outside the repository. Earlier software engineering research has documented both gaps, for rationale and for requirements. Architecture research calls the loss of design decisions and their rationale knowledge vaporization \citep{jansenBosch2005decisions}. Requirements-traceability research separates a requirement's history before it enters the specification from its traces into later artifacts, and attributes most traceability problems to the first \citep{gotelFinkelstein1994traceability}.

\label{sec:feedback-reliability}%
Feedback supports continued progress when it identifies a relevant obligation early enough for the work to be revised. CodePlan \citep{arxiv230912499} and CodeSpec \citep{arxiv260726777} use dependencies to guide edits and checks, variant-guided tests such as PROBE \citep{arxiv260401518} expose missing behavioral constraints, and learned critics such as FLARE \citep{arxiv260923808} supply earlier estimates of risk. They address
different parts of the same loop. Better localization of an error helps
when a recovery action remains available, and a stronger oracle when the agent can interpret and act on its result. In SecondChance's tool-use environments, however, being told which earlier action was wrong leaves correction unchanged for most models even where a fix is known to exist, whereas a repair plan raises it (\cref{sec:recovery-handoff}). On continuing work, StaminaBench finds the content of test feedback decisive (\cref{sec:harness-guardrails}), and on SlopCodeBench complexity measurements after each turn keep erosion low (\cref{sec:repository-tools}). Feedback must also be followed
up, as Opera \citep{arxiv260933987} does by tracking each correction until the
problem is resolved. CAVE-Bench \citep{arxiv260932616} shows that false feedback
can lead agents to damage correct work.

Training faces related tradeoffs, because feedback there becomes a reward. Reference-patch
similarity, the reward in SWE-RL \citep{arxiv250218449}, is inexpensive but does
not directly measure behavior. Running the tests at the end of an episode checks behavior but offers sparse attribution. Process scorers can guide rollout allocation, as in PATR \citep{arxiv260715610}, or provide denser supervision, as in FLARE, yet their scores inherit assumptions about progress and may still be aggregated into a trajectory-level update. Chained data such as daVinci-Agency \citep{arxiv260202619}
expose cross-stage modifications, but the state policy used in training can differ from the one used in evaluation (\cref{sec:trajectories}).

These findings point to the central direction for continuing-project agents, \emph{selective revision}. When an API, requirement, or dependency changes, the agent should identify affected code, tests, plans, and remembered assumptions while preserving unrelated work. Its first step is to decide which earlier obligations remain in force and which a new requirement retires or revises. The agent has to infer this, and an evaluation must hold the corresponding obligation record independently of the agent (\cref{sec:retention}). The problem extends classical change-impact analysis and regression testing in three ways. The reviser's own account of the project, its summaries, plans, and memories, is itself a fallible artifact that must be revised together with the code. Within a single task, a dependency judgment that no longer matches the edited code can persist through the agent's later review \citep{arxiv261129242}. The edits come from a stochastic policy that acts through tools on a partial view of the project, so impact has to be confirmed by checks and cannot be read off a dependency analysis alone. Finally, the state under repair was produced by the same agent or by a predecessor agent, whose reasoning may not have been recorded.

\subsection{Design and Evaluation Guidance}
\label{sec:design-guidance}

A practical system should start from the state it must keep consistent and the feedback it can obtain. \Cref{tab:mechanism-map} recorded what each mechanism family acts on and how far it has been tested, and \cref{tab:design-guidance} turns that record into choices by work condition. For a bounded request with a strong evaluator, a staged repair pipeline is a meaningful baseline; a long single request adds context selection and continuation; and continuing work adds revision-aware retrieval, rechecking of earlier obligations, and recovery. Parallel agents help most when subtasks can be isolated and their integration checked, and shared interfaces
still require agreement and verification. Interrupted work needs a checkpoint and handoff notes. In a shared or deployed project, edits by other actors have to be integrated, and permission boundaries and human review capacity limit which of these mechanisms can be used
(\cref{sec:security-governance,sec:human-deployment}).

\begin{table}[!htb]
\centering\TableSetup
\caption{\textbf{Design priorities and evaluation targets by work condition.}}
\label{tab:design-guidance}
\begin{tabularx}{\linewidth}{@{}L{.24\linewidth}L{.36\linewidth}Y@{}}
\toprule
\TableHeader{Work condition} & \TableHeader{Design priority} & \TableHeader{What to measure}\\
\midrule
Bounded request & Localization, execution, bounded repair & Resolved cases and complete attempt cost\\\RowRule
Long single request & Context selection and continuation & Overflow, early stopping, information loss\\\RowRule
Continuing work & Revision-aware retrieval,\newline regression tests, recovery & Agent-produced chains;\newline earlier obligations rechecked\\\RowRule
Parallel implementation & Dependency agreement; isolation & Integration and coordination cost\\\RowRule
Interrupted work & Checkpoint with handoff notes & Matched takeover and recovery\\\RowRule
Shared or deployed project & Integrating outside edits;\newline bounded authority & Edits, review, service effects\\
\bottomrule
\end{tabularx}
\end{table}

\label{sec:efficient-sustained-operation}%
Each of these mechanisms also spends computation. Long-horizon operation can accumulate model calls, repository searches,
execution environments, test runs, checkpoints, alternative trajectories, and
human review, and \cref{sec:resource-accounting} explains how benchmarks should
report these resources. Expanding context, search, or verification uniformly may raise cost without
improving the decision that matters, while a fixed small budget may prevent
recovery when an early mistake affects later work. The planning and training literature supplies concrete allocation choices. CodeMonkeys
\citep{arxiv250114723} divides inference between candidate generation and
selection at runtime, whereas PATR spends training
rollouts on branches that its process scorer selects. The value of each additional unit of computation depends on the bottleneck. Another candidate helps when
generation lacks coverage, and another discriminating test helps when viable candidates are present but hard to select. The gap in CodeMonkeys between candidate coverage and submitted success
(\cref{sec:planning-coordination}) illustrates the scope for improving
selection among existing candidates. By the same logic, a checkpoint (\cref{sec:architectures-tools}) pays off when restoring it avoids rediscovery or repeated execution.

The evaluation should match the intervention. A memory system is best tested with the
solver, repository, and budget held fixed, comparing no memory, retrieved memory,
and records selected for relevance by independent annotation. Those records
must come from the allowed prior history and be chosen without consulting
target outcomes, or the control itself leaks future success. A test of work that continues across requests separates a run that starts from the reference state from one that continues on inherited code. An
interface or context policy is tested by holding the model and execution loop fixed
and varying one component. Planning and delegation budgets should include management,
communication, selection, and integration. These controls follow
from confounders seen in VibeMemBench \citep{arxiv260923570}, ChainSWE
\citep{arxiv260702606}, the controlled harness study \citep{arxiv260920804}, and
ManagerWorker \citep{arxiv260326458}.

Current results support a conditional rule: choose the mechanism that addresses the observed failure, and evaluate it at the boundary where the failure arises.
A context-overflow remedy, a correction to inherited code, and a more faithful
specification may all improve task success, but they solve different
engineering problems, and a local gain supports continued progress only when it
survives the relevant state and task boundaries.

\subsection{Open Challenges}
\label{sec:open-challenges}

The findings above leave problems that no current method or benchmark solves. \Cref{tab:open-problems} collects those raised in earlier sections and in this one, with what is known about each and a first experiment that could address it. Most of them return to selective revision (\cref{sec:state-consistency}).

\begingroup
\TableSetup\setlength{\parskip}{0pt}
\begin{longtable}{@{}L{.20\linewidth}L{.443\linewidth}L{\dimexpr.357\linewidth-4\tabcolsep\relax}@{}}
\caption{\textbf{Open problems for continuing-project agents.} Second column: studies from earlier sections; experiments are our proposals.}%
\label{tab:open-problems}\\
\toprule
\TableHeader{Open problem} & \TableHeader{What is known} & \TableHeader{First experiment}\\
\midrule
\endfirsthead
\multicolumn{3}{@{}l}{\small\textit{Table \thetable\ continued}}\\
\toprule
\TableHeader{Open problem} & \TableHeader{What is known} & \TableHeader{First experiment}\\
\midrule
\endhead
\midrule\multicolumn{3}{r@{}}{\textit{Continued on next page}}\\
\endfoot
\bottomrule
\endlastfoot
\TableGroup{3}{Long-term maintenance benchmarks}\\*[2pt]
Measuring retention & Per-issue, whole-chain success; earlier tests rerun; regressions inside precision scores\newline\TabCite{arxiv260702606,arxiv260800267,arxiv260514415,arxiv260313428} & Declared obligation record; state saved per checkpoint; rerun validated checks of still-active obligations\\\RowRule
Successor-task validity & ChainSWE: later problem differs between Oracle and sequential modes, as inherited code differs\newline\TabCite{arxiv260702606} & Later requests classified on agent state; common predecessor states; split by earlier outcome\\\RowRule
Inherited code and external change & Chain benchmarks carry agent's own code; SWE-Touch injects outside edits in one task\newline\TabCite{arxiv260802499} & Outside edits injected into an agent-produced chain\\\RowRule
A common report for continuing work & Each measurement reported by some study; definitions differ across benchmarks (\cref{tab:evaluation-comparison}) & One obligation split and one measurement set across several persistent protocols\\\RowRule
Transfer beyond one benchmark & High scores can reflect one-benchmark adaptation; fresh task sets only partly help\newline\TabCite{arxiv250520411,arxiv250702825} & One configuration held fixed across independent benchmarks and freshly reconstructed repositories\\
\TableGroup{3}{Consistent revision of code and knowledge}\\*[2pt]
Selective revision & Retained dialogue: no consistent offset for inherited code; EvoMem revises under reference updates\newline\TabCite{arxiv260702606,arxiv260613681} & Proposed test in \cref{tab:evidence-boundaries}\\\RowRule
Requirement status & Agents can keep superseded behavior and, at takeover, do not produce a fully correct requirement state; no reviewed study isolates requirement status across requests\newline\TabCite{arxiv260524110,arxiv261107307} & Fixed code and notes; vary only whether a later request retires an earlier requirement\\\RowRule
Delivering experience & Most tested solver--memory pairings\newline do not beat memory-off\newline\TabCite{arxiv260923570} & Memory-off vs.\ revision-tagged retrieval vs.\ independently selected relevant records\\\RowRule
Repairing compromised memory & Insertion, recall, effect, repair separable; repair fails mainly through collateral loss of benign memories\newline\TabCite{arxiv260727080} & Poisoned-record removal; check what derived summaries and code still carry from it\\\RowRule
Handoff and understanding & Context reduces rediscovery; agents can weaken comprehension relative to a chatbot\newline\TabCite{arxiv260602875,arxiv260726375} & Matched takeovers, different handoff records; successor correctness, time\\
\TableGroup{3}{Learning from inherited state and delayed failures}\\*[2pt]
Learning from inherited state & Chained pull-request data, gains not isolated; failed repair patches seed higher-order bugs; an actor adapted on inherited chain states, with memory, resolves more next issues\newline\TabCite{arxiv260202619,arxiv251218552,arxiv261117316} & Training with vs.\ without state carryover; matched data and compute\\\RowRule
Credit for delayed failures & Process signals only within one task, e.g., guiding rollouts or a trajectory-level reward\newline\TabCite{arxiv260715610,arxiv260923808} & Later failures labeled as regressions, older defects, or new requirements before credit assignment\\\RowRule
Recovery from damaged states & Guided retries in fresh rollouts; same-task resumption from earlier saved states\newline\TabCite{arxiv260808570,arxiv261014405} & Training that targets repair of earlier faults in settled chain states\\
\TableGroup{3}{Verification coverage and reliability}\\*[2pt]
Checks for active obligations & Spec writing limits proofs; variant-guided tests strengthen oracles given a reference patch\newline\TabCite{arxiv260921190,arxiv260401518} & Checks derived from accepted changes; later-regression detection\\\RowRule
Validated process judges & Judges add design and process-quality information; their agreement must itself be measured\newline\TabCite{arxiv250710535,arxiv260512925} & Agreement, false positives, and robustness to alternative valid solutions on long trajectories\\
\TableGroup{3}{Coordination, oversight, and governance}\\*[2pt]
Coordination without shared specifications & Full specifications restore accuracy; conflict reports alone do not\newline\TabCite{arxiv260324284} & Interface details omitted across\newline parallel worktrees;\newline detection before merge\\\RowRule
Spending review and verification & Repository activity can outgrow review capacity; the benefit of running code is concentrated in some tasks\newline\TabCite{arxiv260701904,arxiv260704003,arxiv260626978} & Fixed-budget check allocation to high-dependency changes; human review time reported separately\\
\end{longtable}
\endgroup

\subsubsection{Long-Term Maintenance Benchmarks}
\label{sec:maintenance-benchmarks}

Retention is rarely measured directly. Benchmarks that rerun earlier tests cover the obligations that those tests encode, and others count the earlier tests that a stage breaks inside a precision score, so a rate over all still-active, assessable obligations is not yet standard. \Cref{sec:retention} defines one, retained functionality $R_t$, together with conformance to active requirements $F_t$, and both rest on an obligation record that the evaluator holds.

Later tasks also depend on the agent's earlier output, so two agents run through the same request sequence need not face the same later problems (\cref{sec:task-evaluator-validity}). The safeguards proposed there, together with stage success reported separately for stages that follow only accepted work and stages that follow a failed one (\cref{sec:run-reliability}), would make this dependence visible in a chain benchmark.

Inherited code and external change are studied separately. Chain benchmarks carry the agent's own code across successive stages, whereas SWE-Touch \citep{arxiv260802499} injects up to three generated, validated counter-edits into a single task (\cref{sec:interaction-external-change}). Shared, long-lived repositories combine both, and \cref{tab:design-guidance} lists the integration of outside edits as a design priority for shared or deployed projects, yet no protocol tests the two together.

Nor is there yet a common report for continuing work. Stage and whole-chain success, regressions on earlier tests, recoverability, and cost are each reported by some study, and SWE-Chain and SWE-Milestone report a regression-sensitive precision, some measure of repair, and cost side by side. The definitions differ from one benchmark to the next, however, so these results cannot yet be compared across benchmarks (\cref{tab:evaluation-comparison}). Retained functionality is comparable only within one protocol, and outside authored requirement sequences the obligation record needs annotation (\cref{sec:retention}).

Finally, showing that a configuration of model and harness transfers requires holding it fixed across independent benchmarks and freshly reconstructed repositories (\cref{sec:task-evaluator-validity}), and for continuing work the same test has to be run on held-out project chains.

\subsubsection{Consistent Revision of Code and Knowledge}
\label{sec:consistent-revision}

Selective revision still lacks a direct test: \cref{sec:state-consistency} separates recovering knowledge from repairing inherited code, but no common experiment estimates their relative benefit (\cref{tab:evidence-boundaries}). A useful experiment would hold the project change
fixed, vary the knowledge representation among latest-state summaries,
revision-tagged records, and explicit change histories, and vary the repair actions available, under matched budgets. It would measure use of obsolete information, successful downstream repair, and selectivity itself, because
a repair can succeed without being selective: an agent that rewrites dozens of
files to absorb one API change may pass every check and still have discarded
work that needed no revision. Selectivity has two sides, and both are best judged on behavior, because valid designs can absorb the same change in different files. One is whether the agent changed every behavior that the change requires, which the experiment can fix in advance from the obligation record: the requirements that the change introduces and the obligations that it revises or retires. The other is what the agent changed beyond those behaviors. $R_t$ restricted to the obligations that the change left in force shows whether behavior was lost, and the amount of code changed beyond the revised behavior is reported descriptively, since a justified refactoring can also enlarge it.
Such a comparison would test when provenance helps an agent act, beyond showing that provenance can be stored. EA-Graph
\citep{arxiv260804278} and Impact Is Not Invalidation \citep{arxiv260925130}
take first steps by asking whether a specific stored claim
still holds after a code change (\cref{sec:context-memory}).

Requirement status, the case without a controlled comparison in \cref{tab:evidence-boundaries}, calls for its own
test, which would score the agent's inference about retired requirements
against the obligation record. Take It from Here \citep{arxiv261107307} scores a related inference at project takeover, where no evaluated configuration produces a fully correct requirement state after a request (\cref{sec:context-memory}). Running the same sequence with the record shown and with it hidden (\cref{sec:retention}) would then estimate the effect of making obligation status explicit.

Stored experience must also reach the solver, and in VibeMemBench \citep{arxiv260923570} most tested solver--memory
pairings fail to exceed their matched memory-off baseline
(\cref{sec:context-memory}). Supplying a concise record that applies to the current task and repository revision therefore remains an open design problem. On ChainSWE chains, CoReMem's record of at most ten lines raises a frozen 27B actor's next-issue resolution by about two points (\cref{sec:persistent-adaptation}). Whether such a record also helps an agent repair faults in the inherited code is untested, and VibeMemBench's delivery bottleneck suggests that its form matters.

Revision also has to reach information that should never have been stored. Poisoned records act in later sessions, and deleting one can leave derived summaries, edited code, or learned procedures behind (\cref{sec:security-governance}). Provenance that follows information into everything derived from it is an open problem.

Revision often falls to a successor. For an agent successor, predecessor context in Handoff Debt \citep{arxiv260602875} mainly saves rediscovery effort, whereas in BECOS \citep{arxiv261140983}, records recalled from earlier sessions raise the hidden tests that the final code of a ten-task sequence passes when each task starts a fresh session (\cref{sec:context-memory}). For human successors, a coding agent can weaken its users' comprehension without helping them extend the code later (\cref{sec:human-deployment}). Which content of such records lets the next person or agent continue correctly is not yet known.

\subsubsection{Learning from Inherited State and Delayed Failures}
\label{sec:learning-inherited-state}

Almost all training in the work reviewed here is still confined to a single request (\cref{sec:training}), and the patches that an agent wrote for earlier requests carry into later requests only in chained data: the pull-request chains of daVinci-Agency \citep{arxiv260202619} and the issue chains of CoReMem \citep{arxiv261117316}, whose training rollouts start from the states that the agent's earlier issues in a chain left behind. BugPilot \citep{arxiv251019898}, whose bugs arise when an agent's feature work breaks existing tests, and Self-play SWE-RL \citep{arxiv251218552}, whose higher-order bugs are built from the solver's failed repair patches, also start training tasks from agent patches, but they use these patches to synthesize repair tasks, and neither follows a project through successive requests. daVinci-Agency propagates earlier agent patches through chains of related pull requests, but its reported gains do not isolate that choice from other data decisions (\cref{sec:trajectories}). CoReMem evaluates on held-out chains and compares the base actor without memory, the base actor with memory, and the adapted actor with memory, each on the next issue alone (\cref{sec:persistent-adaptation}). Models trained with and without carried-over state should therefore be compared under matched data and compute, and evaluated for retained functionality and recovery on held-out project chains, before a gain is attributed to chaining.

Credit for delayed failures is the second gap. Process scores in the methods reviewed here rank actions or attempts, select what a rollout retains, redirect a run, form a trajectory-level reward, or guide rollout allocation, each within one task (\cref{sec:rl-critics}), so the next step is training on consequences that remain active after the current request closes. Seq-RL \citep{arxiv261141417} (\cref{sec:persistent-adaptation}), trained on personal-assistant tasks, takes a step in this direction: it mixes into each task's reward the mean outcome of the later tasks in the same session, and on its three sequential evaluations, one of them SWE-Bench Pro, this downstream credit scores higher than a reward for the current task alone, with overlapping 95\% confidence intervals. A later failure should be labeled as a regression, an older defect, or a new requirement before it can train the decision that caused it. Matched checks on saved versions separate the first two, and the obligation record identifies the third (\cref{sec:retention}). Evaluation should then compare downstream retention and
recovery under fixed budgets, alongside success on the current request, to test whether a
policy maintains useful progress beyond the immediate acceptance signal.

Training data that start from an earlier mistake also remain scarce. Successful-only curation removes failed attempts from the data, and the methods that do learn from failures stay within one task or one failed attempt: FailForge \citep{arxiv260808570} learns from guided retries in fresh rollouts (\cref{sec:trajectories}), SPROUT \citep{arxiv261014405} resumes failed rollouts from earlier saved states of the same task, and Self-play SWE-RL builds test-specified repair tasks from failed repair patches (\cref{sec:rollout-curricula}). CoReMem starts its training rollouts from the settled states that a sequence of the agent's earlier requests left behind, and its reward uses only the next issue's tests and the step count. Training that targets the repair of an earlier fault in such a state is still missing.

\subsubsection{Verification Coverage and Reliability}
\label{sec:verification-coverage}

Tests encode only some of the obligations that remain active (\cref{tab:verification-recovery-comparison}). SWE-Proof \citep{arxiv260921190} shows that writing the specification limits what proofs can deliver. Generated assertions can copy the implementation's mistakes, and variant-guided tests such as PROBE need a reference patch (\cref{sec:harness-guardrails}). What is still missing is a way to derive checks for still-active obligations from a project's accepted history.

Learned and agentic judges can add information about design, explanation, and process quality that tests do not encode, but each is another verifier, whose agreement, false positives, and robustness to alternative valid solutions (\cref{sec:task-evaluator-validity}) still have to be measured on long trajectories.

\subsubsection{Coordination, Oversight, and Governance}
\label{sec:coordination-governance}

Parallel agents depend on a shared specification: when shared details are omitted, a conflict report alone does not repair the incompatible representations that result (\cref{sec:planning-coordination}). The open step is to detect, before integration, the semantic disagreements that a structural conflict check misses.

Oversight is limited by review capacity, which repository activity can outgrow (\cref{sec:collaboration}). Review and verification therefore have to be spent where they matter, and how an agent should decide where additional computation is useful remains a research problem (\cref{sec:efficient-sustained-operation}). For continuing projects, adaptive allocation should be tested against uniform
budgets under the same total model and execution cost. One concrete comparison
would allocate extra checks to changes with many downstream dependents, while
holding the overall test budget fixed. Another would reserve recovery budget
for later stages instead of spending it all on the first difficult issue.
Measuring retained obligations and completed chains would show whether
these policies preserve more useful work, with human review time reported as a
separate constraint.

\section{Conclusion}
\label{sec:conclusion}

In a continuing software project, later requests continue from the code that an agent leaves, and tests can check again the behavior for which that code was accepted. We examined long-horizon software engineering through these
inherited consequences, comparing protocols by who produces the next project
state and by whether earlier obligations are rechecked. Of single-episode
builds, reference-updated repositories, and agent-produced chains, only the
last can test continued responsibility for earlier work. Three findings stand out. First,
continuing work depends on keeping project state, communicated requirements,
and retained knowledge aligned. Current results suggest that recovering
knowledge and repairing inherited code are distinct problems: retaining the
dialogue of earlier issues does not consistently recover what is lost when
later issues build on the agent's own patches, so memory, planning, or feedback
should target the failure that actually occurs. Second, almost all training in
the work reviewed here is still confined to a single request, so agents seldom
learn from the states left behind by their own previous work. Third, the
benchmarks we review do not yet report cross-stage retention, recovery, and
cost in a common form; retained functionality and conformance to active
requirements, measured against an explicit obligation record, can anchor such
a report. Beyond measurement, persistence also widens what must be governed,
since poisoned memory can outlive its session and permissions can outlive the
decision that granted them. The practical objective is software that remains
understandable, changeable, verifiable, and recoverable after the current task
ends, and the open problems in \cref{sec:open-challenges} therefore center on selective revision: keeping useful code and knowledge while correcting what
later changes invalidate. Agents that revise in this way would let a team
entrust a project to them and receive it back in better shape, with its
history, its obligations, and the reasons behind its changes intact.

\clearpage
\appendix
\section{Additional Benchmark Settings}
\label{app:protocols}

\Cref{tab:additional-benchmarks} complements \cref{tab:task-benchmark-comparison} by listing further benchmarks with their unit of work and the dependency that each makes visible, without placing them on the two comparison axes. These
entries help select a setting for a particular engineering question.
A study of persistence should also record the repository revision,
the stage boundary, the source of the next snapshot, dialogue retention,
external actors, and the rechecking of prior obligations.

\begingroup
\TableSetup\setlength{\parskip}{0pt}
\begin{longtable}{@{}L{.27\linewidth}L{.29\linewidth}L{\dimexpr.44\linewidth-4\tabcolsep\relax}@{}}
\caption{\textbf{Additional task settings and the engineering dependency they make visible.}}%
\label{tab:additional-benchmarks}\\
\toprule
\TableHeader{Benchmark} & \TableHeader{Work unit} & \TableHeader{Dependency of interest}\\
\midrule
\endfirsthead
\multicolumn{3}{@{}l}{\small\textit{Table \thetable\ continued}}\\
\toprule
\TableHeader{Benchmark} & \TableHeader{Work unit} & \TableHeader{Dependency of interest}\\
\midrule
\endhead
\midrule\multicolumn{3}{r@{}}{\textit{Continued on next page}}\\
\endfoot
\bottomrule
\endlastfoot
\TableGroup{3}{Repository issue resolution}\\*[2pt]
Multi-SWE-bench\newline\TabCite{arxiv250402605} & Multilingual issue repair & Cross-language repository reasoning\\\RowRule
SWE-bench Multimodal\newline\TabCite{arxiv241003859} & Visual JavaScript issue repair & Visual context beyond Python repositories\\\RowRule
SWE-Bench Pro\newline\TabCite{arxiv250916941} & Larger repository changes & Patch scope and repository origin\\\RowRule
SWE-bench-Live\newline\TabCite{arxiv250523419} & Refreshed issue repair & Task recency and repository coverage\\\RowRule
SWE-Bench Pro Verified\newline\TabCite{arxiv260908149} & Audited issue repair & Anti-hacking safeguards and task/test quality\\\RowRule
DeepSWE (benchmark)\newline\TabCite{arxiv260707946} & Original engineering tasks & Hand-written functional verifiers\\\RowRule
SWE-Lancer\newline\TabCite{arxiv250212115} & Freelance implementation and managerial tasks & Realistic requests and task acceptance\\
\TableGroup{3}{Feature and project development}\\*[2pt]
FeatureBench\newline\TabCite{arxiv260210975} & Cross-component features & Interface creation and integration\\\RowRule
FEA-Bench\newline\TabCite{arxiv250306680} & Feature implementation from pull requests & New components within existing code\\\RowRule
GameDevBench\newline\TabCite{arxiv260211103} & Game-project changes & Code, visual assets, and observed behavior\\\RowRule
NL2Repo-Bench\newline\TabCite{arxiv251212730} & Repository generation from requirements & Agent-built structure, dependencies, and interfaces\\\RowRule
Commit0\newline\TabCite{arxiv241201769} & Library generation from a specification & API fidelity under unit-test feedback\\\RowRule
ProgramBench\newline\TabCite{arxiv260503546} & Program reconstruction & Reference behavior; agent-chosen architecture\\\RowRule
SpecBench\newline\TabCite{arxiv260521384} & Systems construction & Visible features versus held-out compositions\\\RowRule
SaaSBench\newline\TabCite{arxiv260517526} & Multi-component applications & Data, APIs, access control, and deployment\\\RowRule
SWE-WebDevBench\newline\TabCite{arxiv260504637} & Application creation; modification on one platform & Product, engineering, and operational concerns\\\RowRule
RoadmapBench\newline\TabCite{arxiv260515846} & Multiple development targets & Coordinated roadmap implementation\\\pagebreak
\TableGroup{3}{Evolution and shared codebases}\\*[2pt]
SWE-EVO\newline\TabCite{arxiv251218470} & Single release transition & Release integration and regression checks\\\RowRule
SWE-Bench-CL\newline\TabCite{arxiv250700014} & Chronologically ordered issues & Experience retained across tasks\\\RowRule
CodeClash\newline\TabCite{arxiv251100839} & Multi-round codebase competition & Agent-maintained codebases under open-ended goals\\\RowRule
RepoReuse\newline\TabCite{arxiv260935357} & Turn-by-turn requirements in one workspace & Reuse versus duplication of accumulated code\\\RowRule
SWE-CI\newline\TabCite{arxiv260303823} & Iterative evolution of the agent's own code toward a target commit & Regressions across up to 20 requirement iterations\\\RowRule
SWE-STEPS\newline\TabCite{arxiv260403035} & Sequences of pull requests & Isolated and sequential runs of the same chain\\\RowRule
SLUMP\newline\TabCite{arxiv260317104} & Progressively revealed design & Fidelity to a design emerging over many requests\\\RowRule
CooperBench\newline\TabCite{arxiv260113295} & Two agents, separate features, one repository & Coordination on a shared codebase\\\RowRule
DEPBENCH\newline\TabCite{arxiv260830300} & Dependency upgrades with hidden breakage & Source adaptation to upstream changes\\\RowRule
SWE Refactor Bench\newline\TabCite{arxiv260823564} & Whole-repository stack migration & Migration completion with behavior preserved\\
\TableGroup{3}{Interaction and extended sessions}\\*[2pt]
SWE-Together\newline\TabCite{arxiv260629957} & Reconstructed coding sessions & Simulated feedback on ongoing work\\\RowRule
SWE-INTERACT\newline\TabCite{arxiv260630573} & User-driven multi-turn session & Requirements revealed progressively through simulated dialogue\\\RowRule
PersonaCodeBench\newline\TabCite{arxiv261105739} & Persona-driven multi-turn session & Task completion and persona requirements, verified separately\\\RowRule
Ambig-SWE\newline\TabCite{arxiv250213069} & Underspecified issue repair & Detecting missing information and asking\\\RowRule
TheAgentCompany\newline\TabCite{arxiv241214161} & Simulated company tasks & Web, code, and coworker communication\\\RowRule
DreamBench-SWE\newline\TabCite{arxiv260820664} & Dependent multi-session tasks & Information carried in memory across sessions\\\RowRule
SWE-Marathon\newline\TabCite{arxiv260607682} & Extended project tasks & Execution and terminal artifact quality\\\RowRule
FronTalk\newline\TabCite{arxiv260104203} & Multi-turn front-end dialogue & Earlier-turn features kept intact\\
\TableGroup{3}{Operations and infrastructure}\\*[2pt]
Terminal-Bench\newline\TabCite{arxiv260111868} & Command-line tasks & Environment state and verified terminal outcomes\\\RowRule
ABC-Bench\newline\TabCite{arxiv260111077} & Containerized deployment & Code, configuration, service behavior\\\RowRule
SWE-InfraBench\newline\TabCite{arxiv260605249} & Infrastructure-as-code changes & Dependencies among cloud resources\\\pagebreak
\TableGroup{3}{Security}\\*[2pt]
VulnGym\newline\TabCite{arxiv260802001} & Repository-level vulnerability detection & Security-relevant paths across a codebase\\\RowRule
SecureVibeBench\newline\TabCite{arxiv250922097} & Security-sensitive edits & Functional and security requirements\\\RowRule
CyberGym-E2E\newline\TabCite{arxiv260604460} & Vulnerability lifecycle & Discovery, proof of concept, and patch; post-patch functionality\\\RowRule
EVMbench\newline\TabCite{arxiv260304915} & Smart-contract security & Detection, exploitation, repair;\newline execution state\\\RowRule
LinuxArena\newline\TabCite{arxiv260415384} & Engineering tasks in live multi-service environments & Operational effects and adversarial actions\\
\end{longtable}
\endgroup

\clearpage
\pagestyle{swerefs}
\phantomsection\addcontentsline{toc}{section}{References}
\bibliographystyle{plainnat}
\bibliography{references}

\begin{thebibliography}{521}
\providecommand{\natexlab}[1]{#1}
\providecommand{\url}[1]{\texttt{#1}}
\expandafter\ifx\csname urlstyle\endcsname\relax
  \providecommand{\doi}[1]{doi: #1}\else
  \providecommand{\doi}{doi: \begingroup \urlstyle{rm}\Url}\fi

\bibitem[Adamczewski et~al.(2026)Adamczewski, Owen, Rein, Brand, Edkins, Hart,
  and O'Connell]{arxiv260630182}
Tom Adamczewski, David Owen, David Rein, Florian Brand, Giles Edkins, Allen
  Hart, and Daniel O'Connell.
\newblock {MirrorCode: AI can rebuild entire programs from behavior alone}.
\newblock arXiv preprint arXiv:2606.30182, 2026.
\newblock URL \url{https://arxiv.org/abs/2606.30182}.

\bibitem[Afroz et~al.(2026)Afroz, Miller, Menezes, Gilmour, Sarma, and
  Feng]{arxiv260704003}
Sadia Afroz, Courtney Miller, Tyler Menezes, Edward Gilmour, Anita Sarma, and
  Zixuan Feng.
\newblock {"AI Slop is DDoSing Open Source": Understanding the Impact of
  AI-Generated Contributions on Open Source Sustainability}.
\newblock arXiv preprint arXiv:2607.04003, 2026.
\newblock URL \url{https://arxiv.org/abs/2607.04003}.

\bibitem[Agarwal et~al.(2026)Agarwal, He, and Vasilescu]{arxiv260113597}
Shyam Agarwal, Hao He, and Bogdan Vasilescu.
\newblock {AI IDEs or Autonomous Agents? Measuring the Impact of Coding Agents
  on Software Development}.
\newblock arXiv preprint arXiv:2601.13597, 2026.
\newblock URL \url{https://arxiv.org/abs/2601.13597}.

\bibitem[Aggarwal and Hu(2026)]{arxiv261131839}
Avi Aggarwal and Yiran Hu.
\newblock {Spec-Test Coverage Gap: Detecting Overspecified Tests in
  SWE-Bench-Style Benchmarks}.
\newblock arXiv preprint arXiv:2611.31839, 2026.
\newblock URL \url{https://arxiv.org/abs/2611.31839}.

\bibitem[Ahmad et~al.(2026)Ahmad, Ludwig, Majumdar, and
  Ginsburg]{arxiv260616038}
Wasi~Uddin Ahmad, Nikolai Ludwig, Somshubra Majumdar, and Boris Ginsburg.
\newblock {Open-SWE-Traces: Advancing Dual-Mode Multilingual Distillation for
  Software Engineering Agents}.
\newblock arXiv preprint arXiv:2606.16038, 2026.
\newblock URL \url{https://arxiv.org/abs/2606.16038}.

\bibitem[Ahmed et~al.(2026)Ahmed, Ganhotra, Shinnar, and
  Hirzel]{arxiv251116858}
Toufique Ahmed, Jatin Ganhotra, Avraham Shinnar, and Martin Hirzel.
\newblock {Investigating Test Overfitting on SWE-bench}.
\newblock In \emph{34th ACM Joint European Software Engineering Conference and
  Symposium on the Foundations of Software Engineering (FSE Companion '26)}.
  ACM, 2026.
\newblock \doi{10.1145/3803437.3805574}.
\newblock URL \url{https://doi.org/10.1145/3803437.3805574}.

\bibitem[Aleithan et~al.(2024)Aleithan, Xue, Mohajer, Nnorom, Uddin, and
  Wang]{arxiv241006992}
Reem Aleithan, Haoran Xue, Mohammad~Mahdi Mohajer, Elijah Nnorom, Gias Uddin,
  and Song Wang.
\newblock {SWE-Bench+: Enhanced Coding Benchmark for LLMs}.
\newblock arXiv preprint arXiv:2410.06992, 2024.
\newblock URL \url{https://arxiv.org/abs/2410.06992}.

\bibitem[Alonso et~al.(2026)Alonso, Yovine, and Braberman]{arxiv260317973}
Pepe Alonso, Sergio Yovine, and Victor~A. Braberman.
\newblock {TDAD: Test-Driven Agentic Development - Reducing Code Regressions in
  AI Coding Agents via Graph-Based Impact Analysis}.
\newblock arXiv preprint arXiv:2603.17973, 2026.
\newblock URL \url{https://arxiv.org/abs/2603.17973}.

\bibitem[Anand(2026)]{arxiv260925130}
Atul Anand.
\newblock {Impact Is Not Invalidation: Ask About the Claim, Not the Diff}.
\newblock arXiv preprint arXiv:2609.25130, 2026.
\newblock URL \url{https://arxiv.org/abs/2609.25130}.

\bibitem[Antoniades et~al.(2024)Antoniades, Örwall, Zhang, Xie, Goyal, and
  Wang]{arxiv241020285}
Antonis Antoniades, Albert Örwall, Kexun Zhang, Yuxi Xie, Anirudh Goyal, and
  William Wang.
\newblock {SWE-Search: Enhancing Software Agents with Monte Carlo Tree Search
  and Iterative Refinement}.
\newblock arXiv preprint arXiv:2410.20285, 2024.
\newblock URL \url{https://arxiv.org/abs/2410.20285}.

\bibitem[Applis et~al.(2025)Applis, Zhang, Liang, Jiang, Tan, and
  Roychoudhury]{arxiv250614683}
Leonhard Applis, Yuntong Zhang, Shanchao Liang, Nan Jiang, Lin Tan, and Abhik
  Roychoudhury.
\newblock {Unified Software Engineering Agent as AI Software Engineer}.
\newblock arXiv preprint arXiv:2506.14683, 2025.
\newblock URL \url{https://arxiv.org/abs/2506.14683}.

\bibitem[Arora et~al.(2025)Arora, Jang, and Moghaddam]{arxiv250709063}
Avi Arora, Jinu Jang, and Roshanak~Zilouchian Moghaddam.
\newblock {SetupBench: Assessing Software Engineering Agents' Ability to
  Bootstrap Development Environments}.
\newblock arXiv preprint arXiv:2507.09063, 2025.
\newblock URL \url{https://arxiv.org/abs/2507.09063}.

\bibitem[Arora et~al.(2024)Arora, Sonwane, Wadhwa, Mehrotra, Utpala, Bairi,
  Kanade, and Natarajan]{arxiv240611638}
Daman Arora, Atharv Sonwane, Nalin Wadhwa, Abhav Mehrotra, Saiteja Utpala,
  Ramakrishna Bairi, Aditya Kanade, and Nagarajan Natarajan.
\newblock {MASAI: Modular Architecture for Software-engineering AI Agents}.
\newblock arXiv preprint arXiv:2406.11638, 2024.
\newblock URL \url{https://arxiv.org/abs/2406.11638}.

\bibitem[Asawa et~al.(2026)Asawa, Glaze, Orlanski, Ramakrishnan, Xu, Biswal,
  Chen, Sala, Zaharia, and Gonzalez]{arxiv260605661}
Parth Asawa, Christopher~M. Glaze, Gabriel Orlanski, Ramya Ramakrishnan, Benji
  Xu, Asim Biswal, Vincent~Sunn Chen, Frederic Sala, Matei Zaharia, and
  Joseph~E. Gonzalez.
\newblock {Continual Learning Bench: Evaluating Frontier AI Systems in
  Real-World Stateful Environments}.
\newblock arXiv preprint arXiv:2606.05661, 2026.
\newblock URL \url{https://arxiv.org/abs/2606.05661}.

\bibitem[Bacchelli and Bird(2013)]{bacchelliBird2013review}
Alberto Bacchelli and Christian Bird.
\newblock {Expectations, Outcomes, and Challenges of Modern Code Review}.
\newblock In \emph{Proceedings of the 35th International Conference on Software
  Engineering}, pages 712--721. IEEE, 2013.
\newblock \doi{10.1109/ICSE.2013.6606617}.
\newblock URL \url{https://doi.org/10.1109/ICSE.2013.6606617}.

\bibitem[Badertdinov et~al.(2025)Badertdinov, Golubev, Nekrashevich, Shevtsov,
  Karasik, Andriushchenko, Trofimova, Litvintseva, and Yangel]{arxiv250520411}
Ibragim Badertdinov, Alexander Golubev, Maksim Nekrashevich, Anton Shevtsov,
  Simon Karasik, Andrei Andriushchenko, Maria Trofimova, Daria Litvintseva, and
  Boris Yangel.
\newblock {SWE-rebench: An Automated Pipeline for Task Collection and
  Decontaminated Evaluation of Software Engineering Agents}.
\newblock In \emph{Advances in Neural Information Processing Systems 38}, 2025.
\newblock URL \url{https://arxiv.org/abs/2505.20411}.

\bibitem[Badertdinov et~al.(2026)Badertdinov, Nekrashevich, Shevtsov, and
  Golubev]{arxiv260223866}
Ibragim Badertdinov, Maksim Nekrashevich, Anton Shevtsov, and Alexander
  Golubev.
\newblock {SWE-rebench V2: Language-Agnostic SWE Task Collection at Scale}.
\newblock arXiv preprint arXiv:2602.23866, 2026.
\newblock URL \url{https://arxiv.org/abs/2602.23866}.

\bibitem[Bai et~al.(2026{\natexlab{a}})Bai, Jian, Yan, Chen, and
  Wen]{arxiv261124073}
Bizhe Bai, Jiliang Jian, Yuqing Yan, Tao Chen, and Ying Wen.
\newblock {3D GameDev Arena: Benchmarking Coding Agents That Plan, Build, and
  Playtest extreme Long-Horizon Browser Games}.
\newblock arXiv preprint arXiv:2611.24073, 2026{\natexlab{a}}.
\newblock URL \url{https://arxiv.org/abs/2611.24073}.

\bibitem[Bai et~al.(2026{\natexlab{b}})Bai, Huang, Wang, Sun, Mihalcea,
  Brynjolfsson, Pentland, and Pei]{arxiv260422750}
Longju Bai, Zhemin Huang, Xingyao Wang, Jiao Sun, Rada Mihalcea, Erik
  Brynjolfsson, Alex Pentland, and Jiaxin Pei.
\newblock {How Do AI Agents Spend Your Money? Analyzing and Predicting Token
  Consumption in Agentic Coding Tasks}.
\newblock arXiv preprint arXiv:2604.22750, 2026{\natexlab{b}}.
\newblock URL \url{https://arxiv.org/abs/2604.22750}.

\bibitem[Bairi et~al.(2024)Bairi, Sonwane, Kanade, C, Iyer, Parthasarathy,
  Rajamani, Ashok, and Shet]{arxiv230912499}
Ramakrishna Bairi, Atharv Sonwane, Aditya Kanade, Vageesh~D C, Arun Iyer,
  Suresh Parthasarathy, Sriram Rajamani, B.~Ashok, and Shashank Shet.
\newblock {CodePlan: Repository-level Coding using LLMs and Planning}.
\newblock \emph{Proceedings of the ACM on Software Engineering}, 1\penalty0
  (FSE):\penalty0 675--698, 2024.
\newblock \doi{10.1145/3643757}.
\newblock URL \url{https://arxiv.org/abs/2309.12499}.

\bibitem[Balepur et~al.(2026)Balepur, Baumler, Chen, Choi, Rudinger, and
  Boyd-Graber]{arxiv260726375}
Nishant Balepur, Connor Baumler, Valerie Chen, Eunsol Choi, Rachel Rudinger,
  and Jordan~Lee Boyd-Graber.
\newblock {(Im)Paired Programming: Coding Agents Improve Productivity but Harm
  Understanding}.
\newblock arXiv preprint arXiv:2607.26375, 2026.
\newblock URL \url{https://arxiv.org/abs/2607.26375}.

\bibitem[Barbaste et~al.(2026)Barbaste, Darrigol, Vu, and
  Wiltberger]{arxiv260900006}
Paul Barbaste, Tristan Darrigol, Germain Vu, and Tom Wiltberger.
\newblock {Harness Engineering: Anatomy, Architecture, and Evolution of Coding
  Agents -- A Source-Code Study of Eleven Systems}.
\newblock arXiv preprint arXiv:2609.00006, 2026.
\newblock URL \url{https://arxiv.org/abs/2609.00006}.

\bibitem[Barke et~al.(2023)Barke, James, and Polikarpova]{barke2023grounded}
Shraddha Barke, Michael~B. James, and Nadia Polikarpova.
\newblock {Grounded Copilot: How Programmers Interact with Code-Generating
  Models}.
\newblock \emph{Proceedings of the ACM on Programming Languages}, 7\penalty0
  (OOPSLA1):\penalty0 78:1--78:27, 2023.
\newblock \doi{10.1145/3586030}.
\newblock URL \url{https://doi.org/10.1145/3586030}.

\bibitem[Barr et~al.(2015)Barr, Harman, McMinn, Shahbaz, and
  Yoo]{barr2015OracleSurvey}
Earl~T. Barr, Mark Harman, Phil McMinn, Muzammil Shahbaz, and Shin Yoo.
\newblock {The Oracle Problem in Software Testing: A Survey}.
\newblock \emph{IEEE Transactions on Software Engineering}, 41\penalty0
  (5):\penalty0 507--525, 2015.
\newblock \doi{10.1109/TSE.2014.2372785}.
\newblock URL \url{https://doi.org/10.1109/TSE.2014.2372785}.

\bibitem[Baumann et~al.(2026)Baumann, Padmakumar, Li, Yang, Yang, and
  Koyejo]{arxiv260420779}
Joachim Baumann, Vishakh Padmakumar, Xiang Li, John Yang, Diyi Yang, and Sanmi
  Koyejo.
\newblock {SWE-chat: Coding Agent Interactions From Real Users in the Wild}.
\newblock arXiv preprint arXiv:2604.20779, 2026.
\newblock URL \url{https://arxiv.org/abs/2604.20779}.

\bibitem[Becker et~al.(2025)Becker, Rush, Barnes, and Rein]{arxiv250709089}
Joel Becker, Nate Rush, Elizabeth Barnes, and David Rein.
\newblock {Measuring the Impact of Early-2025 AI on Experienced Open-Source
  Developer Productivity}.
\newblock arXiv preprint arXiv:2507.09089, 2025.
\newblock URL \url{https://arxiv.org/abs/2507.09089}.

\bibitem[Benkovich and Valkov(2026)]{arxiv260201465}
Nikita Benkovich and Vitalii Valkov.
\newblock {Agyn: A Multi-Agent System for Team-Based Autonomous Software
  Engineering}.
\newblock arXiv preprint arXiv:2602.01465, 2026.
\newblock URL \url{https://arxiv.org/abs/2602.01465}.

\bibitem[Bin et~al.(2026)Bin, Yuan, Zeng, Ye, Shao, Qian, Ye, Ding, Wang, Zeng,
  Song, and Shen]{arxiv260820485}
Yi~Bin, Xiaoyang Yuan, Haoxi Zeng, Wencheng Ye, Wenqi Shao, Chen Qian, Wei Ye,
  Yujuan Ding, Zheng Wang, Pengpeng Zeng, Jingkuan Song, and Heng~Tao Shen.
\newblock {Terminal Agents: A Survey of AI Agents in Command-Line
  Environments}.
\newblock arXiv preprint arXiv:2608.20485, 2026.
\newblock URL \url{https://arxiv.org/abs/2608.20485}.

\bibitem[bin Tengku~Harizam and binti Adzhan(2026)]{arxiv261209551}
Tengku Aideed~Amsyar bin Tengku~Harizam and Nabilah~Aliah binti Adzhan.
\newblock {I Told You Not To: Coding Agents Break Owner Rules They Can Still
  See}.
\newblock arXiv preprint arXiv:2612.09551, 2026.
\newblock URL \url{https://arxiv.org/abs/2612.09551}.

\bibitem[Bjarnason et~al.(2026)Bjarnason, Silva, and Monperrus]{arxiv260207150}
Bjarni~Haukur Bjarnason, Andr{\'e} Silva, and Martin Monperrus.
\newblock {On Randomness in Agentic Evals}.
\newblock arXiv preprint arXiv:2602.07150, 2026.
\newblock URL \url{https://arxiv.org/abs/2602.07150}.

\bibitem[Bohner and Arnold(1996)]{bohnerArnold1996impact}
Shawn~A. Bohner and Robert~S. Arnold.
\newblock \emph{{Software Change Impact Analysis}}.
\newblock IEEE Computer Society Press, 1996.
\newblock ISBN 978-0-8186-7384-9.

\bibitem[Bolin(2026)]{title4f96e34796ab2b99}
Michael Bolin.
\newblock {Unrolling the Codex agent loop}, 2026.
\newblock URL \url{https://openai.com/index/unrolling-the-codex-agent-loop/}.

\bibitem[Booth et~al.(2024)Booth, Souppaya, Vassilev, Ogata, Stanley, and
  Scarfone]{doi7a30d4dad6d881e0}
Harold Booth, Murugiah Souppaya, Apostol Vassilev, Michael Ogata, Martin
  Stanley, and Karen Scarfone.
\newblock {Secure Software Development Practices for Generative AI and Dual-Use
  Foundation Models: An SSDF Community Profile}.
\newblock Technical report, National Institute of Standards and Technology
  (U.S.), 2024.
\newblock URL \url{https://csrc.nist.gov/pubs/sp/800/218/a/final}.

\bibitem[Booth et~al.(2026)Booth, Fisher, Galluzzo, and
  Roberts]{title88606112e16ef350}
Harold Booth, William Fisher, Ryan Galluzzo, and Joshua Roberts.
\newblock {Accelerating the Adoption of Software and Artificial Intelligence
  Agent Identity and Authorization}, 2026.
\newblock URL
  \url{https://csrc.nist.gov/pubs/other/2026/02/05/accelerating-the-adoption-of-software-and-ai-agent/ipd}.

\bibitem[Borg et~al.(2025)Borg, Hewett, Hagatulah, Couderc, Söderberg, Graham,
  Kini, and Farley]{arxiv250700788}
Markus Borg, Dave Hewett, Nadim Hagatulah, Noric Couderc, Emma Söderberg,
  Donald Graham, Uttam Kini, and Dave Farley.
\newblock {Echoes of AI: Investigating the Downstream Effects of AI Assistants
  on Software Maintainability}.
\newblock arXiv preprint arXiv:2507.00788, 2025.
\newblock URL \url{https://arxiv.org/abs/2507.00788}.

\bibitem[Bouzenia and Pradel(2025)]{arxiv250618824}
Islem Bouzenia and Michael Pradel.
\newblock {Understanding Software Engineering Agents: A Study of
  Thought-Action-Result Trajectories}.
\newblock arXiv preprint arXiv:2506.18824, 2025.
\newblock URL \url{https://arxiv.org/abs/2506.18824}.

\bibitem[Bouzenia et~al.(2025)Bouzenia, Devanbu, and Pradel]{arxiv240317134}
Islem Bouzenia, Premkumar Devanbu, and Michael Pradel.
\newblock {RepairAgent: An Autonomous, LLM-Based Agent for Program Repair}.
\newblock In \emph{2025 IEEE/ACM 47th International Conference on Software
  Engineering (ICSE)}, pages 2188--2200. IEEE, 2025.
\newblock \doi{10.1109/icse55347.2025.00157}.
\newblock URL \url{https://arxiv.org/abs/2403.17134}.

\bibitem[Buchanan et~al.(2026)Buchanan, Zhou, Linderman, and
  R{\'e}]{arxiv261108417}
E.~Kelly Buchanan, Crystal Zhou, Scott~W. Linderman, and Christopher R{\'e}.
\newblock {Benchmarks as Software: Terminal-Bench and the Case for Continuous
  Benchmarks}.
\newblock arXiv preprint arXiv:2611.08417, 2026.
\newblock URL \url{https://arxiv.org/abs/2611.08417}.

\bibitem[Bühler et~al.(2026)Bühler, Biagiola, Di~Grazia, and
  Salvaneschi]{arxiv251021236}
Christoph Bühler, Matteo Biagiola, Luca Di~Grazia, and Guido Salvaneschi.
\newblock {AgentBound: Securing Execution Boundaries of AI Agents}.
\newblock \emph{Proceedings of the ACM on Software Engineering}, 3\penalty0
  (FSE):\penalty0 2141--2164, 2026.
\newblock \doi{10.1145/3808103}.
\newblock URL \url{https://doi.org/10.1145/3808103}.

\bibitem[Cao et~al.(2026)Cao, Lin, Gu, Luo, and Ma]{cao2026diffcot}
Shidong Cao, Hongzhan Lin, Yuxuan Gu, Ziyang Luo, and Jing Ma.
\newblock {DiffCoT: Diffusion-styled Chain-of-Thought Reasoning in LLMs}.
\newblock In \emph{Findings of the Association for Computational Linguistics:
  ACL 2026}, pages 38942--38957. Association for Computational Linguistics,
  2026.
\newblock \doi{10.18653/v1/2026.findings-acl.1939}.
\newblock URL \url{https://aclanthology.org/2026.findings-acl.1939/}.

\bibitem[Cao et~al.(2025)Cao, Li, Zhao, Yuan, Hegde, Chen, Ruan, Griggs, Liu,
  Tang, Liaw, Moritz, Zaharia, Gonzalez, and Stoica]{arxiv251116108}
Shiyi Cao, Dacheng Li, Fangzhou Zhao, Shuo Yuan, Sumanth~R. Hegde, Connor Chen,
  Charlie Ruan, Tyler Griggs, Shu Liu, Eric Tang, Richard Liaw, Philipp Moritz,
  Matei Zaharia, Joseph~E. Gonzalez, and Ion Stoica.
\newblock {SkyRL-Agent: Efficient RL Training for Multi-turn LLM Agent}.
\newblock arXiv preprint arXiv:2511.16108, 2025.
\newblock URL \url{https://arxiv.org/abs/2511.16108}.

\bibitem[Ceka et~al.(2026)Ceka, Mitchell, Pujar, Buratti, Ramji, Yang, Kaiser,
  and Ray]{arxiv250608311}
Ira Ceka, Hailie Mitchell, Saurabh Pujar, Luca Buratti, Shyam Ramji, Junfeng
  Yang, Gail Kaiser, and Baishakhi Ray.
\newblock {Understanding Automated Program Repair Agents Through the Lens of
  Traceability: An Empirical Study}.
\newblock In \emph{Proceedings of the ACM SIGSOFT International Symposium on
  Software Testing and Analysis (ISSTA 2026)}, 2026.
\newblock URL
  \url{https://conf.researchr.org/track/issta-2026/issta-2026-research-papers}.

\bibitem[Cemri et~al.(2025)Cemri, Pan, Yang, Agrawal, Chopra, Tiwari, Keutzer,
  Parameswaran, Klein, Ramchandran, Zaharia, Gonzalez, and
  Stoica]{arxiv250313657}
Mert Cemri, Melissa~Z. Pan, Shuyi Yang, Lakshya~A. Agrawal, Bhavya Chopra,
  Rishabh Tiwari, Kurt Keutzer, Aditya Parameswaran, Dan Klein, Kannan
  Ramchandran, Matei Zaharia, Joseph~E. Gonzalez, and Ion Stoica.
\newblock {Why Do Multi-Agent LLM Systems Fail?}
\newblock arXiv preprint arXiv:2503.13657, 2025.
\newblock URL \url{https://arxiv.org/abs/2503.13657}.

\bibitem[Chan et~al.(2024)Chan, Chowdhury, Jaffe, Aung, Sherburn, Mays,
  Starace, Liu, Maksin, Patwardhan, Weng, and Mądry]{arxiv241007095}
Jun~Shern Chan, Neil Chowdhury, Oliver Jaffe, James Aung, Dane Sherburn, Evan
  Mays, Giulio Starace, Kevin Liu, Leon Maksin, Tejal Patwardhan, Lilian Weng,
  and Aleksander Mądry.
\newblock {MLE-bench: Evaluating Machine Learning Agents on Machine Learning
  Engineering}.
\newblock arXiv preprint arXiv:2410.07095, 2024.
\newblock URL \url{https://arxiv.org/abs/2410.07095}.

\bibitem[Chang et~al.(2026)Chang, Ma, Miao, Liu, Gao, Zhao, Sun, Sun, Zhao, and
  Li]{arxiv261102017}
Shuochen Chang, Qianli Ma, Yibo Miao, Qingyang Liu, Bingjie Gao, Haonan Zhao,
  Siyu Sun, Yulin Sun, Han Zhao, and Jiangtong Li.
\newblock {Switch-SWE: Do Coding Agents Hold Focus When Switching Between
  Unfinished Tasks?}
\newblock arXiv preprint arXiv:2611.02017, 2026.
\newblock URL \url{https://arxiv.org/abs/2611.02017}.

\bibitem[Chapados et~al.(2026)Chapados, Gagn{\'e}, and Dziri]{arxiv261123817}
Nicolas Chapados, Jean-Fran{\c{c}}ois Gagn{\'e}, and Nouha Dziri.
\newblock {Metrics-in-the-Loop: Complexity Feedback Reshapes Agent-Written
  Code}.
\newblock arXiv preprint arXiv:2611.23817, 2026.
\newblock URL \url{https://arxiv.org/abs/2611.23817}.

\bibitem[Chatlatanagulchai et~al.(2025)Chatlatanagulchai, Thonglek, Reid,
  Kashiwa, Leelaprute, Rungsawang, Manaskasemsak, and Iida]{arxiv250914744}
Worawalan Chatlatanagulchai, Kundjanasith Thonglek, Brittany Reid, Yutaro
  Kashiwa, Pattara Leelaprute, Arnon Rungsawang, Bundit Manaskasemsak, and
  Hajimu Iida.
\newblock {On the Use of Agentic Coding Manifests: An Empirical Study of Claude
  Code}.
\newblock In \emph{Proceedings of the 26th International Conference on
  Product-Focused Software Process Improvement (PROFES 2025)}, 2025.
\newblock URL \url{https://arxiv.org/abs/2509.14744}.

\bibitem[Chen et~al.(2024)Chen, Lin, Zeng, Zan, Wang, Cheshkov, Sun, Yu, Dong,
  Aliev, Wang, Cheng, Liang, Ma, Bian, Xie, and Wang]{arxiv240601304}
Dong Chen, Shaoxin Lin, Muhan Zeng, Daoguang Zan, Jian-Gang Wang, Anton
  Cheshkov, Jun Sun, Hao Yu, Guoliang Dong, Artem Aliev, Jie Wang, Xiao Cheng,
  Guangtai Liang, Yuchi Ma, Pan Bian, Tao Xie, and Qianxiang Wang.
\newblock {CodeR: Issue Resolving with Multi-Agent and Task Graphs}.
\newblock arXiv preprint arXiv:2406.01304, 2024.
\newblock URL \url{https://arxiv.org/abs/2406.01304}.

\bibitem[Chen et~al.(2026{\natexlab{a}})Chen, Liu, Huang, Zhang, Jiang, Wang,
  Sun, He, Li, Hu, Hao, and Feng]{arxiv261027524}
Guorui Chen, Tao Liu, Zhenzhen Huang, Yidan Zhang, Liyu Jiang, Shuoyuan Wang,
  Hanchen Sun, Xu~He, Dong Li, Yihan Hu, Jianye Hao, and Lei Feng.
\newblock {MemDev-Bench: Does Memory Help Code Agents? Benchmarking Memory
  Systems over Real Repository Histories}.
\newblock arXiv preprint arXiv:2610.27524, 2026{\natexlab{a}}.
\newblock URL \url{https://arxiv.org/abs/2610.27524}.

\bibitem[Chen et~al.(2026{\natexlab{b}})Chen, Xu, Wei, Chen, and
  Zhao]{arxiv260303823}
Jialong Chen, Xander Xu, Hu~Wei, Chuan Chen, and Bing Zhao.
\newblock {SWE-CI: Evaluating Agent Capabilities in Maintaining Codebases via
  Continuous Integration}.
\newblock arXiv preprint arXiv:2603.03823, 2026{\natexlab{b}}.
\newblock URL \url{https://arxiv.org/abs/2603.03823}.

\bibitem[Chen et~al.(2026{\natexlab{c}})Chen, Huang, Lyu, An, Shi, Yang, Zhang,
  Tian, Li, Li, Zhou, Hu, and Lo]{arxiv250922097}
Junkai Chen, Huihui Huang, Yunbo Lyu, Junwen An, Jieke Shi, Chengran Yang, Ting
  Zhang, Haoye Tian, Yikun Li, Zhenhao Li, Xin Zhou, Xing Hu, and David Lo.
\newblock {SecureVibeBench: Benchmarking Secure Vibe Coding of AI Agents via
  Reconstructing Vulnerability-Introducing Scenarios}.
\newblock In \emph{Proceedings of the 64th Annual Meeting of the Association
  for Computational Linguistics (Volume 1: Long Papers)}, pages 24144--24168.
  Association for Computational Linguistics, 2026{\natexlab{c}}.
\newblock \doi{10.18653/v1/2026.acl-long.1107}.
\newblock URL \url{https://arxiv.org/abs/2509.22097}.

\bibitem[Chen et~al.(2021)Chen, Tworek, Jun, Yuan, de~Oliveira~Pinto, Kaplan,
  Edwards, Burda, Joseph, Brockman, et~al.]{chen2021evaluating}
Mark Chen, Jerry Tworek, Heewoo Jun, Qiming Yuan, Henrique~Ponde
  de~Oliveira~Pinto, Jared Kaplan, Harri Edwards, Yuri Burda, Nicholas Joseph,
  Greg Brockman, et~al.
\newblock {Evaluating Large Language Models Trained on Code}.
\newblock arXiv preprint arXiv:2107.03374, 2021.
\newblock URL \url{https://arxiv.org/abs/2107.03374}.

\bibitem[Chen et~al.(2026{\natexlab{d}})Chen, Zhang, Feng, Wang, Zhao, Cao,
  Yang, Chen, Li, Ma, Ge, Zhang, Cui, Liu, Zhou, Sun, Lin, Hui, and
  Liu]{arxiv260202361}
Mouxiang Chen, Lei Zhang, Yunlong Feng, Xuwu Wang, Wenting Zhao, Ruisheng Cao,
  Jiaxi Yang, Jiawei Chen, Mingze Li, Zeyao Ma, Hao Ge, Zongmeng Zhang, Zeyu
  Cui, Dayiheng Liu, Jingren Zhou, Jianling Sun, Junyang Lin, Binyuan Hui, and
  Zhongxin Liu.
\newblock {SWE-Universe: Scale Real-World Verifiable Environments to Millions}.
\newblock arXiv preprint arXiv:2602.02361, 2026{\natexlab{d}}.
\newblock URL \url{https://arxiv.org/abs/2602.02361}.

\bibitem[Chen et~al.(2025{\natexlab{a}})Chen, Lin, Shi, Lian, Gu, Yun, Chen,
  Cao, Liu, Xia, and Wang]{arxiv250723361}
Silin Chen, Shaoxin Lin, Yuling Shi, Heng Lian, Xiaodong Gu, Longfei Yun, Dong
  Chen, Lin Cao, Jiyang Liu, Nu~Xia, and Qianxiang Wang.
\newblock {SWE-Exp: Experience-Driven Software Issue Resolution}.
\newblock arXiv preprint arXiv:2507.23361, 2025{\natexlab{a}}.
\newblock URL \url{https://arxiv.org/abs/2507.23361}.

\bibitem[Chen et~al.(2026{\natexlab{e}})Chen, Li, Gu, Shi, and
  Guan]{arxiv260818933}
Silin Chen, Han Li, Xiaodong Gu, Yuling Shi, and Haibing Guan.
\newblock {SkillForge: Self-Distilling Agents for Project-Specific Issue
  Resolution}.
\newblock arXiv preprint arXiv:2608.18933, 2026{\natexlab{e}}.
\newblock URL \url{https://arxiv.org/abs/2608.18933}.

\bibitem[Chen et~al.(2025{\natexlab{b}})Chen, Talwalkar, Brennan, and
  Neubig]{arxiv250708149}
Valerie Chen, Ameet Talwalkar, Robert Brennan, and Graham Neubig.
\newblock {Code with Me or for Me? How Increasing AI Automation Transforms
  Developer Workflows}.
\newblock arXiv preprint arXiv:2507.08149, 2025{\natexlab{b}}.
\newblock URL \url{https://arxiv.org/abs/2507.08149}.

\bibitem[Chen et~al.(2026{\natexlab{f}})Chen, Lu, Shen, Li, Guo, Sun, Zhang,
  Zhang, Ban, Li, Wang, and Zhuang]{arxiv261134400}
Wei Chen, Xiaodong Lu, Weihao Shen, Gongxun Li, Xingyu Guo, Qihang Sun, Fuwei
  Zhang, Zhao Zhang, Yikun Ban, Shuang Li, Deqing Wang, and Fuzhen Zhuang.
\newblock {EvoLink-Bench: A Benchmark for Evaluating Self-Evolving Agents in
  Long-Horizon Interdependent Task Streams}.
\newblock arXiv preprint arXiv:2611.34400, 2026{\natexlab{f}}.
\newblock URL \url{https://arxiv.org/abs/2611.34400}.

\bibitem[Chen et~al.(2026{\natexlab{g}})Chen, Xie, Fu, Zhou, Yu, and
  Xuan]{arxiv260727080}
Xuanze Chen, Xukang Xie, Wentao Fu, Jiajun Zhou, Shanqing Yu, and Qi~Xuan.
\newblock {MemSecBench: Tracking Agent Memory Poisoning from Persistence to
  Consequence and Repair}.
\newblock arXiv preprint arXiv:2607.27080, 2026{\natexlab{g}}.
\newblock URL \url{https://arxiv.org/abs/2607.27080}.

\bibitem[Chen et~al.(2025{\natexlab{c}})Chen, Ahmed, Jabbarvand, and
  Hirzel]{arxiv251018270}
Yang Chen, Toufique Ahmed, Reyhaneh Jabbarvand, and Martin Hirzel.
\newblock {Can Old Tests Do New Tricks for Resolving SWE Issues?}
\newblock arXiv preprint arXiv:2510.18270, 2025{\natexlab{c}}.
\newblock URL \url{https://arxiv.org/abs/2510.18270}.

\bibitem[Chen et~al.(2026{\natexlab{h}})Chen, Chang, Chawa, Lin, Chen, Wang,
  and Hassan]{arxiv260727146}
Yihao Chen, Shi Chang, Khaled Chawa, Feng Lin, Boyuan Chen, Shaowei Wang, and
  Ahmed~E. Hassan.
\newblock {MindForge: Teaching Small Language Models Whole-Life-Cycle Software
  Engineering via Source-Free Program Synthesis}.
\newblock arXiv preprint arXiv:2607.27146, 2026{\natexlab{h}}.
\newblock URL \url{https://arxiv.org/abs/2607.27146}.

\bibitem[Chen et~al.(2025{\natexlab{d}})Chen, Tang, Deng, Wu, Wu, Jiang,
  Prasanna, Cohan, and Wang]{arxiv250309089}
Zhaoling Chen, Xiangru Tang, Gangda Deng, Fang Wu, Jialong Wu, Zhiwei Jiang,
  Viktor Prasanna, Arman Cohan, and Xingyao Wang.
\newblock {LocAgent: Graph-Guided LLM Agents for Code Localization}.
\newblock arXiv preprint arXiv:2503.09089, 2025{\natexlab{d}}.
\newblock URL \url{https://arxiv.org/abs/2503.09089}.

\bibitem[Chen et~al.(2026{\natexlab{i}})Chen, Sun, Shi, Peng, Gu, Lo, and
  Jiang]{arxiv260207900}
Zhi Chen, Zhensu Sun, Yuling Shi, Chao Peng, Xiaodong Gu, David Lo, and
  Lingxiao Jiang.
\newblock {Rethinking the Value of Agent-Generated Tests for LLM-Based Software
  Engineering Agents}.
\newblock arXiv preprint arXiv:2602.07900, 2026{\natexlab{i}}.
\newblock URL \url{https://arxiv.org/abs/2602.07900}.

\bibitem[Chen et~al.(2025{\natexlab{e}})Chen, Lin, Li, Luo, Deng, and
  Ma]{chen2025memearena}
Zixin Chen, Hongzhan Lin, Kaixin Li, Ziyang Luo, Yayue Deng, and Jing Ma.
\newblock {MemeArena: Automating Context-Aware Unbiased Evaluation of
  Harmfulness Understanding for Multimodal Large Language Models}.
\newblock In \emph{Proceedings of the 2025 Conference on Empirical Methods in
  Natural Language Processing}, pages 17637--17659. Association for
  Computational Linguistics, 2025{\natexlab{e}}.
\newblock \doi{10.18653/v1/2025.emnlp-main.890}.
\newblock URL \url{https://aclanthology.org/2025.emnlp-main.890/}.

\bibitem[Chen et~al.(2025{\natexlab{f}})Chen, Lin, Li, Luo, Ye, Chen, Huang,
  and Ma]{chen2025adammeme}
Zixin Chen, Hongzhan Lin, Kaixin Li, Ziyang Luo, Zhen Ye, Guang Chen, Zhiyong
  Huang, and Jing Ma.
\newblock {AdamMeme: Adaptively Probe the Reasoning Capacity of Multimodal
  Large Language Models on Harmfulness}.
\newblock In \emph{Proceedings of the 63rd Annual Meeting of the Association
  for Computational Linguistics (Volume 1: Long Papers)}, pages 4234--4253.
  Association for Computational Linguistics, 2025{\natexlab{f}}.
\newblock \doi{10.18653/v1/2025.acl-long.213}.
\newblock URL \url{https://aclanthology.org/2025.acl-long.213/}.

\bibitem[Chi et~al.(2026)Chi, Fang, Yayavaram, Yayavaram, Karten, Wei, Chen,
  Wang, Chen, Talwalkar, and Donahue]{arxiv260211103}
Wayne Chi, Yixiong Fang, Arnav Yayavaram, Siddharth Yayavaram, Seth Karten,
  Qiuhong~Anna Wei, Runkun Chen, Alexander Wang, Valerie Chen, Ameet Talwalkar,
  and Chris Donahue.
\newblock {GameDevBench: Evaluating Agentic Capabilities Through Game
  Development}.
\newblock arXiv preprint arXiv:2602.11103, 2026.
\newblock URL \url{https://arxiv.org/abs/2602.11103}.

\bibitem[Choi(2026)]{title823b72c1d913c294}
Derrick Choi.
\newblock {Run long horizon tasks with Codex}, 2026.
\newblock URL
  \url{https://developers.openai.com/blog/run-long-horizon-tasks-with-codex}.

\bibitem[Chowdhury et~al.(2026)Chowdhury, Banik, Ferdous, and
  Shamim]{arxiv260403196}
Kowshik Chowdhury, Dipayan Banik, K~M Ferdous, and Shazibul~Islam Shamim.
\newblock {From Industry Claims to Empirical Reality: An Empirical Study of
  Code Review Agents in Pull Requests}.
\newblock arXiv preprint arXiv:2604.03196, 2026.
\newblock URL \url{https://arxiv.org/abs/2604.03196}.

\bibitem[Chowdhury et~al.(2024)Chowdhury, Aung, Shern, Jaffe, Sherburn,
  Starace, Mays, Dias, Aljubeh, Glaese, Jimenez, Yang, Ho, Patwardhan, Liu, and
  Madry]{title08db4697b5e72161}
Neil Chowdhury, James Aung, Chan~Jun Shern, Oliver Jaffe, Dane Sherburn, Giulio
  Starace, Evan Mays, Rachel Dias, Marwan Aljubeh, Mia Glaese, Carlos~E.
  Jimenez, John Yang, Leyton Ho, Tejal Patwardhan, Kevin Liu, and Aleksander
  Madry.
\newblock {Introducing SWE-bench Verified}, 2024.
\newblock URL \url{https://openai.com/index/introducing-swe-bench-verified/}.

\bibitem[Chumchal et~al.(2026)Chumchal, Kon{\v{e}}rza, and
  Ko{\v{c}}{\'\i}]{arxiv261201448}
V{\v{e}}nceslav Chumchal, Jakub Kon{\v{e}}rza, and Jan Ko{\v{c}}{\'\i}.
\newblock {Measuring an Autonomous Issue-to-Merge Pipeline in Production: Cost,
  Autonomy, and What the Instrumentation Missed}.
\newblock arXiv preprint arXiv:2612.01448, 2026.
\newblock URL \url{https://arxiv.org/abs/2612.01448}.

\bibitem[Costa(2026)]{arxiv260207072}
Igor Costa.
\newblock {AgentSpawn: Adaptive Multi-Agent Collaboration Through Dynamic
  Spawning for Long-Horizon Code Generation}.
\newblock arXiv preprint arXiv:2602.07072, 2026.
\newblock URL \url{https://arxiv.org/abs/2602.07072}.

\bibitem[Cui et~al.(2026)Cui, Zhou, Chen, Meng, and Mao]{arxiv260932631}
Chaoqun Cui, Hao Zhou, Meiqi Chen, Fandong Meng, and Wenji Mao.
\newblock {SWE-MILE: Asynchronous Potential-Induced Milestone Credit Assignment
  for Long-Horizon Software Engineering Agents}.
\newblock arXiv preprint arXiv:2609.32631, 2026.
\newblock URL \url{https://arxiv.org/abs/2609.32631}.

\bibitem[Da et~al.(2025)Da, Wang, Deng, Ma, Barhate, and
  Hendryx]{arxiv250611425}
Jeff Da, Clinton Wang, Xiang Deng, Yuntao Ma, Nikhil Barhate, and Sean Hendryx.
\newblock {Agent-RLVR: Training Software Engineering Agents via Guidance and
  Environment Rewards}.
\newblock arXiv preprint arXiv:2506.11425, 2025.
\newblock URL \url{https://arxiv.org/abs/2506.11425}.

\bibitem[Dabirsiaghi(2026)]{arxiv261029869}
Arshan Dabirsiaghi.
\newblock {Compaction Laundering: Provenance Destruction in Context-Compacting
  Coding Agents}.
\newblock arXiv preprint arXiv:2610.29869, 2026.
\newblock URL \url{https://arxiv.org/abs/2610.29869}.

\bibitem[Daniotti et~al.(2025)Daniotti, Wachs, Feng, and
  Neffke]{arxiv250608945}
Simone Daniotti, Johannes Wachs, Xiangnan Feng, and Frank Neffke.
\newblock {Who is using AI to code? Global diffusion and impact of generative
  AI}.
\newblock arXiv preprint arXiv:2506.08945, 2025.
\newblock URL \url{https://arxiv.org/abs/2506.08945}.

\bibitem[Debenedetti et~al.(2024)Debenedetti, Zhang, Balunović,
  Beurer-Kellner, Fischer, and Tramèr]{arxiv240613352}
Edoardo Debenedetti, Jie Zhang, Mislav Balunović, Luca Beurer-Kellner, Marc
  Fischer, and Florian Tramèr.
\newblock {AgentDojo: A Dynamic Environment to Evaluate Prompt Injection
  Attacks and Defenses for LLM Agents}.
\newblock arXiv preprint arXiv:2406.13352, 2024.
\newblock URL \url{https://arxiv.org/abs/2406.13352}.

\bibitem[Debenedetti et~al.(2025)Debenedetti, Shumailov, Fan, Hayes, Carlini,
  Fabian, Kern, Shi, Terzis, and Tramèr]{arxiv250318813}
Edoardo Debenedetti, Ilia Shumailov, Tianqi Fan, Jamie Hayes, Nicholas Carlini,
  Daniel Fabian, Christoph Kern, Chongyang Shi, Andreas Terzis, and Florian
  Tramèr.
\newblock {Defeating Prompt Injections by Design}.
\newblock arXiv preprint arXiv:2503.18813, 2025.
\newblock URL \url{https://arxiv.org/abs/2503.18813}.

\bibitem[Demirer et~al.(2026)Demirer, Musolff, and Yang]{doie408f4f238a3f7f4}
Mert Demirer, Leon Musolff, and Liyuan Yang.
\newblock {Writing Code vs. Shipping Code: Productivity Effects Across
  Generations of AI Coding Tools}.
\newblock Technical report, National Bureau of Economic Research, 2026.
\newblock URL \url{https://www.nber.org/papers/w35275}.

\bibitem[Deng et~al.(2026)Deng, Chen, Yu, Fan, Liu, Yang, Parikh, Kannan, Cong,
  Wang, Zhang, Prasanna, Tang, and Wang]{arxiv260313428}
Gangda Deng, Zhaoling Chen, Zhongming Yu, Haoyang Fan, Yuhong Liu, Yuxin Yang,
  Dhruv Parikh, Rajgopal Kannan, Le~Cong, Mengdi Wang, Qian Zhang, Viktor
  Prasanna, Xiangru Tang, and Xingyao Wang.
\newblock {SWE-Milestone: Evaluating AI Agents on Continuous Software
  Evolution}.
\newblock In \emph{Proceedings of the 43rd International Conference on Machine
  Learning}, 2026.
\newblock URL \url{https://arxiv.org/abs/2603.13428}.

\bibitem[Deng et~al.(2025)Deng, Da, Pan, He, Ide, Garg, Lauffer, Park, Pasari,
  Rane, Sampath, Krishnan, Kundurthy, Hendryx, Wang, Bharadwaj, Holm, Aluri,
  Zhang, Jacobson, Liu, and Kenstler]{arxiv250916941}
Xiang Deng, Jeff Da, Edwin Pan, Yannis~Yiming He, Charles Ide, Kanak Garg,
  Niklas Lauffer, Andrew Park, Nitin Pasari, Chetan Rane, Karmini Sampath, Maya
  Krishnan, Srivatsa Kundurthy, Sean Hendryx, Zifan Wang, Vijay Bharadwaj, Jeff
  Holm, Raja Aluri, Chen Bo~Calvin Zhang, Noah Jacobson, Bing Liu, and Brad
  Kenstler.
\newblock {SWE-Bench Pro: Can AI Agents Solve Long-Horizon Software Engineering
  Tasks?}
\newblock arXiv preprint arXiv:2509.16941, 2025.
\newblock URL \url{https://arxiv.org/abs/2509.16941}.

\bibitem[Desai et~al.(2026)Desai, Hu, Cabezas, Harsola, Shukla, Chaim, Assadi,
  Kamath, Faldu, Hebbar, Sun, Li, Srinivasan, Gupta, Settles, Wang, Chen, Raja,
  Liu, Šuppa, Sasikumar, Kong, Quintanilla, Li, Bercovich, and
  Dillmann]{arxiv260607682}
Rishi Desai, Jesse Hu, Joan Cabezas, Neel Harsola, Pratyush Shukla, Roey~Ben
  Chaim, Adnan~El Assadi, Omkaar~Mukund Kamath, Fenil Faldu, Prannay Hebbar,
  Jiankai Sun, Yiyuan Li, Pramod Srinivasan, Ishan Gupta, Christopher Settles,
  Daniel Wang, Derek Chen, Pranav Raja, Albert Liu, Marek Šuppa, Nevasini
  Sasikumar, Luyang Kong, Erik Quintanilla, Xiangyi Li, Ivan Bercovich, and
  Steven Dillmann.
\newblock {SWE-Marathon: Can Agents Autonomously Complete Ultra-Long-Horizon
  Software Work?}
\newblock arXiv preprint arXiv:2606.07682, 2026.
\newblock URL \url{https://arxiv.org/abs/2606.07682}.

\bibitem[Dig and Johnson(2006)]{digJohnson2006apiEvolution}
Danny Dig and Ralph Johnson.
\newblock {How Do APIs Evolve? A Story of Refactoring}.
\newblock \emph{Journal of Software Maintenance and Evolution: Research and
  Practice}, 18\penalty0 (2):\penalty0 83--107, 2006.
\newblock \doi{10.1002/smr.328}.
\newblock URL \url{https://doi.org/10.1002/smr.328}.

\bibitem[Dihan and Khan(2026)]{arxiv260410493}
Mahir~Labib Dihan and Md~Ashrafur~Rahman Khan.
\newblock {SWE-Shepherd: Advancing PRMs for Reinforcing Code Agents}.
\newblock arXiv preprint arXiv:2604.10493, 2026.
\newblock URL \url{https://arxiv.org/abs/2604.10493}.

\bibitem[Ding(2026{\natexlab{a}})]{arxiv261030635}
Fei Ding.
\newblock {What the Specification Did Not Say: Specification--Oracle Gaps in
  Test-Graded Coding-Agent Benchmarks}.
\newblock arXiv preprint arXiv:2610.30635, 2026{\natexlab{a}}.
\newblock URL \url{https://arxiv.org/abs/2610.30635}.

\bibitem[Ding(2026{\natexlab{b}})]{arxiv261129242}
Fei Ding.
\newblock {Edit-Induced Dependency Mismatch: Propagation Omissions, Recovery,
  and Evaluation Blind Spots in Coding Agents}.
\newblock arXiv preprint arXiv:2611.29242, 2026{\natexlab{b}}.
\newblock URL \url{https://arxiv.org/abs/2611.29242}.

\bibitem[Ding et~al.(2025)Ding, Long, Pu, Zhou, Gao, Gao, He, Hou, Hu, Li, Shi,
  Wang, Zan, Zhang, Zhang, Chen, Cheng, Deng, Gu, Hua, Lin, Liu, Li, Pan, Peng,
  Qin, Shan, Tan, Xie, Wang, Yuan, Zhang, Zhao, Zhao, Zhu, Zhu, Zou, Ding,
  Jiao, Liu, Liu, Liu, Tao, Yang, Yang, Zhang, Chen, Huang, and
  Zhang]{arxiv251212730}
Jingzhe Ding, Shengda Long, Changxin Pu, Huan Zhou, Hongwan Gao, Xiang Gao,
  Chao He, Yue Hou, Fei Hu, Zhaojian Li, Weiran Shi, Zaiyuan Wang, Daoguang
  Zan, Chenchen Zhang, Xiaoxu Zhang, Qizhi Chen, Xianfu Cheng, Bo~Deng,
  Qingshui Gu, Kai Hua, Juntao Lin, Pai Liu, Mingchen Li, Xuanguang Pan, Zifan
  Peng, Yujia Qin, Yong Shan, Zhewen Tan, Weihao Xie, Zihan Wang, Yishuo Yuan,
  Jiayu Zhang, Enduo Zhao, Yunfei Zhao, He~Zhu, Liya Zhu, Chenyang Zou, Ming
  Ding, Jianpeng Jiao, Jiaheng Liu, Minghao Liu, Qian Liu, Chongyang Tao, Jian
  Yang, Tong Yang, Zhaoxiang Zhang, Xinjie Chen, Wenhao Huang, and Ge~Zhang.
\newblock {NL2Repo-Bench: Towards Long-Horizon Repository Generation Evaluation
  of Coding Agents}.
\newblock arXiv preprint arXiv:2512.12730, 2025.
\newblock URL \url{https://arxiv.org/abs/2512.12730}.

\bibitem[Ding et~al.(2026)Ding, Nannapaneni, Liu, and Zhang]{arxiv260630306}
Tianyu Ding, Aditya Nannapaneni, Bingfan Liu, and Ling Zhang.
\newblock {Always-On Agents: A Survey of Persistent Memory, State, and
  Governance in LLM Agents}.
\newblock arXiv preprint arXiv:2606.30306, 2026.
\newblock URL \url{https://arxiv.org/abs/2606.30306}.

\bibitem[Ding and Zhang(2026)]{arxiv260122129}
Yifeng Ding and Lingming Zhang.
\newblock {SWE-Replay: Efficient Test-Time Scaling for Software Engineering
  Agents}.
\newblock arXiv preprint arXiv:2601.22129, 2026.
\newblock URL \url{https://arxiv.org/abs/2601.22129}.

\bibitem[Dokme et~al.(2026)Dokme, Avsian, and Heck]{arxiv261131586}
Atahan Dokme, Adar Avsian, and Larry Heck.
\newblock {SecondChance: Benchmarking Reliable Error Recovery in AI Agents}.
\newblock arXiv preprint arXiv:2611.31586, 2026.
\newblock URL \url{https://arxiv.org/abs/2611.31586}.

\bibitem[Dong et~al.(2026{\natexlab{a}})Dong, Song, Hu, Jin, Zhang, Chen, Li,
  Yuan, Yang, Wen, Tan, Qian, Huang, Lu, Li, Zhong, Zhu, Chua, Dou, and
  Wen]{doi1d3535c9c0afefe1}
Guanting Dong, Xiaoshuai Song, Yuyang Hu, Jiajie Jin, Chenghao Zhang, Yifei
  Chen, Xiaoxi Li, Huaying Yuan, Xinyu Yang, Tongyu Wen, Jiejun Tan, Hongjin
  Qian, Shijue Huang, Junting Lu, Zhenyu Li, Wanjun Zhong, Yutao Zhu, Tat-Seng
  Chua, Zhicheng Dou, and Ji-Rong Wen.
\newblock {Towards Long-Horizon Agents: A Survey}, 2026{\natexlab{a}}.
\newblock URL \url{https://github.com/RUC-NLPIR/Awesome-Long-Horizon-Agents}.

\bibitem[Dong et~al.(2025)Dong, Jiang, Qian, Wang, Zhang, Jin, and
  Li]{arxiv250800083}
Yihong Dong, Xue Jiang, Jiaru Qian, Tian Wang, Kechi Zhang, Zhi Jin, and Ge~Li.
\newblock {A Survey on Code Generation with LLM-based Agents}.
\newblock arXiv preprint arXiv:2508.00083, 2025.
\newblock URL \url{https://arxiv.org/abs/2508.00083}.

\bibitem[Dong et~al.(2026{\natexlab{b}})Dong, He, Liu, Hou, Du, Xu, Yu, Yang,
  Xia, and Chen]{arxiv260522781}
Yunpeng Dong, Jingkai He, Shiqi Liu, Yuze Hou, Dong Du, Zhonghu Xu, Si~Yu,
  Baochuan Yang, Yubin Xia, and Haibo Chen.
\newblock {DeltaBox: Scaling Stateful AI Agents with Millisecond-Level Sandbox
  Checkpoint/Rollback}.
\newblock arXiv preprint arXiv:2605.22781, 2026{\natexlab{b}}.
\newblock URL \url{https://arxiv.org/abs/2605.22781}.

\bibitem[Du et~al.(2026)Du, Jiang, Yuan, Dai, Wang, Chen, Tao, Yu, Shang, Wong,
  Li, and Bai]{arxiv260817393}
Yiming Du, Yuxin Jiang, Tao Yuan, Jianbo Dai, Shaowei Wang, Jierun Chen,
  Chaofan Tao, Xianzhi Yu, Lifeng Shang, Kam-Fai Wong, Xiaohui Li, and Haoli
  Bai.
\newblock {LEGO-RL: Harness-Native Reinforcement Learning for Coding Agents}.
\newblock arXiv preprint arXiv:2608.17393, 2026.
\newblock URL \url{https://arxiv.org/abs/2608.17393}.

\bibitem[Du et~al.(2025)Du, Tian, Ronanki, Rongali, Bodapati, Galstyan, Wells,
  Schwartz, Huerta, and Peng]{arxiv251005381}
Yufeng Du, Minyang Tian, Srikanth Ronanki, Subendhu Rongali, Sravan Bodapati,
  Aram Galstyan, Azton Wells, Roy Schwartz, Eliu~A Huerta, and Hao Peng.
\newblock {Context Length Alone Hurts LLM Performance Despite Perfect
  Retrieval}.
\newblock In \emph{Findings of the Association for Computational Linguistics:
  EMNLP 2025}, 2025.
\newblock URL \url{https://arxiv.org/abs/2510.05381}.

\bibitem[Ehrlich et~al.(2025)Ehrlich, Brown, Juravsky, Clark, Ré, and
  Mirhoseini]{arxiv250114723}
Ryan Ehrlich, Bradley Brown, Jordan Juravsky, Ronald Clark, Christopher Ré,
  and Azalia Mirhoseini.
\newblock {CodeMonkeys: Scaling Test-Time Compute for Software Engineering}.
\newblock arXiv preprint arXiv:2501.14723, 2025.
\newblock URL \url{https://arxiv.org/abs/2501.14723}.

\bibitem[Eliseeva et~al.(2025)Eliseeva, Kovrigin, Kholkin, Bogomolov, and
  Zharov]{arxiv250314443}
Aleksandra Eliseeva, Alexander Kovrigin, Ilia Kholkin, Egor Bogomolov, and
  Yaroslav Zharov.
\newblock {EnvBench: A Benchmark for Automated Environment Setup}.
\newblock arXiv preprint arXiv:2503.14443, 2025.
\newblock URL \url{https://arxiv.org/abs/2503.14443}.

\bibitem[Estublier(2000)]{estublier2000scm}
Jacky Estublier.
\newblock {Software Configuration Management: A Roadmap}.
\newblock In \emph{Proceedings of the Conference on the Future of Software
  Engineering}, pages 279--289. Association for Computing Machinery, 2000.
\newblock \doi{10.1145/336512.336576}.
\newblock URL \url{https://doi.org/10.1145/336512.336576}.

\bibitem[Ethayarajh et~al.(2024)Ethayarajh, Xu, Muennighoff, Jurafsky, and
  Kiela]{ethayarajh2024kto}
Kawin Ethayarajh, Winnie Xu, Niklas Muennighoff, Dan Jurafsky, and Douwe Kiela.
\newblock {KTO: Model Alignment as Prospect Theoretic Optimization}.
\newblock In \emph{Proceedings of the 41st International Conference on Machine
  Learning}. PMLR, 2024.
\newblock URL \url{https://arxiv.org/abs/2402.01306}.

\bibitem[Etteib et~al.(2026)Etteib, Lunghi, and Bissyandé]{arxiv260623416}
Bacem Etteib, Daniele Lunghi, and Tégawendé~F. Bissyandé.
\newblock {Detecting Malicious Agent Skills in the Wild using Attention}.
\newblock arXiv preprint arXiv:2606.23416, 2026.
\newblock URL \url{https://arxiv.org/abs/2606.23416}.

\bibitem[Fan et~al.(2026{\natexlab{a}})Fan, Shi, Li, Sun, Chen, Xu, Wei, Ni,
  Yang, and Ye]{arxiv260923570}
Liyang Fan, Yingcheng Shi, Yongbin Li, Chenghao Sun, Xin Chen, Xander Xu,
  Hu~Wei, Shiwen Ni, Min Yang, and Jieping Ye.
\newblock {VibeMemBench: Evaluating Memory Systems for Coding Agents on Real
  Repository Coding Tasks}.
\newblock arXiv preprint arXiv:2609.23570, 2026{\natexlab{a}}.
\newblock URL \url{https://arxiv.org/abs/2609.23570}.

\bibitem[Fan et~al.(2026{\natexlab{b}})Fan, Zhang, Ma, Hu, Wang, Song, Liu,
  Zamani, and Wang]{arxiv260920804}
Run-Ze Fan, Zihao Zhang, Simin Ma, Yebowen Hu, Shouju Wang, Kaiqiang Song, Fei
  Liu, Hamed Zamani, and Xiaoyang Wang.
\newblock {An Empirical Study of Harness Design for Coding Agents}.
\newblock arXiv preprint arXiv:2609.20804, 2026{\natexlab{b}}.
\newblock URL \url{https://arxiv.org/abs/2609.20804}.

\bibitem[Fei et~al.(2026)Fei, Fei, Xu, Wang, and Zhang]{arxiv261132194}
Zeming Fei, Hongming Fei, Yi~Xu, Xiaoyang Wang, and Ying Zhang.
\newblock {LLM Agent Authorization Across Context Compaction}.
\newblock arXiv preprint arXiv:2611.32194, 2026.
\newblock URL \url{https://arxiv.org/abs/2611.32194}.

\bibitem[Feng et~al.(2026)Feng, Wu, Gao, Wang, Lu, and Hu]{arxiv261035488}
Jia Feng, Alyssa Wu, Cuiyun Gao, Yunlong Wang, Songyuanyi Lu, and Zhichao Hu.
\newblock {Benchmarking Coding Agents under Evolving Requirements}.
\newblock arXiv preprint arXiv:2610.35488, 2026.
\newblock URL \url{https://arxiv.org/abs/2610.35488}.

\bibitem[Froger et~al.(2026)Froger, Bettini, Laurent, Kopparapu, Mialon,
  Benhalloum, Seddah, and Scialom]{arxiv261141417}
Romain Froger, Matteo Bettini, Th{\'e}ophile Laurent, Kavya Kopparapu,
  Gr{\'e}goire Mialon, Amine Benhalloum, Djam{\'e} Seddah, and Thomas Scialom.
\newblock {No Reset: Evaluating and Training Persistent Agents on Task
  Sequences}.
\newblock arXiv preprint arXiv:2611.41417, 2026.
\newblock URL \url{https://arxiv.org/abs/2611.41417}.

\bibitem[Fu et~al.(2026)Fu, Wu, Wu, Peng, Huang, Sun, Zeng, Jiang, Zhang, Li,
  Liu, Ma, Zang, Li, Hu, Liu, Hou, and Liu]{arxiv260313023}
Dayuan Fu, Shenyu Wu, Yunze Wu, Zerui Peng, Yaxing Huang, Jie Sun, Ji~Zeng,
  Mohan Jiang, Lin Zhang, Yukun Li, Minhao Liu, Rui Ma, Yueran Zang, Zhaocheng
  Li, Jiarui Hu, Liming Liu, Jinlong Hou, and Pengfei Liu.
\newblock {daVinci-Env: Open SWE Environment Synthesis at Scale}.
\newblock arXiv preprint arXiv:2603.13023, 2026.
\newblock URL \url{https://arxiv.org/abs/2603.13023}.

\bibitem[Fujii et~al.(2026)Fujii, Morishita, Yano, and Suzuki]{arxiv260122597}
Ryo Fujii, Makoto Morishita, Kazuki Yano, and Jun Suzuki.
\newblock {TimeMachine-bench: A Benchmark for Evaluating Model Capabilities in
  Repository-Level Migration Tasks}.
\newblock arXiv preprint arXiv:2601.22597, 2026.
\newblock URL \url{https://arxiv.org/abs/2601.22597}.

\bibitem[Gabor et~al.(2025)Gabor, Lynch, and Rosenfeld]{arxiv251121654}
Jonathan Gabor, Jayson Lynch, and Jonathan Rosenfeld.
\newblock {EvilGenie: A Reward Hacking Benchmark}.
\newblock arXiv preprint arXiv:2511.21654, 2025.
\newblock URL \url{https://arxiv.org/abs/2511.21654}.

\bibitem[Gandhi et~al.(2026{\natexlab{a}})Gandhi, Agarwal, Kotalwar, and
  Naik]{arxiv261201914}
Shubham Gandhi, Shyam Agarwal, Nachiket Kotalwar, and Atharva Naik.
\newblock {Evaluating Code Slop in Long-Horizon Coding Agents}.
\newblock arXiv preprint arXiv:2612.01914, 2026{\natexlab{a}}.
\newblock URL \url{https://arxiv.org/abs/2612.01914}.

\bibitem[Gandhi et~al.(2026{\natexlab{b}})Gandhi, Xie, Naik, Zhu, and
  Ros{\'e}]{arxiv260621811}
Shubham Gandhi, Yiqing Xie, Atharva Naik, Ruichen Zhu, and Carolyn Ros{\'e}.
\newblock {Steer, Don't Solve: Training Small Critic Models for Large Coding
  Agents}.
\newblock arXiv preprint arXiv:2606.21811, 2026{\natexlab{b}}.
\newblock URL \url{https://arxiv.org/abs/2606.21811}.

\bibitem[Ganz et~al.(2026)Ganz, Nacson, Kalyanpur, and Litman]{arxiv260824358}
Roy Ganz, Mor~Shpigel Nacson, Adi Kalyanpur, and Ron Litman.
\newblock {The Handoff Tax: Continuing Non-Native Trajectories in LLM Agents}.
\newblock arXiv preprint arXiv:2608.24358, 2026.
\newblock URL \url{https://arxiv.org/abs/2608.24358}.

\bibitem[Gao et~al.(2026)Gao, Zeng, Yu, Wangni, Wang, Cai, He, and
  Lyu]{arxiv260628434}
Shuzheng Gao, Wenhao Zeng, Zhaojian Yu, Jianqiao Wangni, Chaozheng Wang, Kai
  Cai, Shilin He, and Michael~R. Lyu.
\newblock {SWE-MeM: Learning Adaptive Memory Management for Long-Horizon Coding
  Agents}.
\newblock arXiv preprint arXiv:2606.28434, 2026.
\newblock URL \url{https://arxiv.org/abs/2606.28434}.

\bibitem[Gao(2026)]{arxiv261122835}
Xueping Gao.
\newblock {When Passing Checks Do Not Establish Completion: Evidence
  Interpretation in Coding Agents}.
\newblock arXiv preprint arXiv:2611.22835, 2026.
\newblock URL \url{https://arxiv.org/abs/2611.22835}.

\bibitem[Garg et~al.(2025{\natexlab{a}})Garg, Moghaddam, and
  Sundaresan]{arxiv250924091}
Spandan Garg, Roshanak~Zilouchian Moghaddam, and Neel Sundaresan.
\newblock {PerfBench: Can Agents Resolve Real-World Performance Bugs?}
\newblock arXiv preprint arXiv:2509.24091, 2025{\natexlab{a}}.
\newblock URL \url{https://arxiv.org/abs/2509.24091}.

\bibitem[Garg et~al.(2025{\natexlab{b}})Garg, Steenhoek, and
  Huang]{arxiv251008996}
Spandan Garg, Benjamin Steenhoek, and Yufan Huang.
\newblock {Saving SWE-Bench: A Benchmark Mutation Approach for Realistic Agent
  Evaluation}.
\newblock arXiv preprint arXiv:2510.08996, 2025{\natexlab{b}}.
\newblock URL \url{https://arxiv.org/abs/2510.08996}.

\bibitem[Gautam et~al.(2025)Gautam, Garg, Jang, Sundaresan, and
  Moghaddam]{arxiv250307832}
Dhruv Gautam, Spandan Garg, Jinu Jang, Neel Sundaresan, and Roshanak~Zilouchian
  Moghaddam.
\newblock {RefactorBench: Evaluating Stateful Reasoning in Language Agents
  Through Code}.
\newblock arXiv preprint arXiv:2503.07832, 2025.
\newblock URL \url{https://arxiv.org/abs/2503.07832}.

\bibitem[Gehring et~al.(2025)Gehring, Zheng, Copet, Mella, Cohen, and
  Synnaeve]{arxiv241002089}
Jonas Gehring, Kunhao Zheng, Jade Copet, Vegard Mella, Taco Cohen, and Gabriel
  Synnaeve.
\newblock {RLEF}: Grounding code {LLM}s in execution feedback with
  reinforcement learning.
\newblock In \emph{Proceedings of the 42nd International Conference on Machine
  Learning}, volume 267 of \emph{Proceedings of Machine Learning Research},
  pages 19034--19055. PMLR, 2025.
\newblock URL \url{https://proceedings.mlr.press/v267/gehring25a.html}.

\bibitem[Gelvan et~al.(2026)Gelvan, Slinko, Steinbauer, Bogomolov, Kofler, and
  Zharov]{arxiv260511051}
Kirill Gelvan, Igor Slinko, Felix Steinbauer, Egor Bogomolov, Florian Kofler,
  and Yaroslav Zharov.
\newblock {On Problems of Implicit Context Compression for Software Engineering
  Agents}.
\newblock arXiv preprint arXiv:2605.11051, 2026.
\newblock URL \url{https://arxiv.org/abs/2605.11051}.

\bibitem[Geng and Neubig(2026)]{arxiv260321489}
Jiayi Geng and Graham Neubig.
\newblock {Effective Strategies for Asynchronous Software Engineering Agents}.
\newblock arXiv preprint arXiv:2603.21489, 2026.
\newblock URL \url{https://arxiv.org/abs/2603.21489}.

\bibitem[Ghimire and Damian(2026)]{arxiv261129916}
Bachan Ghimire and Daniela Damian.
\newblock {Does the Agent's Map Match the Territory? Architectural Claims in AI
  Agent Context Files and Their Fit with the Code}.
\newblock arXiv preprint arXiv:2611.29916, 2026.
\newblock URL \url{https://arxiv.org/abs/2611.29916}.

\bibitem[Ghosh(2026)]{arxiv261123335}
Bravish Ghosh.
\newblock {Truthgate: Checking Coding Agents Against a Record They Cannot Edit
  -- Cheating, Deterrence and Disclosure on Impossible Tasks}.
\newblock arXiv preprint arXiv:2611.23335, 2026.
\newblock URL \url{https://arxiv.org/abs/2611.23335}.

\bibitem[Gloaguen et~al.(2026)Gloaguen, M{\"u}ndler-Sasahara, M{\"u}ller,
  Raychev, and Vechev]{arxiv260211988}
Thibaud Gloaguen, Niels M{\"u}ndler-Sasahara, Mark~Niklas M{\"u}ller, Veselin
  Raychev, and Martin Vechev.
\newblock {Evaluating AGENTS.md: Are Repository-Level Context Files Helpful for
  Coding Agents?}
\newblock arXiv preprint arXiv:2602.11988, 2026.
\newblock URL \url{https://arxiv.org/abs/2602.11988}.

\bibitem[Golubev et~al.(2025)Golubev, Trofimova, Polezhaev, Badertdinov,
  Nekrashevich, Shevtsov, Karasik, Abramov, Andriushchenko, Fisin, Skvortsov,
  and Yangel]{arxiv250803501}
Alexander Golubev, Maria Trofimova, Sergei Polezhaev, Ibragim Badertdinov,
  Maksim Nekrashevich, Anton Shevtsov, Simon Karasik, Sergey Abramov, Andrei
  Andriushchenko, Filipp Fisin, Sergei Skvortsov, and Boris Yangel.
\newblock {Training Long-Context, Multi-Turn Software Engineering Agents with
  Reinforcement Learning}.
\newblock arXiv preprint arXiv:2508.03501, 2025.
\newblock URL \url{https://arxiv.org/abs/2508.03501}.

\bibitem[Gorinova et~al.(2026)Gorinova, Baker, Heineike, Shaposhnikov,
  Willoughby, and Knox]{arxiv260617799}
Maria~I. Gorinova, Macey Baker, Amy Heineike, Maksim Shaposhnikov, Rob
  Willoughby, and Dru Knox.
\newblock {Position: Coding Benchmarks Are Misaligned with Agentic Software
  Engineering}.
\newblock arXiv preprint arXiv:2606.17799, 2026.
\newblock URL \url{https://arxiv.org/abs/2606.17799}.

\bibitem[Gotel and Finkelstein(1994)]{gotelFinkelstein1994traceability}
Orlena C.~Z. Gotel and Anthony C.~W. Finkelstein.
\newblock {An Analysis of the Requirements Traceability Problem}.
\newblock In \emph{Proceedings of the IEEE International Conference on
  Requirements Engineering}, pages 94--101. IEEE, 1994.
\newblock \doi{10.1109/ICRE.1994.292398}.
\newblock URL \url{https://doi.org/10.1109/ICRE.1994.292398}.

\bibitem[Graviet et~al.(2026)Graviet, Pesut, Dagelic, Jukic, and
  Burazin]{arxiv260701415}
Daniel~Thi Graviet, Lovre Pesut, Ivan Dagelic, Vedran Jukic, and Ivan Burazin.
\newblock {The Rollout Infrastructure Tax in Coding-Agent Reinforcement
  Learning}.
\newblock arXiv preprint arXiv:2607.01415, 2026.
\newblock URL \url{https://arxiv.org/abs/2607.01415}.

\bibitem[Greshake et~al.(2023)Greshake, Abdelnabi, Mishra, Endres, Holz, and
  Fritz]{arxiv230212173}
Kai Greshake, Sahar Abdelnabi, Shailesh Mishra, Christoph Endres, Thorsten
  Holz, and Mario Fritz.
\newblock {Not what you've signed up for: Compromising Real-World
  LLM-Integrated Applications with Indirect Prompt Injection}.
\newblock arXiv preprint arXiv:2302.12173, 2023.
\newblock URL \url{https://arxiv.org/abs/2302.12173}.

\bibitem[Guo et~al.(2026{\natexlab{a}})Guo, Hao, Wang, Fan, Luo, Li, Gao, Mei,
  Peng, Xu, Dong, Wu, Zheng, Han, Wang, Xu, and Wang]{arxiv260620683}
Jianyuan Guo, Zhiwei Hao, Chengcheng Wang, Cheng Fan, Tingzhang Luo, Hongguang
  Li, Ying Gao, Hefei Mei, Jiankun Peng, Rongjian Xu, Minjing Dong, Han Wu,
  Mengyu Zheng, Kai Han, Shiqi Wang, Chang Xu, and Yunhe Wang.
\newblock {From Question Answering to Task Completion: A Survey on Agent System
  and Harness Design}.
\newblock arXiv preprint arXiv:2606.20683, 2026{\natexlab{a}}.
\newblock URL \url{https://arxiv.org/abs/2606.20683}.

\bibitem[Guo et~al.(2026{\natexlab{b}})Guo, Patir, Cai, and Hu]{arxiv261133519}
Keyan Guo, Rupam Patir, Haipeng Cai, and Hongxin Hu.
\newblock {PRECEPT: Security Self-Improvement of Coding Agents via Evolving
  Principles}.
\newblock arXiv preprint arXiv:2611.33519, 2026{\natexlab{b}}.
\newblock URL \url{https://arxiv.org/abs/2611.33519}.

\bibitem[Guo et~al.(2026{\natexlab{c}})Guo, Zeng, Liu, Jia, Xu, Tang, Fang, and
  Liu]{arxiv260607131}
Wenbo Guo, Wei Zeng, Chengwei Liu, Xiaojun Jia, Yijia Xu, Lei Tang, Yong Fang,
  and Yang Liu.
\newblock {MalSkillBench: A Runtime-Verified Benchmark of Malicious Agent
  Skills}.
\newblock arXiv preprint arXiv:2606.07131, 2026{\natexlab{c}}.
\newblock URL \url{https://arxiv.org/abs/2606.07131}.

\bibitem[Guo et~al.(2026{\natexlab{d}})Guo, Liu, Zhang, Ma, Lou, and
  Chen]{arxiv260700990}
Yaoqi Guo, Yang Liu, Jie~M. Zhang, Yun Ma, Yiling Lou, and Zhenpeng Chen.
\newblock {SWE-Doctor: Guiding Software Engineering Agents with Runtime
  Diagnosis from Multi-Faceted Bug Reproduction Tests}.
\newblock arXiv preprint arXiv:2607.00990, 2026{\natexlab{d}}.
\newblock URL \url{https://arxiv.org/abs/2607.00990}.

\bibitem[Han et~al.(2026)Han, Xie, Ma, Zhu, Zhang, Long, Chen, and
  Ye]{arxiv260414820}
Hao Han, Jin Xie, Xuehao Ma, Weiquan Zhu, Ziyao Zhang, ZhiLiang Long, Hongkai
  Chen, and Qingwen Ye.
\newblock {SWE-TRACE: Optimizing Long-Horizon SWE Agents Through Rubric Process
  Reward Models and Heuristic Test-Time Scaling}.
\newblock arXiv preprint arXiv:2604.14820, 2026.
\newblock URL \url{https://arxiv.org/abs/2604.14820}.

\bibitem[He et~al.(2026{\natexlab{a}})He, Chen, Zhang, and Liu]{arxiv260714171}
Bowei He, Yankai Chen, Xiaokun Zhang, and Xue Liu.
\newblock {Branching Policy Optimization: Sandbox-Native Language Agent
  Reinforcement Learning}.
\newblock arXiv preprint arXiv:2607.14171, 2026{\natexlab{a}}.
\newblock URL \url{https://arxiv.org/abs/2607.14171}.

\bibitem[He et~al.(2025)He, Miller, Agarwal, K{\"a}stner, and
  Vasilescu]{arxiv251104427}
Hao He, Courtney Miller, Shyam Agarwal, Christian K{\"a}stner, and Bogdan
  Vasilescu.
\newblock {Speed at the Cost of Quality: How Cursor AI Increases Short-Term
  Velocity and Long-Term Complexity in Open-Source Projects}.
\newblock arXiv preprint arXiv:2511.04427, 2025.
\newblock URL \url{https://arxiv.org/abs/2511.04427}.

\bibitem[He et~al.(2026{\natexlab{b}})He, Agarwal, Denisov-Blanch, Azaletskiy,
  Koyejo, and Vasilescu]{arxiv260701904}
Hao He, Shyam Agarwal, Yegor Denisov-Blanch, Pavel Azaletskiy, Sanmi Koyejo,
  and Bogdan Vasilescu.
\newblock {AI Writes Faster Than Humans Can Review: A Longitudinal Study of an
  Enterprise ``2$\times$'' Mandate}.
\newblock arXiv preprint arXiv:2607.01904, 2026{\natexlab{b}}.
\newblock URL \url{https://arxiv.org/abs/2607.01904}.

\bibitem[He et~al.(2026{\natexlab{c}})He, Chen, Guo, Zhu, Tian, Ge, Ren, He,
  Chen, Shang, Wang, Zhang, King, and Liu]{arxiv261121020}
Yuhang He, Yanyu Chen, Chuanzhe Guo, Jie Zhu, Zichen Tian, Hongyu Ge, Zixuan
  Ren, Huang He, Bingjin Chen, Junyuan Shang, Shuohuan Wang, Yongqi Zhang,
  Irwin King, and Jing Liu.
\newblock {SWE-OPD: On-Policy Distillation for Agentic Coding}.
\newblock arXiv preprint arXiv:2611.21020, 2026{\natexlab{c}}.
\newblock URL \url{https://arxiv.org/abs/2611.21020}.

\bibitem[Heddad(2026)]{arxiv261119549}
Reda Heddad.
\newblock {Beyond Prompts: Runtime Contracts for Coding Agents}.
\newblock arXiv preprint arXiv:2611.19549, 2026.
\newblock URL \url{https://arxiv.org/abs/2611.19549}.

\bibitem[Heilman et~al.(2026)Heilman, Kyllo, and Murphy-Hill]{arxiv260600438}
Alex Heilman, Alex Kyllo, and Emerson Murphy-Hill.
\newblock {GitHub Copilot and Developer Productivity: An Observational
  Dose-Response Analysis}.
\newblock arXiv preprint arXiv:2606.00438, 2026.
\newblock URL \url{https://arxiv.org/abs/2606.00438}.

\bibitem[Heule and Katz(2026)]{title60e9f0acfa20ad35}
Stefan Heule and Jediah Katz.
\newblock {Continually improving our agent harness}, 2026.
\newblock URL
  \url{https://cursor.com/blog/continually-improving-agent-harness}.

\bibitem[Hilton et~al.(2016)Hilton, Tunnell, Huang, Marinov, and
  Dig]{hilton2016ContinuousIntegration}
Michael Hilton, Timothy Tunnell, Kai Huang, Darko Marinov, and Danny Dig.
\newblock {Usage, Costs, and Benefits of Continuous Integration in Open-Source
  Projects}.
\newblock In \emph{Proceedings of the 31st IEEE/ACM International Conference on
  Automated Software Engineering}, pages 426--437. Association for Computing
  Machinery, 2016.
\newblock \doi{10.1145/2970276.2970358}.
\newblock URL \url{https://doi.org/10.1145/2970276.2970358}.

\bibitem[Hoda(2025)]{arxiv251019692}
Rashina Hoda.
\newblock {Toward Agentic Software Engineering Beyond Code: Framing Vision,
  Values, and Vocabulary}.
\newblock arXiv preprint arXiv:2510.19692, 2025.
\newblock URL \url{https://arxiv.org/abs/2510.19692}.

\bibitem[Hong et~al.(2026)Hong, Chi, Li, Wang, Gao, Yang, He, Zheng, Xiao, and
  Na]{arxiv260823564}
Deyao Hong, Yizhe Chi, Wenyi Li, Xiaoqiu Wang, Mingju Gao, Kaisen Yang,
  Bingxiang He, Youjie Zheng, Calvin Xiao, and Qinhuai Na.
\newblock {SWE Refactor Bench: Can Coding Agents Complete a Long-Horizon,
  Whole-Repository Stack Migration?}
\newblock arXiv preprint arXiv:2608.23564, 2026.
\newblock URL \url{https://arxiv.org/abs/2608.23564}.

\bibitem[Hong et~al.(2023)Hong, Zhuge, Chen, Zheng, Cheng, Zhang, Wang, Wang,
  Yau, Lin, Zhou, Ran, Xiao, Wu, and Schmidhuber]{arxiv230800352}
Sirui Hong, Mingchen Zhuge, Jiaqi Chen, Xiawu Zheng, Yuheng Cheng, Ceyao Zhang,
  Jinlin Wang, Zili Wang, Steven Ka~Shing Yau, Zijuan Lin, Liyang Zhou, Chenyu
  Ran, Lingfeng Xiao, Chenglin Wu, and Jürgen Schmidhuber.
\newblock {MetaGPT: Meta Programming for A Multi-Agent Collaborative
  Framework}.
\newblock arXiv preprint arXiv:2308.00352, 2023.
\newblock URL \url{https://arxiv.org/abs/2308.00352}.

\bibitem[Hsu et~al.(2026)Hsu, Chi, and Everett]{arxiv260804278}
Hwai-Jung Hsu, Cheng-Jan Chi, and Hanna Everett.
\newblock {EA-Graph: Artifact-Anchored Verification Memory for Coding Agents
  under Upstream Drift}.
\newblock arXiv preprint arXiv:2608.04278, 2026.
\newblock URL \url{https://arxiv.org/abs/2608.04278}.

\bibitem[Hu et~al.(2026{\natexlab{a}})Hu, Tang, Wang, Zhao, Zhang, Qing, Yao,
  Huang, Zhang, and Ji]{arxiv260601317}
Qi~Hu, Yifeng Tang, Qinghua Wang, Lanyang Zhao, Pengji Zhang, Yuhao Qing, Xin
  Yao, Dong Huang, Lin Zhang, and Zhuoran Ji.
\newblock {SABER: Benchmarking Operational Safety of LLM Coding Agents in
  Stateful Project Workspaces}.
\newblock arXiv preprint arXiv:2606.01317, 2026{\natexlab{a}}.
\newblock URL \url{https://arxiv.org/abs/2606.01317}.

\bibitem[Hu et~al.(2025)Hu, Peng, Wang, Xu, and Gao]{arxiv250213681}
Ruida Hu, Chao Peng, Xinchen Wang, Junjielong Xu, and Cuiyun Gao.
\newblock {Repo2Run: Automated Building Executable Environment for Code
  Repository at Scale}.
\newblock arXiv preprint arXiv:2502.13681, 2025.
\newblock URL
  \url{https://proceedings.neurips.cc/paper\_files/paper/2025/hash/2f2b1d6bbd50865eca40e2774a057eef-Abstract-Conference.html}.

\bibitem[Hu et~al.(2026{\natexlab{b}})Hu, Jacob, Huang, Chen, Li, and
  Wagner]{arxiv260719595}
Zhanhao Hu, Dennis Jacob, Xiao Huang, Zhaorun Chen, Bo~Li, and David Wagner.
\newblock {Twin Agent: Context Residual Compression for Privilege Separated
  Agents}.
\newblock arXiv preprint arXiv:2607.19595, 2026{\natexlab{b}}.
\newblock URL \url{https://arxiv.org/abs/2607.19595}.

\bibitem[Hua(2026)]{arxiv261123216}
Yining Hua.
\newblock {Higher-Scoring Coding Models Did Not Get More Work Done}.
\newblock arXiv preprint arXiv:2611.23216, 2026.
\newblock URL \url{https://arxiv.org/abs/2611.23216}.

\bibitem[Huang et~al.(2026{\natexlab{a}})Huang, Liang, Zheng, and
  Cheng]{arxiv260810450}
Beichen Huang, Zhenyu Liang, Bowen Zheng, and Ran Cheng.
\newblock {Persistent Recursive Worlds Enable Autonomous Software Evolution}.
\newblock arXiv preprint arXiv:2608.10450, 2026{\natexlab{a}}.
\newblock URL \url{https://arxiv.org/abs/2608.10450}.

\bibitem[Huang et~al.(2026{\natexlab{b}})Huang, Huang, and
  Fard]{arxiv260321642}
Charoes Huang, Xin Huang, and Amin~Milani Fard.
\newblock {Are AI-assisted Development Tools Immune to Prompt Injection?}
\newblock arXiv preprint arXiv:2603.21642, 2026{\natexlab{b}}.
\newblock URL \url{https://arxiv.org/abs/2603.21642}.

\bibitem[Huang et~al.(2026{\natexlab{c}})Huang, Huang, Tran, and
  Fard]{arxiv260322489}
Charoes Huang, Xin Huang, Ngoc~Phu Tran, and Amin~Milani Fard.
\newblock {Model Context Protocol Threat Modeling and Analyzing Vulnerabilities
  to Prompt Injection with Tool Poisoning}.
\newblock arXiv preprint arXiv:2603.22489, 2026{\natexlab{c}}.
\newblock URL \url{https://arxiv.org/abs/2603.22489}.

\bibitem[Huang et~al.(2023)Huang, Zhang, Luck, Bu, Qing, and
  Cui]{arxiv231213010}
Dong Huang, Jie~M. Zhang, Michael Luck, Qingwen Bu, Yuhao Qing, and Heming Cui.
\newblock {AgentCoder: Multi-Agent Code Generation with Effective Testing and
  Self-optimisation}.
\newblock arXiv preprint arXiv:2312.13010, 2023.
\newblock URL \url{https://arxiv.org/abs/2312.13010}.

\bibitem[Huang et~al.(2024)Huang, Lin, Liu, Luo, Chen, and
  Ma]{huang2024lmmagents}
Jianzhao Huang, Hongzhan Lin, Ziyan Liu, Ziyang Luo, Guang Chen, and Jing Ma.
\newblock {Towards Low-Resource Harmful Meme Detection with LMM Agents}.
\newblock In \emph{Proceedings of the 2024 Conference on Empirical Methods in
  Natural Language Processing}, pages 2269--2293. Association for Computational
  Linguistics, 2024.
\newblock \doi{10.18653/v1/2024.emnlp-main.136}.
\newblock URL \url{https://aclanthology.org/2024.emnlp-main.136/}.

\bibitem[Huang et~al.(2026{\natexlab{d}})Huang, Zhang, and Jia]{arxiv260913889}
Shuhuai Huang, Jingfeng Zhang, and Hong Jia.
\newblock {When Malicious Instructions Persist: Persistent Memory Poisoning
  Attack on Harness-Based Agents}.
\newblock arXiv preprint arXiv:2609.13889, 2026{\natexlab{d}}.
\newblock URL \url{https://arxiv.org/abs/2609.13889}.

\bibitem[Huang et~al.(2026{\natexlab{e}})Huang, Li, Yin, Mao, Zhao, Wang, Yin,
  Luo, Zhang, and Li]{arxiv261032196}
Victor Shea-Jay Huang, Rongqing Li, Zhangyue Yin, Kelong Mao, Yaqi Zhao,
  Xinyuan Wang, Yao Yin, Lirui Luo, Renrui Zhang, and Hongsheng Li.
\newblock {SWE-Shift: Evaluating Coding Agents in Evolving Workspaces}.
\newblock arXiv preprint arXiv:2610.32196, 2026{\natexlab{e}}.
\newblock URL \url{https://arxiv.org/abs/2610.32196}.

\bibitem[Huang et~al.(2026{\natexlab{f}})Huang, Zhang, Liang, Bei, Chen, Feng,
  Pan, Tan, Wang, Wei, Wu, Xu, Yang, Yang, Yang, Yeh, Zhang, Zhang, Zhu, Zou,
  Zhao, Wang, Xu, Ke, Hui, Li, Wu, He, Wang, Xu, Huang, Tan, Heinecke, Wang,
  Xiong, Metwally, Yan, Lee, Zeng, Xia, Wei, Payani, Wang, Ma, Wang, Wang,
  Zhang, Wang, Zhang, You, Tong, Luo, Liu, Sun, Wang, McAuley, Zou, Han, Yu,
  and Shu]{arxiv260206052}
Wei-Chieh Huang, Weizhi Zhang, Yueqing Liang, Yuanchen Bei, Yankai Chen, Tao
  Feng, Xinyu Pan, Zhen Tan, Yu~Wang, Tianxin Wei, Shanglin Wu, Ruiyao Xu,
  Liangwei Yang, Rui Yang, Wooseong Yang, Chin-Yuan Yeh, Hanrong Zhang, Haozhen
  Zhang, Siqi Zhu, Henry~Peng Zou, Wanjia Zhao, Song Wang, Wujiang Xu, Zixuan
  Ke, Zheng Hui, Dawei Li, Yaozu Wu, Langzhou He, Chen Wang, Xiongxiao Xu,
  Baixiang Huang, Juntao Tan, Shelby Heinecke, Huan Wang, Caiming Xiong,
  Ahmed~A. Metwally, Jun Yan, Chen-Yu Lee, Hanqing Zeng, Yinglong Xia, Xiaokai
  Wei, Ali Payani, Yu~Wang, Haitong Ma, Wenya Wang, Chenguang Wang, Yu~Zhang,
  Xin~Eric Wang, Yongfeng Zhang, Jiaxuan You, Hanghang Tong, Xiao Luo, Xue Liu,
  Yizhou Sun, Wei Wang, Julian McAuley, James Zou, Jiawei Han, Philip~S. Yu,
  and Kai Shu.
\newblock {A Survey of Agent Memory in the Second Half: Towards Self-Evolving
  and Long-Horizon Agents}.
\newblock arXiv preprint arXiv:2602.06052, 2026{\natexlab{f}}.
\newblock URL \url{https://arxiv.org/abs/2602.06052}.

\bibitem[Huang et~al.(2026{\natexlab{g}})Huang, Lee, Tng, and
  Ge]{arxiv260707946}
Wenqi Huang, Charley Lee, Leonard Tng, and Serena Ge.
\newblock {DeepSWE: Measuring Frontier Coding Agents on Original, Long-Horizon
  Engineering Tasks}.
\newblock arXiv preprint arXiv:2607.07946, 2026{\natexlab{g}}.
\newblock URL \url{https://arxiv.org/abs/2607.07946}.

\bibitem[Imajuku et~al.(2025)Imajuku, Horie, Iwata, Aoki, Takahashi, and
  Akiba]{arxiv250609050}
Yuki Imajuku, Kohki Horie, Yoichi Iwata, Kensho Aoki, Naohiro Takahashi, and
  Takuya Akiba.
\newblock {ALE-Bench: A Benchmark for Long-Horizon Objective-Driven Algorithm
  Engineering}.
\newblock arXiv preprint arXiv:2506.09050, 2025.
\newblock URL \url{https://arxiv.org/abs/2506.09050}.

\bibitem[Isbarov et~al.(2026)Isbarov, Suleymanov, Shumailov, and
  Kantarcioglu]{arxiv260609935}
Jafar Isbarov, Umid Suleymanov, Ilia Shumailov, and Murat Kantarcioglu.
\newblock {GitInject: Real-World Prompt Injection Attacks in AI-Powered CI/CD
  Pipelines}.
\newblock arXiv preprint arXiv:2606.09935, 2026.
\newblock URL \url{https://arxiv.org/abs/2606.09935}.

\bibitem[Islam et~al.(2026)Islam, Shuvo, Waseem, and
  Abrahamsson]{arxiv261120927}
Md~Aidul Islam, Md~Nasir~Uddin Shuvo, Muhammad Waseem, and Pekka Abrahamsson.
\newblock {LEDGER: Auditable Agent Memory Under Change}.
\newblock arXiv preprint arXiv:2611.20927, 2026.
\newblock URL \url{https://arxiv.org/abs/2611.20927}.

\bibitem[Jain et~al.(2025)Jain, Singh, Shetty, Zheng, Sen, and
  Stoica]{arxiv250407164}
Naman Jain, Jaskirat Singh, Manish Shetty, Liang Zheng, Koushik Sen, and Ion
  Stoica.
\newblock {R2E-Gym: Procedural Environments and Hybrid Verifiers for Scaling
  Open-Weights SWE Agents}.
\newblock arXiv preprint arXiv:2504.07164, 2025.
\newblock URL \url{https://arxiv.org/abs/2504.07164}.

\bibitem[Jansen and Bosch(2005)]{jansenBosch2005decisions}
Anton Jansen and Jan Bosch.
\newblock {Software Architecture as a Set of Architectural Design Decisions}.
\newblock In \emph{Proceedings of the 5th Working IEEE/IFIP Conference on
  Software Architecture}, pages 109--120. IEEE, 2005.
\newblock \doi{10.1109/WICSA.2005.61}.
\newblock URL \url{https://doi.org/10.1109/WICSA.2005.61}.

\bibitem[Jha and Cheema(2026)]{arxiv261140983}
Nikhil~Kumar Jha and Amitoj Cheema.
\newblock {BECOS: Consolidating Session Evidence for Coding Teams}.
\newblock arXiv preprint arXiv:2611.40983, 2026.
\newblock URL \url{https://arxiv.org/abs/2611.40983}.

\bibitem[Ji et~al.(2026)Ji, Liu, Hu, Gao, Lian, Liu, Zhang, Dong, Chen, and
  Bin]{arxiv260802001}
Kexing Ji, Jiachen Liu, Enze Hu, Cuiyun Gao, Keke Lian, Yongheng Liu, Lei
  Zhang, Tian Dong, Hao Chen, and Wang Bin.
\newblock {VulnGym: Benchmarking Coding Agents for Repository-Level
  Vulnerability Detection}.
\newblock arXiv preprint arXiv:2608.02001, 2026.
\newblock URL \url{https://arxiv.org/abs/2608.02001}.

\bibitem[Jia et~al.(2024)Jia, Wu, Qin, and Squicciarini]{arxiv241216682}
Feiran Jia, Tong Wu, Xin Qin, and Anna Squicciarini.
\newblock {The Task Shield: Enforcing Task Alignment to Defend Against Indirect
  Prompt Injection in LLM Agents}.
\newblock arXiv preprint arXiv:2412.16682, 2024.
\newblock URL \url{https://arxiv.org/abs/2412.16682}.

\bibitem[Jiang et~al.(2025{\natexlab{a}})Jiang, Chen, Cao, Lee, and
  Tan]{arxiv250710535}
Hongchao Jiang, Yiming Chen, Yushi Cao, {Hung-yi} Lee, and Robby~T. Tan.
\newblock {CodeJudgeBench: Benchmarking LLM-as-a-Judge for Coding Tasks}.
\newblock arXiv preprint arXiv:2507.10535, 2025{\natexlab{a}}.
\newblock URL \url{https://arxiv.org/abs/2507.10535}.

\bibitem[Jiang et~al.(2025{\natexlab{b}})Jiang, Ruan, Lastras, Kapanipathi, and
  Hashimoto]{arxiv250508120}
Mingjian Jiang, Yangjun Ruan, Luis Lastras, Pavan Kapanipathi, and Tatsunori
  Hashimoto.
\newblock {Putting It All into Context: Simplifying Agents with LCLMs}.
\newblock arXiv preprint arXiv:2505.08120, 2025{\natexlab{b}}.
\newblock URL \url{https://arxiv.org/abs/2505.08120}.

\bibitem[Jiang et~al.(2026)Jiang, Fu, Shi, Zeng, Si, Li, Li, Xiao, Li, Wang,
  and Liu]{arxiv260202619}
Mohan Jiang, Dayuan Fu, Junhao Shi, Ji~Zeng, Weiye Si, Keyu Li, Xuefeng Li,
  Yang Xiao, Wenjie Li, Dequan Wang, and Pengfei Liu.
\newblock {daVinci-Agency: Unlocking Long-Horizon Agency Data-Efficiently}.
\newblock arXiv preprint arXiv:2602.02619, 2026.
\newblock URL \url{https://arxiv.org/abs/2602.02619}.

\bibitem[Jiang et~al.(2025{\natexlab{c}})Jiang, Lo, and Liu]{arxiv251222256}
Zhonghao Jiang, David Lo, and Zhongxin Liu.
\newblock {Agentic Software Issue Resolution with Large Language Models: A
  Survey}.
\newblock arXiv preprint arXiv:2512.22256, 2025{\natexlab{c}}.
\newblock URL \url{https://arxiv.org/abs/2512.22256}.

\bibitem[Jimenez et~al.(2024)Jimenez, Yang, Wettig, Yao, Pei, Press, and
  Narasimhan]{arxiv231006770}
Carlos~E. Jimenez, John Yang, Alexander Wettig, Shunyu Yao, Kexin Pei, Ofir
  Press, and Karthik Narasimhan.
\newblock {SWE-bench: Can Language Models Resolve Real-World GitHub Issues?}
\newblock In \emph{The Twelfth International Conference on Learning
  Representations}. OpenReview.net, 2024.
\newblock URL \url{https://openreview.net/forum?id=VTF8yNQM66}.

\bibitem[Jin et~al.(2026)Jin, Tung, Li, Shi, She, Jia, Zhao, Xia, Du, Pei,
  Zhang, Qi, Duan, Lee, and Jin]{arxiv260702606}
Qirui Jin, Lingching Tung, Kenan Li, Qiyang Shi, Yushi She, Huanzhong Jia,
  Harrison Zhao, Kejing Xia, Zhenbang Du, Jiaxin Pei, Zhenyu Zhang, Zhen Qi,
  Yuyan Duan, Wenke Lee, and Zijian Jin.
\newblock {ChainSWE: Benchmarking Coding Agents on Multi-Bug Software
  Maintenance}.
\newblock arXiv preprint arXiv:2607.02606, 2026.
\newblock URL \url{https://arxiv.org/abs/2607.02606}.

\bibitem[Johnston et~al.(2026)Johnston, Holtz, Richmond, Ong, Tambe, and
  Chatterji]{title3393aac10795573f}
Drew Johnston, David Holtz, Alex~Martin Richmond, Christopher Ong, Prasanna
  Tambe, and Aaron Chatterji.
\newblock {The Shift to Agentic AI: Evidence from Codex}, 2026.
\newblock URL
  \url{https://cdn.openai.com/pdf/5d1e1489-21c0-43e4-9d42-f87efdbf0082/the-shift-to-agentic-ai-evidence-from-codex.pdf}.

\bibitem[Joshi et~al.(2025)Joshi, Chowdhury, and Uysal]{arxiv250700014}
Thomas Joshi, Shayan Chowdhury, and Fatih Uysal.
\newblock {SWE-Bench-CL: Continual Learning for Coding Agents}.
\newblock arXiv preprint arXiv:2507.00014, 2025.
\newblock URL \url{https://arxiv.org/abs/2507.00014}.

\bibitem[Just et~al.(2014)Just, Jalali, and Ernst]{just2014Defects4J}
René Just, Darioush Jalali, and Michael~D. Ernst.
\newblock {Defects4J: A Database of Existing Faults to Enable Controlled
  Testing Studies for Java Programs}.
\newblock In \emph{Proceedings of the 2014 International Symposium on Software
  Testing and Analysis (ISSTA)}, pages 437--440. ACM, 2014.
\newblock \doi{10.1145/2610384.2628055}.
\newblock URL \url{https://doi.org/10.1145/2610384.2628055}.

\bibitem[Kaddour et~al.(2026)Kaddour, Patel, Dovonon, Richter, Minervini, and
  Kusner]{arxiv260206948}
Jean Kaddour, Srijan Patel, Gbètondji Dovonon, Leo Richter, Pasquale
  Minervini, and Matt~J. Kusner.
\newblock {Agentic Uncertainty Reveals Agentic Overconfidence}.
\newblock arXiv preprint arXiv:2602.06948, 2026.
\newblock URL \url{https://arxiv.org/abs/2602.06948}.

\bibitem[Kaelbling et~al.(1998)Kaelbling, Littman, and
  Cassandra]{kaelbling1998planning}
Leslie~Pack Kaelbling, Michael~L. Littman, and Anthony~R. Cassandra.
\newblock {Planning and Acting in Partially Observable Stochastic Domains}.
\newblock \emph{Artificial Intelligence}, 101\penalty0 (1--2):\penalty0
  99--134, 1998.
\newblock \doi{10.1016/S0004-3702(98)00023-X}.
\newblock URL \url{https://doi.org/10.1016/S0004-3702(98)00023-X}.

\bibitem[Kang et~al.(2026)Kang, Suresh, Saad-Falcon, and
  Mirhoseini]{arxiv260405336}
Hangoo Kang, Tarun Suresh, Jon Saad-Falcon, and Azalia Mirhoseini.
\newblock {TRACE: Capability-Targeted Agentic Training}.
\newblock arXiv preprint arXiv:2604.05336, 2026.
\newblock URL \url{https://arxiv.org/abs/2604.05336}.

\bibitem[Kapoor et~al.(2024)Kapoor, Stroebl, Siegel, Nadgir, and
  Narayanan]{arxiv240701502}
Sayash Kapoor, Benedikt Stroebl, Zachary~S. Siegel, Nitya Nadgir, and Arvind
  Narayanan.
\newblock {AI Agents That Matter}.
\newblock arXiv preprint arXiv:2407.01502, 2024.
\newblock URL \url{https://arxiv.org/abs/2407.01502}.

\bibitem[Kattakinda et~al.(2026)Kattakinda, Wang, and Feizi]{arxiv261202506}
Priyatham Kattakinda, Wenxiao Wang, and Soheil Feizi.
\newblock {MergeReady-Bench: Evaluating and Improving Coding Agents Beyond Test
  Passing}.
\newblock arXiv preprint arXiv:2612.02506, 2026.
\newblock URL \url{https://arxiv.org/abs/2612.02506}.

\bibitem[KC and Budathoki(2026)]{arxiv260602875}
Dipesh KC and Anjila Budathoki.
\newblock {Handoff Debt: The Rediscovery Cost When Coding Agents Take Over
  Interrupted Tasks}.
\newblock arXiv preprint arXiv:2606.02875, 2026.
\newblock URL \url{https://arxiv.org/abs/2606.02875}.

\bibitem[Khanal et~al.(2026)Khanal, Tao, and Zhou]{arxiv260329231}
Aaditya Khanal, Yangyang Tao, and Junxiu Zhou.
\newblock {Beyond pass@1: A Reliability Science Framework for Long-Horizon LLM
  Agents}.
\newblock arXiv preprint arXiv:2603.29231, 2026.
\newblock URL \url{https://arxiv.org/abs/2603.29231}.

\bibitem[Khatua et~al.(2026)Khatua, Zhu, Tran, Prabhudesai, Sadrieh,
  Lieberwirth, Yu, Fu, Ryan, Pei, and Yang]{arxiv260113295}
Arpandeep Khatua, Hao Zhu, Peter Tran, Arya Prabhudesai, Frederic Sadrieh,
  Johann~K. Lieberwirth, Xinkai Yu, Yicheng Fu, Michael~J. Ryan, Jiaxin Pei,
  and Diyi Yang.
\newblock {CooperBench: Why Coding Agents Cannot be Your Teammates Yet}.
\newblock arXiv preprint arXiv:2601.13295, 2026.
\newblock URL \url{https://arxiv.org/abs/2601.13295}.

\bibitem[Kim et~al.(2026{\natexlab{a}})Kim, Wang, Cui, Farmahinifarahani, Zhuo,
  Garg, Ray, Mukherjee, and Kumar]{arxiv260324631}
Myeongsoo Kim, Dingmin Wang, Siwei Cui, Farima Farmahinifarahani, Terry~Yue
  Zhuo, Shweta Garg, Baishakhi Ray, Rajdeep Mukherjee, and Varun Kumar.
\newblock {Coherence Collapse: Diagnosing Why Code Agents Fail After Reaching
  the Right Code}.
\newblock arXiv preprint arXiv:2603.24631, 2026{\natexlab{a}}.
\newblock URL \url{https://arxiv.org/abs/2603.24631}.

\bibitem[Kim et~al.(2026{\natexlab{b}})Kim, Wu, and Kim]{arxiv261121095}
Tae~Soo Kim, Tongshuang Wu, and Juho Kim.
\newblock {SWE-WhatIf: Simulating Real Users of Coding Agents from Recorded
  Sessions}.
\newblock arXiv preprint arXiv:2611.21095, 2026{\natexlab{b}}.
\newblock URL \url{https://arxiv.org/abs/2611.21095}.

\bibitem[Ko et~al.(2006)Ko, Myers, Coblenz, and Aung]{ko2006maintenanceInfo}
Amy~J. Ko, Brad~A. Myers, Michael~J. Coblenz, and Htet~Htet Aung.
\newblock {An Exploratory Study of How Developers Seek, Relate, and Collect
  Relevant Information during Software Maintenance Tasks}.
\newblock \emph{IEEE Transactions on Software Engineering}, 32\penalty0
  (12):\penalty0 971--987, 2006.
\newblock \doi{10.1109/TSE.2006.116}.
\newblock URL \url{https://doi.org/10.1109/TSE.2006.116}.

\bibitem[Kon et~al.(2026)Kon, Pradeep, Chen, Ellis, Hunt, Wang, Yang, and
  Thompson]{arxiv260222124}
Patrick Tser~Jern Kon, Archana Pradeep, Ang Chen, Alexander~P. Ellis, Warren
  Hunt, Zijian Wang, John Yang, and Samuel Thompson.
\newblock {SWE-Protégé: Learning to Selectively Collaborate With an Expert
  Unlocks Small Language Models as Software Engineering Agents}.
\newblock arXiv preprint arXiv:2602.22124, 2026.
\newblock URL \url{https://arxiv.org/abs/2602.22124}.

\bibitem[Kraishan(2026)]{arxiv260917598}
Obada Kraishan.
\newblock {Not All Agents Are Equal: Code Quality and Post-Merge Maintenance
  Across Five Autonomous Coding Agents in the Wild}.
\newblock arXiv preprint arXiv:2609.17598, 2026.
\newblock URL \url{https://arxiv.org/abs/2609.17598}.

\bibitem[Kruchten et~al.(2012)Kruchten, Nord, and
  Ozkaya]{kruchtenEtAl2012technicalDebt}
Philippe Kruchten, Robert~L. Nord, and Ipek Ozkaya.
\newblock {Technical Debt: From Metaphor to Theory and Practice}.
\newblock \emph{IEEE Software}, 29\penalty0 (6):\penalty0 18--21, 2012.
\newblock \doi{10.1109/MS.2012.167}.
\newblock URL \url{https://doi.org/10.1109/MS.2012.167}.

\bibitem[Kumar et~al.(2025)Kumar, Bajpai, Gulwani, Soares, and
  Murphy-Hill]{arxiv250612347}
Aayush Kumar, Yasharth Bajpai, Sumit Gulwani, Gustavo Soares, and Emerson
  Murphy-Hill.
\newblock {Why AI Agents Still Need You: Findings from Developer-Agent
  Collaborations in the Wild}.
\newblock arXiv preprint arXiv:2506.12347, 2025.
\newblock URL \url{https://arxiv.org/abs/2506.12347}.

\bibitem[Kwa et~al.(2025)Kwa, West, Becker, Deng, Garcia, Hasin, Jawhar,
  Kinniment, Rush, Arx, Bloom, Broadley, Du, Goodrich, Jurkovic, Miles, Nix,
  Lin, Painter, Parikh, Rein, Sato, Wijk, Ziegler, Barnes, and
  Chan]{arxiv250314499}
Thomas Kwa, Ben West, Joel Becker, Amy Deng, Katharyn Garcia, Max Hasin, Sami
  Jawhar, Megan Kinniment, Nate Rush, Sydney~Von Arx, Ryan Bloom, Thomas
  Broadley, Haoxing Du, Brian Goodrich, Nikola Jurkovic, Luke~Harold Miles,
  Seraphina Nix, Tao Lin, Chris Painter, Neev Parikh, David Rein, Lucas
  Jun~Koba Sato, Hjalmar Wijk, Daniel~M. Ziegler, Elizabeth Barnes, and
  Lawrence Chan.
\newblock {Measuring AI Ability to Complete Long Software Tasks}.
\newblock In \emph{Advances in Neural Information Processing Systems 38}, 2025.
\newblock URL \url{https://arxiv.org/abs/2503.14499}.

\bibitem[Lam et~al.(2026{\natexlab{a}})Lam, Wang, Li, Peng, Wu, Liu, Huang,
  Zhuo, and Lyu]{arxiv261201824}
Man~Ho Lam, Chaozheng Wang, Zongjie Li, Ting Peng, Yulun Wu, Hange Liu,
  {Jen-tse} Huang, Terry~Yue Zhuo, and Michael~R. Lyu.
\newblock {ReleaseSynth: Scaling Data from Software Evolution for Long-Horizon
  Coding Agents}.
\newblock arXiv preprint arXiv:2612.01824, 2026{\natexlab{a}}.
\newblock URL \url{https://arxiv.org/abs/2612.01824}.

\bibitem[Lam et~al.(2026{\natexlab{b}})Lam, Wang, Liu, Xiao, Li, Huang, Zhuo,
  and Lyu]{arxiv260514415}
Man~Ho Lam, Chaozheng Wang, Hange Liu, Jingyu Xiao, {Haau-sing} Li, {Jen-tse}
  Huang, Terry~Yue Zhuo, and Michael~R. Lyu.
\newblock {SWE-Chain: Benchmarking Coding Agents on Chained Release-Level
  Package Upgrades}.
\newblock arXiv preprint arXiv:2605.14415, 2026{\natexlab{b}}.
\newblock URL \url{https://arxiv.org/abs/2605.14415}.

\bibitem[Lan et~al.(2026)Lan, Kaul, Jones, and Westrum]{arxiv260222450}
Qianlong Lan, Anuj Kaul, Shaun Jones, and Stephanie Westrum.
\newblock {Silent Egress: When Implicit Prompt Injection Makes LLM Agents Leak
  Without a Trace}.
\newblock arXiv preprint arXiv:2602.22450, 2026.
\newblock URL \url{https://arxiv.org/abs/2602.22450}.

\bibitem[Le et~al.(2025)Le, Pham, Manh, Phan, and Bui]{arxiv251218470}
Tue Le, Minh Vu~Thai Pham, Dung~Nguyen Manh, Huy~Nhat Phan, and Nghi D.~Q. Bui.
\newblock {SWE-EVO: Benchmarking Coding Agents in Long-Horizon Software
  Evolution Scenarios}.
\newblock arXiv preprint arXiv:2512.18470, 2025.
\newblock URL \url{https://arxiv.org/abs/2512.18470}.

\bibitem[Le~Goues et~al.(2019)Le~Goues, Pradel, and
  Roychoudhury]{legoues2019AutomatedProgramRepair}
Claire Le~Goues, Michael Pradel, and Abhik Roychoudhury.
\newblock {Automated Program Repair}.
\newblock \emph{Communications of the ACM}, 62\penalty0 (12):\penalty0 56--65,
  2019.
\newblock \doi{10.1145/3318162}.
\newblock URL \url{https://doi.org/10.1145/3318162}.

\bibitem[Lee et~al.(2025)Lee, Xia, Yang, Huang, Zhu, Zhang, and
  Lyu]{arxiv240417153}
Cheryl Lee, Chunqiu~Steven Xia, Longji Yang, {Jen-tse} Huang, Zhouruixing Zhu,
  Lingming Zhang, and Michael~R. Lyu.
\newblock {UniDebugger: Hierarchical Multi-Agent Framework for Unified Software
  Debugging}.
\newblock In \emph{Proceedings of the 2025 Conference on Empirical Methods in
  Natural Language Processing}, pages 18248--18277. Association for
  Computational Linguistics, 2025.
\newblock \doi{10.18653/v1/2025.emnlp-main.921}.
\newblock URL \url{https://aclanthology.org/2025.emnlp-main.921/}.

\bibitem[Lee et~al.(2026)Lee, Dai, Wijaya, and Li]{arxiv261204234}
Ding~Lin Lee, Jiaxin Dai, Ivonne Wijaya, and Fang Li.
\newblock {Locally Correct, Globally Wrong: The Defects Humans Had to Catch in
  an Agent-Built System}.
\newblock arXiv preprint arXiv:2612.04234, 2026.
\newblock URL \url{https://arxiv.org/abs/2612.04234}.

\bibitem[Lehman(1980)]{lehman1980programs}
Meir~M. Lehman.
\newblock {Programs, Life Cycles, and Laws of Software Evolution}.
\newblock \emph{Proceedings of the IEEE}, 68\penalty0 (9):\penalty0 1060--1076,
  1980.
\newblock \doi{10.1109/PROC.1980.11805}.
\newblock URL \url{https://doi.org/10.1109/PROC.1980.11805}.

\bibitem[Lei et~al.(2026)Lei, Liu, Zhu, Hu, Li, Zhang, Chai, Li, Wang, Zhang,
  Zhao, Shi, Liang, Yang, Wang, Yao, Ma, Li, Yang, Zhou, Shi, Yan, Liu, Huang,
  Cheung, and Xuan]{arxiv261120218}
Xinping Lei, Minghao Liu, Ruijie Zhu, Xiaohui Hu, Xingqiao Li, Ao~Zhang, Wenhao
  Chai, Han Li, Tao Wang, Jingyuan Zhang, Enduo Zhao, Yunfeng Shi, Yiming
  Liang, Zetao Yang, Xingjian Wang, Yifan Yao, Xinkai Ma, Yingru Li, Tianhan
  Yang, Huan Zhou, Weiran Shi, Shen Yan, Jiaheng Liu, Stephen Huang, Eli
  Cheung, and Weihao Xuan.
\newblock {SWE-CoWork: Benchmarking Coding Agents as Digital Employees in
  Organizations}.
\newblock arXiv preprint arXiv:2611.20218, 2026.
\newblock URL \url{https://arxiv.org/abs/2611.20218}.

\bibitem[Li et~al.(2026{\natexlab{a}})Li, Guo, Wang, Guo, Tao, Shan, Liu, Chen,
  Song, Tang, Zhang, and Zheng]{arxiv260111655}
Caihua Li, Lianghong Guo, Yanlin Wang, Daya Guo, Wei Tao, Zhenyu Shan, Mingwei
  Liu, Jiachi Chen, Haoyu Song, Duyu Tang, Hongyu Zhang, and Zibin Zheng.
\newblock {Advances and Frontiers of LLM-based Issue Resolution in Software
  Engineering: A Comprehensive Survey}.
\newblock arXiv preprint arXiv:2601.11655, 2026{\natexlab{a}}.
\newblock URL \url{https://arxiv.org/abs/2601.11655}.

\bibitem[Li et~al.(2026{\natexlab{b}})Li, Xu, Wang, Tan, and
  Chen]{arxiv260401518}
Chenglin Li, Yisen Xu, Zehao Wang, Shin~Hwei Tan, and Tse-Hsun~(Peter) Chen.
\newblock {Probe to Generate: Program Variant-Guided Test Augmentation for
  Repository-Level Repair Benchmarks}.
\newblock In \emph{Proceedings of the 41st IEEE/ACM International Conference on
  Automated Software Engineering (ASE 2026)}, 2026{\natexlab{b}}.
\newblock URL \url{https://arxiv.org/abs/2604.01518}.

\bibitem[Li et~al.(2026{\natexlab{c}})Li, Xu, Wang, Tan, and
  Chen]{arxiv260808950}
Chenglin Li, Yisen Xu, Zehao Wang, Shin~Hwei Tan, and Tse-Hsun~Peter Chen.
\newblock {Independent Patch Verification for Coding Agents with a
  Bidirectional Reconstruct-and-Verify Framework}.
\newblock arXiv preprint arXiv:2608.08950, 2026{\natexlab{c}}.
\newblock URL \url{https://arxiv.org/abs/2608.08950}.

\bibitem[Li et~al.(2025{\natexlab{a}})Li, Shi, Lin, Gu, Lian, Wang, Jia, Huang,
  and Wang]{arxiv250723348}
Han Li, Yuling Shi, Shaoxin Lin, Xiaodong Gu, Heng Lian, Xin Wang, Yantao Jia,
  Tao Huang, and Qianxiang Wang.
\newblock {SWE-Debate: Competitive Multi-Agent Debate for Software Issue
  Resolution}.
\newblock arXiv preprint arXiv:2507.23348, 2025{\natexlab{a}}.
\newblock URL \url{https://arxiv.org/abs/2507.23348}.

\bibitem[Li et~al.(2026{\natexlab{d}})Li, Fang, Feng, Zhao, Liu, Gao, Ye, Lin,
  Lin, Rajmohan, and Zhang]{arxiv260800267}
Han Li, Zhemin Fang, Rili Feng, Yingqi Zhao, Jiaheng Liu, Pengfei Gao, He~Ye,
  Dayi Lin, Qingwei Lin, Saravan Rajmohan, and Dongmei Zhang.
\newblock {LoopsBench: From Harness Engineering to Loop Engineering in Coding
  Agent Evaluation}.
\newblock arXiv preprint arXiv:2608.00267, 2026{\natexlab{d}}.
\newblock URL \url{https://arxiv.org/abs/2608.00267}.

\bibitem[Li et~al.(2026{\natexlab{e}})Li, Yao, Zhu, Feng, Ye, Wang, He, Zou,
  Zhang, Lei, Huang, Deng, Zhan, Sun, Zhang, Ye, and Liu]{arxiv260411641}
Han Li, Yifan Yao, Letian Zhu, Rili Feng, Hongyi Ye, Jiaming Wang, Yancheng He,
  Pengyu Zou, Lehan Zhang, Xinping Lei, Haoyang Huang, Ken Deng, Zizheng Zhan,
  Ming Sun, Zhaoxiang Zhang, He~Ye, and Jiaheng Liu.
\newblock {CodeTracer: Towards Traceable Agent States}.
\newblock arXiv preprint arXiv:2604.11641, 2026{\natexlab{e}}.
\newblock URL \url{https://arxiv.org/abs/2604.11641}.

\bibitem[Li et~al.(2026{\natexlab{f}})Li, Zhang, and Hassan]{arxiv260209185}
Hao Li, Haoxiang Zhang, and Ahmed~E. Hassan.
\newblock {AIDev: Studying AI Coding Agents on GitHub}.
\newblock In \emph{Proceedings of the 23rd International Conference on Mining
  Software Repositories}, pages 1029--1033. ACM, 2026{\natexlab{f}}.
\newblock \doi{10.1145/3793302.3797249}.
\newblock URL \url{https://arxiv.org/abs/2602.09185}.

\bibitem[Li et~al.(2025{\natexlab{b}})Li, Tang, Wang, and Guo]{arxiv250202747}
Hongwei Li, Yuheng Tang, Shiqi Wang, and Wenbo Guo.
\newblock {PatchPilot: A Cost-Efficient Software Engineering Agent with Early
  Attempts on Formal Verification}.
\newblock arXiv preprint arXiv:2502.02747, 2025{\natexlab{b}}.
\newblock URL \url{https://arxiv.org/abs/2502.02747}.

\bibitem[Li et~al.(2026{\natexlab{g}})Li, Liu, Xu, Yang, Yang, Zhang, Wang,
  Shan, and Ngai]{arxiv261025899}
Jinze Li, Weijie Liu, Jinfeng Xu, Shuo Yang, Xin Yang, Yang Zhang, Yijin Wang,
  Zifei Shan, and Edith C.~H. Ngai.
\newblock {SWE-Residual: Evaluating Starting-State Robustness of Coding
  Agents}.
\newblock arXiv preprint arXiv:2610.25899, 2026{\natexlab{g}}.
\newblock URL \url{https://arxiv.org/abs/2610.25899}.

\bibitem[Li et~al.(2026{\natexlab{h}})Li, Luo, Li, Tian, Liu, Jian, Yang, Xi,
  Zhang, Luo, Cheng, and Lin]{arxiv261122291}
Kaixin Li, Meng Luo, Yanlin Li, Yuchen Tian, Xiang Liu, Xiangru Jian, Yan Yang,
  Zhiheng Xi, Yang Zhang, Ziyang Luo, Mingfei Cheng, and Hongzhan Lin.
\newblock {When the World Is the Test Suite: Agentic Intelligence for the
  Physical World}.
\newblock arXiv preprint arXiv:2611.22291, 2026{\natexlab{h}}.
\newblock URL \url{https://arxiv.org/abs/2611.22291}.

\bibitem[Li et~al.(2026{\natexlab{i}})Li, Shi, Xiao, Jiang, Sun, Wu, Fu, Xia,
  Cai, Xu, Si, Li, Wang, and Liu]{arxiv260111044}
Keyu Li, Junhao Shi, Yang Xiao, Mohan Jiang, Jie Sun, Yunze Wu, Dayuan Fu,
  Shijie Xia, Xiaojie Cai, Tianze Xu, Weiye Si, Wenjie Li, Dequan Wang, and
  Pengfei Liu.
\newblock {AgencyBench: Benchmarking the Frontiers of Autonomous Agents in
  1M-Token Real-World Contexts}.
\newblock arXiv preprint arXiv:2601.11044, 2026{\natexlab{i}}.
\newblock URL \url{https://arxiv.org/abs/2601.11044}.

\bibitem[Li et~al.(2026{\natexlab{j}})Li, Xu, Tan, Cao, and
  Liu]{arxiv260326664}
Mo~Li, L.~H. Xu, Qitai Tan, Ting Cao, and Yunxin Liu.
\newblock {Learning to Commit: Generating Organic Pull Requests via Online
  Repository Memory}.
\newblock arXiv preprint arXiv:2603.26664, 2026{\natexlab{j}}.
\newblock URL \url{https://arxiv.org/abs/2603.26664}.

\bibitem[Li et~al.(2026{\natexlab{k}})Li, Verma, Zhou, Wang, Bui, Chang, Fei,
  van Dijk, and Ying]{arxiv261117316}
Peiwen Li, Harshit Verma, Sophia Zhou, Haiwen Wang, Ngoc Bui, Heng Chang, Fei
  Fei, David van Dijk, and Rex Ying.
\newblock {CoReMem: Cost-Internalizing Memory for Successive Coding Tasks with
  Prospective Valuation}.
\newblock arXiv preprint arXiv:2611.17316, 2026{\natexlab{k}}.
\newblock URL \url{https://arxiv.org/abs/2611.17316}.

\bibitem[Li et~al.(2025{\natexlab{c}})Li, Zhang, Guo, Mao, Luo, Peng, Huang,
  Wang, and Li]{arxiv250306680}
Wei Li, Xin Zhang, Zhongxin Guo, Shaoguang Mao, Wen Luo, Guangyue Peng, Yangyu
  Huang, Houfeng Wang, and Scarlett Li.
\newblock {FEA-Bench: A Benchmark for Evaluating Repository-Level Code
  Generation for Feature Implementation}.
\newblock In \emph{Proceedings of the 63rd Annual Meeting of the Association
  for Computational Linguistics (Volume 1: Long Papers)}, 2025{\natexlab{c}}.
\newblock URL \url{https://arxiv.org/abs/2503.06680}.

\bibitem[Li et~al.(2026{\natexlab{l}})Li, Li, Li, Maeda, Ogawa, and
  Haseyama]{arxiv261036523}
Wenyuan Li, Guang Li, Dongyuan Li, Keisuke Maeda, Takahiro Ogawa, and Miki
  Haseyama.
\newblock {Benchmarking Task Takeover Across Agent Handoffs}.
\newblock arXiv preprint arXiv:2610.36523, 2026{\natexlab{l}}.
\newblock URL \url{https://arxiv.org/abs/2610.36523}.

\bibitem[Li et~al.(2026{\natexlab{m}})Li, Lu, Sarro, Goues, and
  Ye]{arxiv261118443}
Xiang Li, Siyu Lu, Federica Sarro, Claire~Le Goues, and He~Ye.
\newblock {HerAgent: A Block-Level Checkpointing Harness for Coding-Agent
  Environment Setup}.
\newblock arXiv preprint arXiv:2611.18443, 2026{\natexlab{m}}.
\newblock URL \url{https://arxiv.org/abs/2611.18443}.

\bibitem[Li et~al.(2026{\natexlab{n}})Li, Liu, Chen, You, Di, He, Zheng, Choe,
  Sun, Wang, Tao, Li, Zhao, Geng, Wu, Zhou, Chen, Xing, Li, Zeng, Wang, Wang,
  Chaim, Jiang, Shen, Kong, Liu, Wang, Liu, Li, Lan, Lin, Ye, He, Li, Zhang,
  Gao, Li, Ma, Jing, Wang, Li, Xue, Lyu, He, Tian, Wu, Wang, Gao, Chen, Liu,
  Cheng, Bao, Tong, Xu, Zhuo, Ye, Qi, Li, Liao, Tan, Shi, Tang, Tankasala,
  Yuan, Qian, Tu, Wang, Sun, Wang, Taylor, Yang, Guan, Dong, Zhang, Dillmann,
  chung Lee, and Song]{arxiv260212670}
Xiangyi Li, Yimin Liu, Wenbo Chen, Bingran You, Zonglin Di, Yifeng He, Shenghan
  Zheng, Kyoung~Whan Choe, Jiankai Sun, Shuyi Wang, Chujun Tao, Binxu Li,
  Xuandong Zhao, Hejia Geng, Xiaojun Wu, Junwei Zhou, Xiaokun Chen, Hanwen
  Xing, Yubo Li, Qunhong Zeng, Di~Wang, Yuanli Wang, Roey~Ben Chaim, Penghao
  Jiang, Haotian Shen, Luyang Kong, Xinyi Liu, Runhui Wang, Xuanqing Liu,
  Jiachen Li, Xin Lan, Yueqian Lin, Wengao Ye, Junwei He, Songlin Li, Yue
  Zhang, Yipeng Gao, Yijiang Li, Ze~Ma, Liqiang Jing, Tianyu Wang, Kaixin Li,
  Yiqi Xue, Haoran Lyu, Yizhuo He, Yuchen Tian, Shutong Wu, Bowei Wang, Yixuan
  Gao, Bo~Chen, Litong Liu, Sikai Cheng, Jiajun Bao, Shuaicheng Tong, Shuwen
  Xu, Terry~Yue Zhuo, Tinghan Ye, Qi~Qi, Miao Li, Longtai Liao, Zelin Tan,
  Chang Shi, Xilin Tang, Srinath Tankasala, Boqin Yuan, Yaoyao Qian, Jianhong
  Tu, Chenguang Wang, Yizhou Sun, Wei Wang, Aaron Taylor, Ziyue Yang, Changkun
  Guan, Zhikang Dong, Xinyu Zhang, Steven Dillmann, Han chung Lee, and Dawn
  Song.
\newblock {SkillsBench: Benchmarking How Well Agent Skills Work Across Diverse
  Tasks}.
\newblock arXiv preprint arXiv:2602.12670, 2026{\natexlab{n}}.
\newblock URL \url{https://arxiv.org/abs/2602.12670}.

\bibitem[Li et~al.(2026{\natexlab{o}})Li, Li, Zhang, Yu, Lin, Jin, Guan, Liu,
  Li, Yin, and Shang]{arxiv260715610}
Xintong Li, Sha Li, Yuwei Zhang, Changlong Yu, Rongmei Lin, Hongye Jin, Shuyi
  Guan, Xin Liu, Linwei Li, Qingyu Yin, and Jingbo Shang.
\newblock {Process Reward Informed Tree Rollout for Effective Multi-Turn RL}.
\newblock arXiv preprint arXiv:2607.15610, 2026{\natexlab{o}}.
\newblock URL \url{https://arxiv.org/abs/2607.15610}.

\bibitem[Li et~al.(2026{\natexlab{p}})Li, Hao, Wu, Fei, Lee, and
  Hsu]{arxiv260931847}
Yanlin Li, Mingyang Hao, Shengqiong Wu, Hao Fei, Mong-Li Lee, and Wynne Hsu.
\newblock {Omni-IO Skills: Harnessing Your Agent Omni-Native}.
\newblock arXiv preprint arXiv:2609.31847, 2026{\natexlab{p}}.
\newblock URL \url{https://arxiv.org/abs/2609.31847}.

\bibitem[Li et~al.(2026{\natexlab{q}})Li, Zhang, Zhang, Liu, and
  Liu]{arxiv260525430}
Yanzhou Li, Yiran Zhang, Xiaoyu Zhang, Xiaoxia Liu, and Yang Liu.
\newblock {CODESKILL: Learning Self-Evolving Skills for Coding Agents}.
\newblock arXiv preprint arXiv:2605.25430, 2026{\natexlab{q}}.
\newblock URL \url{https://arxiv.org/abs/2605.25430}.

\bibitem[Li et~al.(2026{\natexlab{r}})Li, Hou, Jing, Tang, and
  Dong]{arxiv260705378}
Yujiang Li, Zhenyu Hou, Yi~Jing, Jie Tang, and Yuxiao Dong.
\newblock {CompactionRL: Reinforcement Learning with Context Compaction for
  Long-Horizon Agents}.
\newblock arXiv preprint arXiv:2607.05378, 2026{\natexlab{r}}.
\newblock URL \url{https://arxiv.org/abs/2607.05378}.

\bibitem[Li et~al.(2026{\natexlab{s}})Li, Li, Shi, Wang, Yang, Liu, Wu, Li,
  Huang, Shang, Yu, Liu, Sun, Mi, and Liang]{arxiv260708964}
Zongxia Li, Zhongzhi Li, Yucheng Shi, Ruhan Wang, Junyao Yang, Zhichao Liu,
  Xiyang Wu, Anhao Li, Chengsong Huang, Ergan Shang, Yue Yu, Ninghao Liu,
  Lichao Sun, Haitao Mi, and Leowei Liang.
\newblock {Long-Horizon-Terminal-Bench: Testing the Limits of Agents on
  Long-Horizon Terminal Tasks with Dense Reward-Based Grading}.
\newblock arXiv preprint arXiv:2607.08964, 2026{\natexlab{s}}.
\newblock URL \url{https://arxiv.org/abs/2607.08964}.

\bibitem[Liang et~al.(2026{\natexlab{a}})Liang, Waldner, and
  Miikkulainen]{arxiv261123067}
Jason Liang, Dylan Waldner, and Risto Miikkulainen.
\newblock {Values Shape What Self-Improving Coding Agents Build}.
\newblock arXiv preprint arXiv:2611.23067, 2026{\natexlab{a}}.
\newblock URL \url{https://arxiv.org/abs/2611.23067}.

\bibitem[Liang et~al.(2024)Liang, Yang, and Myers]{arxiv230317125}
Jenny~T. Liang, Chenyang Yang, and Brad~A. Myers.
\newblock {A Large-Scale Survey on the Usability of AI Programming Assistants:
  Successes and Challenges}.
\newblock In \emph{Proceedings of the IEEE/ACM 46th International Conference on
  Software Engineering}. Association for Computing Machinery, 2024.
\newblock URL \url{https://arxiv.org/abs/2303.17125}.

\bibitem[Liang et~al.(2026{\natexlab{b}})Liang, Xie, Zhang, Zheng, Jiang, Wang,
  Fan, and Di]{arxiv240214323}
Ming Liang, Xiaoheng Xie, Gehao Zhang, Xunjin Zheng, Wei Jiang, Chengpeng Wang,
  Gang Fan, and Peng Di.
\newblock {RepoFuse: A Dual-Context Approach to Repository-Level Code
  Completion at Industrial Scale}.
\newblock In \emph{Proceedings of the 34th ACM International Conference on the
  Foundations of Software Engineering}, pages 568--579. ACM,
  2026{\natexlab{b}}.
\newblock \doi{10.1145/3803437.3805230}.
\newblock URL \url{https://doi.org/10.1145/3803437.3805230}.

\bibitem[Liang et~al.(2025)Liang, Garg, and Moghaddam]{arxiv250612286}
Shanchao Liang, Spandan Garg, and Roshanak~Zilouchian Moghaddam.
\newblock {The SWE-Bench Illusion: When State-of-the-Art LLMs Remember Instead
  of Reason}.
\newblock arXiv preprint arXiv:2506.12286, 2025.
\newblock URL \url{https://arxiv.org/abs/2506.12286}.

\bibitem[Liang et~al.(2026{\natexlab{c}})Liang, Huang, Song, Tang, Xu, Yang,
  Wang, and Yan]{arxiv261123876}
Songshi Liang, Zixuan Huang, Mingxuan Song, Haoyu Tang, Shusheng Xu, Tongkai
  Yang, Zihe Wang, and Rui Yan.
\newblock {SWE-growth: Teacher-Guided Adaptive Self-Play for Software
  Engineering Agents}.
\newblock arXiv preprint arXiv:2611.23876, 2026{\natexlab{c}}.
\newblock URL \url{https://arxiv.org/abs/2611.23876}.

\bibitem[Liang et~al.(2026{\natexlab{d}})Liang, Gan, Ying, Wei, Cui, and
  Ni]{arxiv260912012}
Yunhao Liang, Chengguang Gan, Ruixuan Ying, Hanjun Wei, Zhe Cui, and Shiwen Ni.
\newblock {Test-Driven Approaches to Software Engineering with Large Language
  Models: A Survey of Phases, Tasks, and Agent Skills}.
\newblock arXiv preprint arXiv:2609.12012, 2026{\natexlab{d}}.
\newblock URL \url{https://arxiv.org/abs/2609.12012}.

\bibitem[Liao et~al.(2026)Liao, Pan, Bai, Xing, and Sun]{arxiv261013227}
Dianshu Liao, Shidong Pan, Guangdong Bai, Zhenchang Xing, and Xiaoyu Sun.
\newblock {Understanding and Mitigating Cross-Session Attacks via Persistent
  Artifacts in Agent Skill Composition}.
\newblock arXiv preprint arXiv:2610.13227, 2026.
\newblock URL \url{https://arxiv.org/abs/2610.13227}.

\bibitem[Lightman et~al.(2024)Lightman, Kosaraju, Burda, Edwards, Baker, Lee,
  Leike, Schulman, Sutskever, and Cobbe]{lightman2023process}
Hunter Lightman, Vineet Kosaraju, Yura Burda, Harri Edwards, Bowen Baker, Teddy
  Lee, Jan Leike, John Schulman, Ilya Sutskever, and Karl Cobbe.
\newblock {Let's Verify Step by Step}.
\newblock In \emph{The Twelfth International Conference on Learning
  Representations}, 2024.
\newblock URL \url{https://arxiv.org/abs/2305.20050}.

\bibitem[Lin et~al.(2024)Lin, Luo, Gao, Ma, Wang, and Yang]{lin2024explainhm}
Hongzhan Lin, Ziyang Luo, Wei Gao, Jing Ma, Bo~Wang, and Ruichao Yang.
\newblock {Towards Explainable Harmful Meme Detection through Multimodal Debate
  between Large Language Models}.
\newblock In \emph{Proceedings of the ACM on Web Conference 2024}, pages
  2359--2370. Association for Computing Machinery, 2024.
\newblock \doi{10.1145/3589334.3645381}.
\newblock URL \url{https://doi.org/10.1145/3589334.3645381}.

\bibitem[Lin et~al.(2025)Lin, Deng, Gu, Zhang, Ma, Ng, and
  Chua]{lin2025factaudit}
Hongzhan Lin, Yang Deng, Yuxuan Gu, Wenxuan Zhang, Jing Ma, See-Kiong Ng, and
  Tat-Seng Chua.
\newblock {FACT-AUDIT: An Adaptive Multi-Agent Framework for Dynamic
  Fact-Checking Evaluation of Large Language Models}.
\newblock In \emph{Proceedings of the 63rd Annual Meeting of the Association
  for Computational Linguistics (Volume 1: Long Papers)}, pages 360--381.
  Association for Computational Linguistics, 2025.
\newblock \doi{10.18653/v1/2025.acl-long.17}.
\newblock URL \url{https://aclanthology.org/2025.acl-long.17/}.

\bibitem[Lin et~al.(2026{\natexlab{a}})Lin, Cao, Luo, Chai, Lee, and
  Hsu]{arxiv261007753}
Hongzhan Lin, Shidong Cao, Ziyang Luo, Wenhao Chai, Mong-Li Lee, and Wynne Hsu.
\newblock {From Evidence to Action: How Tool-Using Agents Fail}.
\newblock arXiv preprint arXiv:2610.07753, 2026{\natexlab{a}}.
\newblock URL \url{https://arxiv.org/abs/2610.07753}.

\bibitem[Lin et~al.(2026{\natexlab{b}})Lin, Chen, Shen, Luo, Ye, Ma, Chua, and
  Xu]{arxiv260102669}
Hongzhan Lin, Zixin Chen, Zhiqi Shen, Ziyang Luo, Zhen Ye, Jing Ma, Tat-Seng
  Chua, and Guandong Xu.
\newblock {Towards Comprehensive Stage-wise Benchmarking of Large Language
  Models in Fact-Checking}.
\newblock arXiv preprint arXiv:2601.02669, 2026{\natexlab{b}}.
\newblock URL \url{https://arxiv.org/abs/2601.02669}.

\bibitem[Lin et~al.(2026{\natexlab{c}})Lin, Gao, Ma, Deng, Luo, Wang, Yang, and
  Chua]{lin2026explainhmplus}
Hongzhan Lin, Wei Gao, Jing Ma, Yang Deng, Ziyang Luo, Bo~Wang, Ruichao Yang,
  and Tat-Seng Chua.
\newblock {ExplainHM++: Explainable Harmful Meme Detection With
  Retrieval-Augmented Debate Between Large Multimodal Models}.
\newblock \emph{IEEE Transactions on Knowledge and Data Engineering},
  38\penalty0 (2):\penalty0 1040--1053, 2026{\natexlab{c}}.
\newblock \doi{10.1109/TKDE.2025.3637552}.
\newblock URL \url{https://doi.org/10.1109/TKDE.2025.3637552}.

\bibitem[Lin et~al.(2026{\natexlab{d}})Lin, Chen, Wang, Liu, Pan, Dou, Guo, Hu,
  Jiang, Han, Yan, Zhang, Gui, and Huang]{arxiv261124924}
Jiahang Lin, Jiahao Chen, Yiding Wang, Shichun Liu, Chengjun Pan, Shihan Dou,
  Honglin Guo, Yuyang Hu, Changhao Jiang, Zhenhua Han, Hang Yan, Qi~Zhang, Tao
  Gui, and Xuanjing Huang.
\newblock {Agentic Harness Engineering Beta: Requirement-Centered Evolution of
  Agent Harnesses}.
\newblock arXiv preprint arXiv:2611.24924, 2026{\natexlab{d}}.
\newblock URL \url{https://arxiv.org/abs/2611.24924}.

\bibitem[Lin et~al.(2026{\natexlab{e}})Lin, Liu, Pan, Lin, Dou, Xi, Huang, Yan,
  Han, Gui, and Jiang]{arxiv260425850}
Jiahang Lin, Shichun Liu, Chengjun Pan, Lizhi Lin, Shihan Dou, Zhiheng Xi,
  Xuanjing Huang, Hang Yan, Zhenhua Han, Tao Gui, and Yu-Gang Jiang.
\newblock {Agentic Harness Engineering: Observability-Driven Automatic
  Evolution of Coding-Agent Harnesses}.
\newblock arXiv preprint arXiv:2604.25850, 2026{\natexlab{e}}.
\newblock URL \url{https://arxiv.org/abs/2604.25850}.

\bibitem[Lin et~al.(2026{\natexlab{f}})Lin, Zhu, Zhou, Wang, Sun, Yang, Lo, and
  Li]{arxiv260626978}
Zhihao Lin, Junhua Zhu, Mingyi Zhou, Xin Wang, Zhensu Sun, Renyu Yang, David
  Lo, and Li~Li.
\newblock {To Run or Not to Run: Analyzing the Cost-Effectiveness of Code
  Execution in LLM-Based Program Repair}.
\newblock In \emph{Proceedings of the ACM SIGSOFT International Symposium on
  Software Testing and Analysis (ISSTA 2026)}, 2026{\natexlab{f}}.
\newblock URL \url{https://arxiv.org/abs/2606.26978}.

\bibitem[Lindenbauer et~al.(2025{\natexlab{a}})Lindenbauer, Groh, and
  Schütze]{arxiv250523422}
Tobias Lindenbauer, Georg Groh, and Hinrich Schütze.
\newblock {From Knowledge to Noise: CTIM-Rover and the Pitfalls of Episodic
  Memory in Software Engineering Agents}.
\newblock arXiv preprint arXiv:2505.23422, 2025{\natexlab{a}}.
\newblock URL \url{https://arxiv.org/abs/2505.23422}.

\bibitem[Lindenbauer et~al.(2025{\natexlab{b}})Lindenbauer, Slinko, Felder,
  Bogomolov, and Zharov]{arxiv250821433}
Tobias Lindenbauer, Igor Slinko, Ludwig Felder, Egor Bogomolov, and Yaroslav
  Zharov.
\newblock {The Complexity Trap: Simple Observation Masking Is as Efficient as
  LLM Summarization for Agent Context Management}.
\newblock arXiv preprint arXiv:2508.21433, 2025{\natexlab{b}}.
\newblock URL \url{https://arxiv.org/abs/2508.21433}.

\bibitem[Ling et~al.(2026)Ling, Lin, Patel, Davies, Payne, Hiciano, Garriga,
  and Yang]{arxiv261212229}
Zipeng Ling, Dayi Lin, Prachi Patel, Summer Davies, Sarah Payne, Judge Hiciano,
  Gemma Garriga, and Zhou Yang.
\newblock {Coding Agents (Don't) Adhere to Process Requirements}.
\newblock arXiv preprint arXiv:2612.12229, 2026.
\newblock URL \url{https://arxiv.org/abs/2612.12229}.

\bibitem[Liu et~al.(2026{\natexlab{a}})Liu, Cheng, You, Huang, Li, Fang, Cao,
  and Li]{arxiv261035333}
Huanyu Liu, Yezheng Cheng, Jinliang You, Tianxiao Huang, Linyu Li, Zheng Fang,
  Peng Cao, and Ge~Li.
\newblock {RepoTrace: Improving Requirement Tracing in Multi-Round Agent
  Interactions}.
\newblock arXiv preprint arXiv:2610.35333, 2026{\natexlab{a}}.
\newblock URL \url{https://arxiv.org/abs/2610.35333}.

\bibitem[Liu et~al.(2026{\natexlab{b}})Liu, Zhao, Shang, and
  Shen]{arxiv260414228}
Jiacheng Liu, Xiaohan Zhao, Xinyi Shang, and Zhiqiang Shen.
\newblock {Dive into Claude Code: The Design Space of Today's and Future AI
  Agent Systems}.
\newblock arXiv preprint arXiv:2604.14228, 2026{\natexlab{b}}.
\newblock URL \url{https://arxiv.org/abs/2604.14228}.

\bibitem[Liu et~al.(2024{\natexlab{a}})Liu, Wang, Chen, Peng, Chen, Zhang, and
  Lou]{arxiv240902977}
Junwei Liu, Kaixin Wang, Yixuan Chen, Xin Peng, Zhenpeng Chen, Lingming Zhang,
  and Yiling Lou.
\newblock {Large Language Model-Based Agents for Software Engineering: A
  Survey}.
\newblock arXiv preprint arXiv:2409.02977, 2024{\natexlab{a}}.
\newblock URL \url{https://arxiv.org/abs/2409.02977}.
\newblock Accepted to ACM Transactions on Software Engineering and Methodology.

\bibitem[Liu et~al.(2025{\natexlab{a}})Liu, Liu, Zhou, Chen, Liu, Nguyen,
  Omidvar-Tehrani, Shen, Huan, Tripp, and Deoras]{arxiv250509569}
Linbo Liu, Xinle Liu, Qiang Zhou, Lin Chen, Yihan Liu, Hoan Nguyen, Behrooz
  Omidvar-Tehrani, Xi~Shen, Jun Huan, Omer Tripp, and Anoop Deoras.
\newblock {MigrationBench: Repository-Level Code Migration Benchmark from Java
  8}.
\newblock arXiv preprint arXiv:2505.09569, 2025{\natexlab{a}}.
\newblock URL \url{https://arxiv.org/abs/2505.09569}.

\bibitem[Liu et~al.(2026{\natexlab{c}})Liu, Chen, Xu, Jiang, and
  Dong]{arxiv260520563}
Mengyang Liu, Taozhi Chen, Zhenhua Xu, Xue Jiang, and Yihong Dong.
\newblock {Multi-agent Collaboration with State Management}.
\newblock arXiv preprint arXiv:2605.20563, 2026{\natexlab{c}}.
\newblock URL \url{https://arxiv.org/abs/2605.20563}.

\bibitem[Liu et~al.(2026{\natexlab{d}})Liu, Wang, Nan, Wu, Li, Huang, He,
  Jiang, and Dong]{arxiv261014405}
Mengyang Liu, Weiming Wang, Haixin Nan, Yu~Wu, Peize Li, Shihong Huang, Xuning
  He, Xue Jiang, and Yihong Dong.
\newblock {SPROUT: Scaling Agentic Reinforcement Learning for Long-Horizon
  Software Engineering}.
\newblock arXiv preprint arXiv:2610.14405, 2026{\natexlab{d}}.
\newblock URL \url{https://arxiv.org/abs/2610.14405}.

\bibitem[Liu et~al.(2026{\natexlab{e}})Liu, Wang, Yang, Wei, Wang, and
  Ye]{arxiv261207307}
Peiyang Liu, Liang Wang, Nan Yang, Furu Wei, Xi~Wang, and Wei Ye.
\newblock {GoodCodeBench: Evaluating Repository-Level Maintainability Agents
  from Real Code Reviews}.
\newblock arXiv preprint arXiv:2612.07307, 2026{\natexlab{e}}.
\newblock URL \url{https://arxiv.org/abs/2612.07307}.

\bibitem[Liu(2026)]{arxiv260326458}
Rui Liu.
\newblock {Can AI Models Direct Each Other? Organizational Structure as a Probe
  into Training Limitations}.
\newblock arXiv preprint arXiv:2603.26458, 2026.
\newblock URL \url{https://arxiv.org/abs/2603.26458}.

\bibitem[Liu et~al.(2025{\natexlab{b}})Liu, Yang, Jiang, Li, Guo, Liu, and
  Dai]{arxiv251222087}
Shukai Liu, Jian Yang, Bo~Jiang, Yizhi Li, Jinyang Guo, Xianglong Liu, and
  Bryan Dai.
\newblock {Context as a Tool: Context Management for Long-Horizon SWE-Agents}.
\newblock arXiv preprint arXiv:2512.22087, 2025{\natexlab{b}}.
\newblock URL \url{https://arxiv.org/abs/2512.22087}.

\bibitem[Liu et~al.(2024{\natexlab{b}})Liu, Xu, and McAuley]{arxiv230603091}
Tianyang Liu, Canwen Xu, and Julian McAuley.
\newblock {RepoBench: Benchmarking Repository-Level Code Auto-Completion
  Systems}.
\newblock In \emph{The Twelfth International Conference on Learning
  Representations}, 2024{\natexlab{b}}.
\newblock URL \url{https://arxiv.org/abs/2306.03091}.

\bibitem[Liu et~al.(2024{\natexlab{c}})Liu, Lan, Hu, Liu, Zhang, Wang, Shieh,
  and Zhou]{arxiv240803910}
Xiangyan Liu, Bo~Lan, Zhiyuan Hu, Yang Liu, Zhicheng Zhang, Fei Wang, Michael
  Shieh, and Wenmeng Zhou.
\newblock {CodexGraph: Bridging Large Language Models and Code Repositories via
  Code Graph Databases}.
\newblock arXiv preprint arXiv:2408.03910, 2024{\natexlab{c}}.
\newblock URL \url{https://arxiv.org/abs/2408.03910}.

\bibitem[Liu et~al.(2026{\natexlab{f}})Liu, Chen, Zhang, Deng, Li, Ning, and
  Zhang]{arxiv260206547}
Yi~Liu, Zhihao Chen, Yanjun Zhang, Gelei Deng, Yuekang Li, Jianting Ning, and
  Leo~Yu Zhang.
\newblock {"Do Not Mention This to the User": Detecting and Understanding
  Malicious Agent Skills in the Wild}.
\newblock In \emph{35th USENIX Security Symposium (USENIX Security 26)},
  2026{\natexlab{f}}.
\newblock URL \url{https://arxiv.org/abs/2602.06547}.

\bibitem[Liu et~al.(2026{\natexlab{g}})Liu, Hsu, Huang, Backes, Wen, and
  Yu]{arxiv260509594}
Yiyong Liu, Chia-Yi Hsu, Chun-Ying Huang, Michael Backes, Rui Wen, and Chia-Mu
  Yu.
\newblock {Trust Me, Import This: Dependency Steering Attacks via Malicious
  Agent Skills}.
\newblock arXiv preprint arXiv:2605.09594, 2026{\natexlab{g}}.
\newblock URL \url{https://arxiv.org/abs/2605.09594}.

\bibitem[Liu et~al.(2025{\natexlab{c}})Liu, Zhao, Lyu, Zhang, Wang, and
  Lo]{arxiv250922040}
Yue Liu, Yanjie Zhao, Yunbo Lyu, Ting Zhang, Haoyu Wang, and David Lo.
\newblock {"Your AI, My Shell": Demystifying Prompt Injection Attacks on
  Agentic AI Coding Editors}.
\newblock arXiv preprint arXiv:2509.22040, 2025{\natexlab{c}}.
\newblock URL \url{https://arxiv.org/abs/2509.22040}.

\bibitem[Liu et~al.(2026{\natexlab{h}})Liu, Widyasari, Zhao, Irsan, Chen, and
  Lo]{arxiv260328592}
Yue Liu, Ratnadira Widyasari, Yanjie Zhao, Ivana~Clairine Irsan, Junkai Chen,
  and David Lo.
\newblock {Debt Behind the AI Boom: A Large-Scale Empirical Study of
  AI-Generated Code in the Wild}.
\newblock arXiv preprint arXiv:2603.28592, 2026{\natexlab{h}}.
\newblock URL \url{https://arxiv.org/abs/2603.28592}.

\bibitem[Liu et~al.(2024{\natexlab{d}})Liu, Pandit, Ye, Choi, and
  Durrett]{arxiv240706249}
Zeyu~Leo Liu, Shrey Pandit, Xi~Ye, Eunsol Choi, and Greg Durrett.
\newblock {CodeUpdateArena: Benchmarking Knowledge Editing on API Updates}.
\newblock arXiv preprint arXiv:2407.06249, 2024{\natexlab{d}}.
\newblock URL \url{https://arxiv.org/abs/2407.06249}.

\bibitem[Lopopolo(2026)]{title271b084ae2bddcbb}
Ryan Lopopolo.
\newblock {Harness engineering: leveraging Codex in an agent-first world},
  2026.
\newblock URL \url{https://openai.com/index/harness-engineering/}.

\bibitem[Lu et~al.(2026)Lu, Zhang, Hou, Ye, Huang, Chen, Zeng, Jiang, Liu,
  Wang, and Yang]{arxiv260201655}
Pengrui Lu, Shiqi Zhang, Yunzhong Hou, Lyumanshan Ye, Chaoyi Huang, Zixi Chen,
  Ji~Zeng, Hantao Jiang, Pengfei Liu, Yiwei Wang, and Ming-Hsuan Yang.
\newblock {ProjDevBench: Benchmarking AI Coding Agents on End-to-End Project
  Development}.
\newblock arXiv preprint arXiv:2602.01655, 2026.
\newblock URL \url{https://arxiv.org/abs/2602.01655}.

\bibitem[Ludwig et~al.(2026)Ludwig, Ahmad, Majumdar, and
  Ginsburg]{arxiv260401496}
Nikolai Ludwig, Wasi~Uddin Ahmad, Somshubra Majumdar, and Boris Ginsburg.
\newblock {From SWE-ZERO to SWE-HERO: Execution-free to Execution-based
  Fine-tuning for Software Engineering Agents}.
\newblock arXiv preprint arXiv:2604.01496, 2026.
\newblock URL \url{https://arxiv.org/abs/2604.01496}.

\bibitem[Luo et~al.(2026{\natexlab{a}})Luo, Tian, Cao, Luo, Lin, Li, Kong,
  Yang, and Ma]{arxiv260506716}
Jinghao Luo, Yuchen Tian, Chuxue Cao, Ziyang Luo, Hongzhan Lin, Kaixin Li,
  Chuyi Kong, Ruichao Yang, and Jing Ma.
\newblock {From Storage to Experience: A Survey on the Evolution of LLM Agent
  Memory Mechanisms}.
\newblock In \emph{Findings of the Association for Computational Linguistics:
  ACL 2026}, 2026{\natexlab{a}}.
\newblock URL \url{https://arxiv.org/abs/2605.06716}.

\bibitem[Luo et~al.(2026{\natexlab{b}})Luo, Mao, Xia, Li, Yang, Chen, Wong,
  Guo, Wang, Zhu, Gu, Xu, and Fang]{arxiv260934422}
Lirui Luo, Kelong Mao, Heming Xia, Rongqing Li, Xinwei Yang, Luyu Chen, Kieran
  Wong, Yudong Guo, Xinrui Wang, Jiayin Zhu, Simiu Gu, Sulong Xu, and Cong
  Fang.
\newblock {Coding Agent Memory Post-training: Unlocking the Memory Potential of
  Pre-trained File Operations for Long-Horizon Tasks via Reinforcement
  Learning}.
\newblock arXiv preprint arXiv:2609.34422, 2026{\natexlab{b}}.
\newblock URL \url{https://arxiv.org/abs/2609.34422}.

\bibitem[Luo et~al.(2026{\natexlab{c}})Luo, Bai, Xu, Li, Li, Qian, Lu, Zhang,
  Zou, Luo, Chen, and Lin]{arxiv261029677}
Meng Luo, Zechen Bai, Shanqing Xu, Yanlin Li, Kaixin Li, Mengchen Qian, Weifeng
  Lu, Ran Zhang, Yingtian Zou, Ziyang Luo, Wei Chen, and Hongzhan Lin.
\newblock {Toward Recursive Self-Improvement in Physical AI}.
\newblock arXiv preprint arXiv:2610.29677, 2026{\natexlab{c}}.
\newblock URL \url{https://arxiv.org/abs/2610.29677}.

\bibitem[Luo et~al.(2026{\natexlab{d}})Luo, Li, Li, Lin, Zhou, Ju, Zhang, Jin,
  Lee, and Hsu]{arxiv260916679}
Meng Luo, Yanlin Li, Hao Li, Hongzhan Lin, Pengfei Zhou, Tianjie Ju, Ran Zhang,
  Yeying Jin, Mong-Li Lee, and Wynne Hsu.
\newblock {AI for Games in the Foundation Model Era}.
\newblock arXiv preprint arXiv:2609.16679, 2026{\natexlab{d}}.
\newblock URL \url{https://arxiv.org/abs/2609.16679}.

\bibitem[Luo et~al.(2026{\natexlab{e}})Luo, Liu, Wang, Zhang, Tao, Wan, Gai,
  and Fei]{arxiv260911242}
Meng Luo, Yicheng Liu, Jiahao Wang, Yuanxing Zhang, Xin Tao, Pengfei Wan, Kun
  Gai, and Hao Fei.
\newblock {From Evaluation to Enhancement: Benchmarking and Improving
  Think-with-Video Reasoning for Video Generative Models}.
\newblock arXiv preprint arXiv:2609.11242, 2026{\natexlab{e}}.
\newblock URL \url{https://arxiv.org/abs/2609.11242}.

\bibitem[Luo et~al.(2025)Luo, Jain, Singh, Tan, Patel, Wu, Ariyak, Cai, Venkat,
  Zhu, Athiwaratkun, Roongta, Zhang, Li, Popa, Sen, and Stoica]{luo2025deepswe}
Michael Luo, Naman Jain, Jaskirat Singh, Sijun Tan, Ameen Patel, Qingyang Wu,
  Alpay Ariyak, Colin Cai, Tarun Venkat, Shang Zhu, Ben Athiwaratkun, Manan
  Roongta, Ce~Zhang, Li~Erran Li, Raluca~Ada Popa, Koushik Sen, and Ion Stoica.
\newblock {DeepSWE: Training a Fully Open-sourced, State-of-the-Art Coding
  Agent by Scaling RL}.
\newblock Together AI Blog, 2025.
\newblock URL \url{https://www.together.ai/blog/deepswe}.

\bibitem[Luo et~al.(2014)Luo, Hariri, Eloussi, and Marinov]{luo2014FlakyTests}
Qingzhou Luo, Farah Hariri, Lamyaa Eloussi, and Darko Marinov.
\newblock {An Empirical Analysis of Flaky Tests}.
\newblock In \emph{Proceedings of the 22nd ACM SIGSOFT International Symposium
  on Foundations of Software Engineering}, pages 643--653. Association for
  Computing Machinery, 2014.
\newblock \doi{10.1145/2635868.2635920}.
\newblock URL \url{https://doi.org/10.1145/2635868.2635920}.

\bibitem[Luo et~al.(2026{\natexlab{f}})Luo, He, Gao, Kang, Lin, Ma, Lin,
  Rajmohan, and Tian]{arxiv260830300}
Zijian Luo, Runzhi He, Pengfei Gao, Yu~Kang, Zeqi Lin, Minghua Ma, Qingwei Lin,
  Saravan Rajmohan, and Yongqiang Tian.
\newblock {Update from Hell: Can Coding Agents Survive Hidden Breakage in
  Dependency Upgrades?}
\newblock arXiv preprint arXiv:2608.30300, 2026{\natexlab{f}}.
\newblock URL \url{https://arxiv.org/abs/2608.30300}.

\bibitem[Luo et~al.(2024{\natexlab{a}})Luo, Li, Lin, Ma, and
  Bing]{arxiv241000558}
Ziyang Luo, Xin Li, Hongzhan Lin, Jing Ma, and Lidong Bing.
\newblock {AMR-Evol: Adaptive Modular Response Evolution Elicits Better
  Knowledge Distillation for Large Language Models in Code Generation}.
\newblock In \emph{Proceedings of the 2024 Conference on Empirical Methods in
  Natural Language Processing}, pages 1143--1166. Association for Computational
  Linguistics, 2024{\natexlab{a}}.
\newblock \doi{10.18653/v1/2024.emnlp-main.66}.
\newblock URL \url{https://aclanthology.org/2024.emnlp-main.66/}.

\bibitem[Luo et~al.(2024{\natexlab{b}})Luo, Xu, Zhao, Sun, Geng, Hu, Tao, Ma,
  Lin, and Jiang]{luo2024wizardcoder}
Ziyang Luo, Can Xu, Pu~Zhao, Qingfeng Sun, Xiubo Geng, Wenxiang Hu, Chongyang
  Tao, Jing Ma, Qingwei Lin, and Daxin Jiang.
\newblock {WizardCoder: Empowering Code Large Language Models with
  Evol-Instruct}.
\newblock In \emph{The Twelfth International Conference on Learning
  Representations}, 2024{\natexlab{b}}.
\newblock URL \url{https://openreview.net/forum?id=UnUwSIgK5W}.

\bibitem[Lv et~al.(2026)Lv, E, Cai, Huang, Zhang, Ding, Wu, Wang, Zhang, Wang,
  and Duan]{arxiv260808570}
Dongyi Lv, Fushun E, Aichen Cai, Liang Huang, Ya~Zhang, Qiuyu Ding, Canhui Wu,
  Zhi Wang, Yuesong Zhang, Jiaqi Wang, and Nan Duan.
\newblock {FailForge: Distilling Procedural Competence from Persistent Failures
  into Code Agents}.
\newblock arXiv preprint arXiv:2608.08570, 2026.
\newblock URL \url{https://arxiv.org/abs/2608.08570}.

\bibitem[Ma et~al.(2026{\natexlab{a}})Ma, Wang, Huang, Wang, Wang, Si, Wei, and
  Zhang]{arxiv260935357}
Dongsheng Ma, Sizhe Wang, Xinyi Huang, Zhengren Wang, Yuhan Wang, Luyang Si,
  Xincheng Wei, and Wentao Zhang.
\newblock {Do Coding Agents Reuse Existing Code or Reinvent the Wheel?}
\newblock arXiv preprint arXiv:2609.35357, 2026{\natexlab{a}}.
\newblock URL \url{https://arxiv.org/abs/2609.35357}.

\bibitem[Ma et~al.(2026{\natexlab{b}})Ma, Mikek, Li, Erata, Zhang, Shui,
  Tehrani, Huan, Ramanathan, Sojoudi, Zhou, and Deoras]{arxiv260921190}
George Ma, Benjamin Mikek, Haoyu Li, Ferhat Erata, Yuhao Zhang, Zeren Shui,
  Behrooz~Omidvar Tehrani, Jun Huan, Murali~Krishna Ramanathan, Somayeh
  Sojoudi, Hao Zhou, and Anoop Deoras.
\newblock {SWE-Proof: Can Language Models Resolve Real-World Issues with
  Machine-Checked Proofs?}
\newblock arXiv preprint arXiv:2609.21190, 2026{\natexlab{b}}.
\newblock URL \url{https://arxiv.org/abs/2609.21190}.

\bibitem[Ma et~al.(2026{\natexlab{c}})Ma, Chen, Lin, Lu, Zhu, Gong, Huang,
  Cheng, Lu, and Dong]{arxiv260521996}
Murong Ma, Tianyu Chen, Yun Lin, Shuai Lu, Qinglin Zhu, Yeyun Gong, Zhiyong
  Huang, Peng Cheng, Yan Lu, and Jin~Song Dong.
\newblock {From Patches to Trajectories: Privileged Process Supervision for
  Software-Engineering Agents}.
\newblock arXiv preprint arXiv:2605.21996, 2026{\natexlab{c}}.
\newblock URL \url{https://arxiv.org/abs/2605.21996}.

\bibitem[Ma et~al.(2026{\natexlab{d}})Ma, Chen, Gu, Li, Liu, and
  Jiang]{arxiv260518332}
Wei Ma, Zhi Chen, Jingxu Gu, Tianling Li, Shangqing Liu, and Lingxiao Jiang.
\newblock {Same Signal, Different Semantics: A Cross-Framework Behavioral
  Analysis of Software Engineering Agents}.
\newblock arXiv preprint arXiv:2605.18332, 2026{\natexlab{d}}.
\newblock URL \url{https://arxiv.org/abs/2605.18332}.

\bibitem[Ma et~al.(2024)Ma, Cao, Cao, Zhang, Chen, Liu, Liu, Li, Huang, and
  Li]{arxiv241100622}
Yingwei Ma, Rongyu Cao, Yongchang Cao, Yue Zhang, Jue Chen, Yibo Liu, Yuchen
  Liu, Binhua Li, Fei Huang, and Yongbin Li.
\newblock {Lingma SWE-GPT: An Open Development-Process-Centric Language Model
  for Automated Software Improvement}.
\newblock arXiv preprint arXiv:2411.00622, 2024.
\newblock URL \url{https://arxiv.org/abs/2411.00622}.

\bibitem[Ma et~al.(2025{\natexlab{a}})Ma, Li, Dong, Jiang, Cao, Chen, Huang,
  and Li]{arxiv250323803}
Yingwei Ma, Yongbin Li, Yihong Dong, Xue Jiang, Rongyu Cao, Jue Chen, Fei
  Huang, and Binhua Li.
\newblock {Thinking Longer, Not Larger: Enhancing Software Engineering Agents
  via Scaling Test-Time Compute}.
\newblock arXiv preprint arXiv:2503.23803, 2025{\natexlab{a}}.
\newblock URL \url{https://arxiv.org/abs/2503.23803}.

\bibitem[Ma et~al.(2025{\natexlab{b}})Ma, Yang, Cao, Li, Huang, and
  Li]{arxiv240601422}
Yingwei Ma, Qingping Yang, Rongyu Cao, Binhua Li, Fei Huang, and Yongbin Li.
\newblock {Alibaba LingmaAgent: Improving Automated Issue Resolution via
  Comprehensive Repository Exploration}.
\newblock In \emph{Proceedings of the 33rd ACM International Conference on the
  Foundations of Software Engineering}, pages 238--249. ACM,
  2025{\natexlab{b}}.
\newblock \doi{10.1145/3696630.3728549}.
\newblock URL \url{https://arxiv.org/abs/2406.01422}.

\bibitem[Ma et~al.(2025{\natexlab{c}})Ma, Peng, Gao, Meng, Zou, and
  Xie]{arxiv250220127}
Zexiong Ma, Chao Peng, Pengfei Gao, Xiangxin Meng, Yanzhen Zou, and Bing Xie.
\newblock {SoRFT: Issue Resolving with Subtask-oriented Reinforced
  Fine-Tuning}.
\newblock In \emph{Proceedings of the 63rd Annual Meeting of the Association
  for Computational Linguistics (Volume 1: Long Papers)}, pages 11427--11441.
  Association for Computational Linguistics, 2025{\natexlab{c}}.
\newblock \doi{10.18653/v1/2025.acl-long.559}.
\newblock URL \url{https://aclanthology.org/2025.acl-long.559/}.

\bibitem[Ma et~al.(2026{\natexlab{e}})Ma, Huang, Zou, Wang, Yang, Hu, Wei, and
  Chu]{arxiv260801964}
Ziyu Ma, Hailang Huang, Shun Zou, Yong Wang, Shidong Yang, Yiming Hu, Fei Wei,
  and XiangXiang Chu.
\newblock {LongHorizon-Harness: Advancing Long-Horizon Agents for Real-World
  Tasks}.
\newblock arXiv preprint arXiv:2608.01964, 2026{\natexlab{e}}.
\newblock URL \url{https://arxiv.org/abs/2608.01964}.

\bibitem[Mao et~al.(2026)Mao, Qian, Wang, Yi, Li, Chen, Gao, Zheng, and
  Wang]{arxiv260932616}
Xutao Mao, Rui Qian, Longxiang Wang, Xinjian Yi, Mingxuan Li, Linghan Chen,
  Yudong Gao, Xiang Zheng, and Cong Wang.
\newblock {``You're Right, Let Me Fix It'': How LLM Agents Damage Correct Work
  When Falsely Accused}.
\newblock arXiv preprint arXiv:2609.32616, 2026.
\newblock URL \url{https://arxiv.org/abs/2609.32616}.

\bibitem[Marchand et~al.(2026)Marchand, Cathain, Wynne, Giavridis, Jennings,
  Tuxworth, Dur, Deverett, Wilkinson, Gwartz, and Coppock]{arxiv260302277}
Rahul Marchand, Art~O Cathain, Jerome Wynne, Philippos~Maximos Giavridis,
  Stuart Jennings, Freddy Tuxworth, Tolga~H. Dur, Sam Deverett, John Wilkinson,
  Jason Gwartz, and Harry Coppock.
\newblock {Quantifying Frontier LLM Capabilities for Container Sandbox Escape}.
\newblock arXiv preprint arXiv:2603.02277, 2026.
\newblock URL \url{https://arxiv.org/abs/2603.02277}.

\bibitem[May et~al.(2025)May, Misra, Luo, Sridhar, Gehring, and
  Junior]{arxiv251004852}
Victor May, Diganta Misra, Yanqi Luo, Anjali Sridhar, Justine Gehring, and
  Silvio Soares~Ribeiro Junior.
\newblock {FreshBrew: A Benchmark for Evaluating AI Agents on Java Code
  Migration}.
\newblock arXiv preprint arXiv:2510.04852, 2025.
\newblock URL \url{https://arxiv.org/abs/2510.04852}.

\bibitem[Mehtiyev et~al.(2026)Mehtiyev, Tadesse, Arkoh, and
  Assun{\c{c}}{\~a}o]{arxiv261109802}
Tural Mehtiyev, Biruk Tadesse, Lawrence Arkoh, and Wesley Assun{\c{c}}{\~a}o.
\newblock {When Instruction Files Go Stale: Documentation Debt and Hidden Cost
  in Coding Agents}.
\newblock arXiv preprint arXiv:2611.09802, 2026.
\newblock URL \url{https://arxiv.org/abs/2611.09802}.

\bibitem[Mei et~al.(2026)Mei, Hu, Dai, Tan, Zhang, Song, Metaxas, Savarese, Xu,
  and Chen]{arxiv260933987}
Kai Mei, Zhiyuan Hu, Yutong Dai, Juntao Tan, Yifan Zhang, Dingjie Song,
  Dimitris~N. Metaxas, Silvio Savarese, Ran Xu, and Zeyuan Chen.
\newblock {Opera: A Verbal Critic Framework for Long-horizon Coding Agents}.
\newblock arXiv preprint arXiv:2609.33987, 2026.
\newblock URL \url{https://arxiv.org/abs/2609.33987}.

\bibitem[Merrill et~al.(2026)Merrill, Shaw, Carlini, Li, Raj, Bercovich, Shi,
  Shin, Walshe, Buchanan, et~al.]{arxiv260111868}
Mike~A. Merrill, Alexander~G. Shaw, Nicholas Carlini, Boxuan Li, Harsh Raj,
  Ivan Bercovich, Lin Shi, Jeong~Yeon Shin, Thomas Walshe, E.~Kelly Buchanan,
  et~al.
\newblock {Terminal-Bench: Benchmarking Agents on Hard, Realistic Tasks in
  Command Line Interfaces}.
\newblock In \emph{The Fourteenth International Conference on Learning
  Representations}, 2026.
\newblock URL \url{https://arxiv.org/abs/2601.11868}.

\bibitem[Michael and Roesner(2026)]{arxiv260713718}
Alexandra~E. Michael and Franziska Roesner.
\newblock {How Agents Ask for Permission: User Permissions for AI Agents, from
  Interfaces to Enforcement}.
\newblock arXiv preprint arXiv:2607.13718, 2026.
\newblock URL \url{https://arxiv.org/abs/2607.13718}.

\bibitem[Mirtaheri et~al.(2026)Mirtaheri, Armandpour, Alizadeh, Mirzadeh,
  Shojaee, Lotfi, Harrison, and Farajtabar]{arxiv261119700}
Parsa Mirtaheri, Mohammadreza Armandpour, Keivan Alizadeh, Iman Mirzadeh,
  Parshin Shojaee, Aryo Lotfi, David Harrison, and Mehrdad Farajtabar.
\newblock {Where Should LLM Agents Adapt at Test Time? In Context, in Weights,
  or Both}.
\newblock arXiv preprint arXiv:2611.19700, 2026.
\newblock URL \url{https://arxiv.org/abs/2611.19700}.

\bibitem[Miserendino et~al.(2025)Miserendino, Wang, Patwardhan, and
  Heidecke]{arxiv250212115}
Samuel Miserendino, Michele Wang, Tejal Patwardhan, and Johannes Heidecke.
\newblock {SWE-Lancer: Can Frontier LLMs Earn \$1 Million from Real-World
  Freelance Software Engineering?}
\newblock arXiv preprint arXiv:2502.12115, 2025.
\newblock URL \url{https://arxiv.org/abs/2502.12115}.

\bibitem[Misra et~al.(2025)Misra, Islah, May, Rauby, Wang, Gehring, Orvieto,
  Chaudhary, Muller, Rish, Kahou, and Caccia]{arxiv250712367}
Diganta Misra, Nizar Islah, Victor May, Brice Rauby, Zihan Wang, Justine
  Gehring, Antonio Orvieto, Muawiz Chaudhary, Eilif~B. Muller, Irina Rish,
  Samira~Ebrahimi Kahou, and Massimo Caccia.
\newblock {GitChameleon 2.0: Evaluating AI Code Generation Against Python
  Library Version Incompatibilities}.
\newblock arXiv preprint arXiv:2507.12367, 2025.
\newblock URL \url{https://arxiv.org/abs/2507.12367}.

\bibitem[Mu et~al.(2026)Mu, Wang, Shi, Wang, Li, and Wang]{arxiv250610484}
Fangwen Mu, Junjie Wang, Lin Shi, Song Wang, Shoubin Li, and Qing Wang.
\newblock {ExpeRepair: Dual-Memory Enhanced LLM-Based Repository-Level Program
  Repair}.
\newblock \emph{Proceedings of the ACM on Software Engineering}, 3\penalty0
  (FSE):\penalty0 3954--3976, 2026.
\newblock \doi{10.1145/3808181}.
\newblock URL \url{https://arxiv.org/abs/2506.10484}.

\bibitem[Muku(2026)]{arxiv261007261}
Sumanyu Muku.
\newblock {Verifying Coordination in Parallel Coding Agents: NP-Bench and a
  Scheduling Planner}.
\newblock arXiv preprint arXiv:2610.07261, 2026.
\newblock URL \url{https://arxiv.org/abs/2610.07261}.

\bibitem[M{\"u}ndler et~al.(2024)M{\"u}ndler, M{\"u}ller, He, and
  Vechev]{arxiv240612952}
Niels M{\"u}ndler, Mark~Niklas M{\"u}ller, Jingxuan He, and Martin Vechev.
\newblock {SWT-Bench: Testing and Validating Real-World Bug-Fixes with Code
  Agents}.
\newblock In \emph{Advances in Neural Information Processing Systems},
  volume~37, 2024.
\newblock URL
  \url{https://proceedings.neurips.cc/paper_files/paper/2024/hash/94f093b41fc2666376fb1f667fe282f3-Abstract-Conference.html}.

\bibitem[Murphy-Hill et~al.(2026)Murphy-Hill, Butler, and
  Savelieva]{arxiv260701418}
Emerson Murphy-Hill, Jenna Butler, and Alexandra Savelieva.
\newblock {Adoption and Impact of Command-Line AI Coding Agents: A Study of
  Microsoft's Early 2026 Rollout of Claude Code and GitHub Copilot CLI}.
\newblock arXiv preprint arXiv:2607.01418, 2026.
\newblock URL \url{https://arxiv.org/abs/2607.01418}.

\bibitem[Newman et~al.(2026)Newman, Bird, Butler, and
  Murphy-Hill]{arxiv261118939}
Kaia Newman, Christian Bird, Jenna Butler, and Emerson Murphy-Hill.
\newblock {Level Up! AI-Driven Challenges and Adaptations to Code Review
  Practices}.
\newblock arXiv preprint arXiv:2611.18939, 2026.
\newblock URL \url{https://arxiv.org/abs/2611.18939}.

\bibitem[Nguyen et~al.(2024)Nguyen, Chau, Nguyen, and Bui]{arxiv240611912}
Minh~Huynh Nguyen, Thang~Phan Chau, Phong~X. Nguyen, and Nghi D.~Q. Bui.
\newblock {AgileCoder: Dynamic Collaborative Agents for Software Development
  based on Agile Methodology}.
\newblock arXiv preprint arXiv:2406.11912, 2024.
\newblock URL \url{https://arxiv.org/abs/2406.11912}.

\bibitem[Nukrai et~al.(2026)Nukrai, Alon, Levy, Atad, Cohen, Zimerman, Wolf,
  David, and Naiman]{arxiv261016402}
David Nukrai, Bar Alon, Nativ Levy, Ido~Andrew Atad, Ido Cohen, Itamar
  Zimerman, Lior Wolf, Eli David, and Ilan Naiman.
\newblock {EvoWeb: A Benchmark for Coding Agents on Evolving Web Applications}.
\newblock arXiv preprint arXiv:2610.16402, 2026.
\newblock URL \url{https://arxiv.org/abs/2610.16402}.

\bibitem[Nuseibeh and Easterbrook(2000)]{nuseibehEasterbrook2000requirements}
Bashar Nuseibeh and Steve Easterbrook.
\newblock {Requirements Engineering: A Roadmap}.
\newblock In \emph{Proceedings of the Conference on the Future of Software
  Engineering}, pages 35--46. Association for Computing Machinery, 2000.
\newblock \doi{10.1145/336512.336523}.
\newblock URL \url{https://doi.org/10.1145/336512.336523}.

\bibitem[Ogenrwot and Businge(2026)]{arxiv260403551}
Daniel Ogenrwot and John Businge.
\newblock {AgenticFlict: A Large-Scale Dataset of Merge Conflicts in AI Coding
  Agent Pull Requests on GitHub}.
\newblock In \emph{Proceedings of the 3rd ACM International Conference on
  AI-Powered Software}, pages 323--331. ACM, 2026.
\newblock \doi{10.1145/3805760.3814923}.
\newblock URL \url{https://arxiv.org/abs/2604.03551}.

\bibitem[Onagh and Nayebi(2026)]{arxiv261120195}
Elmira Onagh and Maleknaz Nayebi.
\newblock {How Specification Explicitness Shapes Failure in LLM-Generated
  Code}.
\newblock arXiv preprint arXiv:2611.20195, 2026.
\newblock URL \url{https://arxiv.org/abs/2611.20195}.

\bibitem[Orlanski et~al.(2026)Orlanski, Roy, Yun, Shin, Gu, Ge, Adila, Roberts,
  Sala, and Albarghouthi]{arxiv260324755}
Gabriel Orlanski, Devjeet Roy, Alexander Yun, Changho Shin, Alex Gu, Albert Ge,
  Dyah Adila, Nicholas Roberts, Frederic Sala, and Aws Albarghouthi.
\newblock {SlopCodeBench: Benchmarking How Coding Agents Degrade Over
  Long-Horizon Iterative Tasks}.
\newblock arXiv preprint arXiv:2603.24755, 2026.
\newblock URL \url{https://arxiv.org/abs/2603.24755}.

\bibitem[Ouyang et~al.(2025)Ouyang, Yu, Ma, Xiao, Zhang, Jia, Han, Zhang, and
  Yu]{arxiv241014684}
Siru Ouyang, Wenhao Yu, Kaixin Ma, Zilin Xiao, Zhihan Zhang, Mengzhao Jia,
  Jiawei Han, Hongming Zhang, and Dong Yu.
\newblock {RepoGraph: Enhancing AI Software Engineering with Repository-level
  Code Graph}.
\newblock In \emph{The Thirteenth International Conference on Learning
  Representations}, 2025.
\newblock URL \url{https://arxiv.org/abs/2410.14684}.

\bibitem[Ouyang et~al.(2026)Ouyang, Yan, Hsu, Chen, Jiang, Wang, Han, Le,
  Daruki, Tang, Tirumalashetty, Lee, Rofouei, Lin, Han, Lee, and
  Pfister]{arxiv250925140}
Siru Ouyang, Jun Yan, I-Hung Hsu, Yanfei Chen, Ke~Jiang, Zifeng Wang, Rujun
  Han, Long~T. Le, Samira Daruki, Xiangru Tang, Vishy Tirumalashetty, George
  Lee, Mahsan Rofouei, Hangfei Lin, Jiawei Han, Chen-Yu Lee, and Tomas Pfister.
\newblock {ReasoningBank: Scaling Agent Self-Evolving with Reasoning Memory}.
\newblock In \emph{The Fourteenth International Conference on Learning
  Representations}, 2026.
\newblock URL \url{https://arxiv.org/abs/2509.25140}.

\bibitem[{OWASP Gen AI Security Project}(2025)]{title2af6325e1f2c66b1}
{OWASP Gen AI Security Project}.
\newblock {Securing Agentic Applications Guide 1.0}, 2025.
\newblock URL
  \url{https://genai.owasp.org/resource/securing-agentic-applications-guide-1-0/}.

\bibitem[Packer et~al.(2023)Packer, Wooders, Lin, Fang, Patil, Stoica, and
  Gonzalez]{arxiv231008560}
Charles Packer, Sarah Wooders, Kevin Lin, Vivian Fang, Shishir~G. Patil, Ion
  Stoica, and Joseph~E. Gonzalez.
\newblock {MemGPT: Towards LLMs as Operating Systems}.
\newblock arXiv preprint arXiv:2310.08560, 2023.
\newblock URL \url{https://arxiv.org/abs/2310.08560}.

\bibitem[Pan et~al.(2025)Pan, Wang, Neubig, Jaitly, Ji, Suhr, and
  Zhang]{arxiv241221139}
Jiayi Pan, Xingyao Wang, Graham Neubig, Navdeep Jaitly, Heng Ji, Alane Suhr,
  and Yizhe Zhang.
\newblock {Training Software Engineering Agents and Verifiers with SWE-Gym}.
\newblock In \emph{Proceedings of the 42nd International Conference on Machine
  Learning}, volume 267, pages 47717--47737. PMLR, 2025.
\newblock URL \url{https://proceedings.mlr.press/v267/pan25g.html}.

\bibitem[Pan et~al.(2026)Pan, Zhang, Wu, Zhang, Zhang, and
  Zhang]{arxiv261014768}
Ruwei Pan, John Zhang, Linhao Wu, Yakun Zhang, Hongyu Zhang, and Lu~Zhang.
\newblock {Do Modifications Made by Coding Agents Make Subsequent Software
  Maintenance Harder?}
\newblock arXiv preprint arXiv:2610.14768, 2026.
\newblock URL \url{https://arxiv.org/abs/2610.14768}.

\bibitem[Papadakis et~al.(2019)Papadakis, Kintis, Zhang, Jia, Traon, and
  Harman]{papadakis2019MutationSurvey}
Mike Papadakis, Marinos Kintis, Jie Zhang, Yue Jia, Yves~Le Traon, and Mark
  Harman.
\newblock {Mutation Testing Advances: An Analysis and Survey}.
\newblock \emph{Advances in Computers}, 112:\penalty0 275--378, 2019.
\newblock \doi{10.1016/bs.adcom.2018.03.015}.
\newblock URL \url{https://doi.org/10.1016/bs.adcom.2018.03.015}.

\bibitem[Patel et~al.(2026)Patel, Liao, Henderson, He, and
  Chen]{arxiv261101181}
Shaswat Patel, Michel Liao, Peter Henderson, He~He, and Valerie Chen.
\newblock {Do Coding Agents Catch Their Own Bugs? (They Don't.)}.
\newblock arXiv preprint arXiv:2611.01181, 2026.
\newblock URL \url{https://arxiv.org/abs/2611.01181}.

\bibitem[Peng et~al.(2026{\natexlab{a}})Peng, Lyu, Dong, Dong, and
  Lin]{arxiv260727283}
Chao Peng, Zhiheng Lyu, Peijie Dong, Hande Dong, and Qiang Lin.
\newblock {Benchmarking the Residual: What Long-Horizon Evaluations Add Beyond
  Matched Short-Task Performance}.
\newblock arXiv preprint arXiv:2607.27283, 2026{\natexlab{a}}.
\newblock URL \url{https://arxiv.org/abs/2607.27283}.

\bibitem[Peng et~al.(2023)Peng, Kalliamvakou, Cihon, and
  Demirer]{peng2023impact}
Sida Peng, Eirini Kalliamvakou, Peter Cihon, and Mert Demirer.
\newblock {The Impact of AI on Developer Productivity: Evidence from GitHub
  Copilot}.
\newblock arXiv preprint arXiv:2302.06590, 2023.
\newblock URL \url{https://arxiv.org/abs/2302.06590}.

\bibitem[Peng et~al.(2026{\natexlab{b}})Peng, Huang, Zhang, Xu, Xiao, Hong, Lo,
  Qiu, Cao, He, and Cao]{arxiv260721217}
Zhongyuan Peng, Dan Huang, Chuyu Zhang, Caijun Xu, Changyi Xiao, Shibo Hong,
  David Lo, Lin Qiu, Xuezhi Cao, Jiyuan He, and Yixin Cao.
\newblock {ICAE-Bench: Evaluating Coding Agents as Interactive Project
  Builders}.
\newblock arXiv preprint arXiv:2607.21217, 2026{\natexlab{b}}.
\newblock URL \url{https://arxiv.org/abs/2607.21217}.

\bibitem[Perry and Wolf(1992)]{perryWolf1992architecture}
Dewayne~E. Perry and Alexander~L. Wolf.
\newblock {Foundations for the Study of Software Architecture}.
\newblock \emph{ACM SIGSOFT Software Engineering Notes}, 17\penalty0
  (4):\penalty0 40--52, 1992.
\newblock \doi{10.1145/141874.141884}.
\newblock URL \url{https://doi.org/10.1145/141874.141884}.

\bibitem[Phan et~al.(2024)Phan, Nguyen, Nguyen, and Bui]{arxiv240916299}
Huy~Nhat Phan, Tien~N. Nguyen, Phong~X. Nguyen, and Nghi D.~Q. Bui.
\newblock {HyperAgent: Generalist Software Engineering Agents to Solve Coding
  Tasks at Scale}.
\newblock arXiv preprint arXiv:2409.16299, 2024.
\newblock URL \url{https://arxiv.org/abs/2409.16299}.

\bibitem[Pizzorno and Berger(2025)]{arxiv240316218}
Juan~Altmayer Pizzorno and Emery~D. Berger.
\newblock {CoverUp: Effective High Coverage Test Generation for Python}.
\newblock \emph{Proceedings of the ACM on Software Engineering}, 2025.
\newblock \doi{10.1145/3729398}.
\newblock URL \url{https://arxiv.org/abs/2403.16218}.

\bibitem[Popescu et~al.(2026)Popescu, Gros, Botocan, Pandita, Devanbu, and
  Izadi]{arxiv260400917}
Razvan~Mihai Popescu, David Gros, Andrei Botocan, Rahul Pandita, Prem Devanbu,
  and Maliheh Izadi.
\newblock {Investigating Autonomous Agent Contributions in the Wild: Activity
  Patterns and Code Change over Time}.
\newblock arXiv preprint arXiv:2604.00917, 2026.
\newblock URL \url{https://arxiv.org/abs/2604.00917}.

\bibitem[Pradel(2025)]{arxiv250318597}
Michael Pradel.
\newblock {Testora: Using Natural Language Intent to Detect Behavioral
  Regressions}.
\newblock arXiv preprint arXiv:2503.18597, 2025.
\newblock URL \url{https://arxiv.org/abs/2503.18597}.

\bibitem[Qi et~al.(2026)Qi, Liu, Liu, Ding, Zeng, Yu, Zhang, Xiao, Wu, Zhao,
  Huang, Huang, Jin, Cheung, Diab, and Xuan]{arxiv261138050}
Heli Qi, Minghao Liu, Jiarui Liu, Jingzhe Ding, Qingcheng Zeng, Kefan Yu,
  Weijia Zhang, Yunze Xiao, Yuchen Wu, Bing Zhao, {Jen-Tse} Huang, Stephen
  Huang, Zhijing Jin, Eli Cheung, Mona Diab, and Weihao Xuan.
\newblock {NL2Repo-Pro: Benchmarking Multilingual Production-Scale Library
  Development Feature by Feature}.
\newblock arXiv preprint arXiv:2611.38050, 2026.
\newblock URL \url{https://arxiv.org/abs/2611.38050}.

\bibitem[Qi et~al.(2015)Qi, Long, Achour, and Rinard]{qi2015Plausibility}
Zichao Qi, Fan Long, Sara Achour, and Martin Rinard.
\newblock {An Analysis of Patch Plausibility and Correctness for
  Generate-and-Validate Patch Generation Systems}.
\newblock In \emph{Proceedings of the 2015 International Symposium on Software
  Testing and Analysis (ISSTA)}, pages 24--36. ACM, 2015.
\newblock \doi{10.1145/2771783.2771791}.
\newblock URL \url{https://doi.org/10.1145/2771783.2771791}.

\bibitem[Qian et~al.(2024)Qian, Liu, Liu, Chen, Dang, Li, Yang, Chen, Su, Cong,
  Xu, Li, Liu, and Sun]{arxiv230707924}
Chen Qian, Wei Liu, Hongzhang Liu, Nuo Chen, Yufan Dang, Jiahao Li, Cheng Yang,
  Weize Chen, Yusheng Su, Xin Cong, Juyuan Xu, Dahai Li, Zhiyuan Liu, and
  Maosong Sun.
\newblock {ChatDev: Communicative Agents for Software Development}.
\newblock In \emph{Proceedings of the 62nd Annual Meeting of the Association
  for Computational Linguistics (Volume 1: Long Papers)}, pages 15174--15186.
  Association for Computational Linguistics, 2024.
\newblock \doi{10.18653/v1/2024.acl-long.810}.
\newblock URL \url{https://arxiv.org/abs/2307.07924}.

\bibitem[Rabanser et~al.(2026)Rabanser, Kapoor, Kirgis, Liu, Utpala, and
  Narayanan]{arxiv260216666}
Stephan Rabanser, Sayash Kapoor, Peter Kirgis, Kangheng Liu, Saiteja Utpala,
  and Arvind Narayanan.
\newblock {Towards a Science of AI Agent Reliability}.
\newblock In \emph{Proceedings of the 43rd International Conference on Machine
  Learning}, 2026.
\newblock URL \url{https://arxiv.org/abs/2602.16666}.

\bibitem[Rafailov et~al.(2023)Rafailov, Sharma, Mitchell, Ermon, Manning, and
  Finn]{rafailov2023dpo}
Rafael Rafailov, Archit Sharma, Eric Mitchell, Stefano Ermon, Christopher~D.
  Manning, and Chelsea Finn.
\newblock {Direct Preference Optimization: Your Language Model is Secretly a
  Reward Model}.
\newblock In \emph{Advances in Neural Information Processing Systems 36}, 2023.
\newblock URL \url{https://arxiv.org/abs/2305.18290}.

\bibitem[Raghavendra et~al.(2026{\natexlab{a}})Raghavendra, Gunjal, Liu, and
  He]{arxiv260104171}
Mohit Raghavendra, Anisha Gunjal, Bing Liu, and Yunzhong He.
\newblock {Agentic Rubrics as Contextual Verifiers for SWE Agents}.
\newblock arXiv preprint arXiv:2601.04171, 2026{\natexlab{a}}.
\newblock URL \url{https://arxiv.org/abs/2601.04171}.

\bibitem[Raghavendra et~al.(2026{\natexlab{b}})Raghavendra, Gunjal, Sabharwal,
  and He]{arxiv260630573}
Mohit Raghavendra, Anisha Gunjal, Aakash Sabharwal, and Yunzhong He.
\newblock {SWE-INTERACT: Reimagining SWE Benchmarks as User-Driven Long-Horizon
  Coding Sessions}.
\newblock arXiv preprint arXiv:2606.30573, 2026{\natexlab{b}}.
\newblock URL \url{https://arxiv.org/abs/2606.30573}.

\bibitem[Rahman et~al.(2026{\natexlab{a}})Rahman, Begoug, and
  Shihab]{arxiv260116809}
Musfiqur Rahman, Mahi Begoug, and Emad Shihab.
\newblock {Will It Survive? Deciphering the Fate of AI Agent-Authored Code in
  Open Source}.
\newblock arXiv preprint arXiv:2601.16809, 2026{\natexlab{a}}.
\newblock URL \url{https://arxiv.org/abs/2601.16809}.

\bibitem[Rahman et~al.(2026{\natexlab{b}})Rahman, Begoug, and
  Shihab]{arxiv261121784}
Musfiqur Rahman, Mahi Begoug, and Emad Shihab.
\newblock {Revisiting the Survival of Agent-Attributed Code: How Measurement
  Choices Decide the Verdict}.
\newblock arXiv preprint arXiv:2611.21784, 2026{\natexlab{b}}.
\newblock URL \url{https://arxiv.org/abs/2611.21784}.

\bibitem[Rahman et~al.(2026{\natexlab{c}})Rahman, Kim, Parmar, Heydari, Liu,
  Lee, Zhang, Hosseini, Metwally, Yang, Mirzasoleiman, Liu, Izmailov, Gabriel,
  Malhotra, Patel, McDuff, and Palangi]{arxiv260917930}
Salman Rahman, Yubin Kim, Mihir Parmar, A.~Ali Heydari, Genglin Liu, Simon~A.
  Lee, Weizhi Zhang, Arian Hosseini, Ahmed~A. Metwally, Yuzhe Yang, Baharan
  Mirzasoleiman, Xin Liu, Pavel Izmailov, Saadia Gabriel, Mark Malhotra,
  Shwetak Patel, Daniel McDuff, and Hamid Palangi.
\newblock {Locating Hidden Failures Makes Long-Horizon Agents More Reliable}.
\newblock arXiv preprint arXiv:2609.17930, 2026{\natexlab{c}}.
\newblock URL \url{https://arxiv.org/abs/2609.17930}.

\bibitem[Rahman et~al.(2025)Rahman, Kuhar, Cirisci, Garg, Wang, Ma, Deoras, and
  Ray]{arxiv250314924}
Shanto Rahman, Sachit Kuhar, Berk Cirisci, Pranav Garg, Shiqi Wang, Xiaofei Ma,
  Anoop Deoras, and Baishakhi Ray.
\newblock {UTFix: Change Aware Unit Test Repairing using LLM}.
\newblock arXiv preprint arXiv:2503.14924, 2025.
\newblock URL \url{https://arxiv.org/abs/2503.14924}.

\bibitem[Rajasekaran(2026)]{title35fd05684472d03f}
Prithvi Rajasekaran.
\newblock {Harness design for long-running application development}, 2026.
\newblock URL
  \url{https://www.anthropic.com/engineering/harness-design-long-running-apps}.

\bibitem[Raju et~al.(2026)Raju, Ji, Upasani, Li, and Thakker]{arxiv260216069}
Ravi Raju, Mengmeng Ji, Shubhangi Upasani, Bo~Li, and Urmish Thakker.
\newblock {The Limits of Long-Context Reasoning in Automated Bug Fixing}.
\newblock arXiv preprint arXiv:2602.16069, 2026.
\newblock URL \url{https://arxiv.org/abs/2602.16069}.

\bibitem[Rein et~al.(2025)Rein, Becker, Deng, Nix, Canal, O'Connel, Arnott,
  Bloom, Broadley, Garcia, Goodrich, Hasin, Jawhar, Kinniment, Kwa, Lajko,
  Rush, Sato, Arx, West, Chan, and Barnes]{arxiv250317354}
David Rein, Joel Becker, Amy Deng, Seraphina Nix, Chris Canal, Daniel O'Connel,
  Pip Arnott, Ryan Bloom, Thomas Broadley, Katharyn Garcia, Brian Goodrich, Max
  Hasin, Sami Jawhar, Megan Kinniment, Thomas Kwa, Aron Lajko, Nate Rush, Lucas
  Jun~Koba Sato, Sydney~Von Arx, Ben West, Lawrence Chan, and Elizabeth Barnes.
\newblock {HCAST: Human-Calibrated Autonomy Software Tasks}.
\newblock arXiv preprint arXiv:2503.17354, 2025.
\newblock URL \url{https://arxiv.org/abs/2503.17354}.

\bibitem[Ren et~al.(2026{\natexlab{a}})Ren, Zou, Huang, Zhang, Shi, Fang, Zhao,
  Zeng, Su, Chen, Wang, Chen, Chu, and Zhao]{arxiv260517526}
Qingnan Ren, Shun Zou, Shiting Huang, Ziao Zhang, Kou Shi, Zhen Fang, Yiming
  Zhao, Yu~Zeng, Qisheng Su, Lin Chen, Yong Wang, Zehui Chen, Xiangxiang Chu,
  and Feng Zhao.
\newblock {SaaSBench: Exploring the Boundaries of Coding Agents in Long-Horizon
  Enterprise SaaS Engineering}.
\newblock arXiv preprint arXiv:2605.17526, 2026{\natexlab{a}}.
\newblock URL \url{https://arxiv.org/abs/2605.17526}.

\bibitem[Ren et~al.(2026{\natexlab{b}})Ren, Rong, Chen, Nanbo, Pi{\k{e}}kos,
  Ostaszewski, Guo, and Schmidhuber]{arxiv261121056}
Zhe Ren, Guowei Rong, Yimeng Chen, Li~Nanbo, Piotr Pi{\k{e}}kos, Mateusz
  Ostaszewski, Dandan Guo, and J{\"u}rgen Schmidhuber.
\newblock {Evaluation-Free Recursive Self-Improvement for Coding Agents}.
\newblock arXiv preprint arXiv:2611.21056, 2026{\natexlab{b}}.
\newblock URL \url{https://arxiv.org/abs/2611.21056}.

\bibitem[Robeyns et~al.(2025)Robeyns, Szummer, and Aitchison]{arxiv250415228}
Maxime Robeyns, Martin Szummer, and Laurence Aitchison.
\newblock {A Self-Improving Coding Agent}.
\newblock arXiv preprint arXiv:2504.15228, 2025.
\newblock URL \url{https://arxiv.org/abs/2504.15228}.

\bibitem[Rombaut(2026)]{arxiv260403515}
Benjamin Rombaut.
\newblock {Inside the Scaffold: A Source-Code Taxonomy of Coding Agent
  Architectures}.
\newblock arXiv preprint arXiv:2604.03515, 2026.
\newblock URL \url{https://arxiv.org/abs/2604.03515}.

\bibitem[Ross et~al.(2011)Ross, Gordon, and Bagnell]{ross2011dagger}
Stephane Ross, Geoffrey Gordon, and Drew Bagnell.
\newblock {A Reduction of Imitation Learning and Structured Prediction to
  No-Regret Online Learning}.
\newblock In \emph{Proceedings of the Fourteenth International Conference on
  Artificial Intelligence and Statistics}, volume~15 of \emph{Proceedings of
  Machine Learning Research}, pages 627--635. PMLR, 2011.
\newblock URL \url{https://proceedings.mlr.press/v15/ross11a.html}.

\bibitem[Ruan et~al.(2025)Ruan, Zhang, and Roychoudhury]{arxiv240802232}
Haifeng Ruan, Yuntong Zhang, and Abhik Roychoudhury.
\newblock {SpecRover: Code Intent Extraction via LLMs}.
\newblock In \emph{2025 IEEE/ACM 47th International Conference on Software
  Engineering (ICSE)}, pages 963--974. IEEE, 2025.
\newblock \doi{10.1109/icse55347.2025.00080}.
\newblock URL \url{https://arxiv.org/abs/2408.02232}.

\bibitem[Sahoo et~al.(2026)Sahoo, Mittal, Li, Ma, Steenhoek, Lin, and
  Hu]{arxiv260512925}
Priyam Sahoo, Gaurav Mittal, Xiaomin Li, Shengjie Ma, Benjamin Steenhoek,
  Pingping Lin, and Yu~Hu.
\newblock {AgentLens: Revealing The Lucky Pass Problem in SWE-Agent
  Evaluation}.
\newblock arXiv preprint arXiv:2605.12925, 2026.
\newblock URL \url{https://arxiv.org/abs/2605.12925}.

\bibitem[Sajadi et~al.(2025)Sajadi, Damevski, and Chatterjee]{arxiv250702976}
Amirali Sajadi, Kostadin Damevski, and Preetha Chatterjee.
\newblock {How Safe Are AI-Generated Patches? A Large-scale Study on Security
  Risks in LLM and Agentic Automated Program Repair on SWE-bench}.
\newblock arXiv preprint arXiv:2507.02976, 2025.
\newblock URL \url{https://arxiv.org/abs/2507.02976}.

\bibitem[Salim et~al.(2026)Salim, Latendresse, Khatoonabadi, and
  Shihab]{arxiv260114470}
Mohamad Salim, Jasmine Latendresse, SayedHassan Khatoonabadi, and Emad Shihab.
\newblock {Tokenomics: Quantifying Where Tokens Are Used in Agentic Software
  Engineering}.
\newblock arXiv preprint arXiv:2601.14470, 2026.
\newblock URL \url{https://arxiv.org/abs/2601.14470}.

\bibitem[Salle et~al.(2026)Salle, Bhatnagar, Bethge, Abdelnabi, and
  Andriushchenko]{arxiv261031778}
Jeanne Salle, Hardik Bhatnagar, Matthias Bethge, Sahar Abdelnabi, and Maksym
  Andriushchenko.
\newblock {Benchmarks Are Surprisingly Compaction-Friendly}.
\newblock arXiv preprint arXiv:2610.31778, 2026.
\newblock URL \url{https://arxiv.org/abs/2610.31778}.

\bibitem[Salomon and Israel(2026)]{arxiv261213980}
Shayell~Aharon Salomon and Noam Israel.
\newblock {Who Said That? Identity and Intent in Coding-Agent Handoffs}.
\newblock arXiv preprint arXiv:2612.13980, 2026.
\newblock URL \url{https://arxiv.org/abs/2612.13980}.

\bibitem[Sartori(2026)]{arxiv260324284}
Camilo~Chacón Sartori.
\newblock {The Specification Gap: Coordination Failure Under Partial Knowledge
  in Code Agents}.
\newblock arXiv preprint arXiv:2603.24284, 2026.
\newblock URL \url{https://arxiv.org/abs/2603.24284}.

\bibitem[Satish et~al.(2026)Satish, Sinha, Kawada, and
  Yadwadkar]{arxiv260932961}
Ritul Satish, Prasoon Sinha, Akiho Kawada, and Neeraja~J. Yadwadkar.
\newblock {Beyond Token Savings: A Systematic Study of Context Compression in
  LLM Agents}.
\newblock arXiv preprint arXiv:2609.32961, 2026.
\newblock URL \url{https://arxiv.org/abs/2609.32961}.

\bibitem[Saxena et~al.(2026)Saxena, Trivedi, and Jyothi]{arxiv260504637}
Siddhant Saxena, Nilesh Trivedi, and Vinayaka Jyothi.
\newblock {SWE-WebDevBench: Evaluating Coding Agent Application Platforms as
  Virtual Software Agencies}.
\newblock arXiv preprint arXiv:2605.04637, 2026.
\newblock URL \url{https://arxiv.org/abs/2605.04637}.

\bibitem[Schulman et~al.(2017)Schulman, Wolski, Dhariwal, Radford, and
  Klimov]{schulman2017ppo}
John Schulman, Filip Wolski, Prafulla Dhariwal, Alec Radford, and Oleg Klimov.
\newblock {Proximal Policy Optimization Algorithms}.
\newblock arXiv preprint arXiv:1707.06347, 2017.
\newblock URL \url{https://arxiv.org/abs/1707.06347}.

\bibitem[{Servera Bondroit} and {Cabezas Martin}(2026)]{arxiv261138898}
Juan~Manuel {Servera Bondroit} and Isabel {Cabezas Martin}.
\newblock {Everything but the Software: Stable Retention, Missing Features and
  the Cost of Consolidation. An Exploratory Case Study and Experiment}.
\newblock arXiv preprint arXiv:2611.38898, 2026.
\newblock URL \url{https://arxiv.org/abs/2611.38898}.

\bibitem[Sghaier et~al.(2026)Sghaier, Li, Adams, and Hassan]{arxiv260703691}
Oussama~Ben Sghaier, Hao Li, Bram Adams, and Ahmed~E. Hassan.
\newblock {Don't Blame the Large Language Model: How Agent Harness Evolution
  Shapes Coding Agent Quality}.
\newblock arXiv preprint arXiv:2607.03691, 2026.
\newblock URL \url{https://arxiv.org/abs/2607.03691}.

\bibitem[Shah and Kathrotia(2026{\natexlab{a}})]{arxiv261119764}
Deep Shah and Nehal Kathrotia.
\newblock {Compositional Exploits in Autonomous Coding Agents: Attack Mechanics
  and Ephemeral Defense}.
\newblock arXiv preprint arXiv:2611.19764, 2026{\natexlab{a}}.
\newblock URL \url{https://arxiv.org/abs/2611.19764}.

\bibitem[Shah and Kathrotia(2026{\natexlab{b}})]{arxiv261122299}
Deep Shah and Nehal Kathrotia.
\newblock {Harnesses That Improve Themselves: A Unifying Framework for
  Self-Improving Agent Harnesses}.
\newblock arXiv preprint arXiv:2611.22299, 2026{\natexlab{b}}.
\newblock URL \url{https://arxiv.org/abs/2611.22299}.

\bibitem[Shah and Kathrotia(2026{\natexlab{c}})]{arxiv261123346}
Deep Shah and Nehal Kathrotia.
\newblock {Securing and Auditing Long-Horizon LLM Agents: State-Transfer
  Auditing and Controls in the Agent Harness}.
\newblock arXiv preprint arXiv:2611.23346, 2026{\natexlab{c}}.
\newblock URL \url{https://arxiv.org/abs/2611.23346}.

\bibitem[Shang et~al.(2026)Shang, Zhang, Hu, Fang, Xiao, and
  Chen]{arxiv260506125}
Ye~Shang, Quanjun Zhang, Haichuan Hu, Chunrong Fang, Liang Xiao, and Zhenyu
  Chen.
\newblock {Breaking, Stale, or Missing? Benchmarking Coding Agents on
  Project-Level Test Evolution}.
\newblock arXiv preprint arXiv:2605.06125, 2026.
\newblock URL \url{https://arxiv.org/abs/2605.06125}.

\bibitem[Shao et~al.(2024)Shao, Wang, Zhu, Xu, Song, Bi, Zhang, Zhang, Li, Wu,
  and Guo]{shao2024deepseekmath}
Zhihong Shao, Peiyi Wang, Qihao Zhu, Runxin Xu, Junxiao Song, Xiao Bi, Haowei
  Zhang, Mingchuan Zhang, Y.~K. Li, Y.~Wu, and Daya Guo.
\newblock {DeepSeekMath: Pushing the Limits of Mathematical Reasoning in Open
  Language Models}.
\newblock arXiv preprint arXiv:2402.03300, 2024.
\newblock URL \url{https://arxiv.org/abs/2402.03300}.

\bibitem[Sharma et~al.(2026)Sharma, Reyes, and Monperrus]{arxiv261123314}
Aman Sharma, Frank Reyes, and Martin Monperrus.
\newblock {YUL: Bringing Software Supply Chain Security to Coding Agents}.
\newblock arXiv preprint arXiv:2611.23314, 2026.
\newblock URL \url{https://arxiv.org/abs/2611.23314}.

\bibitem[Shastry et~al.(2026)Shastry, Senrayan, Satapara, Panda, and
  Devaguptapu]{arxiv260403035}
KN~Ajay Shastry, Ganesh Senrayan, Shrey Satapara, Pranoy Panda, and Chaitanya
  Devaguptapu.
\newblock {Beyond Isolated Tasks: A Framework for Evaluating Coding Agents on
  Sequential Software Evolution}.
\newblock arXiv preprint arXiv:2604.03035, 2026.
\newblock URL \url{https://arxiv.org/abs/2604.03035}.

\bibitem[Shen et~al.(2026{\natexlab{a}})Shen, Chen, Xu, Ma, Chen, and
  Li]{arxiv260524110}
Haiyang Shen, Xuanzhong Chen, Wendong Xu, Yun Ma, Liang Chen, and Kuan Li.
\newblock {EvoCode-Bench: Evaluating Coding Agents in Multi-Turn Iterative
  Interactions}.
\newblock arXiv preprint arXiv:2605.24110, 2026{\natexlab{a}}.
\newblock URL \url{https://arxiv.org/abs/2605.24110}.

\bibitem[Shen et~al.(2026{\natexlab{b}})Shen, Zhang, Sun, Zeng, and
  Yue]{arxiv260221611}
Kangning Shen, Jingyuan Zhang, Chenxi Sun, Wencong Zeng, and Yang Yue.
\newblock {Structurally Aligned Subtask-Level Memory for Software Engineering
  Agents}.
\newblock arXiv preprint arXiv:2602.21611, 2026{\natexlab{b}}.
\newblock URL \url{https://arxiv.org/abs/2602.21611}.

\bibitem[Shi et~al.(2025)Shi, He, Wang, Li, Wu, Guo, and Song]{arxiv250411703}
Tianneng Shi, Jingxuan He, Zhun Wang, Hongwei Li, Linyu Wu, Wenbo Guo, and Dawn
  Song.
\newblock {Progent: Securing AI Agents with Privilege Control}.
\newblock arXiv preprint arXiv:2504.11703, 2025.
\newblock URL \url{https://arxiv.org/abs/2504.11703}.

\bibitem[Shi et~al.(2026)Shi, Rheem, Jiang, Wang, Riega, Wang, Jiang, Cheung,
  Tai, Cha, Tu, Han, Wang, He, Guo, and Song]{arxiv260604460}
Tianneng Shi, Robin Rheem, Dongwei Jiang, Mona Wang, Francisco De~La Riega,
  Zhun Wang, Jingzhi Jiang, Alexander Cheung, Sean Tai, Jonah Cha, Jianhong Tu,
  Gabriel Han, Chenguang Wang, Jingxuan He, Wenbo Guo, and Dawn Song.
\newblock {CyberGym-E2E: Scalable Real-World Benchmark for AI Agents'
  End-to-End Cybersecurity Capabilities}.
\newblock In \emph{Proceedings of the 43rd International Conference on Machine
  Learning}, volume 306. PMLR, 2026.
\newblock URL \url{https://arxiv.org/abs/2606.04460}.

\bibitem[Shinn et~al.(2023)Shinn, Cassano, Berman, Gopinath, Narasimhan, and
  Yao]{arxiv230311366}
Noah Shinn, Federico Cassano, Edward Berman, Ashwin Gopinath, Karthik
  Narasimhan, and Shunyu Yao.
\newblock {Reflexion: Language Agents with Verbal Reinforcement Learning}.
\newblock In \emph{Advances in Neural Information Processing Systems 36}, pages
  8634--8652. Neural Information Processing Systems Foundation, Inc. (NeurIPS),
  2023.
\newblock \doi{10.52202/075280-0377}.
\newblock URL \url{https://arxiv.org/abs/2303.11366}.

\bibitem[Shum et~al.(2025)Shum, Hui, Chen, Zhang, W., Yang, Huang, Lin, and
  He]{arxiv251221919}
KaShun Shum, Binyuan Hui, Jiawei Chen, Lei Zhang, X.~W., Jiaxi Yang, Yuzhen
  Huang, Junyang Lin, and Junxian He.
\newblock {SWE-RM: Execution-free Feedback For Software Engineering Agents}.
\newblock arXiv preprint arXiv:2512.21919, 2025.
\newblock URL \url{https://arxiv.org/abs/2512.21919}.

\bibitem[Singh(2026)]{arxiv260820664}
Sarthak Singh.
\newblock {DreamBench-SWE: A Multi-Session Memory-Hygiene Benchmark for
  Software Agents}.
\newblock arXiv preprint arXiv:2608.20664, 2026.
\newblock URL \url{https://arxiv.org/abs/2608.20664}.

\bibitem[Smith et~al.(2015)Smith, Barr, Le~Goues, and
  Brun]{smith2015Overfitting}
Edward~K. Smith, Earl~T. Barr, Claire Le~Goues, and Yuriy Brun.
\newblock {Is the Cure Worse Than the Disease? Overfitting in Automated Program
  Repair}.
\newblock In \emph{Proceedings of the 2015 10th Joint Meeting on Foundations of
  Software Engineering (ESEC/FSE)}, pages 532--543. ACM, 2015.
\newblock \doi{10.1145/2786805.2786825}.
\newblock URL \url{https://doi.org/10.1145/2786805.2786825}.

\bibitem[Sobal et~al.(2026)Sobal, Yang, Zhang, Xia, and Soatto]{arxiv260619613}
Vlad Sobal, Shuo Yang, Yuting Zhang, Wei Xia, and Stefano Soatto.
\newblock {StaminaBench: Stress-Testing Coding Agents over 100 Interaction
  Turns}.
\newblock arXiv preprint arXiv:2606.19613, 2026.
\newblock URL \url{https://arxiv.org/abs/2606.19613}.

\bibitem[Song et~al.(2026)Song, Huang, Sun, Jiang, Le, Cheng, Chen, Hu, Chen,
  Jia, Zhao, Song, Zhang, and Wen]{arxiv260203411}
Huatong Song, Lisheng Huang, Shuang Sun, Jinhao Jiang, Ran Le, Daixuan Cheng,
  Guoxin Chen, Yiwen Hu, Zongchao Chen, Yiming Jia, Wayne~Xin Zhao, Yang Song,
  Tao Zhang, and Ji-Rong Wen.
\newblock {SWE-Master: Unleashing the Potential of Software Engineering Agents
  via Post-Training}.
\newblock arXiv preprint arXiv:2602.03411, 2026.
\newblock URL \url{https://arxiv.org/abs/2602.03411}.

\bibitem[Sonwane et~al.(2025)Sonwane, White, Lee, Pereira, Caccia, Kim, Shi,
  Singh, Sordoni, Côté, and Yuan]{arxiv251019898}
Atharv Sonwane, Isadora White, Hyunji Lee, Matheus Pereira, Lucas Caccia,
  Minseon Kim, Zhengyan Shi, Chinmay Singh, Alessandro Sordoni, Marc-Alexandre
  Côté, and Xingdi Yuan.
\newblock {BugPilot: Complex Bug Generation for Efficient Learning of SWE
  Skills}.
\newblock arXiv preprint arXiv:2510.19898, 2025.
\newblock URL \url{https://arxiv.org/abs/2510.19898}.

\bibitem[Sonwane et~al.(2026)Sonwane, Tu, Lu, Beger, Larsen, Dhar, Alford,
  Chen, Pattanayak, Dang, Chen, Geng, Ellis, and Dutta]{arxiv260202262}
Atharv Sonwane, Eng-Shen Tu, Wei-Chung Lu, Claas Beger, Carter Larsen, Debjit
  Dhar, Simon Alford, Rachel Chen, Ronit Pattanayak, Tuan~Anh Dang, Guohao
  Chen, Gloria Geng, Kevin Ellis, and Saikat Dutta.
\newblock {OmniCode: A Benchmark for Evaluating Software Development Agents}.
\newblock arXiv preprint arXiv:2602.02262, 2026.
\newblock URL \url{https://arxiv.org/abs/2602.02262}.

\bibitem[Srinivasan and Menzies(2026)]{arxiv261121515}
Srinath Srinivasan and Tim Menzies.
\newblock {Beyond Leaderboard Ranks: Selecting Software Engineering Agents
  Under Budget Constraints}.
\newblock arXiv preprint arXiv:2611.21515, 2026.
\newblock URL \url{https://arxiv.org/abs/2611.21515}.

\bibitem[Srivastava(2026)]{arxiv261139334}
Adarsh Srivastava.
\newblock {You Don't Need Long Context, You Need the Record}.
\newblock arXiv preprint arXiv:2611.39334, 2026.
\newblock URL \url{https://arxiv.org/abs/2611.39334}.

\bibitem[Srivastava and He(2025)]{arxiv251216962}
Saksham~Sahai Srivastava and Haoyu He.
\newblock {MemoryGraft: Persistent Compromise of LLM Agents via Poisoned
  Experience Retrieval}.
\newblock arXiv preprint arXiv:2512.16962, 2025.
\newblock URL \url{https://arxiv.org/abs/2512.16962}.

\bibitem[Starace et~al.(2025)Starace, Jaffe, Sherburn, Aung, Chan, Maksin,
  Dias, Mays, Kinsella, Thompson, Heidecke, Glaese, and
  Patwardhan]{arxiv250401848}
Giulio Starace, Oliver Jaffe, Dane Sherburn, James Aung, Jun~Shern Chan, Leon
  Maksin, Rachel Dias, Evan Mays, Benjamin Kinsella, Wyatt Thompson, Johannes
  Heidecke, Amelia Glaese, and Tejal Patwardhan.
\newblock {PaperBench: Evaluating AI's Ability to Replicate AI Research}.
\newblock arXiv preprint arXiv:2504.01848, 2025.
\newblock URL \url{https://arxiv.org/abs/2504.01848}.

\bibitem[Su et~al.(2026)Su, Wang, Zhang, Wang, Yin, Ma, Yang, and
  Chen]{arxiv261117806}
Hongguan Su, Ming Wang, Shun Zhang, Yifan Wang, Rong Yin, Zhiming Ma, Mengzheng
  Yang, and Peng Chen.
\newblock {Can Agents Keep Up with Time? An Empirical Analysis of Temporal
  Adaptation After a Conversational Hiatus}.
\newblock arXiv preprint arXiv:2611.17806, 2026.
\newblock URL \url{https://arxiv.org/abs/2611.17806}.

\bibitem[Sun et~al.(2026{\natexlab{a}})Sun, M{\"u}ndler-Sasahara, Vero, and
  Vechev]{arxiv261111455}
Chenhao Sun, Niels M{\"u}ndler-Sasahara, Mark Vero, and Martin Vechev.
\newblock {Coding Agents Propagate Vulnerabilities in Code Bases}.
\newblock arXiv preprint arXiv:2611.11455, 2026{\natexlab{a}}.
\newblock URL \url{https://arxiv.org/abs/2611.11455}.

\bibitem[Sun et~al.(2026{\natexlab{b}})Sun, Cai, Zhao, Zhou, and
  Li]{arxiv261031710}
Ruopei Sun, Jianfeng Cai, Kangwen Zhao, Wengang Zhou, and Houqiang Li.
\newblock {Compact-Bench: Measuring What Context Compaction Costs Long-Horizon
  Coding Agents}.
\newblock arXiv preprint arXiv:2610.31710, 2026{\natexlab{b}}.
\newblock URL \url{https://arxiv.org/abs/2610.31710}.

\bibitem[Sun et~al.(2026{\natexlab{c}})Sun, Song, Huang, Jiang, Le, Lv, Chen,
  Hu, Luo, Zhao, Song, Xu, Zhang, and Wen]{arxiv260203419}
Shuang Sun, Huatong Song, Lisheng Huang, Jinhao Jiang, Ran Le, Zhihao Lv,
  Zongchao Chen, Yiwen Hu, Wenyang Luo, Wayne~Xin Zhao, Yang Song, Hongteng Xu,
  Tao Zhang, and Ji-Rong Wen.
\newblock {SWE-World: Building Software Engineering Agents in Docker-Free
  Environments}.
\newblock arXiv preprint arXiv:2602.03419, 2026{\natexlab{c}}.
\newblock URL \url{https://arxiv.org/abs/2602.03419}.

\bibitem[Sun et~al.(2025)Sun, Lu, Ling, Liu, Yao, Yang, and
  Chen]{arxiv251011967}
Weiwei Sun, Miao Lu, Zhan Ling, Kang Liu, Xuesong Yao, Yiming Yang, and Jiecao
  Chen.
\newblock {Scaling Long-Horizon LLM Agent via Context-Folding}.
\newblock arXiv preprint arXiv:2510.11967, 2025.
\newblock URL \url{https://arxiv.org/abs/2510.11967}.

\bibitem[Takerngsaksiri et~al.(2026)Takerngsaksiri, Duong, and
  Barnett]{arxiv260926847}
Wannita Takerngsaksiri, Nhat Duong, and Scott Barnett.
\newblock {Who Finishes the Job? A Study of Follow-Up Fixes and Commit
  Authorship on AI Coding Agent Pull Requests}.
\newblock arXiv preprint arXiv:2609.26847, 2026.
\newblock URL \url{https://arxiv.org/abs/2609.26847}.

\bibitem[Tan et~al.(2026)Tan, Meng, Lei, Wang, He, Zhao, and
  Liu]{arxiv260802499}
Yuqiao Tan, Jinxiang Meng, Fangyu Lei, Minzheng Wang, Shizhu He, Jun Zhao, and
  Kang Liu.
\newblock {SWE-Touch: Benchmarking Coding Agents When Users Touch the Code}.
\newblock arXiv preprint arXiv:2608.02499, 2026.
\newblock URL \url{https://arxiv.org/abs/2608.02499}.

\bibitem[Tang et~al.(2026{\natexlab{a}})Tang, Chen, Xu, Shi, Huang, McMillan,
  Dong, and Li]{arxiv260529442}
Ningzhi Tang, Chaoran Chen, Gelei Xu, Yiyu Shi, Yu~Huang, Collin McMillan, Tao
  Dong, and Toby Jia-Jun Li.
\newblock {How Coding Agents Fail Their Users: A Large-Scale Analysis of
  Developer-Agent Misalignment in 20,574 Real-World Sessions}.
\newblock arXiv preprint arXiv:2605.29442, 2026{\natexlab{a}}.
\newblock URL \url{https://arxiv.org/abs/2605.29442}.

\bibitem[Tang et~al.(2026{\natexlab{b}})Tang, Wang, Zhang, Wang, Chen, Zhang,
  Ma, Jiang, Guo, Li, Jiao, Cui, Yin, Liang, Wan, Lin, Zhao, Zhang, Zhou,
  Zhang, and You]{arxiv261036077}
Weidong Tang, Ruiheng Wang, Jingxuan Zhang, Hexin Wang, Haoyuan Chen,
  Zhengfeiyang Zhang, Yixing Ma, Zichen Jiang, Ziyu Guo, Haodong Li, Zhengbo
  Jiao, Zhiqing Cui, Xinxiang Yin, Shuo Liang, Zhenglin Wan, Hongzhan Lin,
  Wangbo Zhao, Kaipeng Zhang, Pengfei Zhou, Odin Zhang, and Yang You.
\newblock {The Trinity: Capability-Driven Recursive Self-Improvement for
  Multimodal Agents}.
\newblock arXiv preprint arXiv:2610.36077, 2026{\natexlab{b}}.
\newblock URL \url{https://arxiv.org/abs/2610.36077}.

\bibitem[Tao et~al.(2026)Tao, Chen, Jiang, Kou, Wang, Wang, Li, Yang, Du, Dai,
  Mao, Wang, Shang, and Bai]{arxiv260101426}
Chaofan Tao, Jierun Chen, Yuxin Jiang, Kaiqi Kou, Shaowei Wang, Ruoyu Wang,
  Xiaohui Li, Sidi Yang, Yiming Du, Jianbo Dai, Zhiming Mao, Xinyu Wang, Lifeng
  Shang, and Haoli Bai.
\newblock {SWE-Lego: Pushing the Limits of Supervised Fine-tuning for Software
  Issue Resolving}.
\newblock arXiv preprint arXiv:2601.01426, 2026.
\newblock URL \url{https://arxiv.org/abs/2601.01426}.

\bibitem[Tao et~al.(2024)Tao, Zhou, Wang, Zhang, Zhang, and
  Cheng]{arxiv240317927}
Wei Tao, Yucheng Zhou, Yanlin Wang, Wenqiang Zhang, Hongyu Zhang, and Yu~Cheng.
\newblock {MAGIS: LLM-Based Multi-Agent Framework for GitHub Issue Resolution}.
\newblock arXiv preprint arXiv:2403.17927, 2024.
\newblock URL \url{https://arxiv.org/abs/2403.17927}.

\bibitem[Tarasova et~al.(2026)Tarasova, Balp-Straffon, Iancheruk, Sielskyi,
  Kozodoi, Byrne, Butler, Jiang, Czelej, Ang, Shah, Blanco, and
  Ivanov]{arxiv260605249}
Natalia Tarasova, Enrique Balp-Straffon, Aleksei Iancheruk, Yevhenii Sielskyi,
  Nikita Kozodoi, Liam~H. Byrne, Jack Butler, Dayuan Jiang, Marcin Czelej,
  Andrew Ang, Yash Shah, Roi Blanco, and Sergei Ivanov.
\newblock {SWE-InfraBench: Evaluating Language Models on Cloud Infrastructure
  Code}.
\newblock arXiv preprint arXiv:2606.05249, 2026.
\newblock URL \url{https://arxiv.org/abs/2606.05249}.

\bibitem[Tian et~al.(2026)Tian, Zheng, Yang, Du, Yang, Zhao, Yang, and
  Dai]{arxiv261121152}
Yang Tian, Tianyu Zheng, Xiyuan Yang, Yaxin Du, Chengran Yang, Bo~Zhao, Jian
  Yang, and Bryan Dai.
\newblock {From Repositories to Training Environments: Scaling Long-Horizon
  Coding Agents with Environment Evolution Loop}.
\newblock arXiv preprint arXiv:2611.21152, 2026.
\newblock URL \url{https://arxiv.org/abs/2611.21152}.

\bibitem[Tracy et~al.(2026)Tracy, Potham, Kuhn, Heller, Khandelwal, Rushing,
  Lemoine, Brand{\~a}o, Turlik, Hanson, Hills, Ngo, Rachum, Mitchell, Galperin,
  Sykes, Arnott, Lima, Giudice, Goldwater, Popp, de~Wet, Castaing, Guo, Marx,
  Shaffrey, Shenk, Milbradt, Meagher, Ahmed-Chowdhury, O'Connell, Canal,
  Shlegeris, and Bhatt]{arxiv260415384}
Tyler Tracy, Ram Potham, Nick Kuhn, Myles Heller, Anshul Khandelwal, Cody
  Rushing, Henri Lemoine, Miguel Brand{\~a}o, Tom{\'a}{\v{s}} Turlik, Adam
  Hanson, Josh Hills, Amy Ngo, Ram Rachum, Nik Mitchell, Falko Galperin, Oscar
  Sykes, Pip Arnott, Samuel~Prieto Lima, Carlos Giudice, Matt Goldwater, Daniel
  Popp, Drew de~Wet, Ruben Castaing, Qi~Guo, Douw Marx, Benjamin Shaffrey,
  Justin Shenk, Martin Milbradt, Hannah Meagher, Shaheen Ahmed-Chowdhury,
  Daniel O'Connell, Chris Canal, Buck Shlegeris, and Aryan Bhatt.
\newblock {LinuxArena: A Control Setting for AI Agents in Live Production
  Software Environments}.
\newblock arXiv preprint arXiv:2604.15384, 2026.
\newblock URL \url{https://arxiv.org/abs/2604.15384}.

\bibitem[Treude and Baltes(2026)]{arxiv261034938}
Christoph Treude and Sebastian Baltes.
\newblock {How Do Coding-Agent Harnesses Self-Evolve? An Empirical Study of
  Retrospective Adaptation}.
\newblock arXiv preprint arXiv:2610.34938, 2026.
\newblock URL \url{https://arxiv.org/abs/2610.34938}.

\bibitem[Trofimov and Novikov(2026)]{arxiv261131554}
Artem Trofimov and Boris Novikov.
\newblock {Agent Recovery Gone Wrong: Measuring Harm Beyond Duplicate Calls}.
\newblock arXiv preprint arXiv:2611.31554, 2026.
\newblock URL \url{https://arxiv.org/abs/2611.31554}.

\bibitem[Tufano et~al.(2024)Tufano, Agarwal, Jang, Moghaddam, and
  Sundaresan]{arxiv240308299}
Michele Tufano, Anisha Agarwal, Jinu Jang, Roshanak~Zilouchian Moghaddam, and
  Neel Sundaresan.
\newblock {AutoDev: Automated AI-Driven Development}.
\newblock arXiv preprint arXiv:2403.08299, 2024.
\newblock URL \url{https://arxiv.org/abs/2403.08299}.

\bibitem[Ugare and Chandra(2026)]{arxiv260301896}
Shubham Ugare and Satish Chandra.
\newblock {Agentic Code Reasoning}.
\newblock arXiv preprint arXiv:2603.01896, 2026.
\newblock URL \url{https://arxiv.org/abs/2603.01896}.

\bibitem[Vaithilingam et~al.(2022)Vaithilingam, Zhang, and
  Glassman]{vaithilingam2022expectation}
Priyan Vaithilingam, Tianyi Zhang, and Elena~L. Glassman.
\newblock {Expectation vs. Experience: Evaluating the Usability of Code
  Generation Tools Powered by Large Language Models}.
\newblock In \emph{Extended Abstracts of the 2022 CHI Conference on Human
  Factors in Computing Systems}, pages 332:1--332:7. Association for Computing
  Machinery, 2022.
\newblock \doi{10.1145/3491101.3519665}.
\newblock URL \url{https://doi.org/10.1145/3491101.3519665}.

\bibitem[Vartziotis et~al.(2026)Vartziotis, Peranidze, Kosteli, Sarikayak,
  Dasoulas, Keckeisen, Kotsopoulos, and Dominici]{arxiv261120873}
Tina Vartziotis, Ketevan Peranidze, Rodopi Kosteli, Ezgi Sarikayak, George
  Dasoulas, Michael Keckeisen, Sotirios Kotsopoulos, and Francesca Dominici.
\newblock {Re-Reading Is Not Free: Token Traces and Cache-Aware Energy
  Estimation for LLM Agents in Software Engineering}.
\newblock arXiv preprint arXiv:2611.20873, 2026.
\newblock URL \url{https://arxiv.org/abs/2611.20873}.

\bibitem[Vasilopoulos(2026)]{arxiv260220478}
Aristidis Vasilopoulos.
\newblock {Codified Context: Infrastructure for AI Agents in a Complex
  Codebase}.
\newblock arXiv preprint arXiv:2602.20478, 2026.
\newblock URL \url{https://arxiv.org/abs/2602.20478}.

\bibitem[Vella and Blincoe(2026)]{arxiv260523135}
Annie Vella and Kelly Blincoe.
\newblock {The Impact of AI Coding Assistants on Software Engineering: A
  Longitudinal Study}.
\newblock arXiv preprint arXiv:2605.23135, 2026.
\newblock URL \url{https://arxiv.org/abs/2605.23135}.

\bibitem[Vijayvargiya et~al.(2026)Vijayvargiya, Zhou, Yerukola, Sap, and
  Neubig]{arxiv250213069}
Sanidhya Vijayvargiya, Xuhui Zhou, Akhila Yerukola, Maarten Sap, and Graham
  Neubig.
\newblock {Ambig-SWE: Interactive Agents to Overcome Underspecificity in
  Software Engineering}.
\newblock In \emph{The Fourteenth International Conference on Learning
  Representations}, 2026.
\newblock URL \url{https://arxiv.org/abs/2502.13069}.

\bibitem[Wang et~al.(2026{\natexlab{a}})Wang, Xu, Li, Gao, Xie, Sun, and
  Chen]{arxiv251001003}
Boshi Wang, Weijian Xu, Yunsheng Li, Mei Gao, Yujia Xie, Huan Sun, and Dongdong
  Chen.
\newblock {Improving Code Localization with Repository Memory}.
\newblock In \emph{The Fourteenth International Conference on Learning
  Representations}, 2026{\natexlab{a}}.
\newblock URL \url{https://arxiv.org/abs/2510.01003}.

\bibitem[Wang et~al.(2026{\natexlab{b}})Wang, Fu, Deng, Yin, Prabhu, Rajagopal,
  Yi, Huo, Xu, Wang, Rabinovich, and Chen]{arxiv261107307}
Dingxian Wang, Zhe Fu, Jiaqi Deng, Chao Yin, Ganesh Prabhu, Karthik~Gomadam
  Rajagopal, Darwin Yi, Huan Huo, Guandong Xu, Xianzhi Wang, Andrew Rabinovich,
  and Zhao Chen.
\newblock {Take It from Here: Evaluating Coding Agents on Project Takeover}.
\newblock arXiv preprint arXiv:2611.07307, 2026{\natexlab{b}}.
\newblock URL \url{https://arxiv.org/abs/2611.07307}.

\bibitem[Wang et~al.(2026{\natexlab{c}})Wang, Hou, Shen, Fan, Huang, Zhu, Li,
  Li, Yao, Wang, Peng, Jiang, Chen, Liang, Li, Cao, Hu, Wu, Yang, Hu, Zhang,
  Wang, Yu, Zhang, Wang, Huang, Sun, Wang, Hao, and Li]{arxiv261105739}
Haixin Wang, Jianheng Hou, Hongyu Shen, Wenzhe Fan, Wei-Chieh Huang, Qianyu
  Zhu, Weichen Li, Taoran Li, Yuhang Yao, Ruohan Wang, Zhejian Peng, Wanting
  Jiang, Yifan Chen, Shushu Liang, Haoming Li, Defu Cao, Xu~Hu, Siyang Wu, Chen
  Yang, Haodi Hu, Haichao Zhang, Cong Wang, Zhiyuan Yu, Weizhi Zhang, Yifan
  Wang, Jintao Huang, Yizhou Sun, Yijun Wang, Yuexing Hao, and Xiaomin Li.
\newblock {PersonaCodeBench: Evaluating Coding Agents in Persona-driven
  Human-Interactive Sessions}.
\newblock arXiv preprint arXiv:2611.05739, 2026{\natexlab{c}}.
\newblock URL \url{https://arxiv.org/abs/2611.05739}.

\bibitem[Wang et~al.(2026{\natexlab{d}})Wang, Li, Mang, Cheung, Sen, and
  Song]{arxiv260512673}
Hao Wang, Hanchen Li, Qiuyang Mang, Alvin Cheung, Koushik Sen, and Dawn Song.
\newblock {Do Androids Dream of Breaking the Game? Systematically Auditing AI
  Agent Benchmarks with BenchJack}.
\newblock arXiv preprint arXiv:2605.12673, 2026{\natexlab{d}}.
\newblock URL \url{https://arxiv.org/abs/2605.12673}.

\bibitem[Wang et~al.(2025{\natexlab{a}})Wang, Hou, Wei, Tang, and
  Dong]{arxiv250607636}
Haoran Wang, Zhenyu Hou, Yao Wei, Jie Tang, and Yuxiao Dong.
\newblock {SWE-Dev: Building Software Engineering Agents with Training and
  Inference Scaling}.
\newblock In \emph{Findings of the Association for Computational Linguistics:
  ACL 2025}, 2025{\natexlab{a}}.
\newblock URL \url{https://arxiv.org/abs/2506.07636}.

\bibitem[Wang et~al.(2026{\natexlab{e}})Wang, Poskitt, and Sun]{arxiv250318666}
Haoyu Wang, Christopher~M. Poskitt, and Jun Sun.
\newblock {AgentSpec: Customizable Runtime Enforcement for Safe and Reliable
  LLM Agents}.
\newblock In \emph{Proceedings of the IEEE/ACM 48th International Conference on
  Software Engineering}, pages 2938--2950, 2026{\natexlab{e}}.
\newblock \doi{10.1145/3744916.3764546}.
\newblock URL \url{https://arxiv.org/abs/2503.18666}.

\bibitem[Wang et~al.(2026{\natexlab{f}})Wang, Yang, Wang, Wang, Huang, Wang,
  and An]{arxiv261211030}
Haoyu Wang, Zhiyu Yang, Zhen Wang, Hanqing Wang, Kaichen Huang, Shuo Wang, and
  Bo~An.
\newblock {Remembering Is Not Being Right: Long-Horizon Agents Hold State but
  Do Not Check It}.
\newblock arXiv preprint arXiv:2612.11030, 2026{\natexlab{f}}.
\newblock URL \url{https://arxiv.org/abs/2612.11030}.

\bibitem[Wang et~al.(2025{\natexlab{b}})Wang, Gong, Zhang, Xu, and
  Wang]{arxiv250811126}
Huanting Wang, Jingzhi Gong, Huawei Zhang, Jie Xu, and Zheng Wang.
\newblock {AI Agentic Programming: A Survey of Techniques, Challenges, and
  Opportunities}.
\newblock arXiv preprint arXiv:2508.11126, 2025{\natexlab{b}}.
\newblock URL \url{https://arxiv.org/abs/2508.11126}.

\bibitem[Wang et~al.(2025{\natexlab{c}})Wang, Yan, Wang, Tian, Mishra, Xu,
  Gandhi, Xu, and Cheong]{arxiv251217102}
Jiongxiao Wang, Qiaojing Yan, Yawei Wang, Yijun Tian, Soumya~Smruti Mishra,
  Zhichao Xu, Megha Gandhi, Panpan Xu, and Lin~Lee Cheong.
\newblock {Reinforcement Learning for Self-Improving Agent with Skill Library}.
\newblock arXiv preprint arXiv:2512.17102, 2025{\natexlab{c}}.
\newblock URL \url{https://arxiv.org/abs/2512.17102}.

\bibitem[Wang et~al.(2026{\natexlab{g}})Wang, Bigger, Xu, Lin, Applebaum,
  Patwardhan, Yukseloglu, and Watkins]{arxiv260304915}
Justin Wang, Andreas Bigger, Xiaohai Xu, Justin~W. Lin, Andy Applebaum, Tejal
  Patwardhan, Alpin Yukseloglu, and Olivia Watkins.
\newblock {EVMbench: Evaluating AI Agents on Smart Contract Security}.
\newblock arXiv preprint arXiv:2603.04915, 2026{\natexlab{g}}.
\newblock URL \url{https://arxiv.org/abs/2603.04915}.

\bibitem[Wang et~al.(2026{\natexlab{h}})Wang, Wu, Li, Lyu, Wang, and
  Cheung]{arxiv261119886}
Liwen Wang, Jiangrong Wu, Zongjie Li, Zongyi Lyu, Shuai Wang, and Shing-Chi
  Cheung.
\newblock {Recovery Gone Too Far: Understanding and Repairing Risky Fallback in
  LLM Agents}.
\newblock arXiv preprint arXiv:2611.19886, 2026{\natexlab{h}}.
\newblock URL \url{https://arxiv.org/abs/2611.19886}.

\bibitem[Wang et~al.(2026{\natexlab{i}})Wang, Zhang, Liu, Li, and
  Zhu]{arxiv260726777}
Peiding Wang, Li~Zhang, Fang Liu, Taichuan Li, and Yinghao Zhu.
\newblock {CodeSpec: Dual Executable Specifications for Agentic Long-Horizon
  Feature Development}.
\newblock arXiv preprint arXiv:2607.26777, 2026{\natexlab{i}}.
\newblock URL \url{https://arxiv.org/abs/2607.26777}.

\bibitem[Wang et~al.(2024{\natexlab{a}})Wang, Cheng, Ford, and
  Zimmermann]{arxiv230511248}
Ruotong Wang, Ruijia Cheng, Denae Ford, and Thomas Zimmermann.
\newblock {Investigating and Designing for Trust in AI-Powered Code Generation
  Tools}.
\newblock In \emph{Proceedings of the 2024 ACM Conference on Fairness,
  Accountability, and Transparency}, 2024{\natexlab{a}}.
\newblock \doi{10.1145/3630106.3658984}.
\newblock URL \url{https://arxiv.org/abs/2305.11248}.

\bibitem[Wang et~al.(2025{\natexlab{d}})Wang, Wang, Ma, Yu, Ling, Li, Xiong,
  and Zhang]{arxiv250421751}
Sizhe Wang, Zhengren Wang, Dongsheng Ma, Yongan Yu, Rui Ling, Zhiyu Li, Feiyu
  Xiong, and Wentao Zhang.
\newblock {CodeFlowBench: A Multi-turn, Iterative Benchmark for Complex Code
  Generation}.
\newblock arXiv preprint arXiv:2504.21751, 2025{\natexlab{d}}.
\newblock URL \url{https://arxiv.org/abs/2504.21751}.

\bibitem[Wang et~al.(2026{\natexlab{j}})Wang, Zhou, Chen, Zhang, Zhang, Luo,
  Yin, Wu, Jiang, Yao, Zheng, and Zhang]{arxiv260933848}
Weiqi Wang, Yuxin Zhou, Mouxiang Chen, Siyuan Zhang, Yi~Zhang, Yuyan Luo, Zhiyu
  Yin, Chencan Wu, Jiemin Jiang, Wentao Yao, Chujie Zheng, and JianWei Zhang.
\newblock {QwenGyre: An Elastic Reinforcement Learning Framework for Training
  xLong-Horizon Agents}.
\newblock arXiv preprint arXiv:2609.33848, 2026{\natexlab{j}}.
\newblock URL \url{https://arxiv.org/abs/2609.33848}.

\bibitem[Wang et~al.(2025{\natexlab{e}})Wang, Piękos, Nanbo, Laakom, Chen,
  Ostaszewski, Zhuge, and Schmidhuber]{arxiv251021614}
Wenyi Wang, Piotr Piękos, Li~Nanbo, Firas Laakom, Yimeng Chen, Mateusz
  Ostaszewski, Mingchen Zhuge, and Jürgen Schmidhuber.
\newblock {Huxley-Gödel Machine: Human-Level Coding Agent Development by an
  Approximation of the Optimal Self-Improving Machine}.
\newblock arXiv preprint arXiv:2510.21614, 2025{\natexlab{e}}.
\newblock URL \url{https://arxiv.org/abs/2510.21614}.

\bibitem[Wang et~al.(2024{\natexlab{b}})Wang, Chen, Yuan, Zhang, Li, Peng, and
  Ji]{arxiv240201030}
Xingyao Wang, Yangyi Chen, Lifan Yuan, Yizhe Zhang, Yunzhu Li, Hao Peng, and
  Heng Ji.
\newblock {Executable Code Actions Elicit Better LLM Agents}.
\newblock In \emph{Proceedings of the 41st International Conference on Machine
  Learning}, 2024{\natexlab{b}}.
\newblock URL \url{https://arxiv.org/abs/2402.01030}.

\bibitem[Wang et~al.(2025{\natexlab{f}})Wang, Li, Song, Xu, Tang, Zhuge, Pan,
  Song, Li, Singh, Tran, Li, Ma, Zheng, Qian, Shao, Muennighoff, Zhang, Hui,
  Lin, Brennan, Peng, Ji, and Neubig]{arxiv240716741}
Xingyao Wang, Boxuan Li, Yufan Song, Frank~F. Xu, Xiangru Tang, Mingchen Zhuge,
  Jiayi Pan, Yueqi Song, Bowen Li, Jaskirat Singh, Hoang~H. Tran, Fuqiang Li,
  Ren Ma, Mingzhang Zheng, Bill Qian, Yanjun Shao, Niklas Muennighoff, Yizhe
  Zhang, Binyuan Hui, Junyang Lin, Robert Brennan, Hao Peng, Heng Ji, and
  Graham Neubig.
\newblock {OpenHands: An Open Platform for AI Software Developers as Generalist
  Agents}.
\newblock In \emph{The Thirteenth International Conference on Learning
  Representations}, 2025{\natexlab{f}}.
\newblock URL \url{https://arxiv.org/abs/2407.16741}.

\bibitem[Wang et~al.(2025{\natexlab{g}})Wang, Rosenberg, Michelini, Smith,
  Tran, Nyst, Malhotra, Zhou, Chen, Brennan, and Neubig]{arxiv251103690}
Xingyao Wang, Simon Rosenberg, Juan Michelini, Calvin Smith, Hoang Tran, Engel
  Nyst, Rohit Malhotra, Xuhui Zhou, Valerie Chen, Robert Brennan, and Graham
  Neubig.
\newblock {The OpenHands Software Agent SDK: A Composable and Extensible
  Foundation for Production Agents}.
\newblock arXiv preprint arXiv:2511.03690, 2025{\natexlab{g}}.
\newblock URL \url{https://arxiv.org/abs/2511.03690}.

\bibitem[Wang et~al.(2026{\natexlab{k}})Wang, Chen, Ji, and
  Neubig]{arxiv260303800}
Xingyao Wang, Valerie Chen, Heng Ji, and Graham Neubig.
\newblock {A Rubric-Supervised Critic from Sparse Real-World Outcomes}.
\newblock arXiv preprint arXiv:2603.03800, 2026{\natexlab{k}}.
\newblock URL \url{https://arxiv.org/abs/2603.03800}.

\bibitem[Wang et~al.(2024{\natexlab{c}})Wang, Zhong, Huang, Shi, Yang, Chen,
  Li, Ma, Wang, and Zheng]{arxiv240909030}
Yanlin Wang, Wanjun Zhong, Yanxian Huang, Ensheng Shi, Min Yang, Jiachi Chen,
  Hui Li, Yuchi Ma, Qianxiang Wang, and Zibin Zheng.
\newblock {Agents in Software Engineering: Survey, Landscape, and Vision}.
\newblock arXiv preprint arXiv:2409.09030, 2024{\natexlab{c}}.
\newblock URL \url{https://arxiv.org/abs/2409.09030}.

\bibitem[Wang et~al.(2026{\natexlab{l}})Wang, Pradel, and Liu]{arxiv250315223}
You Wang, Michael Pradel, and Zhongxin Liu.
\newblock {Are "Solved Issues" in SWE-bench Really Solved Correctly? An
  Empirical Study}.
\newblock In \emph{Proceedings of the IEEE/ACM 48th International Conference on
  Software Engineering}. ACM, 2026{\natexlab{l}}.
\newblock \doi{10.1145/3744916.3764576}.
\newblock URL \url{https://arxiv.org/abs/2503.15223}.

\bibitem[Wang et~al.(2026{\natexlab{m}})Wang, Shi, Yang, Zhang, He, Lian, Chen,
  Ye, Cai, and Gu]{arxiv260116746}
Yuhang Wang, Yuling Shi, Mo~Yang, Rongrui Zhang, Shilin He, Heng Lian, Yuting
  Chen, Siyu Ye, Kai Cai, and Xiaodong Gu.
\newblock {SWE-Pruner: Self-Adaptive Context Pruning for Coding Agents}.
\newblock arXiv preprint arXiv:2601.16746, 2026{\natexlab{m}}.
\newblock URL \url{https://arxiv.org/abs/2601.16746}.

\bibitem[Wang et~al.(2026{\natexlab{n}})Wang, Wu, Gao, Feng, Lu, and
  Hu]{arxiv261037434}
Yunlong Wang, Alyssa Wu, Cuiyun Gao, Jia Feng, Songyuanyi Lu, and Zhichao Hu.
\newblock {FeatureArc: Benchmarking Coding Agents on Evolving Features}.
\newblock arXiv preprint arXiv:2610.37434, 2026{\natexlab{n}}.
\newblock URL \url{https://arxiv.org/abs/2610.37434}.

\bibitem[Wang et~al.(2026{\natexlab{o}})Wang, Xu, Li, Peng, Adams, Hassan, and
  Chen]{arxiv260800808}
Zehao Wang, Yisen Xu, Chenglin Li, Chao Peng, Bram Adams, Ahmed~E. Hassan, and
  Tse-Hsun~(Peter) Chen.
\newblock {Turning Interaction History into Execution State: A Runtime Layer
  for Long-Horizon Coding Agents}.
\newblock arXiv preprint arXiv:2608.00808, 2026{\natexlab{o}}.
\newblock URL \url{https://arxiv.org/abs/2608.00808}.

\bibitem[Wang et~al.(2025{\natexlab{h}})Wang, Ling, Wang, Yu, Wang, Li, Xiong,
  and Zhang]{arxiv250324260}
Zhengren Wang, Rui Ling, Chufan Wang, Yongan Yu, Sizhe Wang, Zhiyu Li, Feiyu
  Xiong, and Wentao Zhang.
\newblock {MaintainCoder: Maintainable Code Generation Under Dynamic
  Requirements}.
\newblock arXiv preprint arXiv:2503.24260, 2025{\natexlab{h}}.
\newblock URL \url{https://arxiv.org/abs/2503.24260}.

\bibitem[Wang et~al.(2026{\natexlab{p}})Wang, Yang, Lieret, Tartaglini, Chen,
  Wei, Wang, Zhang, Narasimhan, Schmidt, Neubig, Fried, and
  Yang]{arxiv260812355}
Zora~Z. Wang, John Yang, Kilian Lieret, Alexa Tartaglini, Valerie Chen, Yuxiang
  Wei, Zijian Wang, Lingming Zhang, Karthik Narasimhan, Ludwig Schmidt, Graham
  Neubig, Daniel Fried, and Diyi Yang.
\newblock {Humans are Missing from AI Coding Agent Research}.
\newblock arXiv preprint arXiv:2608.12355, 2026{\natexlab{p}}.
\newblock URL \url{https://arxiv.org/abs/2608.12355}.

\bibitem[Wang et~al.(2025{\natexlab{i}})Wang, Mao, Fried, and
  Neubig]{arxiv240907429}
Zora~Zhiruo Wang, Jiayuan Mao, Daniel Fried, and Graham Neubig.
\newblock {Agent Workflow Memory}.
\newblock In \emph{Proceedings of the 42nd International Conference on Machine
  Learning}, volume 267, pages 63897--63911. PMLR, 2025{\natexlab{i}}.
\newblock URL \url{https://proceedings.mlr.press/v267/wang25bx.html}.

\bibitem[Wei et~al.(2025)Wei, Duchenne, Copet, Carbonneaux, Zhang, Fried,
  Synnaeve, Singh, and Wang]{arxiv250218449}
Yuxiang Wei, Olivier Duchenne, Jade Copet, Quentin Carbonneaux, Lingming Zhang,
  Daniel Fried, Gabriel Synnaeve, Rishabh Singh, and Sida~I. Wang.
\newblock {SWE-RL: Advancing LLM Reasoning via Reinforcement Learning on Open
  Software Evolution}.
\newblock In \emph{Advances in Neural Information Processing Systems 38}, 2025.
\newblock URL \url{https://arxiv.org/abs/2502.18449}.

\bibitem[Wei et~al.(2026)Wei, Sun, McMilin, Gehring, Zhang, Synnaeve, Fried,
  Zhang, and Wang]{arxiv251218552}
Yuxiang Wei, Zhiqing Sun, Emily McMilin, Jonas Gehring, David Zhang, Gabriel
  Synnaeve, Daniel Fried, Lingming Zhang, and Sida Wang.
\newblock {Toward Training Superintelligent Software Agents through Self-Play
  SWE-RL}.
\newblock In \emph{Proceedings of the 43rd International Conference on Machine
  Learning}, 2026.
\newblock URL \url{https://arxiv.org/abs/2512.18552}.

\bibitem[Weinberger and Hozez(2026)]{arxiv260712161}
Sarel Weinberger and Amir Hozez.
\newblock {Token Reduction Is Not Cost Reduction: An Empirical Study of
  End-to-End Efficiency in API-Based Coding Agents}.
\newblock arXiv preprint arXiv:2607.12161, 2026.
\newblock URL \url{https://arxiv.org/abs/2607.12161}.

\bibitem[Wen et~al.(2026)Wen, Chen, Lan, Yu, Di, and Gao]{arxiv260307927}
Xin-Cheng Wen, Binbin Chen, Haoxuan Lan, Hang Yu, Peng Di, and Cuiyun Gao.
\newblock {SWE-Fuse: Empowering Software Agents via Issue-free Trajectory
  Learning and Entropy-aware RLVR Training}.
\newblock arXiv preprint arXiv:2603.07927, 2026.
\newblock URL \url{https://arxiv.org/abs/2603.07927}.

\bibitem[Weng et~al.(2026)Weng, Yang, Fu, Pan, and Lv]{arxiv260514478}
Haojun Weng, Qianqian Yang, Hao Fu, Haobin Pan, and Xinwei Lv.
\newblock {When Retrieval Hurts Code Completion: A Diagnostic Study of Stale
  Repository Context}.
\newblock arXiv preprint arXiv:2605.14478, 2026.
\newblock URL \url{https://arxiv.org/abs/2605.14478}.

\bibitem[Whitfill et~al.(2026)Whitfill, Wu, Becker, and Rush]{metr2026merge}
Parker Whitfill, Cheryl Wu, Joel Becker, and Nate Rush.
\newblock {Many SWE-bench-Passing PRs Would Not Be Merged into Main}.
\newblock METR research note, 2026.
\newblock URL
  \url{https://metr.org/notes/2026-03-10-many-swe-bench-passing-prs-would-not-be-merged-into-main/}.

\bibitem[Wijk et~al.(2025)Wijk, Lin, Becker, Jawhar, Parikh, Broadley, Chan,
  Chen, Clymer, Dhyani, Ericheva, Garcia, Goodrich, Jurkovic, Karnofsky,
  Kinniment, Lajko, Nix, Sato, Saunders, Taran, West, and
  Barnes]{arxiv241115114}
Hjalmar Wijk, Tao Lin, Joel Becker, Sami Jawhar, Neev Parikh, Thomas Broadley,
  Lawrence Chan, Michael Chen, Josh Clymer, Jai Dhyani, Elena Ericheva,
  Katharyn Garcia, Brian Goodrich, Nikola Jurkovic, Holden Karnofsky, Megan
  Kinniment, Aron Lajko, Seraphina Nix, Lucas Sato, William Saunders, Maksym
  Taran, Ben West, and Elizabeth Barnes.
\newblock {RE-Bench: Evaluating Frontier AI R\&D Capabilities of Language Model
  Agents against Human Experts}.
\newblock In \emph{Proceedings of the 42nd International Conference on Machine
  Learning}, 2025.
\newblock URL \url{https://arxiv.org/abs/2411.15114}.

\bibitem[Wong et~al.(2025)Wong, Qi, Wang, Hu, Lin, Ge, Gao, Chen, Du, Yu, and
  Zhang]{arxiv251210398}
Sherman Wong, Zhenting Qi, Zhaodong Wang, Nathan Hu, Samuel Lin, Jun Ge, Erwin
  Gao, Wenlin Chen, Yilun Du, Minlan Yu, and Ying Zhang.
\newblock {Confucius Code Agent: Scalable Agent Scaffolding for Real-World
  Codebases}.
\newblock arXiv preprint arXiv:2512.10398, 2025.
\newblock URL \url{https://arxiv.org/abs/2512.10398}.

\bibitem[Wong et~al.(2016)Wong, Gao, Li, Abreu, and
  Wotawa]{wong2016FaultLocalizationSurvey}
W.~Eric Wong, Ruizhi Gao, Yihao Li, Rui Abreu, and Franz Wotawa.
\newblock {A Survey on Software Fault Localization}.
\newblock \emph{IEEE Transactions on Software Engineering}, 42\penalty0
  (8):\penalty0 707--740, 2016.
\newblock \doi{10.1109/tse.2016.2521368}.
\newblock URL \url{https://doi.org/10.1109/TSE.2016.2521368}.

\bibitem[Woolford and Suzuki(2026)]{arxiv261138421}
Felix Woolford and Keisuke Suzuki.
\newblock {Wait\ldots{} what was I doing? How Context Compaction Methods Shape
  a Coding Agent's Task Continuity}.
\newblock arXiv preprint arXiv:2611.38421, 2026.
\newblock URL \url{https://arxiv.org/abs/2611.38421}.

\bibitem[Wu et~al.(2026{\natexlab{a}})Wu, Li, Jiang, Niu, Wang, and
  Zhang]{arxiv260829381}
Guanlong Wu, Dahui Li, Ke~Jiang, Jianyu Niu, Cong Wang, and Yinqian Zhang.
\newblock {Safe to Resume? Breaking Execution Continuity of Agent Execution via
  Rollback}.
\newblock arXiv preprint arXiv:2608.29381, 2026{\natexlab{a}}.
\newblock URL \url{https://arxiv.org/abs/2608.29381}.

\bibitem[Wu et~al.(2026{\natexlab{b}})Wu, Yang, Du, Liu, Chai, Zheng, Zhang,
  Yang, Bai, Lou, Liu, and Dai]{arxiv261031118}
Jiajun Wu, Jian Yang, Yaxin Du, Shukai Liu, Linzheng Chai, Tuney Zheng, Wei
  Zhang, Haitao Yang, Yan Bai, Yihang Lou, Xianglong Liu, and Bryan Dai.
\newblock {ProductWebBench: Evaluating Website Continuity Beyond Task
  Completion}.
\newblock arXiv preprint arXiv:2610.31118, 2026{\natexlab{b}}.
\newblock URL \url{https://arxiv.org/abs/2610.31118}.

\bibitem[Wu et~al.(2025{\natexlab{a}})Wu, Hu, Zhu, Pan, Liu, Xu, and
  Jin]{arxiv250800031}
Junde Wu, Minhao Hu, Jiayuan Zhu, Jiazhen Pan, Yuyuan Liu, Min Xu, and Yueming
  Jin.
\newblock {Git Context Controller: Manage the Context of Agents by Agentic
  Git}.
\newblock arXiv preprint arXiv:2508.00031, 2025{\natexlab{a}}.
\newblock URL \url{https://arxiv.org/abs/2508.00031}.

\bibitem[Wu et~al.(2023)Wu, Bansal, Zhang, Wu, Li, Zhu, Jiang, Zhang, Zhang,
  Liu, Awadallah, White, Burger, and Wang]{arxiv230808155}
Qingyun Wu, Gagan Bansal, Jieyu Zhang, Yiran Wu, Beibin Li, Erkang Zhu,
  Li~Jiang, Xiaoyun Zhang, Shaokun Zhang, Jiale Liu, Ahmed~Hassan Awadallah,
  Ryen~W White, Doug Burger, and Chi Wang.
\newblock {AutoGen: Enabling Next-Gen LLM Applications via Multi-Agent
  Conversation}.
\newblock arXiv preprint arXiv:2308.08155, 2023.
\newblock URL \url{https://arxiv.org/abs/2308.08155}.

\bibitem[Wu et~al.(2026{\natexlab{c}})Wu, Chang, Cao, Gao, and
  Wang]{arxiv260428138}
Tianyuan Wu, Chaokun Chang, Lunxi Cao, Wei Gao, and Wei Wang.
\newblock {Crab: A Semantics-Aware Checkpoint/Restore Runtime for Agent
  Sandboxes}.
\newblock arXiv preprint arXiv:2604.28138, 2026{\natexlab{c}}.
\newblock URL \url{https://arxiv.org/abs/2604.28138}.

\bibitem[Wu et~al.(2026{\natexlab{d}})Wu, Shi, Li, Zhao, Li, Adams, Hassan, and
  Ni]{arxiv260825776}
Xiaodong Wu, Yu~Shi, Qi~Li, Zhimin Zhao, Xiangman Li, Bram Adams, Ahmed~E.
  Hassan, and Jianbing Ni.
\newblock {EVOMAL: Self-Poisoning in Self-Evolving Coding Agents}.
\newblock arXiv preprint arXiv:2608.25776, 2026{\natexlab{d}}.
\newblock URL \url{https://arxiv.org/abs/2608.25776}.

\bibitem[Wu et~al.(2025{\natexlab{b}})Wu, Xue, Yin, Zhou, Chang, Peng, and
  Wen]{arxiv260104203}
Xueqing Wu, Zihan Xue, Da~Yin, Shuyan Zhou, Kai-Wei Chang, Nanyun Peng, and
  Yeming Wen.
\newblock {FronTalk: Benchmarking Front-End Development as Conversational Code
  Generation with Multi-Modal Feedback}.
\newblock arXiv preprint arXiv:2601.04203, 2025{\natexlab{b}}.
\newblock URL \url{https://arxiv.org/abs/2601.04203}.

\bibitem[Wu et~al.(2026{\natexlab{e}})Wu, Zhao, Li, Lee, Zhu, Wu, Yu, Li,
  Zhang, Fan, and Li]{arxiv260629957}
Yifan Wu, Zhuokai Zhao, Songlin Li, Ho~Hin Lee, Jiacheng Zhu, Shirley Wu,
  Tianhe Yu, Serena Li, Lizhu Zhang, Xiangjun Fan, and Shengzhi Li.
\newblock {SWE-Together: Evaluating Coding Agents in Interactive User
  Sessions}.
\newblock arXiv preprint arXiv:2606.29957, 2026{\natexlab{e}}.
\newblock URL \url{https://arxiv.org/abs/2606.29957}.

\bibitem[Wu et~al.(2025{\natexlab{c}})Wu, Roesner, Kohno, Zhang, and
  Iqbal]{arxiv240304960}
Yuhao Wu, Franziska Roesner, Tadayoshi Kohno, Ning Zhang, and Umar Iqbal.
\newblock {IsolateGPT: An Execution Isolation Architecture for LLM-Based
  Agentic Systems}.
\newblock In \emph{Network and Distributed System Security Symposium (NDSS
  2025)}, 2025{\natexlab{c}}.
\newblock URL \url{https://arxiv.org/abs/2403.04960}.

\bibitem[Xia and Zhang(2024)]{arxiv230400385}
Chunqiu~Steven Xia and Lingming Zhang.
\newblock {Keep the Conversation Going: Fixing 162 out of 337 Bugs for \$0.42
  Each Using ChatGPT}.
\newblock In \emph{Proceedings of the 33rd ACM SIGSOFT International Symposium
  on Software Testing and Analysis}, 2024.
\newblock \doi{10.1145/3650212.3680323}.
\newblock URL \url{https://arxiv.org/abs/2304.00385}.

\bibitem[Xia et~al.(2025{\natexlab{a}})Xia, Deng, Dunn, and
  Zhang]{arxiv240701489}
Chunqiu~Steven Xia, Yinlin Deng, Soren Dunn, and Lingming Zhang.
\newblock {Demystifying LLM-Based Software Engineering Agents}.
\newblock \emph{Proceedings of the ACM on Software Engineering}, 2\penalty0
  (FSE):\penalty0 801--824, 2025{\natexlab{a}}.
\newblock \doi{10.1145/3715754}.
\newblock URL \url{https://arxiv.org/abs/2407.01489}.

\bibitem[Xia et~al.(2025{\natexlab{b}})Xia, Wang, Yang, Wei, and
  Zhang]{arxiv251113646}
Chunqiu~Steven Xia, Zhe Wang, Yan Yang, Yuxiang Wei, and Lingming Zhang.
\newblock {Live-SWE-agent: Can Software Engineering Agents Self-Evolve on the
  Fly?}
\newblock arXiv preprint arXiv:2511.13646, 2025{\natexlab{b}}.
\newblock URL \url{https://arxiv.org/abs/2511.13646}.

\bibitem[Xiao et~al.(2026{\natexlab{a}})Xiao, Jiao, Wang, Wang, Zhao, Wei,
  Zhang, and Qu]{arxiv260607412}
Chuan Xiao, Zhengbo Jiao, Shaobo Wang, Wei Wang, Bing Zhao, Hu~Wei, Linfeng
  Zhang, and Lin Qu.
\newblock {Socratic-SWE: Self-Evolving Coding Agents via Trace-Derived Agent
  Skills}.
\newblock arXiv preprint arXiv:2606.07412, 2026{\natexlab{a}}.
\newblock URL \url{https://arxiv.org/abs/2606.07412}.

\bibitem[Xiao et~al.(2026{\natexlab{b}})Xiao, Gao, Peng, and
  Xiong]{arxiv250923586}
Yuan-An Xiao, Pengfei Gao, Chao Peng, and Yingfei Xiong.
\newblock {Reducing Cost of LLM Agents with Trajectory Reduction}.
\newblock \emph{Proceedings of the ACM on Software Engineering}, 3\penalty0
  (FSE):\penalty0 1241--1263, 2026{\natexlab{b}}.
\newblock \doi{10.1145/3797084}.
\newblock URL \url{https://arxiv.org/abs/2509.23586}.

\bibitem[Xie et~al.(2025{\natexlab{a}})Xie, Li, Gao, Du, Lam, Zou, and
  Chen]{arxiv250105040}
Chengxing Xie, Bowen Li, Chang Gao, He~Du, Wai Lam, Difan Zou, and Kai Chen.
\newblock {SWE-Fixer: Training Open-Source LLMs for Effective and Efficient
  GitHub Issue Resolution}.
\newblock arXiv preprint arXiv:2501.05040, 2025{\natexlab{a}}.
\newblock URL \url{https://arxiv.org/abs/2501.05040}.

\bibitem[Xie et~al.(2025{\natexlab{b}})Xie, Liu, Luo, Zhang, Zhang, Yuan, Li,
  Chen, Wang, and She]{arxiv251023675}
Yuchong Xie, Zesen Liu, Mingyu Luo, Zhixiang Zhang, Kaikai Zhang, Yuanyuan
  Yuan, Zongjie Li, Ping Chen, Shuai Wang, and Dongdong She.
\newblock {QueryIPI: Query-agnostic Indirect Prompt Injection on Coding
  Agents}.
\newblock arXiv preprint arXiv:2510.23675, 2025{\natexlab{b}}.
\newblock URL \url{https://arxiv.org/abs/2510.23675}.

\bibitem[Xu et~al.(2026{\natexlab{a}})Xu, Li, and Xu]{arxiv261101718}
Changran Xu, Zeju Li, and Qiang Xu.
\newblock {Delivered, Not Used: Evaluating Agent Memory at Its Point of Use}.
\newblock arXiv preprint arXiv:2611.01718, 2026{\natexlab{a}}.
\newblock URL \url{https://arxiv.org/abs/2611.01718}.

\bibitem[Xu et~al.(2025{\natexlab{a}})Xu, Song, Li, Tang, Jain, Bao, Wang,
  Zhou, Guo, Cao, Yang, Lu, Martin, Su, Maben, Mehta, Chi, Jang, Xie, Zhou, and
  Neubig]{arxiv241214161}
Frank~F. Xu, Yufan Song, Boxuan Li, Yuxuan Tang, Kritanjali Jain, Mengxue Bao,
  Zora~Z. Wang, Xuhui Zhou, Zhitong Guo, Murong Cao, Mingyang Yang, Hao~Yang
  Lu, Amaad Martin, Zhe Su, Leander Maben, Raj Mehta, Wayne Chi, Lawrence Jang,
  Yiqing Xie, Shuyan Zhou, and Graham Neubig.
\newblock {TheAgentCompany: Benchmarking LLM Agents on Consequential Real World
  Tasks}.
\newblock In \emph{Advances in Neural Information Processing Systems 38},
  2025{\natexlab{a}}.
\newblock URL \url{https://arxiv.org/abs/2412.14161}.

\bibitem[Xu et~al.(2026{\natexlab{b}})Xu, Subramanian, and
  Karthik]{arxiv260704697}
George Xu, Arjun Subramanian, and Nithilan Karthik.
\newblock {AI Agent Pull Requests on GitHub: Frequency, Structure, and Merge
  Conflict Rates}.
\newblock arXiv preprint arXiv:2607.04697, 2026{\natexlab{b}}.
\newblock URL \url{https://arxiv.org/abs/2607.04697}.

\bibitem[Xu et~al.(2025{\natexlab{b}})Xu, Zeng, He, Jin, Pareja, Gutfreund,
  Gan, and Hong]{arxiv251223631}
Iris Xu, Guangtao Zeng, Zexue He, Charles Jin, Aldo Pareja, Dan Gutfreund,
  Chuang Gan, and Zhang-Wei Hong.
\newblock {BOAD: Discovering Hierarchical Software Engineering Agents via
  Bandit Optimization}.
\newblock arXiv preprint arXiv:2512.23631, 2025{\natexlab{b}}.
\newblock URL \url{https://arxiv.org/abs/2512.23631}.

\bibitem[Xu et~al.(2026{\natexlab{c}})Xu, Wu, Wu, Mou, Yu, He, Gong, Liu, Xu,
  Zhu, Lei, Li, Bai, Wang, Wu, and Deng]{arxiv260923808}
Jingxuan Xu, Gang Wu, Yanan Wu, Yutao Mou, Songwei Yu, Tianzhuang He, Zhengshuo
  Gong, Zhao Liu, Zihang Xu, Wenqiang Zhu, Xinping Lei, Weihao Li, Yuhui Bai,
  Zhongqiu Wang, Yan Wu, and Ariel Deng.
\newblock {FLARE: A Full-Lifecycle Dense Supervision Paradigm for Long-Horizon
  Coding Agents via Generative Reward Model}.
\newblock arXiv preprint arXiv:2609.23808, 2026{\natexlab{c}}.
\newblock URL \url{https://arxiv.org/abs/2609.23808}.

\bibitem[Xu et~al.(2026{\natexlab{d}})Xu, Li, Wu, Lan, Li, Zhou, Jiang, Wang,
  Wang, Luu, Xiong, Park, Hooi, and Hu]{arxiv260613681}
Jundong Xu, Qingchuan Li, Jiaying Wu, Yihuai Lan, Shuyue~Stella Li, Huichi
  Zhou, Bowen Jiang, Lei Wang, Jun Wang, Anh~Tuan Luu, Caiming Xiong, Hae~Won
  Park, Bryan Hooi, and Zhiyuan Hu.
\newblock {EvoArena: Tracking Memory Evolution for Robust LLM Agents in Dynamic
  Environments}.
\newblock arXiv preprint arXiv:2606.13681, 2026{\natexlab{d}}.
\newblock URL \url{https://arxiv.org/abs/2606.13681}.

\bibitem[Xu et~al.(2025{\natexlab{c}})Xu, Mao, Guan, and Feng]{arxiv250507473}
Kai Xu, YiWei Mao, XinYi Guan, and ZiLong Feng.
\newblock {Web-Bench: A LLM Code Benchmark Based on Web Standards and
  Frameworks}.
\newblock arXiv preprint arXiv:2505.07473, 2025{\natexlab{c}}.
\newblock URL \url{https://arxiv.org/abs/2505.07473}.

\bibitem[Xu(2026)]{arxiv261123353}
Song Xu.
\newblock {Idempotency Is Not Recovery: A Fault-Injection Study of
  Language-Model Agent Tool Actions}.
\newblock arXiv preprint arXiv:2611.23353, 2026.
\newblock URL \url{https://arxiv.org/abs/2611.23353}.

\bibitem[Xu and Wu(2026)]{arxiv261030571}
Xiaonan Xu and Wenjing Wu.
\newblock {Stale Instruction Files Override the Code in Coding Agents: A
  One-Sentence Fix}.
\newblock arXiv preprint arXiv:2610.30571, 2026.
\newblock URL \url{https://arxiv.org/abs/2610.30571}.

\bibitem[Xu et~al.(2026{\natexlab{e}})Xu, Yang, Shen, Xu, Gao, Wu, Shi, Xie,
  Chen, Wu, Zeng, Heinrich, Zhang, Chen, Li, and Chang]{arxiv260515846}
Xinbo Xu, Ruihan Yang, Haiyang Shen, Wendong Xu, Bofei Gao, Ruoyu Wu, Kean Shi,
  Weichu Xie, Xuanzhong Chen, Ming Wu, Jason Zeng, Michael Heinrich, Elvis
  Zhang, Liang Chen, Kuan Li, and Baobao Chang.
\newblock {RoadmapBench: Evaluating Long-Horizon Agentic Software Development
  Across Version Upgrades}.
\newblock arXiv preprint arXiv:2605.15846, 2026{\natexlab{e}}.
\newblock URL \url{https://arxiv.org/abs/2605.15846}.

\bibitem[Xue et~al.(2026)Xue, Yuan, Wang, Chen, Zhang, Chen, Ding, Li, and
  Shang]{arxiv260727409}
Pengyu Xue, He~Yang Yuan, Xin Wang, Junkai Chen, Haonan Zhang, Boyuan Chen,
  Zishuo Ding, Zhenhao Li, and Weiyi Shang.
\newblock {SWE-NFI: Studying and Benchmarking Coding Agents for Non-Functional
  Improvements}.
\newblock arXiv preprint arXiv:2607.27409, 2026.
\newblock URL \url{https://arxiv.org/abs/2607.27409}.

\bibitem[Yan et~al.(2026{\natexlab{a}})Yan, Su, Zhang, Li, Zhang, Zhang, Chen,
  Bai, and Hu]{arxiv260901481}
Haoyang Yan, {Min-le} Su, Hangfan Zhang, Zhanhao Li, Chen Zhang, Shao Zhang,
  Yang Chen, Lei Bai, and Shuyue Hu.
\newblock {Harness-of-Harness: Multi-Day Autonomous Software Development with
  Continual Improvement}.
\newblock arXiv preprint arXiv:2609.01481, 2026{\natexlab{a}}.
\newblock URL \url{https://arxiv.org/abs/2609.01481}.

\bibitem[Yan et~al.(2026{\natexlab{b}})Yan, Chen, and Zhang]{arxiv260317104}
Lu~Yan, Xuan Chen, and Xiangyu Zhang.
\newblock {When the Specification Emerges: Benchmarking Faithfulness Loss in
  Long-Horizon Coding Agents}.
\newblock arXiv preprint arXiv:2603.17104, 2026{\natexlab{b}}.
\newblock URL \url{https://arxiv.org/abs/2603.17104}.

\bibitem[Yang et~al.(2026{\natexlab{a}})Yang, Guo, Ji, Zhou, Zheng, Lei, Zhang,
  Xi, Liu, Wang, Wang, Zheng, Gui, and Qiu]{arxiv260111077}
Jie Yang, Honglin Guo, Li~Ji, Jiazheng Zhou, Rui Zheng, Zhikai Lei, Shuo Zhang,
  Zhiheng Xi, Shichun Liu, Yuxin Wang, Bo~Wang, Yining Zheng, Tao Gui, and
  Xipeng Qiu.
\newblock {ABC-Bench: Benchmarking Agentic Backend Coding in Real-World
  Development}.
\newblock arXiv preprint arXiv:2601.11077, 2026{\natexlab{a}}.
\newblock URL \url{https://arxiv.org/abs/2601.11077}.

\bibitem[Yang et~al.(2024)Yang, Jimenez, Wettig, Lieret, Yao, Narasimhan, and
  Press]{arxiv240515793}
John Yang, Carlos~E. Jimenez, Alexander Wettig, Kilian Lieret, Shunyu Yao,
  Karthik Narasimhan, and Ofir Press.
\newblock {SWE-agent: Agent-Computer Interfaces Enable Automated Software
  Engineering}.
\newblock arXiv preprint arXiv:2405.15793, 2024.
\newblock URL \url{https://arxiv.org/abs/2405.15793}.

\bibitem[Yang et~al.(2025{\natexlab{a}})Yang, Jimenez, Zhang, Lieret, Yang, Wu,
  Press, Muennighoff, Synnaeve, Narasimhan, Yang, Wang, and
  Press]{arxiv241003859}
John Yang, Carlos~E. Jimenez, Alex~L. Zhang, Kilian Lieret, Joyce Yang, Xindi
  Wu, Ori Press, Niklas Muennighoff, Gabriel Synnaeve, Karthik~R. Narasimhan,
  Diyi Yang, Sida~I. Wang, and Ofir Press.
\newblock {SWE-bench Multimodal: Do AI Systems Generalize to Visual Software
  Domains?}
\newblock In \emph{The Thirteenth International Conference on Learning
  Representations}, 2025{\natexlab{a}}.
\newblock URL \url{https://openreview.net/forum?id=riTiq3i21b}.

\bibitem[Yang et~al.(2025{\natexlab{b}})Yang, Lieret, Jimenez, Wettig,
  Khandpur, Zhang, Hui, Press, Schmidt, and Yang]{arxiv250421798}
John Yang, Kilian Lieret, Carlos~E. Jimenez, Alexander Wettig, Kabir Khandpur,
  Yanzhe Zhang, Binyuan Hui, Ofir Press, Ludwig Schmidt, and Diyi Yang.
\newblock {SWE-smith: Scaling Data for Software Engineering Agents}.
\newblock arXiv preprint arXiv:2504.21798, 2025{\natexlab{b}}.
\newblock URL \url{https://arxiv.org/abs/2504.21798}.

\bibitem[Yang et~al.(2025{\natexlab{c}})Yang, Lieret, Yang, Jimenez, Oblokulov,
  Siddiqui, Press, Schmidt, and Yang]{arxiv251100839}
John Yang, Kilian Lieret, Joyce Yang, Carlos~E. Jimenez, Muhtasham Oblokulov,
  Aryan Siddiqui, Ofir Press, Ludwig Schmidt, and Diyi Yang.
\newblock {CodeClash: Benchmarking Goal-Oriented Software Engineering}.
\newblock arXiv preprint arXiv:2511.00839, 2025{\natexlab{c}}.
\newblock URL \url{https://arxiv.org/abs/2511.00839}.

\bibitem[Yang et~al.(2026{\natexlab{b}})Yang, Lieret, Ma, Thakkar, Pedchenko,
  Sootla, McMilin, Yin, Hou, Synnaeve, Yang, and Press]{arxiv260503546}
John Yang, Kilian Lieret, Jeffrey Ma, Parth Thakkar, Dmitrii Pedchenko, Sten
  Sootla, Emily McMilin, Pengcheng Yin, Rui Hou, Gabriel Synnaeve, Diyi Yang,
  and Ofir Press.
\newblock {ProgramBench: Can Language Models Rebuild Programs From Scratch?}
\newblock arXiv preprint arXiv:2605.03546, 2026{\natexlab{b}}.
\newblock URL \url{https://arxiv.org/abs/2605.03546}.

\bibitem[Yang et~al.(2026{\natexlab{c}})Yang, Bian, Gao, Zhang, Ma, Lin, Luo,
  Zhu, and Yin]{yang2026dialectical}
Ruichao Yang, Yufan Bian, Wei Gao, Bo-Wen Zhang, Jing Ma, Hongzhan Lin, Ziyang
  Luo, Xiaobin Zhu, and Xu-Cheng Yin.
\newblock {Dialectical Structured Reasoning for Explainable Multimodal Fake
  News Detection}.
\newblock In \emph{Findings of the Association for Computational Linguistics:
  ACL 2026}, pages 31998--32013. Association for Computational Linguistics,
  2026{\natexlab{c}}.
\newblock \doi{10.18653/v1/2026.findings-acl.1601}.
\newblock URL \url{https://aclanthology.org/2026.findings-acl.1601/}.

\bibitem[Yang et~al.(2026{\natexlab{d}})Yang, Liu, Kharlamova, Alqasimi, Zhang,
  Ismail, Sun, and Xue]{arxiv261124269}
Xinrui Yang, Jiawen Liu, Arina Kharlamova, Humaid Alqasimi, Tianyi Zhang,
  Alnoor Ismail, Youcheng Sun, and Chun~Jason Xue.
\newblock {Keeping Up with the Kernel: Can LLMs Adapt Linux Drivers to
  Interface Changes?}
\newblock arXiv preprint arXiv:2611.24269, 2026{\natexlab{d}}.
\newblock URL \url{https://arxiv.org/abs/2611.24269}.

\bibitem[Yang et~al.(2026{\natexlab{e}})Yang, Dong, Xue, Zhang, Zheng, Wang,
  Ruan, Niu, Song, Zhang, Han, and Bai]{arxiv261122238}
Zerui Yang, Miaomiao Dong, Quan Xue, Chaorui Zhang, Xuanyu Zheng, Xiyuan Wang,
  Haolin Ruan, Xueyan Niu, Guangcheng Song, Weixi Zhang, Wei Han, and Bo~Bai.
\newblock {Context Has a Price: Adding and Removing Context for LLM Coding
  Agents under Prefix Caching}.
\newblock arXiv preprint arXiv:2611.22238, 2026{\natexlab{e}}.
\newblock URL \url{https://arxiv.org/abs/2611.22238}.

\bibitem[Yang et~al.(2026{\natexlab{f}})Yang, Xue, Dong, Zhang, Zheng, Wang,
  Ruan, Niu, Song, Zhang, Han, and Bai]{arxiv261122901}
Zerui Yang, Quan Xue, Miaomiao Dong, Chaorui Zhang, Xuanyu Zheng, Xiyuan Wang,
  Haolin Ruan, Xueyan Niu, Guangcheng Song, Weixi Zhang, Wei Han, and Bo~Bai.
\newblock {Done, But Still Working: Anytime Evaluation of When Coding Agents
  Should Stop}.
\newblock arXiv preprint arXiv:2611.22901, 2026{\natexlab{f}}.
\newblock URL \url{https://arxiv.org/abs/2611.22901}.

\bibitem[Yang et~al.(2025{\natexlab{d}})Yang, Wang, Fu, He, Xiong, Liu, Miao,
  Gao, Wang, Ma, Li, Liu, Hu, Zhang, Wang, Chen, Sung, Liu, Gao, Yang, and
  Liu]{arxiv250923045}
Zonghan Yang, Shengjie Wang, Kelin Fu, Wenyang He, Weimin Xiong, Yibo Liu, Yibo
  Miao, Bofei Gao, Yejie Wang, Yingwei Ma, Yanhao Li, Yue Liu, Zhenxing Hu,
  Kaitai Zhang, Shuyi Wang, Huarong Chen, Flood Sung, Yang Liu, Yang Gao,
  Zhilin Yang, and Tianyu Liu.
\newblock {Kimi-Dev: Agentless Training as Skill Prior for SWE-Agents}.
\newblock arXiv preprint arXiv:2509.23045, 2025{\natexlab{d}}.
\newblock URL \url{https://arxiv.org/abs/2509.23045}.

\bibitem[Yao et~al.(2023)Yao, Zhao, Yu, Du, Shafran, Narasimhan, and
  Cao]{arxiv221003629}
Shunyu Yao, Jeffrey Zhao, Dian Yu, Nan Du, Izhak Shafran, Karthik Narasimhan,
  and Yuan Cao.
\newblock {ReAct: Synergizing Reasoning and Acting in Language Models}.
\newblock In \emph{The Eleventh International Conference on Learning
  Representations}, 2023.
\newblock URL \url{https://arxiv.org/abs/2210.03629}.

\bibitem[Yao et~al.(2026)Yao, Tan, Liu, Li, Wang, Lv, Yu, Tan, Tian, Sun,
  Zhang, Zhao, and Yang]{arxiv260527922}
Yilun Yao, Xinyu Tan, Chao-Hsuan Liu, Yaoming Li, Zhengyang Wang, Zongwei Lv,
  Wenhan Yu, Zhewen Tan, Yuxuan Tian, Lin Sun, Xiangzheng Zhang, Guangxiang
  Zhao, and Tong Yang.
\newblock {Harness-Bench: Evaluating Agent Harnesses across Models and
  Realistic Workflows}.
\newblock arXiv preprint arXiv:2605.27922, 2026.
\newblock URL \url{https://arxiv.org/abs/2605.27922}.

\bibitem[Yin et~al.(2025)Yin, Gao, Fan, Yang, Xue, and Zhang]{arxiv251100872}
Zhuowen Yin, Cuifeng Gao, Chunsong Fan, Wenzhang Yang, Yinxing Xue, and Lijun
  Zhang.
\newblock {A Comprehensive Empirical Evaluation of Agent Frameworks on
  Code-centric Software Engineering Tasks}.
\newblock arXiv preprint arXiv:2511.00872, 2025.
\newblock URL \url{https://arxiv.org/abs/2511.00872}.

\bibitem[Yoo and Harman(2012)]{yoo2012RegressionTestingSurvey}
Shin Yoo and Mark Harman.
\newblock {Regression Testing Minimization, Selection and Prioritization: A
  Survey}.
\newblock \emph{Software Testing, Verification and Reliability}, 22\penalty0
  (2):\penalty0 67--120, 2012.
\newblock \doi{10.1002/stvr.430}.
\newblock URL \url{https://doi.org/10.1002/stvr.430}.

\bibitem[Yu et~al.(2025{\natexlab{a}})Yu, Zhu, He, and Kang]{arxiv250609289}
Boxi Yu, Yuxuan Zhu, Pinjia He, and Daniel Kang.
\newblock {UTBoost: Rigorous Evaluation of Coding Agents on SWE-Bench}.
\newblock arXiv preprint arXiv:2506.09289, 2025{\natexlab{a}}.
\newblock URL \url{https://arxiv.org/abs/2506.09289}.

\bibitem[Yu et~al.(2026{\natexlab{a}})Yu, Cao, Zhang, Lin, Xu, Zhong, Xu, Wang,
  Cao, Cheung, He, and Briand]{arxiv260300520}
Boxi Yu, Yang Cao, Yuzhong Zhang, Liting Lin, Junjielong Xu, Zhiqing Zhong,
  Qinghua Xu, Guancheng Wang, Jialun Cao, Shing-Chi Cheung, Pinjia He, and
  Lionel Briand.
\newblock {SWE-ABS: Adversarial Benchmark Strengthening Exposes Inflated
  Success Rates on Test-based Benchmark}.
\newblock arXiv preprint arXiv:2603.00520, 2026{\natexlab{a}}.
\newblock URL \url{https://arxiv.org/abs/2603.00520}.

\bibitem[Yu et~al.(2026{\natexlab{b}})Yu, Liu, Jiang, Jia, Wang, Qian, and
  Chen]{arxiv260622721}
Haoran Yu, Lifei Liu, Xiaochong Jiang, Yuwen Jia, Su~Wang, Pin Qian, and Yihang
  Chen.
\newblock {Habituation at the Gate: Rising Approval and Declining Scrutiny in
  Human Review of AI Agent Code}.
\newblock arXiv preprint arXiv:2606.22721, 2026{\natexlab{b}}.
\newblock URL \url{https://arxiv.org/abs/2606.22721}.

\bibitem[Yu et~al.(2025{\natexlab{b}})Yu, Cheng, Wu, and Xing]{arxiv250912434}
Jiahao Yu, Zelei Cheng, Xian Wu, and Xinyu Xing.
\newblock {Building Coding Agents via Entropy-Enhanced Multi-Turn Preference
  Optimization}.
\newblock arXiv preprint arXiv:2509.12434, 2025{\natexlab{b}}.
\newblock URL \url{https://arxiv.org/abs/2509.12434}.

\bibitem[Yu et~al.(2025{\natexlab{c}})]{arxiv250314476}
Qiying Yu et~al.
\newblock {DAPO: An Open-Source LLM Reinforcement Learning System at Scale}.
\newblock arXiv preprint arXiv:2503.14476, 2025{\natexlab{c}}.
\newblock URL \url{https://arxiv.org/abs/2503.14476}.

\bibitem[Yu et~al.(2025{\natexlab{d}})Yu, Zhang, Zhao, Huang, Yao, Ding, and
  Zhao]{arxiv250200350}
Zhongming Yu, Hejia Zhang, Yujie Zhao, Hanxian Huang, Matrix Yao, Ke~Ding, and
  Jishen Zhao.
\newblock {OrcaLoca: An LLM Agent Framework for Software Issue Localization}.
\newblock arXiv preprint arXiv:2502.00350, 2025{\natexlab{d}}.
\newblock URL \url{https://arxiv.org/abs/2502.00350}.

\bibitem[Zan et~al.(2025)Zan, Huang, Liu, Chen, Zhang, Xin, Chen, Liu, Zhong,
  Li, Liu, Xiao, Chen, Zhang, Su, Liu, Long, Shen, and Xiang]{arxiv250402605}
Daoguang Zan, Zhirong Huang, Wei Liu, Hanwu Chen, Linhao Zhang, Shulin Xin,
  Lu~Chen, Qi~Liu, Xiaojian Zhong, Aoyan Li, Siyao Liu, Yongsheng Xiao,
  Liangqiang Chen, Yuyu Zhang, Jing Su, Tianyu Liu, Rui Long, Kai Shen, and
  Liang Xiang.
\newblock {Multi-SWE-bench: A Multilingual Benchmark for Issue Resolving}.
\newblock arXiv preprint arXiv:2504.02605, 2025.
\newblock URL \url{https://arxiv.org/abs/2504.02605}.

\bibitem[Zeng et~al.(2025{\natexlab{a}})Zeng, Luo, Lin, Tian, Li, Gong, Guo,
  and Ma]{zeng2025mmcritic}
Gailun Zeng, Ziyang Luo, Hongzhan Lin, Yuchen Tian, Kaixin Li, Ziyang Gong,
  Jianxiong Guo, and Jing Ma.
\newblock {MM-CRITIC: A Holistic Evaluation of Large Multimodal Models as
  Multimodal Critique}.
\newblock In \emph{Findings of the Association for Computational Linguistics:
  EMNLP 2025}, pages 13603--13630. Association for Computational Linguistics,
  2025{\natexlab{a}}.
\newblock \doi{10.18653/v1/2025.findings-emnlp.733}.
\newblock URL \url{https://aclanthology.org/2025.findings-emnlp.733/}.

\bibitem[Zeng et~al.(2025{\natexlab{b}})Zeng, Li, Xiao, Li, Liu, Yan, Wei, He,
  Song, Liu, and Zhou]{arxiv250619290}
Liang Zeng, Yongcong Li, Yuzhen Xiao, Changshi Li, Chris~Yuhao Liu, Rui Yan,
  Tianwen Wei, Jujie He, Xuchen Song, Yang Liu, and Yahui Zhou.
\newblock {Skywork-SWE: Unveiling Data Scaling Laws for Software Engineering in
  LLMs}.
\newblock arXiv preprint arXiv:2506.19290, 2025{\natexlab{b}}.
\newblock URL \url{https://arxiv.org/abs/2506.19290}.

\bibitem[Zeng et~al.(2026)Zeng, Liu, and Lin]{arxiv261107166}
Xiangkai Zeng, Zheng Liu, and Zihao Lin.
\newblock {Multi-step SWE: Can Coding Agents Keep Building on Their Own Code
  Over Long Horizons?}
\newblock arXiv preprint arXiv:2611.07166, 2026.
\newblock URL \url{https://arxiv.org/abs/2611.07166}.

\bibitem[Zhan et~al.(2024)Zhan, Liang, Ying, and Kang]{arxiv240302691}
Qiusi Zhan, Zhixiang Liang, Zifan Ying, and Daniel Kang.
\newblock {InjecAgent: Benchmarking Indirect Prompt Injections in
  Tool-Integrated Large Language Model Agents}.
\newblock In \emph{Findings of the Association for Computational Linguistics:
  ACL 2024}, 2024.
\newblock URL \url{https://arxiv.org/abs/2403.02691}.

\bibitem[Zhan et~al.(2025)Zhan, Fang, Panchal, and Kang]{arxiv250300061}
Qiusi Zhan, Richard Fang, Henil~Shalin Panchal, and Daniel Kang.
\newblock {Adaptive Attacks Break Defenses Against Indirect Prompt Injection
  Attacks on LLM Agents}.
\newblock In \emph{Findings of the Association for Computational Linguistics:
  NAACL 2025}, pages 7101--7117. Association for Computational Linguistics,
  2025.
\newblock \doi{10.18653/v1/2025.findings-naacl.395}.
\newblock URL \url{https://aclanthology.org/2025.findings-naacl.395/}.

\bibitem[Zhang et~al.(2026{\natexlab{a}})Zhang, Li, Luo, Tang, Zhang, Piao,
  Liu, Ma, and Ma]{arxiv261124165}
Baiqiao Zhang, Junze Li, Chunyang Luo, Yuying Tang, Wenshuo Zhang, Shiyuan
  Piao, Dingdong Liu, Shuai Ma, and Xiaojuan Ma.
\newblock {MemoSync: Co-Managing Developer-Agent Metamemory Across Contexts}.
\newblock arXiv preprint arXiv:2611.24165, 2026{\natexlab{a}}.
\newblock URL \url{https://arxiv.org/abs/2611.24165}.

\bibitem[Zhang et~al.(2023)Zhang, Chen, Zhang, Keung, Liu, Zan, Mao, Lou, and
  Chen]{arxiv230312570}
Fengji Zhang, Bei Chen, Yue Zhang, Jacky Keung, Jin Liu, Daoguang Zan, Yi~Mao,
  Jian-Guang Lou, and Weizhu Chen.
\newblock {RepoCoder: Repository-Level Code Completion Through Iterative
  Retrieval and Generation}.
\newblock In \emph{Proceedings of the 2023 Conference on Empirical Methods in
  Natural Language Processing}, 2023.
\newblock URL \url{https://arxiv.org/abs/2303.12570}.

\bibitem[Zhang et~al.(2025{\natexlab{a}})Zhang, Hu, Lu, Lange, and
  Clune]{arxiv250522954}
Jenny Zhang, Shengran Hu, Cong Lu, Robert Lange, and Jeff Clune.
\newblock {Darwin G{\"o}del Machine: Open-Ended Evolution of Self-Improving
  Agents}.
\newblock arXiv preprint arXiv:2505.22954, 2025{\natexlab{a}}.
\newblock URL \url{https://arxiv.org/abs/2505.22954}.

\bibitem[Zhang et~al.(2026{\natexlab{b}})Zhang, Ma, Wan, Qi, Zhao, Hou, Xie,
  Ren, Wu, Huang, Chen, Han, and Zhang]{arxiv260200592}
Jiaran Zhang, Luck Ma, Fanqi Wan, Di~Qi, Xu~Zhao, Jieyi Hou, Zhe Xie, Mengqiang
  Ren, Xin Wu, Zhewei Huang, Liangyu Chen, Qi~Han, and Xiangyu Zhang.
\newblock {DockSmith: Scaling Reliable Coding Environments via an Agentic
  Docker Builder}.
\newblock arXiv preprint arXiv:2602.00592, 2026{\natexlab{b}}.
\newblock URL \url{https://arxiv.org/abs/2602.00592}.

\bibitem[Zhang et~al.(2024{\natexlab{a}})Zhang, Li, Li, Shi, and
  Jin]{arxiv240107339}
Kechi Zhang, Jia Li, Ge~Li, Xianjie Shi, and Zhi Jin.
\newblock {CodeAgent: Enhancing Code Generation with Tool-Integrated Agent
  Systems for Real-World Repo-level Coding Challenges}.
\newblock arXiv preprint arXiv:2401.07339, 2024{\natexlab{a}}.
\newblock URL \url{https://arxiv.org/abs/2401.07339}.

\bibitem[Zhang et~al.(2025{\natexlab{b}})Zhang, Zhang, Li, You, Li, Zhao, and
  Jin]{arxiv250318455}
Kechi Zhang, Huangzhao Zhang, Ge~Li, Jinliang You, Jia Li, Yunfei Zhao, and Zhi
  Jin.
\newblock {SEAlign: Alignment Training for Software Engineering Agent}.
\newblock arXiv preprint arXiv:2503.18455, 2025{\natexlab{b}}.
\newblock URL \url{https://arxiv.org/abs/2503.18455}.

\bibitem[Zhang et~al.(2024{\natexlab{b}})Zhang, Yao, Liu, Feng, Liu, Murthy,
  Lan, Li, Lou, Xu, Pang, Zhou, Heinecke, Savarese, Wang, and
  Xiong]{arxiv240807060}
Kexun Zhang, Weiran Yao, Zuxin Liu, Yihao Feng, Zhiwei Liu, Rithesh Murthy,
  Tian Lan, Lei Li, Renze Lou, Jiacheng Xu, Bo~Pang, Yingbo Zhou, Shelby
  Heinecke, Silvio Savarese, Huan Wang, and Caiming Xiong.
\newblock {Diversity Empowers Intelligence: Integrating Expertise of Software
  Engineering Agents}.
\newblock arXiv preprint arXiv:2408.07060, 2024{\natexlab{b}}.
\newblock URL \url{https://arxiv.org/abs/2408.07060}.

\bibitem[Zhang et~al.(2025{\natexlab{c}})Zhang, He, Zhang, Kang, Li, Xie, Wang,
  Wang, Huang, Fu, Nallipogu, Lin, Dang, Rajmohan, and Zhang]{arxiv250523419}
Linghao Zhang, Shilin He, Chaoyun Zhang, Yu~Kang, Bowen Li, Chengxing Xie,
  Junhao Wang, Maoquan Wang, Yufan Huang, Shengyu Fu, Elsie Nallipogu, Qingwei
  Lin, Yingnong Dang, Saravan Rajmohan, and Dongmei Zhang.
\newblock {SWE-bench Goes Live!}
\newblock arXiv preprint arXiv:2505.23419, 2025{\natexlab{c}}.
\newblock URL \url{https://arxiv.org/abs/2505.23419}.

\bibitem[Zhang(2026)]{arxiv261138501}
Qiyu Zhang.
\newblock {From Software Factory to Solution Factory: Bounded, Human-Gated
  Recursive Self-Improvement of an LLM Agent Pipeline Across Projects}.
\newblock arXiv preprint arXiv:2611.38501, 2026.
\newblock URL \url{https://arxiv.org/abs/2611.38501}.

\bibitem[Zhang et~al.(2026{\natexlab{c}})Zhang, Hu, Upasani, Ma, Hong,
  Kamanuru, Rainton, Wu, Ji, Li, Thakker, Zou, and Olukotun]{arxiv251004618}
Qizheng Zhang, Changran Hu, Shubhangi Upasani, Boyuan Ma, Fenglu Hong,
  Vamsidhar Kamanuru, Jay Rainton, Chen Wu, Mengmeng Ji, Hanchen Li, Urmish
  Thakker, James Zou, and Kunle Olukotun.
\newblock {Agentic Context Engineering: Evolving Contexts for Self-Improving
  Language Models}.
\newblock In \emph{The Fourteenth International Conference on Learning
  Representations}, 2026{\natexlab{c}}.
\newblock URL \url{https://arxiv.org/abs/2510.04618}.

\bibitem[Zhang et~al.(2026{\natexlab{d}})Zhang, Wang, Cui, Qiu, Li, Zhu, and
  He]{arxiv260411088}
Xing Zhang, Guanghui Wang, Yanwei Cui, Wei Qiu, Ziyuan Li, Bing Zhu, and
  Peiyang He.
\newblock {Guardrails Beat Guidance: A Large-Scale Study of Rules, Skills, and
  Persistent Configuration for Coding Agents}.
\newblock arXiv preprint arXiv:2604.11088, 2026{\natexlab{d}}.
\newblock URL \url{https://arxiv.org/abs/2604.11088}.

\bibitem[Zhang et~al.(2026{\natexlab{e}})Zhang, Zheng, Du, An, and
  Dong]{arxiv261002163}
Xuan Zhang, Longtao Zheng, Cunxiao Du, Bo~An, and Xin Dong.
\newblock {AutoCompact: Learning When to Compact Context in Long-Horizon Coding
  Agents}.
\newblock arXiv preprint arXiv:2610.02163, 2026{\natexlab{e}}.
\newblock URL \url{https://arxiv.org/abs/2610.02163}.

\bibitem[Zhang et~al.(2024{\natexlab{c}})Zhang, Ruan, Fan, and
  Roychoudhury]{arxiv240405427}
Yuntong Zhang, Haifeng Ruan, Zhiyu Fan, and Abhik Roychoudhury.
\newblock {AutoCodeRover: Autonomous Program Improvement}.
\newblock In \emph{Proceedings of the 33rd ACM SIGSOFT International Symposium
  on Software Testing and Analysis}, 2024{\natexlab{c}}.
\newblock URL \url{https://arxiv.org/abs/2404.05427}.

\bibitem[Zhang et~al.(2026{\natexlab{f}})Zhang, Wang, Berzin, Mirchev, and
  Roychoudhury]{arxiv241103346}
Yuntong Zhang, Jiawei Wang, Dominic Berzin, Martin Mirchev, and Abhik
  Roychoudhury.
\newblock {Fixing Security Vulnerabilities with Agentic AI in OSS-Fuzz}.
\newblock In \emph{Proceedings of the IEEE/ACM 48th International Conference on
  Software Engineering: Software Engineering in Practice}, pages 374--384. ACM,
  2026{\natexlab{f}}.
\newblock \doi{10.1145/3786583.3786880}.
\newblock URL \url{https://doi.org/10.1145/3786583.3786880}.

\bibitem[Zhang et~al.(2026{\natexlab{g}})Zhang, Xu, Liang, Li, Chen, Qian, Pei,
  Huang, Sun, and Wu]{arxiv260507122}
Zhaoxi Zhang, Yiming Xu, Jiahui Liang, Weikang Li, Xiaoshuai Chen, Liwei Qian,
  Xin Pei, Jizhou Huang, Rui Sun, and Yunfang Wu.
\newblock {RepoZero: Can LLMs Generate a Code Repository from Scratch?}
\newblock arXiv preprint arXiv:2605.07122, 2026{\natexlab{g}}.
\newblock URL \url{https://arxiv.org/abs/2605.07122}.

\bibitem[Zhao et~al.(2026{\natexlab{a}})Zhao, Srikanth, Wu, and
  Jiang]{arxiv260521384}
Bingchen Zhao, Dhruv Srikanth, Yuxiang Wu, and Zhengyao Jiang.
\newblock {SpecBench: Measuring Reward Hacking in Long-Horizon Coding Agents}.
\newblock arXiv preprint arXiv:2605.21384, 2026{\natexlab{a}}.
\newblock URL \url{https://arxiv.org/abs/2605.21384}.

\bibitem[Zhao et~al.(2026{\natexlab{b}})Zhao, Chen, Meng, Zhao, Song, Wen, and
  Jia]{arxiv260610728}
Jiale Zhao, Guoxin Chen, Fanzhe Meng, Wayne~Xin Zhao, Ruihua Song, Ji-Rong Wen,
  and Kai Jia.
\newblock {DeNovoSWE: Scaling Long-Horizon Environments for Generating Entire
  Repositories from Scratch}.
\newblock arXiv preprint arXiv:2606.10728, 2026{\natexlab{b}}.
\newblock URL \url{https://arxiv.org/abs/2606.10728}.

\bibitem[Zhao et~al.(2026{\natexlab{c}})Zhao, Zhang, and Li]{arxiv261103219}
Shangziqi Zhao, Yitong Zhang, and Jia Li.
\newblock {Can Coding Agents Sustain Continual Evolution without Forgetting?}
\newblock arXiv preprint arXiv:2611.03219, 2026{\natexlab{c}}.
\newblock URL \url{https://arxiv.org/abs/2611.03219}.

\bibitem[Zhao et~al.(2025{\natexlab{a}})Zhao, Jiang, Lee, Chiu, Cardie,
  Gall{\'e}, and Rush]{arxiv241201769}
Wenting Zhao, Nan Jiang, Celine Lee, Justin~T. Chiu, Claire Cardie, Matthias
  Gall{\'e}, and Alexander~M. Rush.
\newblock {Commit0: Library Generation from Scratch}.
\newblock In \emph{The Thirteenth International Conference on Learning
  Representations}, 2025{\natexlab{a}}.
\newblock URL \url{https://openreview.net/forum?id=MMwaQEVsAg}.

\bibitem[Zhao et~al.(2025{\natexlab{b}})Zhao, Luo, Tian, Lin, Yan, Li, and
  Ma]{arxiv240810718}
Yuwei Zhao, Ziyang Luo, Yuchen Tian, Hongzhan Lin, Weixiang Yan, Annan Li, and
  Jing Ma.
\newblock {CodeJudge-Eval: Can Large Language Models be Good Judges in Code
  Understanding?}
\newblock In \emph{Proceedings of the 31st International Conference on
  Computational Linguistics}, 2025{\natexlab{b}}.
\newblock URL \url{https://aclanthology.org/2025.coling-main.7/}.

\bibitem[Zheng et~al.(2026{\natexlab{a}})Zheng, Hou, Yang, Zhang, and
  Huang]{arxiv261124357}
Guolong Zheng, Chen Hou, Xu~Yang, Jianshan Zhang, and Tao Huang.
\newblock {Semantic Context Handoff with On-Demand Evidence for Long-Horizon
  Agents}.
\newblock arXiv preprint arXiv:2611.24357, 2026{\natexlab{a}}.
\newblock URL \url{https://arxiv.org/abs/2611.24357}.

\bibitem[Zheng et~al.(2026{\natexlab{b}})Zheng, OBrien, Cui, Pashakhanloo,
  Mukherjee, Kim, and Kuhar]{arxiv260722711}
Mingwei Zheng, David OBrien, Siwei Cui, Pardis Pashakhanloo, Rajdeep Mukherjee,
  Myeongsoo Kim, and Sachit Kuhar.
\newblock {CORVUS: Context Optimization and Reduction Via Underlying
  Synchronization for LLM Coding Agents}.
\newblock arXiv preprint arXiv:2607.22711, 2026{\natexlab{b}}.
\newblock URL \url{https://arxiv.org/abs/2607.22711}.

\bibitem[Zheng et~al.(2026{\natexlab{c}})Zheng, Shang, Jiang, Tian, Zhu, Ma,
  Yuan, and Zhang]{arxiv260908149}
Pujun Zheng, Zixin Shang, Shufan Jiang, Wenhui Tian, Dongsheng Zhu, Zerun Ma,
  Dingbo Yuan, and Qi~Zhang.
\newblock {SWE-Bench Pro Verified: A Reliable Benchmark for Software
  Engineering Agents}.
\newblock arXiv preprint arXiv:2609.08149, 2026{\natexlab{c}}.
\newblock URL \url{https://arxiv.org/abs/2609.08149}.

\bibitem[Zheng et~al.(2026{\natexlab{d}})Zheng, Fan, Fu, Yang, Zhang, and
  Quinn]{arxiv260209345}
Yusheng Zheng, Jiakun Fan, Quanzhi Fu, Yiwei Yang, Wei Zhang, and Andi Quinn.
\newblock {AgentCgroup: Understanding and Controlling OS Resources of AI
  Agents}.
\newblock arXiv preprint arXiv:2602.09345, 2026{\natexlab{d}}.
\newblock URL \url{https://arxiv.org/abs/2602.09345}.

\bibitem[Zheng et~al.(2026{\natexlab{e}})Zheng, Yang, Zhang, and
  Quinn]{arxiv260320625}
Yusheng Zheng, Yiwei Yang, Wei Zhang, and Andi Quinn.
\newblock {ACRFence: Preventing Semantic Rollback Attacks in Agent
  Checkpoint-Restore}.
\newblock arXiv preprint arXiv:2603.20625, 2026{\natexlab{e}}.
\newblock URL \url{https://arxiv.org/abs/2603.20625}.

\bibitem[Zhong et~al.(2026)Zhong, Liao, Liu, Zheng, Arpaci-Dusseau, and
  Arpaci-Dusseau]{arxiv260413536}
Shawn~Wanxiang Zhong, Junxuan Liao, Jing Liu, Mai Zheng, Andrea~C.
  Arpaci-Dusseau, and Remzi~H. Arpaci-Dusseau.
\newblock {Don't Let AI Agents YOLO Your Files: Information and Control in
  Agent-Native Filesystems}.
\newblock arXiv preprint arXiv:2604.13536, 2026.
\newblock URL \url{https://arxiv.org/abs/2604.13536}.

\bibitem[Zhong et~al.(2025)Zhong, Raghunathan, and Carlini]{arxiv251020270}
Ziqian Zhong, Aditi Raghunathan, and Nicholas Carlini.
\newblock {ImpossibleBench: Measuring LLMs' Propensity of Exploiting Test
  Cases}.
\newblock arXiv preprint arXiv:2510.20270, 2025.
\newblock URL \url{https://arxiv.org/abs/2510.20270}.

\bibitem[Zhou et~al.(2023)Zhou, Yan, Shlapentokh-Rothman, Wang, and
  Wang]{arxiv231004406}
Andy Zhou, Kai Yan, Michal Shlapentokh-Rothman, Haohan Wang, and Yu-Xiong Wang.
\newblock {Language Agent Tree Search Unifies Reasoning, Acting, and Planning
  in Language Models}.
\newblock arXiv preprint arXiv:2310.04406, 2023.
\newblock URL \url{https://arxiv.org/abs/2310.04406}.

\bibitem[Zhou et~al.(2026{\natexlab{a}})Zhou, Hu, Luo, Shang, Fang, Chen, Xiao,
  and Zhang]{arxiv260803392}
Hao Zhou, Haichuan Hu, Tianyu Luo, Ye~Shang, Chunrong Fang, Zhenyu Chen, Liang
  Xiao, and Quanjun Zhang.
\newblock {Self-Evolving Coding Agents}.
\newblock arXiv preprint arXiv:2608.03392, 2026{\natexlab{a}}.
\newblock URL \url{https://arxiv.org/abs/2608.03392}.

\bibitem[Zhou et~al.(2026{\natexlab{b}})Zhou, Zhang, Wang, Hao, Wang, Han,
  Yang, Wu, Pan, Fan, Tu, and Zhang]{arxiv260210975}
Qixing Zhou, Jiacheng Zhang, Haiyang Wang, Rui Hao, Jiahe Wang, Minghao Han,
  Yuxue Yang, Shuzhe Wu, Feiyang Pan, Lue Fan, Dandan Tu, and Zhaoxiang Zhang.
\newblock {FeatureBench: Benchmarking Agentic Coding for Complex Feature
  Development}.
\newblock In \emph{The Fourteenth International Conference on Learning
  Representations}. OpenReview.net, 2026{\natexlab{b}}.
\newblock URL \url{https://openreview.net/forum?id=41xrZ3uGuI}.

\bibitem[Zhu et~al.(2026{\natexlab{a}})Zhu, Zhao, Lin, He, Du, and
  Ji]{arxiv260830686}
Fukang Zhu, Binbin Zhao, Ruixiao Lin, Ping He, Tianyu Du, and Shouling Ji.
\newblock {Beyond the Payload: How User Invocation Shapes Coding Agent
  Vulnerability to Repository Poisoning}.
\newblock arXiv preprint arXiv:2608.30686, 2026{\natexlab{a}}.
\newblock URL \url{https://arxiv.org/abs/2608.30686}.

\bibitem[Zhu et~al.(2026{\natexlab{b}})Zhu, Xu, Yang, Wang, and
  Zhang]{arxiv261038244}
Haichao Zhu, Geyang Xu, Zhaorui Yang, Jiyuan Wang, and Qian Zhang.
\newblock {Precedent or Intent? What Coding Agents Follow When Evolving
  Existing Code}.
\newblock arXiv preprint arXiv:2610.38244, 2026{\natexlab{b}}.
\newblock URL \url{https://arxiv.org/abs/2610.38244}.

\bibitem[Zhu et~al.(2026{\natexlab{c}})Zhu, Wu, Hu, Zhu, Pan, Shen, Yang, Liu,
  Hao, Jin, Ho, and Xu]{arxiv260208316}
Jiayuan Zhu, Junde Wu, Minhao Hu, Shengda Zhu, Jiazhen Pan, Weixiang Shen,
  Yijun Yang, Fenglin Liu, Jianye Hao, Yueming Jin, Qirong Ho, and Min Xu.
\newblock {SWE Context Bench: A Benchmark for Context Learning in Coding}.
\newblock arXiv preprint arXiv:2602.08316, 2026{\natexlab{c}}.
\newblock URL \url{https://arxiv.org/abs/2602.08316}.

\bibitem[Zhu et~al.(2026{\natexlab{d}})Zhu, Jacob, Ma, Pan, Wang,
  Krishnamurthy, and Kasikci]{arxiv260630560}
Kan Zhu, Mathew Jacob, Chenxi Ma, Yi~Pan, Stephanie Wang, Arvind Krishnamurthy,
  and Baris Kasikci.
\newblock {TraceLab: Characterizing Coding Agent Workloads for LLM Serving}.
\newblock arXiv preprint arXiv:2606.30560, 2026{\natexlab{d}}.
\newblock URL \url{https://arxiv.org/abs/2606.30560}.

\bibitem[Zhu et~al.(2025)Zhu, Jin, Pruksachatkun, Zhang, Liu, Cui, Kapoor,
  Longpre, Meng, Weiss, Barez, Gupta, Dhamala, Merizian, Giulianelli, Coppock,
  Ududec, Sekhon, Steinhardt, Kellermann, Schwettmann, Zaharia, Stoica, Liang,
  and Kang]{arxiv250702825}
Yuxuan Zhu, Tengjun Jin, Yada Pruksachatkun, Andy Zhang, Shu Liu, Sasha Cui,
  Sayash Kapoor, Shayne Longpre, Kevin Meng, Rebecca Weiss, Fazl Barez, Rahul
  Gupta, Jwala Dhamala, Jacob Merizian, Mario Giulianelli, Harry Coppock,
  Cozmin Ududec, Jasjeet Sekhon, Jacob Steinhardt, Antony Kellermann, Sarah
  Schwettmann, Matei Zaharia, Ion Stoica, Percy Liang, and Daniel Kang.
\newblock {Establishing Best Practices for Building Rigorous Agentic
  Benchmarks}.
\newblock arXiv preprint arXiv:2507.02825, 2025.
\newblock URL \url{https://arxiv.org/abs/2507.02825}.

\bibitem[Zhuang et~al.(2026)Zhuang, Chen, Duan, Zheng, Li, and
  Zhang]{arxiv260814380}
Yu~Zhuang, Kefei Chen, Yitong Duan, Shuxin Zheng, Jian Li, and Xu-Yao Zhang.
\newblock {AgentRewind: Recoverable Execution for Long-Horizon LLM Agents}.
\newblock arXiv preprint arXiv:2608.14380, 2026.
\newblock URL \url{https://arxiv.org/abs/2608.14380}.

\end{thebibliography}
\end{document}